\pdfoutput=1
\makeatletter
\AddToHook{package/thm-restate/after}{%
  \@ifundefined{newcounteralias}{}{%
    \renewcommand\thmt@autorefsetup{%
      \@xa\def\csname\thmt@envname autorefname\@xa\endcsname
        \@xa{\thmt@thmname}%
    }%
  }%
}
\makeatother
\documentclass[a4paper,UKenglish,cleveref, autoref,thm-restate,nolineno]{socg-lipics-v2021}

\hideLIPIcs  %

\title{A \texorpdfstring{$(5/3+\eps)$}{(5/3+ε)}-Approximation for 2D Geometric Knapsack Without Rotations and a \texorpdfstring{$(3/2+\eps)$}{(3/2+ε)}-Approximation for Unit Profits} %

\titlerunning{A 5/3-Approximation for 2D Geometric Knapsack, 3/2 for Unit Profits} %

\author{Stefano {Huber}}{Università della Svizzera Italiana, Dalle Molle Institute for Artificial Intelligence, Switzerland}{stefano.huber@usi.ch}{https://orcid.org/0009-0001-7592-6401}{}%

\author{Klaus {Jansen}}{Kiel University, Germany}{kj@informatik.uni-kiel.de}{https://orcid.org/0000-0001-8358-6796}{}

\author{Lis {Pirotton}}{Kiel University, Germany}{lpi@informatik.uni-kiel.de}{https://orcid.org/0009-0001-4984-3696}{}

\authorrunning{S. Huber, K. Jansen, and L. Pirotton} %

\Copyright{Stefano Huber, Klaus Jansen, and Lis Pirotton} %



\category{} %

\relatedversion{} %

\usepackage{mathtools}
\usepackage{booktabs}
\usepackage{xcolor}
\usepackage{todonotes}

\usepackage{tikz}
\usetikzlibrary{arrows.meta}
\definecolor{blueitem}{HTML}{74A6D8}
\definecolor{blueedge}{HTML}{215A95}
\definecolor{orangeitem}{HTML}{F0BA72}
\definecolor{orangeedge}{HTML}{966116}
\definecolor{thinitem}{HTML}{99CEB5}
\definecolor{thinedge}{HTML}{277255}
\definecolor{anchoritem}{HTML}{9477B4}
\definecolor{anchoredge}{HTML}{604585}
\definecolor{pale}{HTML}{E5EAF1}
\definecolor{danger}{HTML}{C96C6C}
\definecolor{muted}{HTML}{4C5968}
\usepackage{algorithm}
\usepackage[noend]{algpseudocode}
\usepackage{etoolbox}
\makeatletter
\patchcmd{\ALG@doentity}{\item[]\nointerlineskip}{}{}{\PackageWarning{SoCG}{Could not patch algorithmicx}}
\makeatother
\usepackage{cleveref}

\newcommand{\eps}{\varepsilon}
\newcommand{\ZZ}{\mathbb{Z}}
\newcommand{\RR}{\mathbb{R}}
\newcommand{\area}{\operatorname{area}}
\newcommand{\OPT}{\operatorname{OPT}}
\newcommand{\ALG}{\operatorname{ALG}}
\newcommand{\dotcup}{\mathbin{\dot\cup}}

\begin{document}

\maketitle

\begin{abstract}
In the two-dimensional geometric knapsack problem, we are given a unit-square knapsack and a set of axis-parallel rectangular items, each with a profit. The goal is to pack a maximum-profit subset of the items into the knapsack without overlap. We study the setting without rotations, where items may be translated but not rotated.
For every fixed $\varepsilon>0$, we give polynomial-time approximation algorithms with ratio $5/3+\varepsilon$ for arbitrary profits and $3/2+\varepsilon$ in the cardinality case, where every item has unit profit. These improve the best previously known bounds of $13/7+\varepsilon$ due to Kar, Khan, and Wiese [STOC '26] and $558/325+\varepsilon$ due to G\'alvez, Grandoni, Ingala, Heydrich, Khan, and Wiese [FOCS '17].
Both guarantees apply to binary-encoded rational inputs with arbitrary item aspect ratios.

The algorithm optimizes over two families of packings: packings into a constant number of rectangular containers, and packings into a boundary L-shaped region together with a constant number of containers. Our main contribution is a structural analysis that turns an optimal packing into three alternative packings (\emph{ring}, \emph{corridor}, and \emph{anchor}), each favoring different types of items.
\end{abstract}

\section{Introduction}\label{sec:introduction}
The two-dimensional geometric knapsack problem combines the selection of valuable items with the geometric constraints of placing them in a limited space. An instance consists of an axis-aligned rectangular knapsack $K=[0,W]\times[0,H]$ with $H,W \in \RR_{>0}$ and a set $I$ of $n$ rectangular items.
After the preprocessing (see \Cref{sec:preliminaries}), we assume that $K=[0,1]\times[0,1]$ and that each item $i\in I$ has width $w_i\in(0,1]$, height $h_i\in(0,1]$, and profit $p_i\in\RR_{>0}$.
The objective is to select a subset $S\subseteq I$ and assign each selected item a position $(x_i,y_i)$ such that
\[
 [x_i,x_i+w_i]\times[y_i,y_i+h_i]\subseteq K
 \qquad \forall i \in S,
\]
the interiors of the selected rectangles are pairwise disjoint, and
the total profit
\[
 p(S)\coloneqq\sum_{i\in S}p_i
\]
is maximized.
In the \emph{cardinality case}, every item has unit profit, so $p(S)=|S|$ and the objective is to pack as many items as possible.
Boundary contacts are allowed. We study the \emph{fixed-orientation} version: items may be translated, but their widths and heights may not be interchanged, i.e., they may not be rotated.
We write $\OPT$ for the maximum
feasible profit; an $\alpha$-approximation returns a feasible packing
of profit at least $\OPT/\alpha$.
All input numbers $W,H,w_i,h_i,p_i$ are rational and encoded in binary, and we write $L_{\mathrm{in}}$ for the total binary encoding length of the instance.

A central part of this problem is that a solution maximizing the packed area is not necessarily the one with the best profit. Early work already studied the area-based knapsack relaxation together with exact algorithms for the geometric problem~\cite{CM04}. The distinction between area and profit is central here: a set containing only a few items may account for almost all of the optimum.

Geometric feasibility creates an additional difficulty beyond the selection problem. A bound on total area is necessary but does not ensure that the selected rectangles can be packed. In particular, long horizontal and vertical items may obstruct each other even when each occupies little area. The problem is strongly NP-hard~\cite{LTWYC90}. A central algorithmic question is therefore how much profit can be preserved when an arbitrary optimal packing is reorganized into a family of packings that can be searched in polynomial time.

\subsection{Related Work}
\begin{table}[tb]
  \caption{Selected approximation factors for two-dimensional geometric
    knapsack. Cardinality means that every item has unit profit.
    For fixed $\varepsilon>0$, polynomial time is measured in the binary input
    length. Pseudo-polynomial time also depends polynomially on the
    numerical values of the dimensions. The quasi-polynomial scheme
    assumes integer data bounded by $2^{(\log n)^{O(1)}}$ and also
    applies when rotations are allowed. A dash indicates that the
    weighted result gives no improvement for cardinality.}
  \label{tab:intro-comparison}
  \centering
  \small
  \setlength{\tabcolsep}{4pt}
  \begin{tabular}{@{}lccl@{}}
    \hline
    Work or setting & Arbitrary profits & Cardinality & Running time \\
    \hline
    \multicolumn{4}{@{}l}{\emph{General rectangles, fixed orientations}}\\
    Caprara--Monaci (2004)~\cite{CM04} & $3+\varepsilon$ & $3+\varepsilon$ & Polynomial \\
    Jansen--Zhang (2004, 2007)~\cite{JZ04,JansenZ04,JZ07} & $2+\varepsilon$ & $2+\varepsilon$ & Polynomial \\
    G\'alvez et al.\ (2017, 2021)~\cite{GGIHKW21} & $17/9+\varepsilon$ & $558/325+\varepsilon$ & Polynomial \\
    Kar--Khan--Wiese (2026)~\cite{KKW26} & $13/7+\varepsilon$ & --- & Polynomial \\
    \textbf{This work} & {\boldmath$5/3+\varepsilon$} & {\boldmath$3/2+\varepsilon$} & Polynomial \\
    \hline
    G\'alvez et al.\ (2021)~\cite{GGKRW21} & $4/3+\varepsilon$ & $4/3+\varepsilon$ & Pseudo-polynomial \\
    Adamaszek--Wiese (2015)~\cite{AW15} & $1+\varepsilon$ & $1+\varepsilon$ & Quasi-polynomial \\
    \hline
    \multicolumn{4}{@{}l}{\emph{General rectangles, $90^\circ$ rotations allowed}}\\
    G\'alvez et al.\ (2017, 2021)~\cite{GGIHKW21} & $3/2+\varepsilon$ & $4/3+\varepsilon$ & Polynomial \\
    Kar--Khan--Wiese (2026)~\cite{KKW26} & $190/127+\varepsilon$ & $1+\varepsilon$ & Polynomial \\
    G\'alvez et al.\ (2021)~\cite{GGKRW21} & $4/3+\varepsilon$ & $5/4+\varepsilon$ & Pseudo-polynomial \\
    \hline
    \multicolumn{4}{@{}l}{\emph{Restricted instances and resource augmentation}}\\
    Bounded density range~\cite{BCJPS09} & $1+\varepsilon$ & $1+\varepsilon$ & Polynomial \\
    Square items~\cite{JSO12,LDHZB13,HW19} & $1+\varepsilon$ & $1+\varepsilon$ & Polynomial \\
    One side enlarged~\cite{JSO09} & $1+\varepsilon$ & $1+\varepsilon$ & Polynomial \\
    Both sides enlarged~\cite{HW19} & $1$ & $1$ & Polynomial \\
    \hline
  \end{tabular}
\end{table}

For arbitrary profits, Caprara and Monaci~\cite{CM04} gave a polynomial-time $(3+\eps)$-approximation for 2D Knapsack. Jansen and Zhang~\cite{JZ04,JZ07} improved the ratio to $2+\eps$.
In a separate paper devoted to the cardinality case, Jansen and Zhang~\cite{JansenZ04} gave a simpler algorithm with the same absolute guarantee.
G\'alvez, Grandoni, Ingala, Heydrich, Khan, and Wiese~\cite{GGIHKW21} were the first to break the barrier of $2$: They obtained $17/9+\eps$ for arbitrary profits and $558/325+\eps<1.717+\eps$ in the cardinality case. They also showed that packings into a constant number of containers alone cannot yield a ratio better than $2$. Recently, Kar, Khan, and Wiese~\cite{KKW26} improved the ratio for arbitrary profits to $13/7+\eps$.

Stronger guarantees are known if more time is allowed. G\'alvez, Grandoni, Khan, Ram{\'{\i}}rez{-}Romero, and Wiese~\cite{GGKRW21} obtained a $(4/3+\eps)$-approximation in time $(nN)^{O_\eps(1)}$ for integral item dimensions and an $N\times N$ knapsack.
Adamaszek and Wiese~\cite{AW15} gave a quasi-polynomial-time approximation scheme (QPTAS) for quasi-polynomially bounded integer data. Both results apply to arbitrary profits and hence to cardinality.
Focusing on the running time, Buchem, Deuker, and Wiese~\cite{BDW24} obtained near-linear-time and dynamic algorithms with ratios $2+\eps$ without rotations and $17/9+\eps$ with rotations.

Allowing $90^\circ$ rotations changes the problem substantially. Kar, Khan, and Wiese~\cite{KKW26} obtained a polynomial-time approximation scheme (PTAS) for cardinality with rotations, improving on the $4/3+\eps$ ratio of G\'alvez, Grandoni, Ingala, Heydrich, Khan, and Wiese~\cite{GGIHKW21}. For arbitrary profits with rotations, they obtained a ratio of $190/127+\eps$ and a PTAS when every item is sufficiently thin in at least one dimension~\cite{KKW26}. Without rotations, the existence of a PTAS remains open even for cardinality~\cite{MPP23,KKW26}.

For cardinality, deciding whether $k$ items fit is $W[1]$-hard parameterized by $k$, with or without rotations~\cite{GKW19}. Grandoni, Kratsch, and Wiese~\cite{GKW19} gave a parameterized approximation scheme when rotations are allowed. Mari, Picavet, and Pilipczuk~\cite{MPP23} obtained such a scheme without rotations when all items are at least as wide as they are tall, the dimensions are polynomially bounded integers, and the knapsack has bounded aspect ratio.

Polynomial-time approximation schemes are also known if the range of the profit to area ratio is bounded by a constant~\cite{BCJPS09}. For square items, Baker et al.~\cite{BCCL83} already studied the maximum number of squares that fit in a rectangle. Jansen and Zhang~\cite{JansenZ04} gave a PTAS for this case, and Lan et al.~\cite{LDHZB13} gave an efficient PTAS (EPTAS) for packing unit-profit squares into a square.
For arbitrary square profits, Jansen and Solis-Oba~\cite{JSO12} gave a PTAS and Heydrich and Wiese~\cite{HW19} an EPTAS. For $d$-dimensional hypercubes, Harren~\cite{Harren09} gave a $(1+1/2^d+\eps)$-approximation, and Jansen, Khan, Lira, and Sreenivas~\cite{JKLS22} a PTAS. Under \emph{resource augmentation}, where the knapsack is enlarged by a factor $1+\eps$ and the solution is compared with the optimum for the original knapsack, there is a PTAS for augmentation in both dimensions~\cite{FGJS08} and in only one dimension~\cite{JSO09}. Heydrich and Wiese~\cite{HW19} improved the running time to that of an EPTAS and obtained a solution of profit at least $\OPT$.
If the packing is separable by guillotine cuts, there are a QPTAS for the cardinality case under the assumption that the input data are quasi-polynomially bounded integers~\cite{ACCKPSW15} and a pseudo-polynomial-time approximation scheme~\cite{KMSW21}.
Table~\ref{tab:intro-comparison} summarizes the landscape of these related approximation results.

\subsection{Our Contribution}
We improve the approximation guarantee for arbitrary weighted
items to $5/3+\eps$ and for the cardinality case, where every item has unit profit, to $3/2+\eps$. Both algorithms allow no rotations of the items. Both guarantees apply to binary-encoded rational instances and require no restriction on the aspect ratios of the items.

\begin{restatable}{theorem}{mainthm}
\label{thm:intro-main}
For every fixed $\eps>0$, there is a polynomial-time
$(5/3+\eps)$-approximation algorithm for weighted two-dimensional
geometric knapsack without rotations. Its running time is
$n^{O_\eps(1)}\operatorname{poly}(L_{\mathrm{in}})$, where
$L_{\mathrm{in}}$ is the total binary input length.
\end{restatable}

\begin{restatable}{theorem}{unitthm}
    For every fixed $\eps>0$ there is a polynomial-time $(3/2+\eps)$-approximation algorithm for the cardinality case of two-dimensional geometric knapsack without rotations. Its running time is $n^{O_\eps(1)}\operatorname{poly}(L_{\mathrm{in}})$, where $L_{\mathrm{in}}$ is the total binary input length.
\end{restatable}

The algorithm uses two families of packings. The first packs items into a constant number of rectangular containers. The second uses a boundary L together with a constant number of containers outside it. The number of containers depends only on $\eps$. Optimization within these families uses the container and L-packing routines of~\cite{GGIHKW21}.

Our contribution is the structural analysis showing that these families contain a sufficiently profitable solution.
The analysis starts from an optimal packing and constructs a ring packing, a corridor packing, and an anchor packing from a common subset of its items. Combining their profit bounds gives the guarantee for arbitrary profits.
In the cardinality case, at most a constant number of items can be large in both dimensions, so the ring and corridor bounds suffice when the optimum is large. For small optima, the container search can use one singleton container per item.

\section{Preliminaries}\label{sec:preliminaries}

\paragraph*{Notation.}
For an item $i\in I$, write $\area(i)\coloneqq w_ih_i$. For a set of items $X\subseteq I$, let
\[
 p(X)\coloneqq\sum_{i\in X}p_i,\qquad
 \area(X)\coloneqq\sum_{i\in X}\area(i).
\]
For a rectangular region $B$, $w(B)$ and $h(B)$ denote its dimensions, and $\area(B)\coloneqq w(B)h(B)$. A packing $\Pi$ consists of a selected item set and its placement, and $p(\Pi)$ is the profit of the selected set. We write $[m]\coloneqq\{1,\dots,m\}$ and $\dotcup$ for a disjoint union. Throughout, a \emph{constant} is a quantity that depends only on $\eps$, and not on the number of items, their sizes, or their profits.

\paragraph*{Preprocessing.}
We discard every item of profit zero and every item that does not fit into the knapsack on its own, and we scale the knapsack to $K=[0,1]^2$. The scaling may stretch the two axes by different factors. This is harmless because items are never rotated: a width remains a width and a height remains a height. Hence, packings of the original and of the scaled instance correspond one-to-one, with equal profits, and the encoding length of the scaled instance is polynomial in $L_{\mathrm{in}}$. From now on, every item satisfies $0<w_i,h_i\le1$ and $p_i>0$.

\paragraph*{Long, short, horizontal, and vertical items.}
Fix thresholds $\ell\in(1/2,1)$ and $\eta\in(0,1/2)$; their values are chosen in \Cref{sec:structural-results}. An item $i$ is \emph{long} if $\max\{w_i,h_i\}>\ell$, and \emph{short} otherwise. A long item $i$ with $\min\{w_i,h_i\}\le\eta$ is \emph{horizontal} if $w_i>\ell$, and \emph{vertical} if $h_i>\ell$. Since $\eta<1/2<\ell$, exactly one of the two cases holds. A long item with $\min\{w_i,h_i\}>\eta$ is neither horizontal nor vertical.

\subsection{Containers}\label{sec:containers}
We use the container framework of~\cite{GGIHKW21}.

\begin{definition}[Container packing]\label{def:container-packing}
A \emph{container} is a rectangle $C=[x_C,x_C+a_C]\times[y_C,y_C+b_C]\subseteq K$, given by its position $(x_C,y_C)$ and its size $a_C\times b_C$, together with a \emph{type} (horizontal, vertical, area, or singleton).
A set of items $S$ is \emph{packed in} $C$ if the items of $S$ are placed inside $C$ with pairwise disjoint interiors and, depending on the type of $C$, the following holds:
\begin{itemize}
    \item \emph{Horizontal}: the items are stacked on top of each other, i.e., the intervals $[y_i,y_i+h_i]$, $i\in S$, have pairwise disjoint interiors.
    \item \emph{Vertical}: the items are placed side by side, i.e., the intervals $[x_i,x_i+w_i]$, $i\in S$, have pairwise disjoint interiors.
    \item \emph{Area with smallness $\delta\in(0,1)$}: every $i\in S$ satisfies $w_i\le\delta a_C$ and $h_i\le\delta b_C$. The placement inside $C$ is otherwise arbitrary.
    \item \emph{Singleton}: $|S|\le1$.
\end{itemize}
A \emph{container packing} of $S$ consists of containers $C_1,\dots,C_m$ with pairwise disjoint interiors and a partition $S=S_1\dotcup\dots\dotcup S_m$ such that $S_j$ is packed in $C_j$ for every $j\in[m]$.
\end{definition}

Every container packing is a feasible packing. Whether a set of items can be packed in a container is decided by simple numerical conditions.

\begin{restatable}[What fits into a container]{lemma}{containerfit}\label{lem:container-fit}
Let $C$ be a container of size $a_C\times b_C$ and let $S$ be a set of items.
\begin{enumerate}
    \item If $C$ is horizontal, then $S$ can be packed in $C$ if and only if $w_i\le a_C$ for all $i\in S$ and $\sum_{i\in S}h_i\le b_C$. The vertical case is symmetric.
    \item If $C$ is an area container with smallness $\delta<1/2$, every $i\in S$ satisfies $w_i\le\delta a_C$ and $h_i\le\delta b_C$, and $\area(S)\le(1-2\delta)a_Cb_C$, then $S$ can be packed in $C$ by Next-Fit-Decreasing-Height strategy (NFDH) (\Cref{thm:nfdh}).
\end{enumerate}
In both cases, a packing can be computed in polynomial time if the conditions hold.
\end{restatable}

The proof is in \Cref{app:searches}.

\paragraph*{L-and-container packings.}
The second family of packings adds a boundary L, which holds long items, to a container packing of short items~\cite[Definition~2]{GGIHKW21}. For $a,b\in[0,1]$, let the L-shaped boundary be:
\[
 L(a,b)\coloneqq([0,a]\times[0,1])\cup([0,1]\times[0,b]).
\]

\begin{definition}[L-and-container packing]\label{def:lc-packing}
Let $a,b\in[0,1]$. An \emph{L-and-container packing} of a set $S\subseteq I$ with \emph{arms} $a$ and $b$ consists of a partition $S=S_{\rm L}\dotcup S_{\rm C}$ such that the following holds.
\begin{enumerate}
    \item Every item of $S_{\rm L}$ is horizontal or vertical. The horizontal items of $S_{\rm L}$ are placed in the bottom arm $[0,1]\times[0,b]$, the vertical items of $S_{\rm L}$ in the left arm $[0,a]\times[0,1]$, and all items of $S_{\rm L}$ have pairwise disjoint interiors.
    \item Every item of $S_{\rm C}$ is short, and $S_{\rm C}$ has a container packing whose containers lie in $[a,1]\times[b,1]$.
\end{enumerate}
\end{definition}

Every L-and-container packing is feasible, since $L(a,b)$ and $[a,1]\times[b,1]$ have disjoint interiors. Since $S_{\rm L}$ consists of long items and $S_{\rm C}$ of short items, the L and the containers can be filled independently from disjoint sets of items. The definition places the L at the bottom-left corner of $K$. This is no restriction: reflecting $K$ along $x=1/2$ or $y=1/2$ moves the L to any other corner, does not rotate any item, and preserves all arm and container sizes. So it suffices to search for packings with the L at the bottom-left corner, as \Cref{alg:search} does.

\paragraph*{Guessable packings.}
Container sizes and arm thicknesses are real numbers and cannot be enumerated directly. Following~\cite[Section~3.1]{GGIHKW21}, the algorithm takes them from a polynomial-size list (called \emph{candidate list} $\mathcal{L}$), consisting of values computed from the input together with constantly many fixed values.

\begin{definition}[Guessable packing]\label{def:guessable}
Let $W_I=\{w_i:i\in I\}$ and $H_I=\{h_i:i\in I\}$. For a finite set $Q\subseteq\RR$ and $k\in\ZZ_{\ge0}$, let
\[
 Q^{(k)}\coloneqq\Bigl\{\,x_1+\dots+x_l+t\,x_{l+1} \;:\; l\le k,\ x_1,\dots,x_{l+1}\in Q,\ t\in\{0,1,\dots,n\}\,\Bigr\}.
\]
Let $c,k\in\ZZ_{\ge0}$ be constants and let $\Lambda\subseteq(0,1]$ be a finite set that depends only on $\eps$. The \emph{candidate list} is
\[
 \mathcal L\coloneqq\bigl(W_I^{(k)}\cup H_I^{(k)}\cup\Lambda\bigr)\cap[0,1].
\]
A container packing is \emph{guessable} if it uses at most $c$ containers and every container has width and height in $\mathcal L$. An L-and-container packing with arms $a$ and $b$ is \emph{guessable} if its L is guessable, i.e., $a,b\in\mathcal L$, and the container packing of $S_{\rm C}$ in $[a,1]\times[b,1]$ is guessable.
\end{definition}

The list $\mathcal L$ has at most $O(n^{k+2})+|\Lambda|$ elements, each of encoding length polynomial in $L_{\mathrm{in}}$, and it can be computed in polynomial time. It contains $0$ (take $l=t=0$). The input-derived part $W_I^{(k)}\cup H_I^{(k)}$ suffices for all container sizes: the analysis of the searches in \Cref{sec:searches} rounds every container inward to sizes in this set. The constant part $\Lambda$ is only needed for the arm thicknesses of the boundary L in the ring packing (\Cref{sec:structural-results}), which are multiples of a carefully fixed $\gamma$ such that $1/\gamma \in \mathbb{Z}_{>0}$. Hence we take $\Lambda=\{j\gamma: j\in[1/\gamma]\}$.

\paragraph*{Resource augmentation.}
All three constructions presented in \Cref{sec:three-packings} turn parts of a packing into containers with the following result. It states that if a box is enlarged slightly in one direction, then almost all profit packed in it can be rearranged into constantly many containers.

\begin{lemma}[Resource augmentation {\cite[Lemma~11]{GGIHKW21}}]\label{lem:augmentation-rounding}
There are absolute constants $C_{\rm RA}\ge1$ and $0<r_{\rm RA}\le1/C_{\rm RA}$ such that the following holds. For every $s\in(0,r_{\rm RA}]$, if a set of items $X$ has a packing in a box of size $u\times v$, then there is a subset $X'\subseteq X$ with
\[
 p(X')\ge(1-C_{\rm RA}\,s)\,p(X)
\]
that has a container packing in a box of size $u\times(1+s)v$ with $O_s(1)$ containers, whose area containers have smallness at most $s$. The symmetric statement, with $(1+s)u\times v$, holds as well.
\end{lemma}

This is a restatement of~\cite[Lemma~11]{GGIHKW21}, which expresses the profit loss as $O(s)$ and does not state the smallness of the area containers; \Cref{rem:augmentation} in \Cref{app:searches} explains why the two formulations are equivalent.

\subsection{Searching the two families}\label{sec:searches}
The algorithm optimizes over the two families of packings by exhaustive search, following the approach of~\cite[Theorems~10 and~13]{GGIHKW21}. Fix constants $\eps_{\rm S}$, $\delta$, $c$, $k$, and a finite set $\Lambda$, and let $\mathcal L$ be the candidate list of \Cref{def:guessable}. Both searches use the following two PTASs as subroutines, each run with accuracy $\eps_{\rm S}$. The first fills given containers; for a set of items $I'$ and placed containers $\mathcal C$ with pairwise disjoint interiors, let $\OPT_{\mathcal C}(I')$ be the maximum profit of a subset of $I'$ that has a container packing in $\mathcal C$.

\begin{restatable}[Filling given containers {\cite[based on Lemma~9]{GGIHKW21}}]{lemma}{containerfilling}\label{lem:container-filling}
Let $\eps_{\rm S}>0$, $\delta\in(0,1/8]$, and $m\in\ZZ_{\ge0}$ be fixed. Given a set of items $I'$ and placed containers $\mathcal C=(C_1,\dots,C_m)$ with pairwise disjoint interiors, in which every area container has smallness $\delta$, one can compute in polynomial time a container packing in $\mathcal C$ of a set $S\subseteq I'$ with
\[
 p(S)\ge(1-\eps_{\rm S})(1-6\delta)\,\OPT_{\mathcal C}(I').
\]
\end{restatable}

\begin{theorem}[PTAS for L-packings {\cite[Theorem~1]{GGIHKW21}}]\label{thm:l-packing}
Let $\eps_{\rm S}>0$ be fixed. Given $a,b\in[0,1]$, a set $I_{\rm hor}$ of items with $w_i>1/2$, and a disjoint set $I_{\rm ver}$ of items with $h_i>1/2$, one can compute in polynomial time a set $S\subseteq I_{\rm hor}\cup I_{\rm ver}$ together with a packing of $S$ in $L(a,b)$, in which the items of $I_{\rm hor}$ lie in $[0,1]\times[0,b]$ and the items of $I_{\rm ver}$ in $[0,a]\times[0,1]$, such that $p(S)$ is at least $(1-\eps_{\rm S})$ times the maximum profit of such a packing.
\end{theorem}

\Cref{alg:search} describes both searches. The \emph{container search} (mode C) uses only the arms $a=b=0$ and fills the containers with arbitrary items. The \emph{L-and-container search} (mode LC) enumerates all arms $a,b\in\mathcal L$, fills the L with horizontal and vertical items using \Cref{thm:l-packing}, and fills the remaining containers with short items using \Cref{lem:container-filling}.

\begin{algorithm}[htb]
\caption{Container search and L-and-container search}\label{alg:search}
\begin{algorithmic}[1]
\Require items $I$; constants $\eps_{\rm S}, \delta, c, k, \Lambda, \ell, \eta$; mode $\in\{\textsc{C},\textsc{LC}\}$
\State compute $\mathcal L=\bigl(W_I^{(k)}\cup H_I^{(k)}\cup\Lambda\bigr)\cap[0,1]$ and set $\Pi^*\gets\emptyset$
\If{mode $=\textsc{C}$} $A\gets\{(0,0)\}$, $I_{\rm C}\gets I$
\Else\ $A\gets\mathcal L\times\mathcal L$, $I_{\rm C}\gets\{i\in I: i\text{ short}\}$
\EndIf
\For{every $(a,b)\in A$}
  \If{mode $=\textsc{LC}$}
    \State $\Pi_{\rm L}\gets$ L-packing of horizontal and vertical items in $L(a,b)$ \Comment{\Cref{thm:l-packing}}
  \Else\ $\Pi_{\rm L}\gets\emptyset$
  \EndIf
  \For{every $m\le c$}
    \For{every guess of containers $C_1,\dots,C_m$ with types and sizes $(a_j,b_j)\in\mathcal L^2$}
      \Statex \hskip\algorithmicindent\hskip\algorithmicindent\hskip\algorithmicindent \textit{(every area container gets smallness $\delta$)}
      \For{every relation (left/right/below/above) of $C_j$ to $C_{j'}$ for all $j<j'$}
        \State solve the LP in the bottom-left corners $(x_j,y_j)$ of $C_1,\dots,C_m$:
        \Statex \hskip\algorithmicindent\hskip\algorithmicindent\hskip\algorithmicindent\hskip\algorithmicindent $a\le x_j\le1-a_j$, $b\le y_j\le1-b_j$, and $x_j+a_j\le x_{j'}$ if $C_j$ is left of $C_{j'}$, etc.
        \If{the LP is feasible}
          \State place $C_1,\dots,C_m$ at the LP solution; \textbf{break}
        \EndIf
      \EndFor
      \If{no LP was feasible} \textbf{continue}
      \EndIf
      \State $\Pi_{\rm C}\gets$ filling of $C_1,\dots,C_m$ with items of $I_{\rm C}$ \Comment{\Cref{lem:container-filling}}
      \If{$p(\Pi_{\rm L})+p(\Pi_{\rm C})>p(\Pi^*)$} $\Pi^*\gets\Pi_{\rm L}\cup\Pi_{\rm C}$
      \EndIf
    \EndFor
  \EndFor
\EndFor
\State \Return $\Pi^*$
\end{algorithmic}
\end{algorithm}

Both PTASs are run with accuracy $\eps_{\rm S}$. For fixed constants, there are $|\mathcal L|^{O(c)}$ choices of arms, types, and sizes, and $4^{\binom c2}$ choices of relations (left, right, below, above), so the number of iterations is polynomial. Two containers with disjoint interiors are always separated by a vertical or a horizontal line, so the containers can be placed if and only if one of the LPs is feasible (see \Cref{lem:container-placement} in \Cref{app:searches}).

\begin{restatable}[Container search {\cite[based on Theorem~10]{GGIHKW21}}]{theorem}{containersearch}\label{thm:container-search}
Let $\eps_{\rm S}\in(0,1)$, $\delta\in(0,1/8]$ with $3\delta\le\eps_{\rm S}$, and $k\ge1/\eps_{\rm S}$, and let $c$ and $\Lambda$ be fixed. If there is a container packing of profit $p$ with at most $c$ containers, in which every area container has smallness at most $\delta/2$, then the container search returns a feasible packing of profit at least $(1-\eps_{\rm S})^2(1-6\delta)\,p$. Its running time is polynomial in $L_{\mathrm{in}}$.
\end{restatable}

\begin{restatable}[L-and-container search {\cite[based on Theorem~13]{GGIHKW21}}]{theorem}{lcsearch}\label{thm:lc-search}
Under the assumptions of \Cref{thm:container-search}, if there is an L-and-container packing of profit $p$ with arms $a,b\in\mathcal L$ and at most $c$ containers, in which every area container has smallness at most $\delta/2$, then the L-and-container search returns a feasible packing of profit at least $(1-\eps_{\rm S})^2(1-6\delta)\,p$. Its running time is polynomial in $L_{\mathrm{in}}$.
\end{restatable}

We give the proofs of \Cref{thm:container-search,thm:lc-search} in \Cref{app:searches} for completeness.

\Cref{thm:container-search,thm:lc-search} reduce the problem to existential statements: in \Cref{sec:structural-results}, we show that there \emph{exists} a container packing or an L-and-container packing of large profit, with at most $c$ containers, area containers of smallness at most $\delta/2$, and arms in $\Lambda\cup\{0\}\subseteq\mathcal L$. These results are purely existential: their proofs modify an optimal packing, which the algorithm does not know. By \Cref{thm:container-search,thm:lc-search}, we guarantee that a polynomial algorithm nevertheless finds a packing whose profit is at least a $(1-\eps_{\rm S})^2(1-6\delta)$ fraction of the profit of such a packing.

\section{Structural Results}\label{sec:structural-results}
Fix an optimal packing $O^*$. In this section, we show that three structured packings of large profit exist. All three are obtained from the same witness $O\subseteq O^*$: the \emph{ring packing} favors thin items, the \emph{corridor packing} favors fat items, and the \emph{anchor packing} preserves the items that are large in both dimensions.

\subsection{The Common Witness and the Item Classes}\label{sec:witness}

\paragraph*{Parameters.}
Fix an accuracy parameter $\xi\in(0,1/100)$ and set $\kappa\coloneqq\xi/4$. We choose constants $\tau,\eta,d,\gamma$ with
\[
 0<\tau\le\eta\le\xi/4000,\qquad
 0<d\le\xi/4000,\qquad
 \gamma=1/m_\gamma\le\kappa/1000 \text{ for some } m_\gamma\in\ZZ_{>0},
\]
and set $\ell\coloneqq1/2+d$. Hence $\ell$ and $\eta$ are the thresholds of \Cref{sec:preliminaries}, and $\gamma$ is the grid spacing defining $\Lambda$. The remaining parameters are internal to the three constructions; \Cref{app:parameters} lists all parameters in the order in which they are chosen.

\paragraph*{The common witness.}
The witness is obtained from the corridor decomposition of~\cite{GGIHKW21}, combined with the two processing orders of Kar, Khan, and Wiese~\cite{KKW26}.

\begin{restatable}[Common witness]{lemma}{corridorwitnesslemma}\label{lem:corridor-witness}
There are a set $O\subseteq O^*$ and a partition $O=F\dotcup T_H\dotcup T_V$ with
\[
 P\coloneqq p(O)\ge(1-\xi)\OPT,\qquad
 \sum_{i\in T_H}h_i\le\tau,\qquad
 \sum_{i\in T_V}w_i\le\tau.
\]
\end{restatable}

We call $T\coloneqq T_H\dotcup T_V$ the \emph{thin} items and $F\coloneqq O\setminus T$ the \emph{fat} items. The witness and its partition are fixed for all three constructions. The witness is used only in the analysis; the algorithm never computes it.

\paragraph*{Item classes.}
Define the set $G$ of items that are large in both dimensions, and its complement $J$, by
\[
 G\coloneqq\{i\in O:\min\{w_i,h_i\}>\eta\},\qquad J\coloneqq O\setminus G.
\]
Every thin item satisfies $\min\{w_i,h_i\}\le\tau\le\eta$, so $G\subseteq F$. Each item of $G$ has area greater than $\eta^2$, hence $|G|<1/\eta^2$. We partition $J$ by thinness and length:
\[
 \begin{aligned}
 L_T&\coloneqq \{i\in T:\max\{w_i,h_i\}>\ell\},&
 S_T&\coloneqq T\setminus L_T,\\
 L_F&\coloneqq \{i\in F\setminus G:\max\{w_i,h_i\}>\ell\},&
 S_F&\coloneqq (F\setminus G)\setminus L_F.
 \end{aligned}
\]
Every long item of $J$ is horizontal or vertical in the sense of \Cref{sec:preliminaries}, and every long item of $T_H$ (resp.\ $T_V$) is horizontal (resp.\ vertical), since its height (resp.\ width) is at most $\tau<\ell$ (see also \Cref{lem:long-thin}). We write the profits of the classes as
\[
 t\coloneqq p(T),\qquad
 l\coloneqq p(L_T),\qquad
 f\coloneqq p(F),\qquad
 g\coloneqq p(G).
\]
Then $P=f+t$, $p(S_T)=t-l$, and $p(L_F)+p(S_F)=f-g$. \Cref{fig:classes} depicts the classes.

\usetikzlibrary{calc,decorations.pathreplacing}
\providecolor{blueitem}{HTML}{74A6D8}
\providecolor{blueedge}{HTML}{215A95}
\providecolor{orangeitem}{HTML}{F0BA72}
\providecolor{orangeedge}{HTML}{966116}
\providecolor{thinitem}{HTML}{99CEB5}
\providecolor{thinedge}{HTML}{277255}
\providecolor{pale}{HTML}{E5EAF1}
\providecolor{muted}{HTML}{4C5968}
\providecommand{\LT}{L_T}
\providecommand{\LF}{L_F}
\providecommand{\ST}{S_T}
\providecommand{\SF}{S_F}
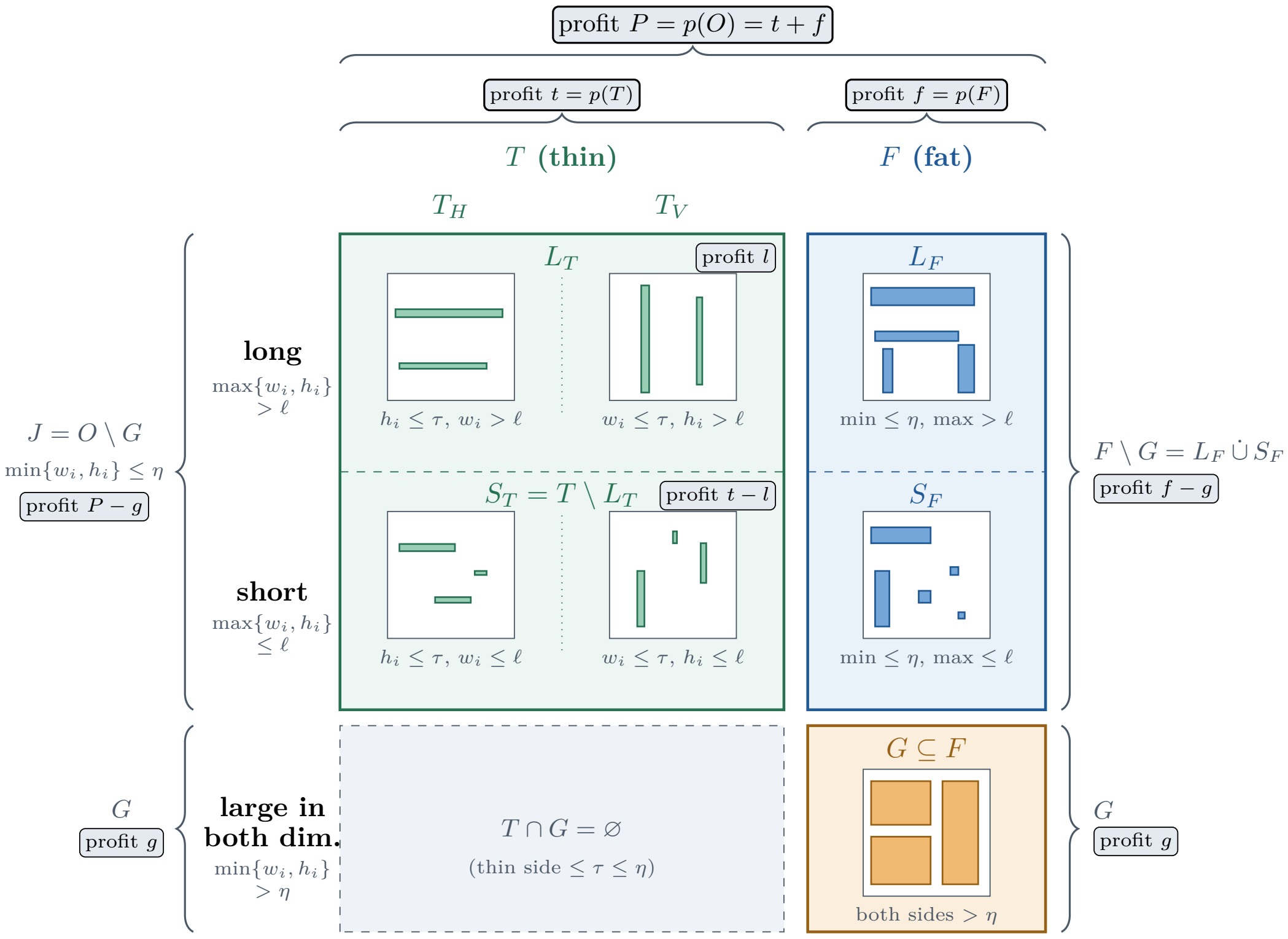
\begin{figure}[t]
\centering
\resizebox{\textwidth}{!}{%
\begin{tikzpicture}[
  font=\small,
  thin item/.style={fill=thinitem,draw=thinedge,line width=.6pt},
  fat item/.style={fill=blueitem,draw=blueedge,line width=.6pt},
  g item/.style={fill=orangeitem,draw=orangeedge,line width=.6pt},
  knap/.style={draw=muted,line width=.4pt,fill=white},
  cond/.style={font=\scriptsize,text=muted,align=center},
  coef/.style={font=\scriptsize,draw=muted,fill=white,rounded corners=2pt,inner sep=2pt},
  brace/.style={decorate,decoration={brace,amplitude=6pt},muted,line width=.7pt},
  prof/.style={font=\scriptsize,draw=black,text=black,fill=pale,rounded corners=2pt,inner sep=2pt},
]
\def\kS{1.6}
\newcommand{\knap}[1]{\draw[knap] (#1) rectangle ++(\kS,\kS);}

\begin{scope}
  \node[text=thinedge,font=\bfseries] at (4.2,10.15) {$T$ (thin)};
  \node[text=thinedge,font=\bfseries] at (2.8,9.55) {$T_H$};
  \node[text=thinedge,font=\bfseries] at (5.6,9.55) {$T_V$};
  \node[text=blueedge,font=\bfseries] at (8.8,10.15) {$F$ (fat)};

  \draw[brace] (1.4,10.5) -- node[above=7pt,prof] {profit $t=p(T)$} (7.0,10.5);
  \draw[brace] (7.3,10.5) -- node[above=7pt,prof] {profit $f=p(F)$} (10.3,10.5);
  \draw[brace] (1.4,11.35) -- node[above=7pt,prof,font=\small] {profit $P=p(O)=t+f$} (10.3,11.35);

  \draw[thinedge,line width=1pt,fill=thinitem!18] (1.4,3.2) rectangle (7.0,9.2);
  \draw[blueedge,line width=1pt,fill=blueitem!15] (7.3,3.2) rectangle (10.3,9.2);
  \draw[orangeedge,line width=1pt,fill=orangeitem!25] (7.3,0.4) rectangle (10.3,3.0);
  \draw[muted,dashed,fill=pale!60] (1.4,0.4) rectangle (7.0,3.0);
  \draw[thinedge,dashed] (1.4,6.2) -- (7.0,6.2);
  \draw[blueedge,dashed] (7.3,6.2) -- (10.3,6.2);
  \draw[thinedge,dotted] (4.2,6.95) -- (4.2,8.65);
  \draw[thinedge,dotted] (4.2,3.95) -- (4.2,5.65);

  \node[align=center,font=\bfseries] at (0.55,7.7) {long};
  \node[cond] at (0.55,7.15) {$\max\{w_i,h_i\}$\\$>\ell$};
  \node[align=center,font=\bfseries] at (0.55,4.7) {short};
  \node[cond] at (0.55,4.15) {$\max\{w_i,h_i\}$\\$\le\ell$};
  \node[align=center,font=\bfseries] at (0.55,1.95) {large in};
  \node[align=center,font=\bfseries] at (0.55,1.6) {both dim.};
  \node[cond] at (0.55,1.05) {$\min\{w_i,h_i\}$\\$>\eta$};
  \draw[brace] (-0.45,3.2) -- node[left=7pt,align=center,font=\small] {$J=O\setminus G$\\[1pt]\scriptsize $\min\{w_i,h_i\}\le\eta$\\[3pt]\tikz\node[prof]{profit $P-g$};} (-0.45,9.2);
  \draw[brace] (-0.45,0.4) -- node[left=7pt,font=\small,align=center] {$G$\\[3pt]\tikz\node[prof]{profit $g$};} (-0.45,3.0);

  \node[text=thinedge,font=\bfseries] at (4.2,8.9) {$\LT$};
  \node[prof,anchor=east] at (6.9,8.9) {profit $l$};
  \coordinate (a) at (2.0,7.1); \knap{a}
  \draw[thin item] ($(a)+(0.1,1.05)$) rectangle ++(1.35,0.1);
  \draw[thin item] ($(a)+(0.15,0.4)$) rectangle ++(1.1,0.07);
  \coordinate (b) at (4.8,7.1); \knap{b}
  \draw[thin item] ($(b)+(0.4,0.1)$) rectangle ++(0.1,1.35);
  \draw[thin item] ($(b)+(1.1,0.2)$) rectangle ++(0.07,1.1);
  \node[cond] at (2.8,6.85) {$h_i\le\tau$, $w_i>\ell$};
  \node[cond] at (5.6,6.85) {$w_i\le\tau$, $h_i>\ell$};

  \node[text=blueedge,font=\bfseries] at (8.8,8.9) {$\LF$};
  \coordinate (e) at (8.0,7.1); \knap{e}
  \draw[fat item] ($(e)+(0.1,1.2)$) rectangle ++(1.3,0.22);
  \draw[fat item] ($(e)+(0.15,0.75)$) rectangle ++(1.05,0.12);
  \draw[fat item] ($(e)+(1.2,0.1)$) rectangle ++(0.2,0.6);
  \draw[fat item] ($(e)+(0.25,0.1)$) rectangle ++(0.12,0.55);
  \node[cond] at (8.8,6.85) {$\min\le\eta$, $\max>\ell$};

  \node[text=thinedge,font=\bfseries] at (4.2,5.9) {$\ST=T\setminus\LT$};
  \node[prof,anchor=east] at (6.9,5.9) {profit $t-l$};
  \coordinate (c) at (2.0,4.1); \knap{c}
  \draw[thin item] ($(c)+(0.15,1.1)$) rectangle ++(0.7,0.09);
  \draw[thin item] ($(c)+(0.6,0.45)$) rectangle ++(0.45,0.07);
  \draw[thin item] ($(c)+(1.1,0.8)$) rectangle ++(0.15,0.05);
  \coordinate (d) at (4.8,4.1); \knap{d}
  \draw[thin item] ($(d)+(0.35,0.15)$) rectangle ++(0.09,0.7);
  \draw[thin item] ($(d)+(1.15,0.7)$) rectangle ++(0.07,0.5);
  \draw[thin item] ($(d)+(0.8,1.2)$) rectangle ++(0.05,0.15);
  \node[cond] at (2.8,3.85) {$h_i\le\tau$, $w_i\le\ell$};
  \node[cond] at (5.6,3.85) {$w_i\le\tau$, $h_i\le\ell$};

  \node[text=blueedge,font=\bfseries] at (8.8,5.9) {$\SF$};
  \coordinate (f) at (8.0,4.1); \knap{f}
  \draw[fat item] ($(f)+(0.1,1.2)$) rectangle ++(0.75,0.2);
  \draw[fat item] ($(f)+(0.15,0.15)$) rectangle ++(0.18,0.7);
  \draw[fat item] ($(f)+(0.7,0.45)$) rectangle ++(0.15,0.15);
  \draw[fat item] ($(f)+(1.1,0.8)$) rectangle ++(0.1,0.1);
  \draw[fat item] ($(f)+(1.2,0.25)$) rectangle ++(0.08,0.08);
  \node[cond] at (8.8,3.85) {$\min\le\eta$, $\max\le\ell$};

  \node[cond,font=\small] at (4.2,1.7) {$T\cap G=\varnothing$};
  \node[cond] at (4.2,1.2) {(thin side $\le\tau\le\eta$)};
  \node[text=orangeedge,font=\bfseries] at (8.8,2.7) {$G\subseteq F$};
  \coordinate (g) at (8.0,0.85); \knap{g}
  \draw[g item] ($(g)+(0.1,0.15)$) rectangle ++(0.75,0.6);
  \draw[g item] ($(g)+(1.0,0.15)$) rectangle ++(0.45,1.3);
  \draw[g item] ($(g)+(0.1,0.9)$) rectangle ++(0.75,0.55);
  \node[cond] at (8.8,0.6) {both sides $>\eta$};

  \draw[brace] (10.5,9.2) -- node[right=8pt,align=left] {$F\setminus G=\LF\,\dot\cup\,\SF$\\[2pt]
     \tikz\node[prof]{profit $f-g$};} (10.5,3.2);
  \draw[brace] (10.5,3.0) -- node[right=8pt,align=left] {$G$\\[2pt]
     \tikz\node[prof]{profit $g$};} (10.5,0.4);

\end{scope}

\end{tikzpicture}%
}
\caption{Partition of the witness $O$ into the item classes. Columns: the thin items
$T=T_H\dotcup T_V$ and the fat items $F$. Rows: long items ($\max\{w_i,h_i\}>\ell$),
short items, and the items $G$ that are large in both dimensions
($\min\{w_i,h_i\}>\eta$). Thin items have their short side at most $\tau\le\eta$, so
$T\cap G=\varnothing$ and $G\subseteq F$. The four classes $\LT$, $\ST$, $\LF$, $\SF$
partition $J=O\setminus G$. Framed grey tags give the profit of each class. The small
squares show example items in the unit knapsack; sizes are not to scale.}
\label{fig:classes}
\end{figure}

\subsection{Three Structured Packings}\label{sec:three-packings}
We now state the three structural lemmas. They are the main technical contribution of the paper, and their proofs are in the appendix (\Cref{app:corridor,app:ring,app:anchor}). In all three lemmas, the number of containers is a constant, and every area container has smallness at most $\kappa/4$.

\begin{restatable}[Ring packing]{lemma}{ringlemma}\label{lem:ring}
There is an L-and-container packing $\Pi_R$ of a subset of $J$, after a reflection of $K$, with arms of the L in $\Lambda\cup\{0\}$, constantly many containers, area containers of smallness at most $\kappa/4$, and
\[
 R\coloneqq p(\Pi_R)\ge t-\tfrac14l+\tfrac12(f-g)-\xi P.
\]
\end{restatable}

The ring packing builds on the L-packings of~\cite[Section~5]{GGIHKW21}: the long items are moved to the boundary of the knapsack (to create a \emph{ring}, hence the name) and, after rearranging, they form the L. The short items are packed in the remaining space using Steinberg's criterion~\cite{Steinberg97} (see \Cref{thm:steinberg}) and \Cref{lem:augmentation-rounding}.

\begin{restatable}[Corridor packing]{lemma}{corridorlemma}\label{lem:corridor}
There is a container packing $\Pi_B$ with constantly many containers, area containers of smallness at most $\kappa/4$, and
\[
 B\coloneqq p(\Pi_B)\ge f+\tfrac12l-\xi P.
\]
\end{restatable}

The corridor packing builds on the corridor decomposition of~\cite{GGIHKW21} and the two processing orders of Kar, Khan, and Wiese~\cite{KKW26}. It is obtained from the same decomposition that provides the witness in \Cref{lem:corridor-witness}.

\begin{restatable}[Anchor packing]{lemma}{anchorlemma}\label{lem:anchor}
There is a container packing $\Pi_Q$ that contains every item of $G$ in a singleton container, with constantly many containers, area containers of smallness at most $\kappa/4$, and
\[
 Q\coloneqq p(\Pi_Q)\ge\tfrac12(P+g)-\xi P.
\]
\end{restatable}

The anchor packing keeps the constantly many items of $G$ at their positions and packs the other items around them, using the protection technique of~\cite[Section~6.3]{GGIHKW21} and \Cref{lem:augmentation-rounding}.

\section{Algorithm for Arbitrary Profits}\label{sec:alg}

\paragraph*{Parameters.}
Given $\eps>0$, let $\bar\eps\coloneqq\min\{\eps,1\}$. We set $\xi\coloneqq\bar\eps/200$, so that $\xi<1/100$ and $\kappa=\xi/4=\bar\eps/800$, and choose the parameters of \Cref{sec:witness} as $\tau=\eta=d\coloneqq\kappa/1000$ and $\gamma\coloneqq1/m_\gamma$ with $m_\gamma\coloneqq\lceil1000/\kappa\rceil$. For the searches, we take
\[
 \eps_{\rm S}\coloneqq2\kappa,\qquad
 \delta\coloneqq\kappa/2,\qquad
 k\coloneqq\lceil1/\eps_{\rm S}\rceil,\qquad
 \Lambda\coloneqq\{j\gamma:j\in[m_\gamma]\}.
\]
These values satisfy $\delta\le1/8$, $3\delta\le\eps_{\rm S}$, and $k\ge1/\eps_{\rm S}$, the assumptions of \Cref{thm:container-search,thm:lc-search}. Finally, let $c$ be an upper bound on the number of containers in \Cref{lem:ring,lem:corridor,lem:anchor}. All parameters, including $c$, depend only on $\eps$, and since no parameter of the structural lemmas depends on $c$, this choice is not circular (\Cref{app:parameters}).

\paragraph*{The algorithm.}
After the preprocessing of \Cref{sec:preliminaries}, the algorithm runs \Cref{alg:search} with these parameters, once in mode \textsc{C} and once in mode \textsc{LC}. It returns the more profitable of the two packings, scaled back to the original knapsack. Both packings are feasible, so the output is feasible. We write $\ALG$ for its profit.

\mainthm*

\begin{proof}
\emph{The searches find the structured packings.}
By \Cref{lem:corridor,lem:anchor}, $\Pi_B$ and $\Pi_Q$ are container packings with at most $c$ containers whose area containers have smallness at most $\kappa/4=\delta/2$. By \Cref{lem:ring}, $\Pi_R$ is an L-and-container packing with arms in $\Lambda\cup\{0\}\subseteq\mathcal L$ and the same properties, after a reflection of $K$. A reflection does not rotate any item and preserves all arm and container sizes (\Cref{sec:containers}), so the reflected packing satisfies the assumptions of \Cref{thm:lc-search}. By \Cref{thm:container-search,thm:lc-search}, and using $(1-\eps_{\rm S})^2(1-6\delta)=(1-2\kappa)^2(1-3\kappa)\ge1-7\kappa=1-\frac74\xi$, we obtain
\[
 \ALG\ge\bigl(1-\tfrac74\xi\bigr)\max\{R,B,Q\}.
\]

\emph{Averaging.}
Adding twice the bound of \Cref{lem:ring}, once the bound of \Cref{lem:corridor}, and twice the bound of \Cref{lem:anchor}, the terms in $l$ and $g$ cancel. With $P=f+t$, we obtain
\[
 2R+B+2Q\ \ge\ 2t+2f+P-5\xi P\ =\ (3-5\xi)P.
\]
Since the weights sum to $5$, we have $\max\{R,B,Q\}\ge\frac15(2R+B+2Q)\ge\frac35\bigl(1-\frac53\xi\bigr)P$.

\emph{Approximation ratio.}
By \Cref{lem:corridor-witness}, $P\ge(1-\xi)\OPT$. Using $(1-x)(1-y)(1-z)\ge1-x-y-z$ for $x,y,z\in[0,1]$, we obtain
\[
 \ALG\ \ge\ \tfrac35\bigl(1-\tfrac74\xi\bigr)\bigl(1-\tfrac53\xi\bigr)(1-\xi)\OPT
 \ \ge\ \tfrac35(1-5\xi)\OPT
 \ =\ \tfrac35\bigl(1-\tfrac{\bar\eps}{40}\bigr)\OPT.
\]
Since $\bar\eps\le1$, we have $\bigl(1-\frac{\bar\eps}{40}\bigr)(5+3\bar\eps)=5+\bar\eps\bigl(3-\frac18-\frac{3\bar\eps}{40}\bigr)\ge5$, and hence
\[
 \ALG\ \ge\ \frac{3\OPT}{5+3\bar\eps}\ \ge\ \frac{3\OPT}{5+3\eps}\ =\ \frac{\OPT}{5/3+\eps}.
\]

\emph{Running time.}
All parameters depend only on $\eps$. By \Cref{thm:container-search,thm:lc-search}, both searches run in time polynomial in $L_{\mathrm{in}}$. More precisely, there are $n^{O(ck)}$ choices in each search, and for each choice, the exponents of $n$ in the running times of \Cref{lem:container-filling,thm:l-packing} depend only on $c$ and $\eps_{\rm S}$. This gives a running time of $n^{O_\eps(1)}\operatorname{poly}(L_{\mathrm{in}})$.
\end{proof}

\section{Algorithm for the Cardinality Case}
We use the algorithm and parameters of \Cref{sec:alg}, with container budget $\max\{c,M\}$, where $M\coloneqq\lceil 1/(\xi\eta^2)\rceil$.

\unitthm*
\begin{proof}
\emph{Small optima.}
Suppose $\OPT\le M$. For each item $i$ in an optimal packing, take the rectangle occupied by $i$ as a singleton container of size $w_i\times h_i$.
These containers lie in $K$ and have pairwise disjoint interiors.
Their dimensions belong to $\mathcal L$ by \Cref{def:guessable}, and their number is $\OPT\le M\le\max\{c,M\}$. We do not have any area containers, since every container is a singleton.
By \Cref{thm:container-search} and the search factor in \Cref{sec:alg}, mode \textsc{C} yields
\[
 \ALG\ \ge\ \bigl(1-\tfrac74\xi\bigr)\OPT.
\]

\emph{Large optima.}
Suppose $\OPT>M$. Since every item has unit profit, the bound on $|G|$ from \Cref{sec:witness} gives $g=|G|<1/\eta^2\le\xi\OPT$.
Adding twice the ring bound and once the corridor bound (\Cref{lem:ring,lem:corridor}), and using $P=f+t$,
\[
 \max\{R,B\}\ \ge\ \tfrac13(2R+B)
 \ \ge\ \tfrac13 \bigl( 2t+2f-g-3\xi P \bigr) = \bigl(\tfrac23-\xi\bigr)P-\tfrac13 g
 \ \ge\ \bigl(\tfrac23-2\xi\bigr)\OPT.
\]
The last inequality uses $P\ge(1-\xi)\OPT$ by \Cref{lem:corridor-witness}.

\emph{Approximation ratio.}
In both cases, applying the search guarantee from \Cref{sec:alg} gives
\[
 \ALG\ \ge\ \bigl(1-\tfrac74\xi\bigr)\bigl(\tfrac23-2\xi\bigr)\OPT = \tfrac23\bigl(1-\tfrac{19}{4}\xi+\tfrac{21}{4}\xi^2\bigr)\OPT
 \ \ge\ \tfrac23(1-5\xi)\OPT
 \ =\ \tfrac23\bigl(1-\tfrac{\bar\eps}{40}\bigr)\OPT.
\]
Since $\bar\eps\le1$, we have
$\bigl(1-\frac{\bar\eps}{40}\bigr)(3+2\bar\eps)\ge3$.
It follows that
\[\ALG\ge 2\OPT/(3+2\bar\eps)\ge\OPT/(3/2+\eps).\]

\emph{Running time.}
Since $M$ depends only on $\eps$, the running-time analysis of
\Cref{sec:alg} applies.
\end{proof}

\section{Conclusion and Future Work}\label{sec:conclusion}
We gave a polynomial-time $(5/3+\eps)$-approximation algorithm for two-dimensional geometric knapsack without rotations, improving the previous best ratio of $13/7+\eps$~\cite{KKW26}. Additionally, using the same algorithmic techniques, we obtain a $(3/2 + \eps)$-approximation for the cardinality case, improving the previous best ratio of $558/325+\varepsilon$~\cite{GGIHKW21}.
The algorithm is the container and L-and-container search of~\cite{GGIHKW21}. The improvements come from the analysis, which compares three structured packings of a common witness and balances them by averaging.

The existence of a PTAS for the problem remains the main open question~\cite{CKPT17}. A QPTAS is known for quasi-polynomially bounded inputs~\cite{AW15}, and a $(4/3+\eps)$-approximation in pseudo-polynomial time~\cite{GGKRW21}. Finally, it would be interesting to see whether our techniques also improve the ratio of $190/127+\eps$~\cite{KKW26} for the setting with rotations.

\bibliography{lipics-v2021-sample-article}

\textbf{AI Statement.} AI-based tools were used to assist in the
preparation of this paper, including editing the text and checking
parts of the proofs. All results and proofs were verified by the
authors, who take full responsibility for the content of this paper.

\appendix
\section{Prerequisites}\label{app:prerequisites}
This section collects the results from the literature and the elementary tools used in the remaining appendices.

\subsection{Results from the Literature}\label{app:literature}

\begin{theorem}[NFDH {\cite[Theorem~8]{GGIHKW21}}]\label{thm:nfdh}
Let $\delta\in(0,1)$, and let $X$ be a set of items with $w_i\le\delta u$ and $h_i\le\delta v$ for every $i\in X$. Then Next-Fit-Decreasing-Height (NFDH) packs into a $u\times v$ rectangle, in polynomial time, a subset $X'\subseteq X$ with
\[
 \area(X')\ge\min\{\area(X),(1-2\delta)uv\}.
\]
In particular, if $\area(X)\le(1-2\delta)uv$, then NFDH packs all of $X$.
\end{theorem}

\begin{theorem}[Steinberg's packing criterion~\cite{Steinberg97}]\label{thm:steinberg}
Let $X$ be a nonempty set of items, and let $w_{\max}\coloneqq\max_{i\in X}w_i$ and $h_{\max}\coloneqq\max_{i\in X}h_i$. If
\[
 w_{\max}\le u,\qquad h_{\max}\le v,\qquad
 2\area(X)\le uv-\max\{2w_{\max}-u,0\}\cdot\max\{2h_{\max}-v,0\},
\]
then $X$ can be packed into a $u\times v$ rectangle, and such a packing can be computed in polynomial time.
\end{theorem}

In the \emph{maximum generalized assignment problem} (GAP), we are given $m$ bins with capacities $C_1,\dots,C_m\ge0$ and a set of items, where item $i$ has profit $p_i\ge0$ and a size $s_{ij}\in\RR_{\ge0}\cup\{+\infty\}$ in bin $j$. The goal is to assign a maximum-profit subset of the items to the bins, each item to at most one bin, such that the total size of the items assigned to bin $j$ is at most $C_j$ for every $j\in[m]$.

\begin{theorem}[PTAS for GAP {\cite[Lemma~50]{GGIHKW21}}]\label{thm:gap}
For every fixed $\eps'>0$ and every fixed number $m$ of bins, there is an algorithm for GAP that runs in time
\[
 O\Bigl(\Bigl(\frac{1+\eps'}{\eps'}\Bigr)^m\,n^{m/\eps'^2+m+1}\Bigr)
\]
and returns a solution of profit at least $(1-3\eps')$ times the optimum.
\end{theorem}

The following result rounds a horizontal or vertical container inward to a size in the candidate list of \Cref{def:guessable}. In~\cite{GGIHKW21}, the lists are built from the widths and heights of the packed items only; since these are subsets of $W_I$ and $H_I$, and $Q\subseteq Q'$ implies $Q^{(k)}\subseteq Q'^{(k)}$, the statement below follows.

\begin{lemma}[Rounding horizontal and vertical containers {\cite[Lemma~60]{GGIHKW21}}]\label{lem:rounding-hv}
Let $\zeta\in(0,1)$ and $k\ge1/\zeta$, and let $X$ be a set of items packed in a horizontal or vertical container $C$. Then there are a set $X'\subseteq X$ with $p(X')\ge(1-\zeta)\,p(X)$ and a container $C'\subseteq C$ of the same type and with the same bottom-left corner as $C$, with width in $W_I^{(k)}$ and height in $H_I^{(k)}$, such that $X'$ is packed in $C'$.
\end{lemma}

\subsection{Elementary Tools}\label{app:tools}
The next lemma concerns an indexed family of scalar sizes and values. In applications, the indices are items, and the size is a width, a height, or an area. Equal sizes may have different values and remain distinct entries.

\begin{lemma}[Density selection]\label{lem:density-selection}
Let $J$ be a finite index set, with a size $s_j>0$ and a value $v_j\ge0$ for every $j\in J$. For every $\lambda\in[0,1]$, one can compute in polynomial time a subset $J'\subseteq J$ such that
\[
 \sum_{j\in J'}v_j\ge\lambda\sum_{j\in J}v_j,\qquad
 \sum_{j\in J'}s_j\le\lambda\sum_{j\in J}s_j+\max_{j\in J}s_j,
\]
where the maximum is defined as zero if $J=\emptyset$.
\end{lemma}

\begin{proof}
The cases $J=\emptyset$ and $\lambda\in\{0,1\}$ are immediate. Otherwise, consider the fractional knapsack problem with capacity $\lambda\sum_{j\in J}s_j$. Taking a $\lambda$ fraction of every entry is feasible and has value $\lambda\sum_{j\in J}v_j$. The greedy solution, which takes the entries in non-increasing order of $v_j/s_j$, is optimal and has at most one partially selected entry. Let $J'$ consist of the fully selected entries and the partially selected one. Its value is at least the fractional optimum, and its size exceeds the capacity by at most $\max_{j\in J}s_j$.
\end{proof}

\begin{lemma}[Weighted gap selection]
\label{lem:weighted-gap}
Suppose that each item $i\in X$ is associated with at most $q$ positive real numbers, called its measurements. For example, these numbers may be its width and height. For thresholds $a_0>a_1>\cdots>a_k>0$, let $M_j$ be the set of items with at least one measurement in $(a_{j+1},a_j]$. Then some $j\in\{0,\ldots,k-1\}$ satisfies
\[
 p(M_j)\le\frac{q}{k}p(X).
\]
\end{lemma}
\begin{proof}
The intervals are disjoint, so each item belongs to at most $q$ of the sets $M_j$. Thus $\sum_j p(M_j)\le q p(X)$, and averaging proves the claim.
\end{proof}

This is the weighted averaging principle used in \cite[Lemma~6]{GGIHKW21}. Width and height give $q=2$.

\begin{lemma}[Deleting a low-profit strip]
\label{lem:cheap-strip}
Suppose $X$ is packed in $u\times v$, with $h_i\le\beta v$ for all
$i\in X$. For $0<\varphi<1$, there is a horizontal strip of height $\varphi v$
whose intersected items have total profit at most
\[
 \frac{\varphi+\beta}{1-\varphi}\,p(X).
\]
After deleting those items, the survivors fit in
$u\times(1-\varphi)v$ by translations. The vertical version is symmetric.
\end{lemma}
\begin{proof}
Choose the strip's lower coordinate uniformly in $[0,(1-\varphi)v]$.
For item $i$, the interval of choices causing intersection has length
at most $\varphi v+h_i$. Linearity of expectation gives the profit bound.
Delete the intersected items and shift the survivors above the strip
down by $\varphi v$. They remain above every survivor below the strip.
\end{proof}

\begin{lemma}[Protection of valuable exceptions]
\label{lem:protection}
Let a set of items $X$ have profit $p(X)>0$, let $0<\theta<1$, and start with a constant-size protected set $A_0\subseteq X$. Let $b\colon\ZZ_{\ge0}\to\ZZ_{\ge0}$ be a function that depends only on the fixed parameters, and not on the instance. Suppose a construction yields, for every protected set $A\subseteq X$, a set of exceptions $E(A)\subseteq X\setminus A$ with $|E(A)|\le b(|A|)$.
Whenever $p(E(A))>\theta p(X)$, replace $A$ by $A\cup E(A)$ and restart.
There are fewer than $1/\theta$ enlargements, and the terminal protected set has size bounded by a constant that depends only on $\theta$, $b$, and $|A_0|$. At termination, $p(E(A))\le\theta p(X)$.
\end{lemma}
\begin{proof}
The sets added in different rounds are disjoint. After $r$ enlargements
their profit exceeds $r\theta p(X)$ and is at most $p(X)$, so
$r<1/\theta$. Replace $b$ by a nondecreasing upper bound and iterate
$K_{j+1}=K_j+b(K_j)$ from $K_0=|A_0|$ for this bounded number of rounds.
The resulting cardinality bound is a constant. Earlier unsuccessful
rounds cause no deletion; only the terminal round's discard sets count.
\end{proof}

\subsection{Protected Grids}\label{app:grids}
We call an item \emph{protected} if we reserve it in a singleton container at its position in the reference packing and retain it there throughout all subsequent steps of the construction.
\begin{definition}[Protected grid]
\label{def:protected-grid}
Fix a feasible packing of $X$ in the knapsack $K$ and a protected set $A\subseteq X$. Keep each protected item $i \in A$ in its original position in a singleton container. The edge coordinates of the protected items, together with $0$ and $1$, define a rectangular grid; repeated coordinates are ignored.
The \emph{grid cells} are the closed rectangles between consecutive vertical grid lines and consecutive horizontal grid lines.
Let $m_x,m_y$ be the numbers of columns and rows, and put $m:=\max\{m_x,m_y\}$. Then
\[
 m_x,m_y\le2|A|+1.
\]
There are $m_x-1$ internal vertical lines and $m_y-1$ internal horizontal lines. Each cell is either covered by a protected item or \emph{free}. A protected item may cover several cells, but uses only one singleton container.

Let $0=x_0<x_1<\dots<x_{m_x}=1$ be the vertical grid lines. Define $f_x\colon[0,1]\to[0,1]$ on the column $[x_{j-1},x_j]$ by
\[
 f_x(x)\coloneqq\frac{j-1}{m_x}+\frac{x-x_{j-1}}{m_x\,(x_j-x_{j-1})},
\]
and $f_y$ analogously on the rows. These increasing piecewise affine maps take the columns and rows to equal-width and equal-height partitions of $[0,1]$. Inside each cell $C$, the map $(x,y)\mapsto(f_x(x),f_y(y))$ is affine with horizontal scale $1/(m_xw(C))$ and vertical scale $1/(m_yh(C))$. Write $\widetilde w_i,\widetilde h_i$ for the width and height of the image of an item $i$. The map takes axis-parallel rectangles to axis-parallel rectangles and preserves disjointness of interiors. It is used for analysis and classification; actual packings use the original dimensions.
\end{definition}

\begin{figure}[htbp]
    \centering
    \begin{tikzpicture}[scale=.80,font=\small]
    \begin{scope}[xshift=0.0cm]
     \fill[pale!35] (0,0) rectangle (5,5);
     \draw[muted,dashed] (0.55,0) -- (0.55,5);
     \draw[muted,dashed] (1.75,0) -- (1.75,5);
     \draw[muted,dashed] (3.05,0) -- (3.05,5);
     \draw[muted,dashed] (4.5,0) -- (4.5,5);
     \draw[muted,dashed] (0,0.65) -- (5,0.65);
     \draw[muted,dashed] (0,1.65) -- (5,1.65);
     \draw[muted,dashed] (0,2.2) -- (5,2.2);
     \draw[muted,dashed] (0,4.45) -- (5,4.45);
     \fill[anchoritem!75,draw=anchoredge,thick] (0.5500,2.2000) rectangle (1.7500,4.4500);
     \node at (1.1500,3.3250) {$a_1$};
     \fill[anchoritem!75,draw=anchoredge,thick] (3.0500,0.6500) rectangle (4.5000,1.6500);
     \node at (3.7750,1.1500) {$a_2$};
     \fill[blueitem!75,draw=blueedge,thick] (1.9500,2.8000) rectangle (4.7500,3.0500);
     \fill[orangeitem!75,draw=orangeedge,thick] (2.2000,0.3500) rectangle (2.4000,2.0500);
     \fill[thinitem!75,draw=thinedge,thick] (3.6500,2.1200) rectangle (3.8200,2.2900);
     \fill[thinitem!75,draw=thinedge,thick] (2.6500,3.6500) rectangle (2.8200,3.8300);
     \draw[thick] (0,0) rectangle (5,5);
     \node at (2.5,-.45) {(a) Original protected grid};
    \end{scope}
    \begin{scope}[xshift=6.4cm]
     \fill[pale!35] (0,0) rectangle (5,5);
     \draw[muted,dashed] (1,0) -- (1,5);
     \draw[muted,dashed] (2,0) -- (2,5);
     \draw[muted,dashed] (3,0) -- (3,5);
     \draw[muted,dashed] (4,0) -- (4,5);
     \draw[muted,dashed] (0,1) -- (5,1);
     \draw[muted,dashed] (0,2) -- (5,2);
     \draw[muted,dashed] (0,3) -- (5,3);
     \draw[muted,dashed] (0,4) -- (5,4);
     \fill[anchoritem!75,draw=anchoredge,thick] (1.0000,3.0000) rectangle (2.0000,4.0000);
     \node at (1.5000,3.5000) {$a_1$};
     \fill[anchoritem!75,draw=anchoredge,thick] (3.0000,1.0000) rectangle (4.0000,2.0000);
     \node at (3.5000,1.5000) {$a_2$};
     \fill[blueitem!75,draw=blueedge,thick] (2.1538,3.2667) rectangle (4.5000,3.3778);
     \fill[orangeitem!75,draw=orangeedge,thick] (2.3462,0.5385) rectangle (2.5000,2.7273);
     \fill[thinitem!75,draw=thinedge,thick] (3.4138,2.8545) rectangle (3.5310,3.0400);
     \fill[thinitem!75,draw=thinedge,thick] (2.6923,3.6444) rectangle (2.8231,3.7244);
     \draw[thick] (0,0) rectangle (5,5);
     \node at (2.5,-.45) {(b) Uniform grid for classification};
    \end{scope}

     \draw[->,>=Stealth,thick] (5.2,2.5) -- (6.15,2.5);
    \end{tikzpicture}
    \caption{The purple protected rectangles define the grid.
    The coordinate map makes its rows and columns uniform for
    classification. Blue, orange, and green illustrate the temporary
    horizontal, vertical, and small classes used in \Cref{app:anchor}.}
    \label{fig:protected-grid}
\label{fig:anchor-grid}
    \end{figure}
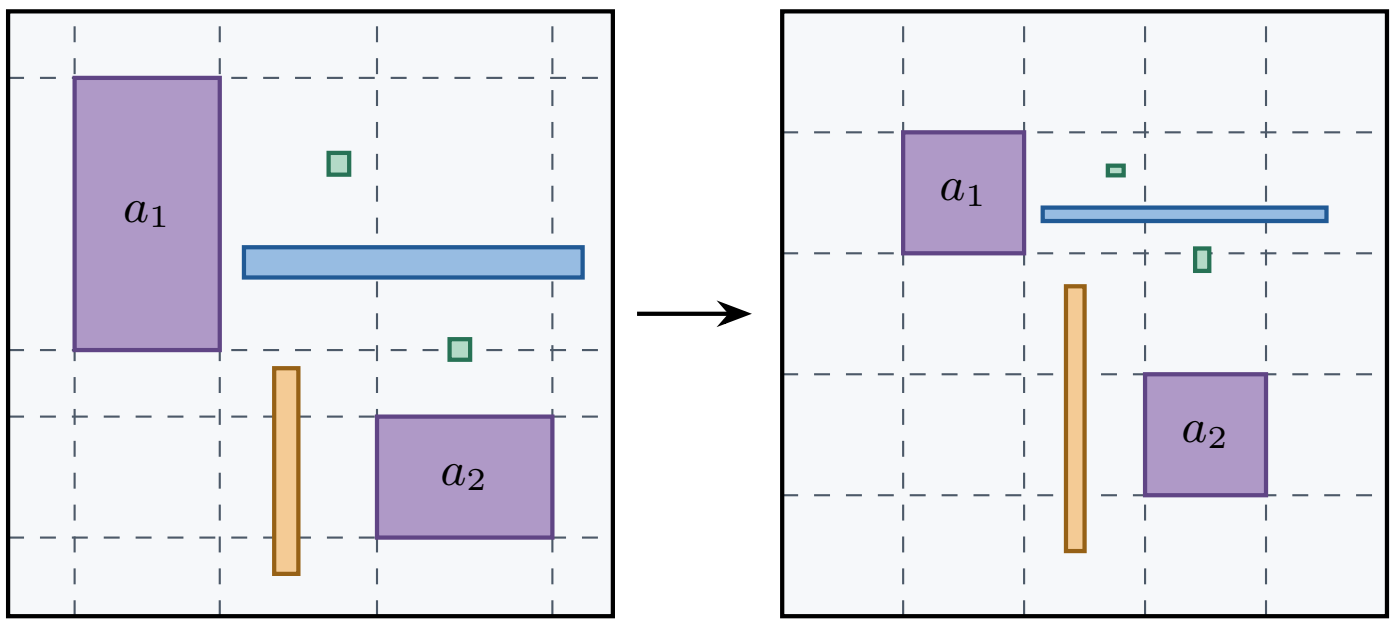

\Cref{fig:anchor-grid} shows graphically the protected grid and the uniform map of \Cref{def:protected-grid}.

An unprotected item $i$ is \emph{locally $\nu$-small}, for $0<\nu<1$, if every positive-area intersection with a cell $C$ (of the original grid, with its original size) satisfies
\[
 w(i\cap C)\le\nu w(C),\qquad
 h(i\cap C)\le\nu h(C).
\]
In particular, $\widetilde w_i,\widetilde h_i\le\mu$ implies local $m\mu$-smallness whenever $m\mu<1$, because the coordinate maps are affine inside each grid cell. Indeed, for every cell $C$, the map stretches the column of $C$ horizontally by the factor $1/(m_xw(C))$, so the relative overlap satisfies
\[
 \frac{w(i\cap C)}{w(C)}=m_x\,\widetilde w(i\cap C)\le m_x\,\widetilde w_i\le m\mu,
\]
where $\widetilde w(i\cap C)$ is the width of the image of $i\cap C$, which is part of the image of $i$. The same holds for heights.

\begin{lemma}[Maximum-overlap assignment]
\label{lem:grid-assignment}
Assign each locally $\nu$-small item $i\in X\setminus A$ to a cell
$C(i)$ maximizing its original overlap area. Then $C(i)$ is free and
\[
 \area(i)\le4\area(i\cap C(i)),\qquad
 w_i\le2\nu w(C(i)),\qquad
 h_i\le2\nu h(C(i)).
\]
For a cell $C$, let
\[
 W_C\coloneqq\bigcup_{i:\,C(i)=C}(i\cap C)
\]
be the region of $C$ covered by the items assigned to $C$. Then
\[
 \sum_{i:\,C(i)=C}\area(i)\le4\area(W_C).
\]
If, in addition, every item assigned to $C$ crosses a horizontal grid line, then $\area(W_C)\le2\nu\area(C)$, and hence the total area of the items assigned to $C$ (not only of their intersections with $C$) satisfies
\[
 \sum_{i:\,C(i)=C}\area(i)\le4\area(W_C)\le4\cdot2\nu\area(C)=8\nu\area(C).
\]
The vertical statement is symmetric.
\end{lemma}
\begin{proof}
An item meets at most two columns: otherwise it covers the full width
of a middle column, contradicting $\nu<1$. The same holds for rows.
Hence an item overlaps at most four adjacent cells, which span at most two
columns and two rows. Its overlap with the cell in a given column and row is a
rectangle whose width is the overlap width with that column and whose height is
the overlap height with that row. So the cell $C(i)$ maximizing the overlap
area has both the larger overlap width and the larger overlap height. Since the
at most two overlap widths sum to $w_i$, and the at most two overlap heights
sum to $h_i$, we get
\[
 w(i\cap C(i))\ge\tfrac12w_i,\qquad h(i\cap C(i))\ge\tfrac12h_i.
\]
This gives $\area(i)\le4\area(i\cap C(i))$, and with local $\nu$-smallness,
$w_i\le2w(i\cap C(i))\le2\nu w(C(i))$ and $h_i\le2\nu h(C(i))$. Every cell met
is free, since the item does not overlap a protected rectangle.

The intersections $i\cap C$ of the items assigned to $C$ have disjoint interiors, so their areas sum to $\area(W_C)$. With $\area(i)\le4\area(i\cap C)$, this proves the bound for $W_C$. If every item assigned to $C$ crosses a horizontal grid line, then it crosses the top or the bottom edge of $C$, and its intersection with $C$ has height at most $\nu h(C)$. So $W_C$ lies in the top or bottom band of $C$, each of height at most $\nu h(C)$, and $\area(W_C)\le2\nu\area(C)$.
\end{proof}

\section{Proofs for Section~\ref{sec:preliminaries}}\label{app:searches}

In this section we include the omitted proofs for the statements in \Cref{sec:preliminaries}.

\containerfit*
\begin{proof}
For the first statement, suppose that the conditions hold. Place the items of $S$ on top of each other, left-aligned with $C$, starting at its bottom edge. Each item fits horizontally because $w_i\le a_C$, and the stack has total height $\sum_{i\in S}h_i\le b_C$.
Conversely, if $S$ is packed in $C$, the vertical intervals of the items are interior-disjoint subintervals of an interval of length $b_C$. Hence $\sum_{i\in S}h_i\le b_C$. Moreover, each item lies inside $C$, so $w_i\le a_C$.
The vertical case follows by exchanging the roles of vertical and horizontal coordinates. The second statement is \Cref{thm:nfdh} with $X=S$, $u=a_C$, and $v=b_C$. In both cases, the packing is computed in polynomial time.
\end{proof}

A set of items $S$ is a \emph{$\sigma$-small area assignment} to an $a_C\times b_C$ container if $w_i\le\sigma a_C$ and $h_i\le\sigma b_C$ for all $i\in S$, and $\area(S)\le a_Cb_C$. The proofs of \Cref{thm:container-search,thm:lc-search} use the following lemma to round the containers of a given packing inward.

\begin{lemma}[Inward rounding]
\label{lem:container-rounding}
Let $\zeta\in(0,1)$, $k\ge1/\zeta$, and $\sigma\in(0,1/12)$. Let $C$ be a container of size $a_C\times b_C$ and let $X\neq\emptyset$ be a set of items. In each of the following cases, there are a set $X'\subseteq X$ and a container $C'\subseteq C$ with the same bottom-left corner as $C$, with width in $W_I^{(k)}$ and height in $H_I^{(k)}$, such that $X'$ is packed in $C'$ and the following holds.
\begin{enumerate}
\item If $C$ is horizontal or vertical and $X$ is packed in $C$, then $C'$ has the same type as $C$ and $p(X')\ge(1-\zeta)p(X)$.
\item If $C$ is a singleton and $X=\{i\}$, then $X'=X$ and $C'$ is a singleton of size $w_i\times h_i$.
\item If $X$ is a $\sigma$-small area assignment to $C$, then $p(X')\ge(1-6\sigma)p(X)$, and $C'$ is either an area container with smallness $\sigma/(1-\sigma)$, or a horizontal or vertical container.
\end{enumerate}
\end{lemma}
\begin{proof}
In all cases, $C'$ is placed at the bottom-left corner of $C$. Let $w_{\max}=\max_{i\in X}w_i$ and $h_{\max}=\max_{i\in X}h_i$.

\emph{Horizontal and vertical containers.} This is \Cref{lem:rounding-hv}. For a horizontal container, its proof keeps the $\lceil1/\zeta\rceil$ tallest items of $X$ exactly and drops the least profitable of them, which costs at most a $\zeta$ fraction of $p(X)$. The new height is then a sum of fewer than $k$ item heights plus an integer multiple of one item height, hence an element of $H_I^{(k)}$; this is where $k\ge1/\zeta$ is used. The width is $w_{\max}\in W_I^{(0)}$. Vertical containers are symmetric.

\emph{Singleton containers.} We take $X'=X=\{i\}$ and $C'$ of size $w_i\times h_i$, where $w_i\in W_I^{(0)}$ and $h_i\in H_I^{(0)}$.

\emph{Area assignments.} Let $X$ be a $\sigma$-small area assignment to $C$, so $w_{\max}\le\sigma a_C$, $h_{\max}\le\sigma b_C$, and $\area(X)\le a_Cb_C$.
If $a_C>n\,w_{\max}$, the at most $n$ items of $X$ fit side by side in a vertical container $C'$ of size $n\,w_{\max}\times h_{\max}$, and $C'\subseteq C$. We take $X'=X$. Note that $n\,w_{\max}\in W_I^{(0)}$ and $h_{\max}\in H_I^{(0)}$. If $b_C>n\,h_{\max}$, we proceed symmetrically with a horizontal container of size $w_{\max}\times n\,h_{\max}$.

Otherwise, let $t_w=\lfloor a_C/w_{\max}\rfloor$ and $t_h=\lfloor b_C/h_{\max}\rfloor$, which satisfy $1\le t_w,t_h\le n$, and let $C'$ be the area container of size $a_{C'}\times b_{C'}$ with $a_{C'}=t_ww_{\max}\in W_I^{(0)}$ and $b_{C'}=t_hh_{\max}\in H_I^{(0)}$.
Then $a_{C'}>a_C-w_{\max}\ge(1-\sigma)a_C$ and $b_{C'}>(1-\sigma)b_C$. Hence every $i\in X$ satisfies $w_i\le\sigma a_C<\frac{\sigma}{1-\sigma}a_{C'}$ and $h_i<\frac{\sigma}{1-\sigma}b_{C'}$.
By \Cref{lem:density-selection}, with size $\area(i)$, value $p_i$, and fraction $1-6\sigma$, there is a subset $X'\subseteq X$ with $p(X')\ge(1-6\sigma)p(X)$ and
\begin{align*}
 \area(X')&\le(1-6\sigma)\area(X)+\sigma^2a_Cb_C
 \le(1-6\sigma+\sigma^2)a_Cb_C\\
 &\le(1-\sigma)(1-3\sigma)a_Cb_C
 \le\Bigl(1-\frac{2\sigma}{1-\sigma}\Bigr)a_{C'}b_{C'}.
\end{align*}
The first step uses $\area(i)\le\sigma^2a_Cb_C$ for every $i\in X$. The third step uses $-6\sigma+\sigma^2\le-4\sigma+3\sigma^2$. The last step uses $(1-\sigma)(1-3\sigma)=(1-\sigma)^2\bigl(1-\frac{2\sigma}{1-\sigma}\bigr)$ and $a_{C'}b_{C'}>(1-\sigma)^2a_Cb_C$.
Since $\sigma/(1-\sigma)<1/2$, \Cref{thm:nfdh} packs $X'$ in $C'$.
\end{proof}

\containerfilling*
\begin{proof}
We follow the proof of~\cite[Lemma~9]{GGIHKW21}.
We build an instance of GAP with one bin per container.
For a horizontal container $C_j$ of size $a_j\times b_j$, bin $j$ has capacity $b_j$, and item $i$ has size $h_i$ if $w_i\le a_j$ and $h_i\le b_j$, and size $+\infty$ otherwise. Vertical containers are symmetric.
For a singleton container, bin $j$ has capacity $1$, and item $i$ has size $1$ if it fits in $C_j$, and size $+\infty$ otherwise.
For an area container, bin $j$ has capacity $a_jb_j$, and item $i$ has size $w_ih_i$ if $w_i\le\delta a_j$ and $h_i\le\delta b_j$, and size $+\infty$ otherwise.

Every subset of $I'$ that has a container packing in $\mathcal C$ yields a GAP solution of the same profit. For horizontal and vertical containers this holds by \Cref{lem:container-fit}. In an area container, the items have pairwise disjoint interiors inside $C_j$, so their total area is at most $a_jb_j$.
Hence the optimum of the GAP instance is at least $\OPT_{\mathcal C}(I')$.
Since $m$ is constant, \Cref{thm:gap} with $\eps'=\eps_{\rm S}/3$ computes in polynomial time a GAP solution of profit at least $(1-\eps_{\rm S})\OPT_{\mathcal C}(I')$.

Let $R_j$ be the items assigned to bin $j$. For horizontal, vertical, and singleton containers, $R_j$ is packed in $C_j$ by \Cref{lem:container-fit}.
Let $C_j$ be an area container. If $\area(R_j)\le(1-2\delta)a_jb_j$, NFDH packs $R_j$ in $C_j$ by \Cref{thm:nfdh}.
Otherwise, we take the items of $R_j$ in arbitrary order and split them into consecutive groups, closing a group as soon as its area is at least $2\delta a_jb_j$. Every item has area at most $\delta^2a_jb_j$, so every closed group has area less than $(2\delta+\delta^2)a_jb_j\le3\delta a_jb_j$. The last group may remain open and has area less than $2\delta a_jb_j$. Let $g$ be the number of closed groups. Then
\[
 (1-2\delta)a_jb_j<\area(R_j)<(3\delta g+2\delta)a_jb_j,
\]
so $3\delta g>1-4\delta\ge1/2$, using $\delta\le1/8$. Hence $g>1/(6\delta)$.
We delete the closed group of smallest profit. Since the groups are disjoint, this loses at most $p(R_j)/g<6\delta p(R_j)$, and it leaves area at most $(1-2\delta)a_jb_j$, so NFDH packs the remaining items in $C_j$ by \Cref{thm:nfdh}.
Altogether, we obtain a container packing in $\mathcal C$ of profit at least $(1-6\delta)(1-\eps_{\rm S})\OPT_{\mathcal C}(I')$, in polynomial time.
\end{proof}

\begin{remark}[On \Cref{thm:l-packing}]\label{rem:l-packing}
In~\cite[Theorem~1]{GGIHKW21}, \Cref{thm:l-packing} is stated for a knapsack of integer side length $N$. Multiplying all item sizes and the arm thicknesses $a,b$ of the given L by a common denominator gives such an instance, with encoding length polynomial in $L_{\mathrm{in}}$ and the encoding lengths of $a$ and $b$. The running time of that algorithm is polynomial in $n$ and in the encoding length, not in $N$.
\end{remark}

\begin{remark}[On \Cref{lem:augmentation-rounding}]\label{rem:augmentation}
Lemma~11 of~\cite{GGIHKW21} guarantees $p(X')\ge(1-O(s))\,p(X)$ with $O_s(1)$ containers. Its proof~\cite[Appendix~C]{GGIHKW21} consists of finitely many steps, each of which loses at most a fixed multiple of $s$ of the profit, independently of the instance, provided that $s$ is smaller than a fixed threshold. Hence there are absolute constants $C_{\rm RA}\ge1$ and $r_{\rm RA}>0$ such that the loss is at most $C_{\rm RAlk}\,s$ for every $s\in(0,r_{\rm RA}]$; their values are not specified in~\cite{GGIHKW21}, and we only use their existence. Decreasing $r_{\rm RA}$ if necessary, we may assume $r_{\rm RA}\le1/C_{\rm RA}$. The smallness of the area containers is part of the restatement~\cite[Lemma~54]{GGIHKW21}, in which the items of every area container are $s$-small for it.
\end{remark}

\begin{lemma}[Placing containers]\label{lem:container-placement}
Let $m\in\ZZ_{\ge0}$ be fixed, let $a,b\in[0,1]$, and let $a_1\times b_1,\dots,a_m\times b_m$ be sizes with rational $a_j,b_j\in(0,1]$, where all these numbers have encoding length polynomial in $L_{\rm in}$. One can decide in time polynomial in $L_{\rm in}$ whether there are containers $C_1,\dots,C_m\subseteq[a,1]\times[b,1]$ with pairwise disjoint interiors such that $C_j$ has size $a_j\times b_j$, and if so, compute them.
\end{lemma}
\begin{proof}
For $m=0$ there is nothing to place. Otherwise, two axis-parallel rectangles with disjoint interiors are separated by a vertical or a horizontal line: otherwise, their open $x$-intervals intersect and their open $y$-intervals intersect, so the two rectangles do not have disjoint interiors.
Hence, for every pair $j<j'$, one of the following holds: $C_j$ is left of $C_{j'}$, right of $C_{j'}$, below $C_{j'}$, or above $C_{j'}$.

For every choice of one such relation per pair, we consider the linear system in the bottom-left corners $(x_j,y_j)$
\[
 a\le x_j\le1-a_j,\qquad b\le y_j\le1-b_j \qquad \text{for all } j\in[m],
\]
together with $x_j+a_j\le x_{j'}$ if $C_j$ is left of $C_{j'}$, and analogously for the other three relations.
Every solution gives containers in $[a,1]\times[b,1]$ with pairwise disjoint interiors. Conversely, suppose that such containers exist. For every pair $j<j'$, choose a relation that holds for $C_j$ and $C_{j'}$. Then the bottom-left corners of the containers satisfy the system of this choice. Hence some system is feasible if and only if the containers can be placed.
There are $4^{\binom m2}$ choices of relative positions, and each system has $2m$ variables and $O(m^2)$ constraints. Since $m$ is constant, each system can be solved in time polynomial in the encoding length of the sizes, which is polynomial in $L_{\rm in}$.
\end{proof}

\containersearch*
\begin{proof}
\emph{Profit.} Consider the given container packing with containers $C_1,\dots,C_m$, $m\le c$, and items partitioned in sets $S_1,\dots,S_m$. We drop every container with $S_j=\emptyset$.
We apply \Cref{lem:container-rounding} to every container, with $\zeta=\eps_{\rm S}$ and $\sigma=\delta/2$. This is allowed since $k\ge1/\eps_{\rm S}$ and $\sigma\le1/16<1/12$, and a set packed in an area container with smallness at most $\delta/2$ is a $\sigma$-small area assignment to it. Horizontal and vertical containers lose at most an $\eps_{\rm S}$ fraction of their profit, singletons lose nothing, and area containers lose at most a $6\sigma=3\delta\le\eps_{\rm S}$ fraction and become horizontal, vertical, or area containers with smallness $\frac{\delta/2}{1-\delta/2}\le\delta$. An area container with smallness at most $\delta$ is in particular one with smallness $\delta$.
This yields sets $S_j'\subseteq S_j$ with $p(S_j')\ge(1-\eps_{\rm S})p(S_j)$, packed in containers $C_j'\subseteq C_j$ whose widths and heights lie in $W_I^{(k)}\cup H_I^{(k)}$, and also in $[0,1]$ since $C_j'\subseteq K$, hence in $\mathcal L$, and in which every area container has smallness $\delta$.
The containers $C_j'$ have pairwise disjoint interiors, since $C_j'\subseteq C_j$.

Hence the types and sizes of the containers $C_j'$ form one of the guesses of \Cref{alg:search} in mode \textsc{C}, with $a=b=0$. For this guess, the containers can be placed in $K$, so by \Cref{lem:container-placement}, one of the LPs is feasible, and the algorithm places containers $\mathcal C''$ with the same types and sizes as the $C_j'$, but possibly at different positions.
The containers $C_j'$ and the sets $S_j'$ are only used in the analysis; the algorithm never computes them. Since being packed in a container depends only on its type and size, the set $S_1'\cup\dots\cup S_m'$ has a container packing in $\mathcal C''$, and hence
\[
 \OPT_{\mathcal C''}(I)\ge\sum_jp(S_j')\ge(1-\eps_{\rm S})p.
\]
By \Cref{lem:container-filling}, the algorithm computes for this guess a packing of profit at least $(1-\eps_{\rm S})(1-6\delta)\OPT_{\mathcal C''}(I)\ge(1-\eps_{\rm S})^2(1-6\delta)p$. It returns a packing that is at least as profitable. Every container packing is a feasible packing.

\emph{Running time.} The list $\mathcal L$ can be computed in polynomial time. For each $m\le c$, there are $4^m$ choices of types, $|\mathcal L|^{2m}$ choices of sizes, and $4^{\binom m2}$ choices of relative positions. Hence the number of iterations is at most
\[
 \sum_{m=0}^{c}4^m|\mathcal L|^{2m}4^{\binom m2}\le(c+1)\,4^{c+\binom c2}\bigl(O(n^{k+2})+|\Lambda|\bigr)^{2c},
\]
which is polynomial in $n$ since $c$, $k$, and $|\Lambda|$ are constants. Every element of $\mathcal L$ has encoding length polynomial in $L_{\rm in}$. Hence, for each iteration, \Cref{lem:container-placement,lem:container-filling} run in time polynomial in $L_{\rm in}$.
\end{proof}

\lcsearch*
\begin{proof}
\emph{Profit.} Let the given packing consist of $S=S_{\rm L}\dotcup S_{\rm C}$ with arms $a,b\in\mathcal L$. We consider the iterations of \Cref{alg:search} in mode \textsc{LC} with these arms. In mode \textsc{LC}, $I_{\rm C}$ is the set of short items of $I$.

For the L, every horizontal item has $w_i>\ell>1/2$ and every vertical item has $h_i>\ell>1/2$, so \Cref{thm:l-packing} applies. The set $S_{\rm L}$ consists of horizontal and vertical items and is packed in $L(a,b)$ as required in \Cref{thm:l-packing}. Hence the maximum profit of such a packing is at least $p(S_{\rm L})$, and the algorithm computes an L-packing $\Pi_{\rm L}$ with $p(\Pi_{\rm L})\ge(1-\eps_{\rm S})p(S_{\rm L})$.

For the containers, the set $S_{\rm C}\subseteq I_{\rm C}$ has a container packing with at most $c$ containers in $[a,1]\times[b,1]$, in which every area container has smallness at most $\delta/2$. Let $C_1,\dots,C_m$ be its containers and $S_1,\dots,S_m$ the corresponding sets. As in the proof of \Cref{thm:container-search}, we drop every container with $S_j=\emptyset$ and apply \Cref{lem:container-rounding} to every remaining container, with $\zeta=\eps_{\rm S}$ and $\sigma=\delta/2$. This yields sets $S_j'\subseteq S_j$ with $p(S_j')\ge(1-\eps_{\rm S})p(S_j)$, packed in containers $C_j'\subseteq C_j$ whose widths and heights lie in $W_I^{(k)}\cup H_I^{(k)}$, and also in $[0,1]$ since $C_j'\subseteq K$, hence in $\mathcal L$, and in which every area container has smallness $\delta$.
The containers $C_j'$ have pairwise disjoint interiors and lie in $[a,1]\times[b,1]$, since $C_j'\subseteq C_j$.
Hence, together with the arms $a$ and $b$, the types and sizes of the containers $C_j'$ form one of the guesses of the algorithm, and by \Cref{lem:container-placement}, the algorithm places containers $\mathcal C''$ in $[a,1]\times[b,1]$ with the same types and sizes.
Again, the $C_j'$ and $S_j'$ are only used in the analysis. Since being packed in a container depends only on its type and size, the set $S_1'\cup\dots\cup S_m'\subseteq I_{\rm C}$ has a container packing in $\mathcal C''$. Hence $\OPT_{\mathcal C''}(I_{\rm C})\ge(1-\eps_{\rm S})p(S_{\rm C})$.
By \Cref{lem:container-filling}, applied to $I_{\rm C}$, the algorithm fills $\mathcal C''$ with items of $I_{\rm C}$ of profit at least $(1-\eps_{\rm S})(1-6\delta)\OPT_{\mathcal C''}(I_{\rm C})\ge(1-\eps_{\rm S})^2(1-6\delta)p(S_{\rm C})$.

Together, the packing computed for this guess has profit at least
\[
 (1-\eps_{\rm S})p(S_{\rm L})+(1-\eps_{\rm S})^2(1-6\delta)p(S_{\rm C})\ge(1-\eps_{\rm S})^2(1-6\delta)\,p.
\]
The algorithm returns a packing that is at least as profitable.
Every packing computed by the algorithm is feasible: the L-packing lies in $L(a,b)$, the containers lie in $[a,1]\times[b,1]$, these two regions have disjoint interiors, and the L contains only long items while the containers contain only short items, so no item is used twice.

\emph{Running time.} There are $|\mathcal L|^2$ choices of arms. For each of them, \Cref{thm:l-packing} runs in polynomial time, and the number of container guesses is bounded as in the proof of \Cref{thm:container-search}. Hence the number of iterations is polynomial in $n$, and for each iteration, \Cref{lem:container-placement,lem:container-filling} run in time polynomial in $L_{\rm in}$.
\end{proof}

\section{The Corridor Construction: Proofs of \texorpdfstring{\Cref{lem:corridor-witness,lem:corridor}}{Lemmas \ref{lem:corridor-witness} and \ref{lem:corridor}}}\label{app:corridor}
In this section, we construct the common witness of \Cref{lem:corridor-witness} and prove the corridor bound of \Cref{lem:corridor}. We use the corridor decomposition of~\cite{GGIHKW21}: after protecting constantly many profitable items, the items of $O^*$ that are not small relative to the protected grid lie in constantly many thin corridors. Processing a corridor cuts it into rectangular boxes and deletes a thin slab from some of its pieces; the items in deleted slabs are the thin items. Following Kar, Khan, and Wiese~\cite{KKW26}, we use two processing orders, one of which never deletes a slab from a long horizontal piece, and the other never from a long vertical one. Each order gives a container packing, and the better of the two satisfies the corridor bound. All the steps just described are discussed in detail in this section.

\subsection{Thresholds and Item Classes}\label{app:corridor-classes}
Throughout this section, the protected set is called $U\subseteq O^*$, and the protected grid of \Cref{def:protected-grid} is built for the packing $O^*$ with $A=U$. The set $U$ is determined by the protection loop at the end of this subsection; until then, it is an arbitrary fixed set of constant size.

\paragraph*{Goal.}
The corridor decomposition needs a clean dichotomy: relative to every cell it meets, the width and the height of every unprotected item should be either \emph{tiny}, at most a threshold $\eps_{\rm small}$, or \emph{substantial}, larger than a threshold $\eps_{\rm large}$, where $\eps_{\rm small}$ is much smaller than $\eps_{\rm large}$. We cannot fix the two thresholds in advance and hope that no item has a size in between. Instead, we delete the items with a relative size in the range $(\eps_{\rm small},\eps_{\rm large}]$, and we choose the thresholds among constantly many candidates with \Cref{lem:weighted-gap}, so that the deleted items have small total profit. For this, we first specify the measurements of an item.

\paragraph*{Measurements.}
For an unprotected item $i$ and each cell $C$ that it meets with positive area, consider the ratios
\[
 \frac{w(i\cap C)}{w(C)}\qquad\text{and}\qquad\frac{h(i\cap C)}{h(C)}.
\]
The first ratio depends only on the column of $C$, the second only on its row. Every column strictly between the leftmost and the rightmost column met by $i$ is fully covered by $i$, so its ratio is $1$; the same holds for rows. Hence the width ratios of $i$ are among $\{r_{\rm left},r_{\rm right},1\}$, the ratios in the leftmost and rightmost column met by $i$ and $1$, and its height ratios are among $\{r_{\rm bottom},r_{\rm top},1\}$. All candidate thresholds will be smaller than $1$, so the ratio $1$ never lies in the range of a deleted item. Hence it suffices to take the at most four end ratios $r_{\rm left},r_{\rm right},r_{\rm bottom},r_{\rm top}$ as the measurements of $i$ in \Cref{lem:weighted-gap}, and $q=4$.

\paragraph*{Thresholds.}
How much smaller than $\eps_{\rm large}$ the threshold $\eps_{\rm small}$ must be depends on $\eps_{\rm large}$ itself: the later steps impose several requirements of the form ``$\eps_{\rm small}$ is small enough in terms of $\eps_{\rm large}$''. We encode all of them in one function $g$ with $0<g(x)<x$, which is specified in \Cref{def:params}. Since $U$ is fixed, $g$ may also depend on $|U|$, and we write $g_{|U|}$ when this matters. The candidate thresholds are
\[
 a_0\coloneqq\min\{d/2,\kappa^3/64\},\qquad a_{j+1}\coloneqq g(a_j)\quad\text{for }j=0,\dots,k_{\rm gap}-1,\qquad\text{where }k_{\rm gap}\coloneqq\lceil8/\kappa\rceil.
\]
Let $M_j$ be the set of unprotected items with a measurement in $(a_{j+1},a_j]$. By \Cref{lem:weighted-gap}, applied to the unprotected items with $q=4$ and $k=k_{\rm gap}$, some $j\in\{0,\dots,k_{\rm gap}-1\}$ satisfies
\[
 p(M_j)\le\frac{4}{k_{\rm gap}}\,\OPT\le\frac\kappa2\,\OPT.
\]
We set $\eps_{\rm large}\coloneqq a_j$ and $\eps_{\rm small}\coloneqq a_{j+1}=g(\eps_{\rm large})$, and delete $M_j$. Two features of this choice are essential.
\begin{itemize}
 \item \emph{The thresholds are constants.} We do not know which index $j$ \Cref{lem:weighted-gap} gives, but $\eps_{\rm large}\le a_0$ and $\eps_{\rm small}\ge a_{k_{\rm gap}}=g^{(k_{\rm gap})}(a_0)$, and the latter depends only on the fixed parameters and on $|U|$. The upper bound $\eps_{\rm large}\le\min\{d/2,\kappa^3/64\}$ is used later: $\eps_{\rm large}\le d/2$ to show that long items are never thin (\Cref{lem:orders} and the paragraph after it), and $\eps_{\rm large}\le\kappa^3/64$ to bound the area of the locally small items that have to be reinserted (\Cref{lem:deferred-area}).
 \item \emph{The function $g$ is fixed before $j$ is known.} The index $j$ depends on the instance, so $\eps_{\rm large}=a_j$ is known only after applying \Cref{lem:weighted-gap}. Hence every later requirement on $\eps_{\rm small}$ has to be built into $g$ in advance. Moreover, no parameter may be decreased after $j$ has been determined, since this would change the deleted set $M_j$ and invalidate its profit bound.
\end{itemize}

\paragraph*{Classes.}
After deleting $M_j$, every remaining unprotected item $i$ satisfies, for every cell $C$ it meets with positive area,
\[
 \frac{w(i\cap C)}{w(C)}\in(0,\eps_{\rm small}]\cup(\eps_{\rm large},1],
 \qquad
 \frac{h(i\cap C)}{h(C)}\in(0,\eps_{\rm small}]\cup(\eps_{\rm large},1].
\]
This gives the following classes. A remaining unprotected item $i$ is
\begin{itemize}
 \item \emph{locally small} if all its ratios are at most $\eps_{\rm small}$, i.e., if it is locally $\eps_{\rm small}$-small in the sense of \Cref{app:grids};
 \item an \emph{exception} if both of its ratios exceed $\eps_{\rm large}$ in the same cell $C$. Then $\area(i\cap C)>\eps_{\rm large}^2\area(C)$, so fewer than $1/\eps_{\rm large}^2$ exceptions meet each cell, and, since the grid has $m_xm_y$ cells (\Cref{def:protected-grid}), there are fewer than $m_xm_y/\eps_{\rm large}^2$ exceptions in total;
 \item \emph{locally horizontal} if its width ratio exceeds $\eps_{\rm large}$ in some cell and its height ratio is at most $\eps_{\rm small}$ in every cell, and \emph{locally vertical} if the same holds with the roles of width and height exchanged.
\end{itemize}
A remaining unprotected item that is not locally small is \emph{non-small}. We write $E_{\rm big}$ for the set of exceptions, $N_H$ and $N_V$ for the sets of locally horizontal and locally vertical items, respectively, and $N\coloneqq N_H\dotcup N_V$. The next remark shows that these classes cover all non-small items.

\begin{remark}[Orientation is consistent]
\label{rem:orientation}
Every non-small item that is not an exception is locally horizontal or locally
vertical. Indeed, a non-small item $i$ has a ratio larger than
$\eps_{\rm small}$, hence larger than $\eps_{\rm large}$, in some cell; say a
width ratio in a cell $C_1$ (the other case is symmetric). If $i$ is not
locally horizontal, it also has a height ratio larger than $\eps_{\rm small}$,
hence larger than $\eps_{\rm large}$, in some cell $C_2$. Let $C$ be the cell in the
column of $C_1$ and the row of $C_2$. Since $i$ is a rectangle, it meets $C$
with positive area, and since width ratios depend only on the column and height
ratios only on the row, both ratios in $C$ are larger than $\eps_{\rm large}$.
So $i$ is an exception.
\end{remark}

\paragraph*{The protection loop.}
There are constantly many exceptions, but nothing bounds their profit: a single exception may carry a constant fraction of $\OPT$. So we do not delete them, but protect them with \Cref{lem:protection}, applied with $X=O^*$, $A_0=\emptyset$ and $\theta\coloneqq\kappa$. A round of the loop runs the whole construction of this section for the current protected set $U$, and its exceptions $E(U)\subseteq O^*\setminus U$ consist of $E_{\rm big}$ and of further exceptions defined later in the construction (\Cref{def:round-exceptions}). \Cref{lem:protection} requires $|E(U)|\le b(|U|)$ for a function $b$ that depends only on the fixed parameters. For $E_{\rm big}$, we have $m_x,m_y\le2|U|+1$ by \Cref{def:protected-grid} and $\eps_{\rm large}\ge\eps_{\rm small}\ge g_{|U|}^{(k_{\rm gap})}(a_0)$, so
\[
 |E_{\rm big}|<\frac{m_xm_y}{\eps_{\rm large}^2}\le\frac{(2|U|+1)^2}{\bigl(g_{|U|}^{(k_{\rm gap})}(a_0)\bigr)^2}.
\]
The right-hand side does not depend on the index $j$, which is determined anew in every round. By \Cref{lem:protection}, the loop ends after fewer than $1/\kappa$ enlargements, with a protected set $U$ of constant size whose exceptions have profit $p(E(U))\le\kappa\OPT$; these exceptions are deleted. Every round restarts from the full packing $O^*$, so the deletions of a round that ends with an enlargement, such as the set $M_j$, never take place: only the deletions of the final round count. In the rest of this section, we describe one round for a fixed protected set $U$.

\subsection{Corridors}\label{app:corridors}
We fix the vocabulary for corridors, following \cite[Section~6]{GGIHKW21}. Corridors are regions of the plane; no packing is involved yet.

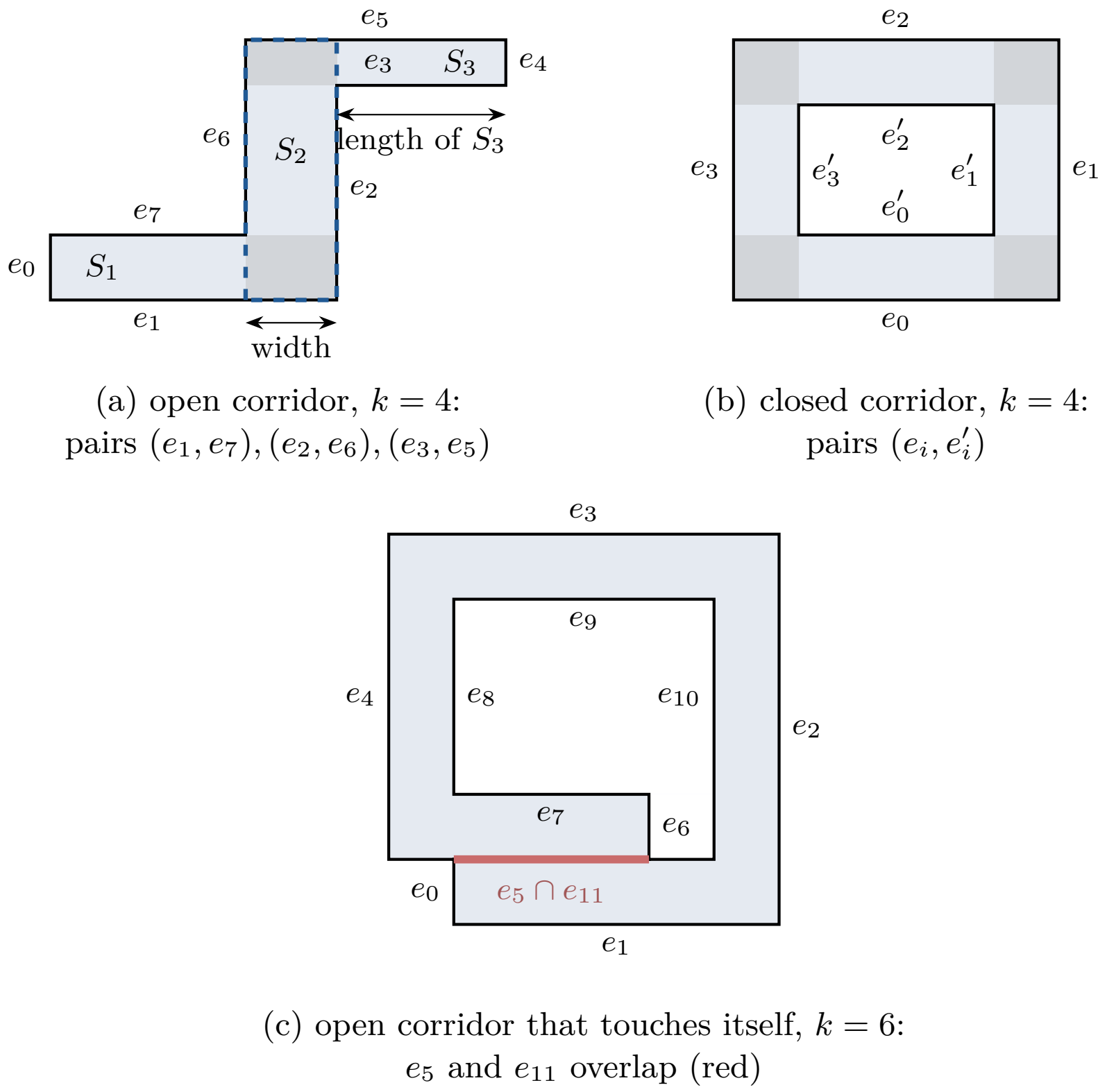
\begin{figure}[ht]
\centering
\begin{tikzpicture}[scale=.62,font=\small,
  seg/.style={muted,dashed,thick},
  lab/.style={font=\footnotesize}]
 \begin{scope}
  \fill[pale] (0,0)--(4.4,0)--(4.4,3.3)--(7,3.3)--(7,4)--(3,4)--(3,1)--(0,1)--cycle;
  \fill[muted!25] (3,0) rectangle (4.4,1);
  \fill[muted!25] (3,3.3) rectangle (4.4,4);
  \draw[thick] (0,0)--(4.4,0)--(4.4,3.3)--(7,3.3)--(7,4)--(3,4)--(3,1)--(0,1)--cycle;
  \node[lab,left] at (0,.5) {$e_0$};
  \node[lab,below] at (1.5,0) {$e_1$};
  \node[lab,right] at (4.4,1.7) {$e_2$};
  \node[lab,above] at (5.05,3.3) {$e_3$};
  \node[lab,right] at (7,3.65) {$e_4$};
  \node[lab,above] at (5,4) {$e_5$};
  \node[lab,left] at (3,2.5) {$e_6$};
  \node[lab,above] at (1.5,1) {$e_7$};
  \draw[blueedge,very thick,dashed] (3,0) rectangle (4.4,4);
  \draw[<->,>=Stealth] (3,-.35)--node[lab,below] {width} (4.4,-.35);
  \draw[<->,>=Stealth] (4.4,2.85)--node[lab,below] {length of $S_3$} (7,2.85);
  \node[lab] at (.8,.5) {$S_1$};
  \node[lab] at (3.7,2.3) {$S_2$};
  \node[lab] at (6.3,3.65) {$S_3$};
  \node[align=center] at (3.5,-1.9) {(a) open corridor, $k=4$:\\pairs $(e_1,e_7),(e_2,e_6),(e_3,e_5)$};
 \end{scope}

 \begin{scope}[xshift=10.5cm]
  \fill[pale,even odd rule] (0,0) rectangle (5,4) (1,1) rectangle (4,3);
  \foreach \x/\y in {0/0,4/0,4/3,0/3}{\fill[muted!25] (\x,\y) rectangle ++(1,1);}
  \draw[thick] (0,0) rectangle (5,4);
  \draw[thick] (1,1) rectangle (4,3);
  \node[lab,below] at (2.5,0) {$e_0$};
  \node[lab,right] at (5,2) {$e_1$};
  \node[lab,above] at (2.5,4) {$e_2$};
  \node[lab,left] at (0,2) {$e_3$};
  \node[lab,above] at (2.5,1) {$e'_0$};
  \node[lab,left] at (4,2) {$e'_1$};
  \node[lab,below] at (2.5,3) {$e'_2$};
  \node[lab,right] at (1,2) {$e'_3$};
  \node[align=center] at (2.5,-1.9) {(b) closed corridor, $k=4$:\\pairs $(e_i,e'_i)$};
 \end{scope}

 \begin{scope}[xshift=5.2cm,yshift=-9.6cm]
  \fill[pale] (1,0)--(6,0)--(6,6)--(0,6)--(0,1)--(4,1)--(4,2)--(1,2)--(1,5)--(5,5)
    --(5,1)--(1,1)--cycle;
  \fill[pale] (1,0) rectangle (6,2) (0,1) rectangle (1,2);
  \fill[white] (4,1) rectangle (5,2);
  \draw[thick] (1,0)--(6,0)--(6,6)--(0,6)--(0,1)--(4,1)--(4,2)--(1,2)--(1,5)--(5,5)
    --(5,1)--(1,1)--cycle;
  \draw[danger,line width=2.2pt] (1,1)--(4,1);
  \node[lab,left] at (1,.5) {$e_0$};
  \node[lab,below] at (3.5,0) {$e_1$};
  \node[lab,right] at (6,3) {$e_2$};
  \node[lab,above] at (3,6) {$e_3$};
  \node[lab,left] at (0,3.5) {$e_4$};
  \node[lab,right] at (4,1.5) {$e_6$};
  \node[lab,below] at (2.5,2) {$e_7$};
  \node[lab,right] at (1,3.5) {$e_8$};
  \node[lab,below] at (3,5) {$e_9$};
  \node[lab,left] at (5,3.5) {$e_{10}$};
  \node[lab,danger!80!black] at (2.5,0.5) {$e_5\cap e_{11}$};
  \node[align=center] at (3,-1.9) {(c) open corridor that touches itself, $k=6$:\\
    $e_5$ and $e_{11}$ overlap (red)};
 \end{scope}
\end{tikzpicture}
\caption{(a) An open corridor bounded by $2k=8$ edges. The ends are $e_0$ and
$e_k=e_4$. For $i=1,2,3$, the edges $e_i$ and $e_{2k-i}=e_{8-i}$ face each
other: a perpendicular segment has one endpoint on each of them and its interior
in the corridor. The
subcorridor $S_i$ is the largest rectangle with $e_i$ and $e_{8-i}$ on its
boundary; the subcorridor $S_2$ is outlined in blue. Consecutive subcorridors overlap in the darker corners. The subcorridors have different distances between their longitudinal edges; the largest one, attained by $S_2$, is the \emph{width} of the corridor. The length of $S_3$ is the length of its shorter longitudinal edge $e_3$.
(b) A closed corridor between an outer and an inner polygon with $k=4$ edges
each; $e_i$ faces $e'_i$, and there are four subcorridors and four corners.
(c) An open corridor with $k=6$ that winds around and touches itself: the edges
$e_5$ and $e_{11}$ overlap in the red segment, which has the corridor on both
sides. Such corridors arise when a closed corridor is cut along a spiral
(\Cref{fig:spiral-strips}).}
\label{fig:open-closed}
\end{figure}

\begin{definition}[Corridors]
\label{def:corridor}
An \emph{open corridor} is a region bounded by a rectilinear polygon
with edges $e_0,e_1,\dots,e_{2k-1}$, for some $k\ge2$, such that for every
$i\in\{1,\dots,k-1\}$ the edges $e_i$ and $e_{2k-i}$ are parallel and face
each other: some segment perpendicular to both has one endpoint on each of them
and its interior in the corridor. The edges $e_0$ and $e_k$ are the two
\emph{ends} of the corridor. The polygon is simple, except that it may touch
itself: two of its edges may overlap, with the corridor on both sides of the
common part (\Cref{fig:open-closed}(c)).
A \emph{closed corridor} is defined analogously as the region between two
nested simple rectilinear polygons, with edges $e_0,\dots,e_{k-1}$ (outer) and
$e'_0,\dots,e'_{k-1}$ (inner), where $e_i$ and $e'_i$ face each other.
\end{definition}

So a corridor is a path (open) or a cycle (closed) of rectangles, turning by
$90^\circ$ at each step.

The rectangles of a corridor are its subcorridors:

\begin{definition}[Subcorridors, width, length]
\label{def:subcorridor}
The \emph{subcorridor} $S_i$ is the largest rectangle contained in the corridor
that has the facing edges $e_i,e_{2k-i}$ (resp.\ $e_i,e'_i$) on its boundary;
these two edges are its \emph{longitudinal edges}. $S_i$ is \emph{horizontal}
if its longitudinal edges are horizontal, and \emph{vertical} otherwise.
Consecutive subcorridors are perpendicular, and they overlap in a rectangle,
the \emph{corner} $S_i\cap S_{i+1}$.
\begin{itemize}
 \item The \emph{width} of the corridor is the maximum, over all subcorridors,
 of the distance between the two longitudinal edges.
 \item The \emph{length} of a subcorridor is the length of the shorter of its
 two longitudinal edges. A subcorridor is \emph{long} if its length is larger
 than $1/2$, and \emph{short} otherwise.
\end{itemize}
\end{definition}

\Cref{fig:open-closed} shows an open and a closed corridor with their subcorridors, and an open corridor that touches itself.

The idea of \emph{long} subcorridors is that a very wide horizontal item can only lie in a long horizontal subcorridor (and, analogously for vertical items). Item width larger than $1/2$ is not quite enough for this: the subcorridor length is measured on the \emph{shorter} longitudinal edge, and the subcorridor can reach beyond it by the width of its neighbors. In a corridor of width $w$, a horizontal item of width larger than $\frac12+2w$ can only lie in a long horizontal subcorridor.
We make this precise later, once items are assigned to subcorridors.

\paragraph*{Bends.}
Let $S$ be a subcorridor with two neighbors, both perpendicular to $S$. If $S$
is horizontal, each neighbor overlaps $S$ at one of its two ends and continues
either \emph{above} $S$ or \emph{below} $S$; similarly, the neighbors of a
vertical subcorridor continue to its left or to its right.

\begin{definition}[U-bends, Z-bends, acute and obtuse]
\label{def:bends}
Three consecutive subcorridors $(S',S,S'')$ form a \emph{U-bend} if $S'$ and
$S''$ continue on the \emph{same} side of $S$, and a \emph{Z-bend} if they
continue on \emph{opposite} sides. In both cases $S$ is the \emph{center} of the
bend and $S',S''$ are its \emph{sides}. We call a subcorridor \emph{acute} if
it is the center of a U-bend or an end subcorridor of an open corridor (it has
only one neighbor), and \emph{obtuse} if it is the center of a Z-bend.
\end{definition}

\paragraph*{Boundary curves and private regions: the idea.}
We want every item of a corridor to belong to exactly one subcorridor, and
every subcorridor to have a region of its own that contains exactly its items.
Away from the corners this is automatic. The difficulty is the corners: two
consecutive subcorridors overlap there, and items of \emph{both} may stick into
the corner. For example, consider a vertical subcorridor $V$ whose upper end
meets a horizontal subcorridor $H$ that continues to the right. Vertical items
of $V$ can enter their corner from below, and horizontal items of $H$ can enter
it from the right. So we cannot simply give the whole corner to one of the two
subcorridors.

Instead, we cut the corner into two parts along a \emph{staircase}:
\begin{itemize}
 \item it starts at the top-left vertex of the corner, the \emph{outer} vertex,  on the outside of the turn, where the left edge of $V$ meets the top edge of $H$;
 \item it ends at the opposite vertex of the corner, the \emph{inner} vertex,
 on the inside of the turn, where the right edge of $V$ meets the bottom edge of $H$;
 \item in between it only moves right and down (it is monotone), and it does not
 cut any non-small item; locally small items may be cut, and they are handled
 separately.
\end{itemize}
The part of the corner below the staircase goes to $V$, the part above it to
$H$. The vertical items of $V$ lie in the first part, the horizontal items
of $H$ in the second.

At an end of an open corridor there is no neighbor, and the end edge of the
corridor plays the role of the curve. So every subcorridor is delimited by two
curves, one at each end, and the region between them is its private region:
the subcorridor with a staircase cut off at each end.

\begin{definition}[Boundary curve, private region]
\label{def:private}
The corner of two consecutive subcorridors is a rectangle. One of its vertices,
the \emph{inner vertex}, lies on the inside of the turn, where a longitudinal
edge of each of the two subcorridors ends; the opposite one, on the outside of
the turn, is the \emph{outer vertex}. A \emph{boundary curve} between the two
subcorridors is a monotone rectilinear curve inside their corner from the outer
vertex to the inner vertex. At an end of an open corridor, the end edge serves as the
boundary curve. The \emph{private region} of a subcorridor is
the part of it between its two boundary curves.
\end{definition}

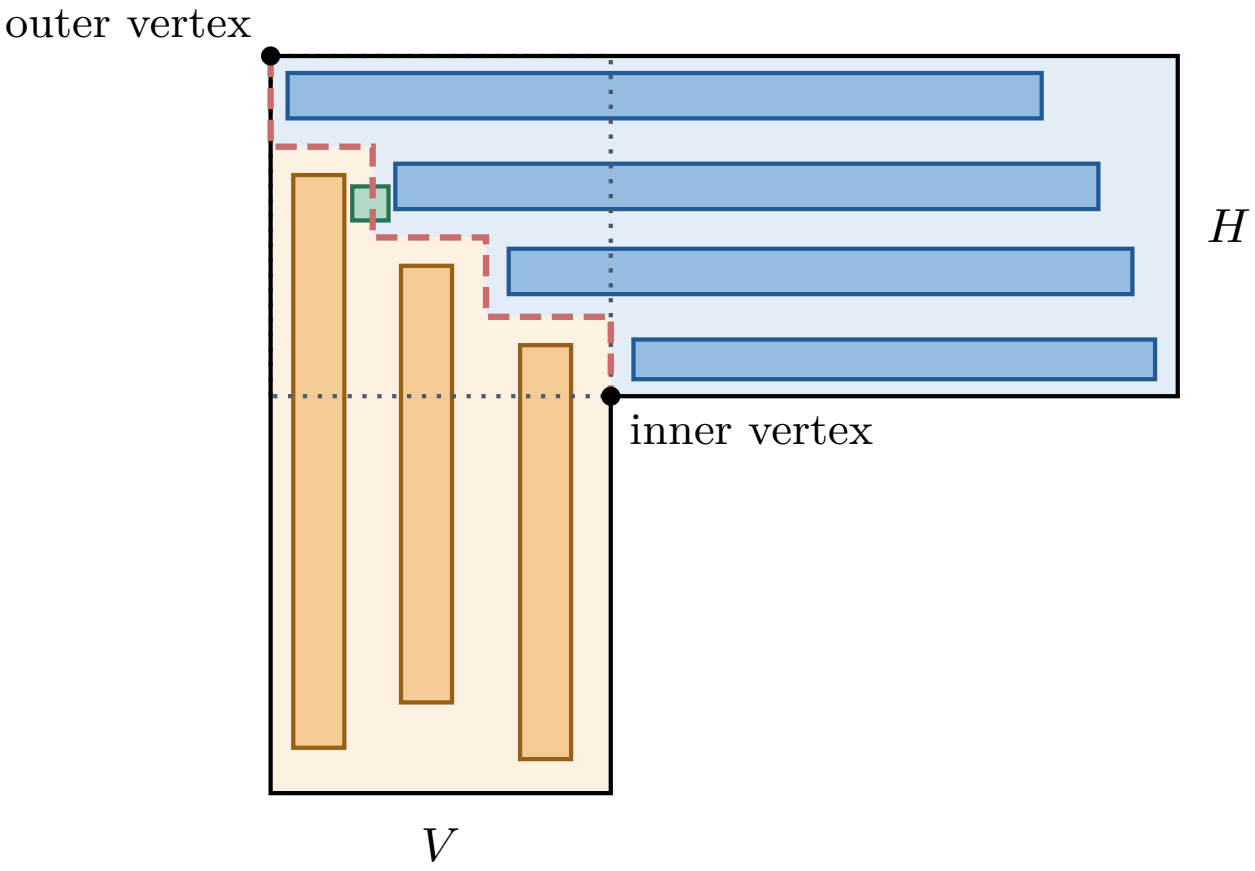
\begin{figure}[htb]
\centering
\begin{tikzpicture}[scale=.75,font=\small,
  lab/.style={font=\footnotesize}]
 \fill[orangeitem!20] (0,0)--(3,0)--(3,4.2)--(1.9,4.2)--(1.9,4.9)--(.9,4.9)--(.9,5.7)--(0,5.7)--cycle;
 \fill[blueitem!20] (0,6.5)--(8,6.5)--(8,3.5)--(3,3.5)--(3,4.2)--(1.9,4.2)--(1.9,4.9)--(.9,4.9)--(.9,5.7)--(0,5.7)--cycle;
 \fill[orangeitem!75,draw=orangeedge,thick] (.2,.4) rectangle (.65,5.45);
 \fill[orangeitem!75,draw=orangeedge,thick] (1.15,.8) rectangle (1.6,4.65);
 \fill[orangeitem!75,draw=orangeedge,thick] (2.2,.3) rectangle (2.65,3.95);
 \fill[blueitem!75,draw=blueedge,thick] (.15,5.95) rectangle (6.8,6.35);
 \fill[blueitem!75,draw=blueedge,thick] (1.1,5.15) rectangle (7.3,5.55);
 \fill[blueitem!75,draw=blueedge,thick] (2.1,4.4) rectangle (7.6,4.8);
 \fill[blueitem!75,draw=blueedge,thick] (3.2,3.65) rectangle (7.8,4.0);
 \fill[thinitem!75,draw=thinedge,thick] (.72,5.05) rectangle (1.04,5.35);
 \draw[muted,dotted,thick] (0,3.5) rectangle (3,6.5);
 \draw[thick] (0,0)--(3,0)--(3,3.5)--(8,3.5)--(8,6.5)--(0,6.5)--cycle;
 \draw[danger,very thick,dash pattern=on 4pt off 2pt] (0,6.5)--(0,5.7)--(.9,5.7)--(.9,4.9)--(1.9,4.9)--(1.9,4.2)--(3,4.2)--(3,3.5);
 \fill (0,6.5) circle (2.4pt);
 \fill (3,3.5) circle (2.4pt);
 \node[lab,above left] at (0,6.5) {outer vertex};
 \node[lab,below right] at (3,3.5) {inner vertex};
 \node at (1.5,-.45) {$V$};
 \node at (8.45,5) {$H$};
\end{tikzpicture}
\caption{A corner (dotted) between a vertical subcorridor $V$ and a horizontal
subcorridor $H$ that continues to its right. The boundary curve (dashed) is a
staircase from the outer vertex to the inner vertex, moving only right and down,
and it cuts no non-small item. The vertical items of $V$ lie below it, in the
private region of $V$ (orange), and the horizontal items of $H$ lie above it, in
the private region of $H$ (blue). Small items, such as the green one, may be cut
by the curve; they are deferred and reinserted later.}
\label{fig:boundary-curve}
\end{figure}

\Cref{fig:boundary-curve} illustrates the definition for the example above.

The private regions of the subcorridors of a corridor have disjoint interiors
and together cover the corridor. If no boundary curve cuts an item, then every
item of the corridor lies in the private region of exactly one subcorridor
\cite[Remark~3]{GGIHKW21}, and from then on each subcorridor can be treated on
its own. For an arbitrary placement of items such curves need not exist; in
the construction, the corridors will come together with boundary curves that
cut no non-small item.

\subsection{The Corridor Partition}\label{app:corridor-partition}
The corridor partition of Adamaszek and Wiese~\cite{AW15} is the basis of the framework: if every item is long in at least one direction, then almost all the profit of a packing lies inside constantly many thin corridors. We use it without proof. To avoid a clash with the parameters $\eps$ of \Cref{thm:intro-main} and $\delta$ of \Cref{sec:searches}, we call its parameters $\eps_{\rm cor}$ and $\delta_{\rm cor}$.

\begin{lemma}[Corridor partition~{\cite{AW15}}, see also {\cite[Lemma~26]{GGIHKW21}}, {\cite[Lemma~6]{KKW26}}]
\label{lem:aw}
Let $\eps_{\rm cor}>0$ and $\delta_{\rm cor}>0$ be constants, and let $I$ be a set of items packed
in $K$ such that every item has width at least $\delta_{\rm cor}$ or height at least
$\delta_{\rm cor}$. Then there are a partition of $K$ into corridors, a set
$I_{\rm corr}\subseteq I$, and a set $I_{\rm cross}\subseteq I_{\rm corr}$
such that:
\begin{enumerate}
 \item $p(I_{\rm corr})\ge(1-O(\eps_{\rm cor}))\,p(I)$;
 \item every item of $I_{\rm corr}\setminus I_{\rm cross}$ lies entirely
 inside one corridor;
 \item $|I_{\rm cross}|$ is bounded by a constant depending only on $\eps_{\rm cor}$
 and $\delta_{\rm cor}$;
 \item the number of corridors is bounded by a constant depending only on
 $\eps_{\rm cor}$ and $\delta_{\rm cor}$, and every corridor has width at most $\delta_{\rm cor}$ and at
 most $1/\eps_{\rm cor}$ bends.
\end{enumerate}
\end{lemma}

So the items of $I$ fall into three groups: the items of $I\setminus I_{\rm corr}$ are \emph{discarded}, at a loss of an $O(\eps_{\rm cor})$ fraction of the profit; the items of $I_{\rm cross}$ cross a corridor boundary, and there are constantly many of them, but they may be valuable; and the items of $I_{\rm corr}\setminus I_{\rm cross}$ lie inside the corridors. The crossing items will be handled by protection (\Cref{lem:protection}).

The hypothesis of \Cref{lem:aw} says that every item has a side of length at least $\delta_{\rm cor}$, and the conclusion gives corridors of width at most $\delta_{\rm cor}$. So the corridors are at most as wide as the items are long. If they are strictly thinner, an item inside a corridor is forced to follow it:

\begin{remark}[Each item lies in one subcorridor]
\label{rem:one-subcorridor}
If an item $i$ inside a corridor is wider than the corridor, then $i$ lies in a
horizontal subcorridor: outside its corners, a vertical subcorridor is at most
as wide as the corridor, so $i$ cannot enter it. Analogously, an item taller
than the corridor lies in a vertical subcorridor \cite[Section~6]{GGIHKW21}.
\end{remark}

This makes the observation after \Cref{def:subcorridor} precise. In a corridor of width $w$, a horizontal item of width larger than $\frac12+2w$ lies in a horizontal subcorridor $S$ by \Cref{rem:one-subcorridor}. The horizontal extent of $S$ exceeds its length by at most the widths of its two neighbors, so by at most $2w$. Hence $S$ has length larger than $\frac12$, i.e., $S$ is long.

\subsection{Boundary Curves}\label{app:boundary-curves}
We now show that boundary curves cutting no item exist as soon as every item is longer than the corridor width.

\begin{lemma}[Boundary curves exist]
\label{lem:curves}
Consider a corridor in which every item has a side longer than the corridor
width, and assign every item to the subcorridor containing it
(\Cref{rem:one-subcorridor}). Then for every two consecutive subcorridors there
is a boundary curve that cuts no item, such that the items assigned to the two
subcorridors lie on different sides of it. Consequently, every item lies in the
private region of the subcorridor it is assigned to.
\end{lemma}

The lemma will be applied to the non-small items only; this is why the curve in \Cref{fig:boundary-curve} may cut small items.

\begin{proof}
Up to reflections and exchanging the axes, the corner looks as in
\Cref{fig:boundary-curve}: a vertical subcorridor $V$ attaches to the corner
$Q=[0,a]\times[0,b]$ from below, and a horizontal subcorridor $H$ from the
right. Then the left and top edges of $Q$ lie on the boundary of the corridor,
the outer vertex is $(0,b)$, and the inner vertex is $(a,0)$. Subcorridors
other than $H$ and $V$ do not meet the interior of $Q$, so only items assigned
to $H$ or $V$ meet it.

\emph{How items meet the corner.} The width $a$ of $Q$ is the width of $V$, and
the height $b$ of $Q$ is the width of $H$; both are at most the corridor
width. Let $i$ be an item of $H$ that meets $Q$. Its width exceeds the corridor
width, hence exceeds $a$, and $i$ cannot extend to the left of $Q$ (that is
outside the corridor). So $i$ extends beyond the right edge of $Q$, and
\[
 i\cap Q=[x_i,a]\times[y_1(i),y_2(i)]\qquad\text{for some }x_i<a .
\]
In the same way, every item $j$ of $V$ that meets $Q$ extends below the bottom
edge of $Q$, and $j\cap Q=[x_1(j),x_2(j)]\times[0,t_j]$ for some $t_j > 0$.

\emph{The curve.} Let
\[
 D\coloneqq\bigcup_{j}\,[0,x_2(j)]\times[0,t_j],
\]
the union over the items $j$ of $V$ that meet $Q$: each such item is extended
to the left edge of $Q$. A union of rectangles that all contain the vertex
$(0,0)$ has a staircase-shaped upper-right boundary, which goes from a point of
the left edge of $Q$ to a point of the bottom edge, moving only right and down.
Extend it upwards along the left edge to $(0,b)$ and to the right along the
bottom edge to $(a,0)$. This gives a monotone rectilinear curve from the outer
to the inner vertex. (If no item of $V$ meets $Q$, then $D=\emptyset$ and the
curve runs along the left and bottom edges of $Q$.)

\emph{The curve cuts no item.} Every item of $V$ meets $Q$ inside $D$, so it
lies on the side of $D$. It remains to show that no item $i$ of $H$ meets the
interior of $D$. Suppose it meets the interior of $[0,x_2(j)]\times[0,t_j]$ for
some $j$. Then $y_1(i)<t_j$ and $x_i<x_2(j)$. At every height $y$ in the
nonempty interval $(y_1(i),\min\{y_2(i),t_j\})$, the item $i$ covers the
horizontal range $[x_i,a]$ and the item $j$ covers $[x_1(j),x_2(j)]$. These two
ranges overlap in an interval of positive length, since $x_i<x_2(j)$ and
$x_1(j)<x_2(j)\le a$. So $i$ and $j$ overlap, contradicting that the items are
packed.

Finally, every subcorridor has two boundary curves (or dummy curves at the ends
of an open corridor), none of which cuts an item. An item assigned to a
subcorridor lies on the side of that subcorridor at both curves, hence between
them, i.e., in its private region.
\end{proof}

\subsection{Corridors Around Obstacles}\label{app:obstacles}
The corridor partition of \Cref{lem:aw} ignores the protected items. These must keep their positions, while the items inside the corridors will be rearranged, so the corridors have to avoid them. The authors of~\cite[Appendix~B]{GGIHKW21} show that the partition can be adapted to avoid constantly many fixed rectangles, which they treat as untouchable items. We state the result for abstract \emph{obstacles}; in the construction, the obstacles will be the protected items. We prove it by cutting the corridors of \Cref{lem:aw} along the obstacles, as in~\cite[Appendix~B]{GGIHKW21}. \Cref{lem:obstacles} is a self-contained version of~\cite[Lemmas~52 and~53]{GGIHKW21} (see also~\cite[Lemma~23]{KKW26}).

\begin{lemma}[Corridor partition around obstacles, cf.~{\cite[Appendix~B]{GGIHKW21}}]
\label{lem:obstacles}
Let $\eps_{\rm cor},\delta_{\rm cor}>0$ and $s\in\mathbb N$. Let $I$ be a set
of items packed in $K$ such that every item has width larger than
$\delta_{\rm cor}$ or height larger than $\delta_{\rm cor}$. Let $P$ be a set of at
most $s$ rectangles in $K$, the \emph{obstacles}, with pairwise disjoint
interiors, each of width and height larger than $\delta_{\rm cor}$ and
interior-disjoint from all items of $I$. Then there are a partition of $K$ into
the rectangles of $P$ and corridors, a set $I_{\rm corr}\subseteq I$, and a set
$I_{\rm cross}\subseteq I_{\rm corr}$ such that:
\begin{enumerate}
 \item $p(I_{\rm corr})\ge(1-O(\eps_{\rm cor}))\,p(I)$;
 \item every item of $I_{\rm corr}\setminus I_{\rm cross}$ lies entirely
 inside one corridor;
 \item $|I_{\rm cross}|$ is bounded by a constant depending only on
 $\eps_{\rm cor}$, $\delta_{\rm cor}$ and $s$;
 \item the number of corridors is bounded by a constant depending only on
 $\eps_{\rm cor}$, $\delta_{\rm cor}$ and $s$, and every corridor has width at
 most $\delta_{\rm cor}$ and at most $b_{\rm cor}$ bends, for a constant
 $b_{\rm cor}\ge1/\eps_{\rm cor}$ depending only on $\eps_{\rm cor}$ and $s$.
\end{enumerate}
\end{lemma}

We include a self-contained proof for two reasons. First, we need the number~$s$ of obstacles as a free parameter. The statement~\cite[Lemma~51]{GGIHKW21}, instead, assumes that there are $O_{\eps_{\rm corr}}(1)$ untouchable items. Second, our choice of parameters needs an explicit bound on the number of bends; as it will be clarified in the following proof, since a path from an obstacle corner may spiral around a closed corridor, this bound depends on~$s$.
Also notice that, for $s=0$, this is \Cref{lem:aw}.

\begin{proof}
Apply \Cref{lem:aw} to $I$, with the same $\eps_{\rm cor}$ and $\delta_{\rm cor}$. It gives corridors of width at most $\delta_{\rm cor}$ with at most $1/\eps_{\rm cor}$ bends, and sets $I'_{\rm cross}\subseteq I'_{\rm corr}\subseteq I$. The obstacles may overlap these corridors, but not the items in them, since every obstacle is interior-disjoint from all items of $I$ by assumption. Fix a corridor $C$, and let $I_C$ be the set of items of $I'_{\rm corr}\setminus I'_{\rm cross}$ inside $C$. Each of them has a side longer than the width of $C$. So, by \Cref{rem:one-subcorridor} and \Cref{lem:curves}, $C$ has boundary curves that cut no item of $I_C$, and every item of $I_C$ lies in the private region of a subcorridor, along which it is long.

\emph{Paths.} Applying the same mechanism that is going to be used in \Cref{app:processing}, a \emph{path} runs through the private region of a subcorridor parallel to its longitudinal edges and turns exactly where it meets a boundary curve. A segment of a path in the private region of a subcorridor $S$ meets only items of $I_C$ assigned to $S$, along their long side, so it cuts fewer than $1/\delta_{\rm cor}$ of them. Two paths never cross: inside a subcorridor they are parallel, and at a corner they turn on the same monotone curve. Two paths can merge, namely when they reach the same segment of a boundary curve, perpendicular to them; the strip between them then ends at this segment.

\emph{Drawing the paths.} We draw the paths through the obstacle corners one corner at a time. Throughout, the paths drawn so far cut $C$ into \emph{strips}, and, as in the re-splitting of \Cref{app:processing}, each strip is a corridor whose subcorridors are strips of those of $C$, cut parallel to their longitudinal edges. Initially, $C$ is the only strip. Let $q$ be the next corner of an obstacle that lies in the interior of $C$. If $q$ lies on a path drawn before, there is nothing to do. Otherwise, let $Q$ be the strip that contains $q$, and draw the path through $q$ with respect to the subcorridors and boundary curves of $Q$, ignoring the obstacles. It consists of two \emph{half-paths}, which start at $q$ and run in opposite directions. We draw them one after the other, and each runs until it reaches an end of $Q$, merges with the boundary of $Q$ or with a part of the path through $q$ drawn before (possibly of itself), or returns to $q$, in which case the path through $q$ is a closed path. Since paths never cross, and a half-path stops when it merges with one, the path through $q$ stays in $Q$. If $Q$ is open, the two half-paths run along $Q$ in opposite directions, so they meet neither each other nor themselves, and no spiral is closed. Each of them follows $Q$, with at most one segment per subcorridor of $Q$, until it reaches an end of $Q$ or merges with one of the two sides of $Q$ between its ends. So the path through $q$ cuts $Q$ into two open strips, one on each side of it. Each of them is bounded by the path through $q$, up to the point where this path merges, and by one side of $Q$, and its ends are pieces of the ends of $Q$ or segments of boundary curves where the path through $q$ merges.

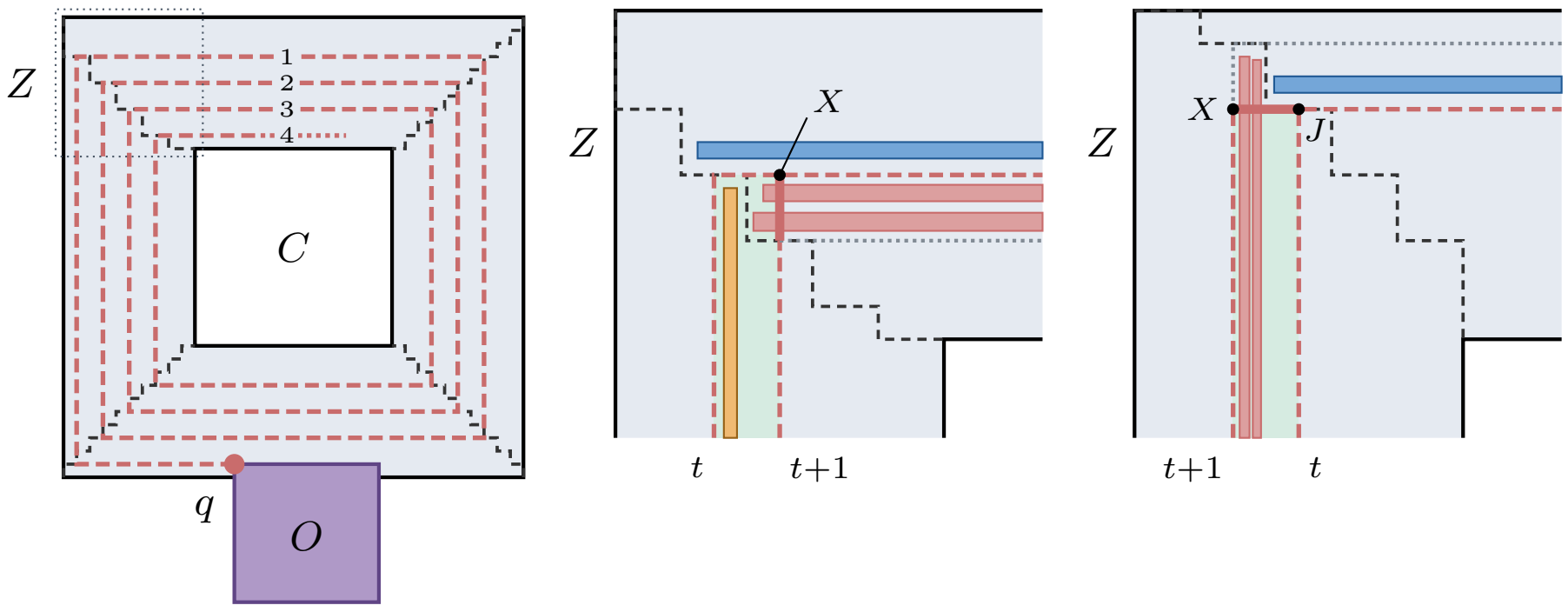
\begin{figure}[htb]
\centering
\begin{tikzpicture}[font=\small,
  curve/.style={black!80,dash pattern=on 2pt off 1.5pt,line width=.7pt},
  proj/.style={danger,line width=1pt,dash pattern=on 3pt off 1.5pt},
  conn/.style={danger,line width=2pt},
  skip/.style={muted!70,densely dotted,line width=.8pt},
  hor/.style={fill=blueitem,draw=blueedge},
  ver/.style={fill=orangeitem,draw=orangeedge},
  cut/.style={fill=danger!65,draw=danger},
  strip/.style={fill=thinitem!40}]
 \def\diag{(0,0) \foreach \k in {0,...,9}{ -- ({.2*\k},{.2*\k+.2})
   -- ({.2*\k+.2},{.2*\k+.2}) }}
 \begin{scope}[x=.5cm,y=.5cm]
  \fill[pale,even odd rule] (0,0) rectangle (7,7) (2,2) rectangle (5,5);
  \draw[thick] (0,0) rectangle (7,7) (2,2) rectangle (5,5);
  \draw[curve] \diag;
  \begin{scope}[shift={(7,0)},xscale=-1]\draw[curve] \diag;\end{scope}
  \begin{scope}[shift={(7,7)},xscale=-1,yscale=-1]\draw[curve] \diag;\end{scope}
  \draw[curve] (0,7)--(0,6.4)--(0.4,6.4)--(0.4,6.0)--(0.8,6.0)--(0.8,5.6)
    --(1.2,5.6)--(1.2,5.2)--(1.6,5.2)--(1.6,5.0)--(2,5.0);
  \fill[anchoritem!75,draw=anchoredge,thick] (2.6,-1.9) rectangle (4.8,0.2);
  \node at (3.7,-0.9) {$O$};
  \draw[proj] (2.6,0.2)--(0.2,0.2)--(0.2,6.4)--(6.4,6.4)--(6.4,0.6)--(0.6,0.6)
    --(0.6,6.0)--(6.0,6.0)--(6.0,1.0)--(1.0,1.0)--(1.0,5.6)--(5.6,5.6)
    --(5.6,1.4)--(1.4,1.4)--(1.4,5.2)--(3.0,5.2);
  \draw[danger,densely dotted,line width=1pt] (3.0,5.2)--(4.3,5.2);
  \fill[danger] (2.6,0.2) circle (2.2pt);
  \node[anchor=north east] at (2.55,-0.05) {$q$};
  \foreach \y/\i in {6.4/1,6.0/2,5.6/3,5.2/4}{
    \node[font=\tiny,fill=pale,inner sep=.7pt] at (3.4,\y) {\i};}
  \draw[muted,densely dotted] (-0.12,4.88) rectangle (2.12,7.12);
  \node[anchor=east] at (-0.15,6.0) {$Z$};
  \node at (3.5,3.5) {$C$};
  \node[align=center] at (3.5,-2.75) {(a) a half-path from $q$\\ winds around $C$};
 \end{scope}
 \begin{scope}[xshift=4.2cm,yshift=-5.2cm,x=1.25cm,y=1.25cm]
  \fill[pale] (0,4.4)--(0,7)--(2.6,7)--(2.6,5)--(2,5)--(2,4.4)--cycle;
  \fill[strip] (0.6,4.4) rectangle (1.0,6.0);
  \draw[thick] (0,4.4)--(0,7)--(2.6,7) (2.6,5)--(2,5)--(2,4.4);
  \draw[curve] (0,7)--(0,6.4)--(0.4,6.4)--(0.4,6.0)--(0.8,6.0)--(0.8,5.6)
    --(1.2,5.6)--(1.2,5.2)--(1.6,5.2)--(1.6,5.0)--(2,5.0);
  \fill[hor] (0.5,6.1) rectangle (2.6,6.2);
  \fill[ver] (0.66,4.4) rectangle (0.74,5.92);
  \fill[cut] (0.84,5.66) rectangle (2.6,5.77);
  \fill[cut] (0.9,5.84) rectangle (2.6,5.94);
  \draw[proj] (0.6,4.4)--(0.6,6.0)--(2.6,6.0);
  \draw[proj] (1.0,4.4)--(1.0,5.6);
  \draw[skip] (1.0,5.6)--(2.6,5.6);
  \draw[conn] (1.0,5.6)--(1.0,6.0);
  \fill (1.0,6.0) circle (1.3pt);
  \node[font=\scriptsize,inner sep=1pt] (Xb) at (1.3,6.45) {$X$};
  \draw[thin] (Xb.south west) -- (1.0,6.0);
  \node[font=\scriptsize,anchor=north east] at (0.64,4.38) {$t$};
  \node[font=\scriptsize,anchor=north west] at (0.96,4.38) {$t{+}1$};
  \node[anchor=east] at (0,6.2) {$Z$};
  \node[align=center] at (1.3,3.06) {(b) $t{+}1$ inside $t$:\\ it goes straight on};
 \end{scope}
 \begin{scope}[xshift=8.15cm,yshift=-5.2cm,x=1.25cm,y=1.25cm]
  \fill[pale] (0,4.4)--(0,7)--(2.6,7)--(2.6,5)--(2,5)--(2,4.4)--cycle;
  \fill[strip] (0.6,4.4) rectangle (1.0,6.4);
  \draw[thick] (0,4.4)--(0,7)--(2.6,7) (2.6,5)--(2,5)--(2,4.4);
  \draw[curve] (0,7)--(0.4,7)--(0.4,6.8)--(0.8,6.8)--(0.8,6.4)--(1.2,6.4)
    --(1.2,6.0)--(1.6,6.0)--(1.6,5.6)--(2,5.6)--(2,5.0);
  \fill[hor] (0.85,6.5) rectangle (2.6,6.6);
  \fill[cut] (0.64,4.4) rectangle (0.7,6.72);
  \fill[cut] (0.72,4.4) rectangle (0.77,6.7);
  \draw[proj] (1.0,4.4)--(1.0,6.4)--(2.6,6.4);
  \draw[proj] (0.6,4.4)--(0.6,6.4);
  \draw[skip] (0.6,6.4)--(0.6,6.8)--(2.6,6.8);
  \draw[conn] (0.6,6.4)--(1.0,6.4);
  \fill (0.6,6.4) circle (1.3pt);
  \node[font=\scriptsize,anchor=east,inner sep=1pt] at (0.55,6.4) {$X$};
  \fill (1.0,6.4) circle (1.3pt);
  \node[font=\scriptsize,anchor=north,inner sep=.5pt] at (1.1,6.36) {$J$};
  \node[font=\scriptsize,anchor=north east] at (0.64,4.38) {$t{+}1$};
  \node[font=\scriptsize,anchor=north west] at (0.96,4.38) {$t$};
  \node[anchor=east] at (0,6.2) {$Z$};
  \node[align=center] at (1.3,3.06) {(c) $t{+}1$ outside $t$:\\ it turns early};
 \end{scope}
\end{tikzpicture}
\caption{(a)~A closed corridor $C$, with an obstacle $O$ whose corner $q$ lies
in $C$. The half-path from $q$ runs clockwise. The boundary curves of three
corners are diagonal, but the one in the corner $Z$ moves the path inwards
whenever it passes, so the passes $1,2,3,4,\dots$ through $Z$ never meet, and
the path may wind around $C$ many more times. (b), (c)~Closing the spiral at
$Z$. Consecutive passes $t$ and $t+1$ are nested L-shapes. Pass $t+1$ is
redirected through the closing point $X$ onto pass~$t$; the dotted line is the
turn it would have taken. The
connecting segment (bold) cuts the items shown in red, which lie between the
two passes and are discarded. In~(b), pass $t+1$ is inside pass $t$, so $X$
lies on the second leg of pass~$t$, and pass $t+1$ goes straight on beyond the
boundary curve; in~(c), it is outside, so $X$ lies on its first leg, and it
turns early at~$X$.
In both cases, the last turn of the half-path turns only once in $Z$, and the
spiral strip (shaded) ends at a straight segment.}
\label{fig:spiral}
\end{figure}

\emph{Closed strips.} If $Q$ is closed, a half-path returns after one turn around $Q$ to the subcorridor it started in, but in general at a different distance from its longitudinal edges. So it may wind around $Q$ like a spiral (see \Cref{fig:spiral}(a), where $Q=C$). The number of turns is finite, since two passes through the same corner cannot turn at the same segment of its boundary curve (the later one would merge with the earlier one), and there are at most $|I|$ segments in each boundary curve. Let $L_{\rm sp}\coloneqq\lceil8s/\eps_{\rm cor}\rceil$, fix a corner $Z$ of $Q$, and suppose that a half-path passes $Z$ at least $L_{\rm sp}+1$ times. Two consecutive passes are nested L-shapes: a first leg ends on the boundary curve in $Z$, and a second leg starts there. No other path lies between them: the paths through other corners do not enter $Q$, and since the path through $q$ does not cross itself, its passes through $Z$ are nested in the order in which it makes them. To close the spiral at the $(t+1)$-st pass, consider the line containing the first leg of the $(t+1)$-st pass and the line containing the second leg of the $t$-th pass. They are perpendicular, so they meet in a single point, which we call the \emph{closing point}~$X$. $X$ lies on one of the two legs: indeed, orient $Z$ as in \Cref{fig:spiral}, so that first legs run upwards, second legs run to the right, and the boundary curve in $Z$ goes down from left to right. If the $(t+1)$-st pass is inside the $t$-th pass (\Cref{fig:spiral}(b)), its first leg lies to the right of that of the $t$-th pass, so it ends on the boundary curve no higher than the second leg of the $t$-th pass, and $X$ lies on this second leg. If it is outside (\Cref{fig:spiral}(c)), its first leg lies to the left, ends on the boundary curve no lower than the second leg of the $t$-th pass, and $X$ lies on this first leg.

We redirect the $(t+1)$-st pass through $X$ onto the $t$-th pass: in the first case, instead of turning on the boundary curve, it goes straight on to $X$; in the second case, it turns at $X$ and runs along the line of the second leg of the $t$-th pass until it reaches the $t$-th pass, at the point where this pass turns. In both cases, the \emph{connecting segment}, i.e., the part of the redirected pass that belongs to neither of the two original passes (in bold red in \Cref{fig:spiral}), crosses the strip between the two passes transversally. In the first case, it lies above the boundary curve, in the private region of the second subcorridor, and in the second case, it lies below the boundary curve, in the private region of the first subcorridor. So it meets only items of $I_C$ assigned to this subcorridor, and it cuts them across their long side. Every item that it cuts and that no other part of a path cuts lies inside the strip between the two passes, since it crosses neither the $t$-th pass nor the rest of the $(t+1)$-st pass, which are paths, nor the boundary curve, which cuts no item of $I_C$. Unlike a segment of a path, which cuts fewer than $1/\delta_{\rm cor}$ items, the connecting segment may cut arbitrarily many items, since they may be arbitrarily thin. So we cannot add these items to $I_{\rm cross}$, whose size must be bounded by a constant (part~3), and we \emph{discard} them instead. To bound the profit loss, let $D_t$, for $t=1,\dots,L_{\rm sp}$, be the set of items that we would discard if we closed the spiral at the $(t+1)$-st pass. Here, the paths are taken as they are after the spiral is closed at the $(t+1)$-st pass; in particular, the part of the $(t+1)$-st pass beyond the connecting segment (dotted in \Cref{fig:spiral}) is no longer part of the half-path. By the above, the items of $D_t$ lie in the strip between the $t$-th and the $(t+1)$-st pass. These strips are disjoint, so $p(D_t)\le p(I_C)/L_{\rm sp}$ for some $t\le L_{\rm sp}$, and we close the spiral there. The half-path now ends at the point $J$ where it reaches the $t$-th pass: $J=X$ in the first case (\Cref{fig:spiral}(b)), and $J$ is the point where the $t$-th pass turns in the second case (\Cref{fig:spiral}(c)). Its part from $J$ onwards goes once around $Q$ and returns to $J$ along the connecting segment, so it is a closed curve $\Gamma$. Like a closed path, $\Gamma$ consists of one segment in each subcorridor of $Q$, parallel to its longitudinal edges, and consecutive segments meet in the corners, where $\Gamma$ turns once; in $Z$, it turns at $X$. Since $\Gamma$ goes once around $Q$, it splits $Q$ into an inner part, between $\Gamma$ and the inner boundary of $Q$, and an outer part. The part of the half-path before $J$ lies in one of them: in the outer part if the $(t+1)$-st pass is inside the $t$-th pass (\Cref{fig:spiral}(b)), and in the inner part otherwise (\Cref{fig:spiral}(c)). In the other part, the region between $\Gamma$ and the boundary of $Q$ is a closed corridor, as between two closed paths. The same holds for the loop that a half-path forms when it merges with an earlier part of itself.

\emph{The strips cut from a closed strip.} After both half-paths are drawn, the path through $q$ cuts $Q$ as follows (\Cref{fig:spiral-strips}). If it is a closed path, it cuts $Q$ into two closed strips. Otherwise, its two half-paths wind around $Q$ in opposite directions: the \emph{inner} half-path towards the inner boundary of $Q$, and the \emph{outer} half-path towards the outer boundary. They cannot both wind inwards, or both outwards, since then one of them would cross the other. They can merge, however: after its first turn, a half-path may merge with the first turn of the other one, which closes a loop through $q$ that goes once around $Q$ (\Cref{fig:spiral-strips}(b)); this loop then plays the role of the curve $\Gamma_{\rm in}$ or $\Gamma_{\rm out}$ defined next. Let $\Gamma_{\rm in}$ be the closed curve at which the inner half-path ends: its curve $\Gamma$ if its spiral is closed, its loop if it merges with an earlier part of the path through $q$, and the inner boundary of $Q$ if it merges with it. Define $\Gamma_{\rm out}$ in the same way for the outer half-path, with the outer boundary of $Q$. Both curves go once around $Q$, and $\Gamma_{\rm in}$ lies inside $\Gamma_{\rm out}$, so they cut $Q$ into three parts:
\begin{itemize}
 \item the part between $\Gamma_{\rm in}$ and the inner boundary of $Q$, which is a closed corridor, as shown above, or empty if $\Gamma_{\rm in}$ is the inner boundary of $Q$;
 \item likewise, the part between $\Gamma_{\rm out}$ and the outer boundary of $Q$;
 \item the ring $R$ between $\Gamma_{\rm out}$ and $\Gamma_{\rm in}$.
\end{itemize}
The rest of the path through $q$, i.e., its part that does not lie on $\Gamma_{\rm in}$ or $\Gamma_{\rm out}$, is an arc in $R$ from a point of $\Gamma_{\rm out}$ to a point of $\Gamma_{\rm in}$. Cutting the ring $R$ along this arc leaves a single region, which runs along the arc, between its consecutive turns, from one endpoint of the arc to the other. So it is an open corridor that winds around $Q$, and its subcorridors are strips of those of $Q$. Its two ends lie at the endpoints of the arc: we call $e_{\rm out}$ the end at the endpoint on $\Gamma_{\rm out}$, and $e_{\rm in}$ the end at the endpoint on $\Gamma_{\rm in}$ (\Cref{fig:spiral-strips}). At a closed spiral, the end is the straight segment between $X$ and the point where the $t$-th pass turns: in \Cref{fig:spiral}(c), this is the connecting segment, as for $e_{\rm out}$ in \Cref{fig:spiral-strips}(c), and in \Cref{fig:spiral}(b), it is a piece of the second leg of the $t$-th pass, as for $e_{\rm in}$ in \Cref{fig:spiral-strips}(b) and~(c). Where a half-path merges with the boundary of $Q$ or with a path, the end is the segment of the boundary curve where they merge, as for $e_{\rm out}$ in \Cref{fig:spiral-strips}(b).

A later obstacle corner may lie in any of the three parts of $Q$. If it lies in one of the two closed strips, its path is drawn there as just described. If it lies in the open strip, we are in the simpler case of an open strip, described above: each of its half-paths follows the strip until it reaches an end of the strip or merges with one of its sides.

\begin{figure}[htb]
\centering
\begin{tikzpicture}[font=\small,x=.4cm,y=.4cm,
  curve/.style={black!70,dash pattern=on 1.5pt off 1.2pt,line width=.5pt},
  path/.style={danger,line width=.9pt},
  endseg/.style={black,line width=2.2pt},
  sOut/.style={fill=orangeitem!55},
  sWind/.style={fill=blueitem!40},
  sIn/.style={fill=thinitem!55},
  obst/.style={fill=anchoritem!75,draw=anchoredge,thick,fill opacity=.85},
  lab/.style={font=\scriptsize,inner sep=1pt}]
 \def\diag{(0,0) \foreach \k in {0,...,29}{ -- ({.1*\k},{.1*\k+.1})
   -- ({.1*\k+.1},{.1*\k+.1}) }}
 \def\threediag{\draw[curve] \diag;
   \begin{scope}[shift={(9,0)},xscale=-1]\draw[curve] \diag;\end{scope}
   \begin{scope}[shift={(9,9)},xscale=-1,yscale=-1]\draw[curve] \diag;\end{scope}}
 \begin{scope}
  \fill[sOut,even odd rule] (0,0) rectangle (9,9) (1.3,1.3) rectangle (7.7,7.7);
  \fill[sIn,even odd rule] (1.3,1.3) rectangle (7.7,7.7) (3,3) rectangle (6,6);
  \threediag
  \begin{scope}[shift={(0,9)},yscale=-1]\draw[curve] \diag;\end{scope}
  \draw[thick] (0,0) rectangle (9,9) (3,3) rectangle (6,6);
  \draw[path] (1.3,1.3) rectangle (7.7,7.7);
  \draw[obst] (4.0,-1.6) rectangle (5.4,1.3);
  \fill[danger] (4.0,1.3) circle (1.8pt);
  \node[lab,anchor=east] at (3.9,1.0) {$q$};
  \node[align=center] at (4.5,-2.9) {(a) closed path};
 \end{scope}
 \begin{scope}[shift={(12,0)}]
  \fill[sOut,even odd rule] (0,0) rectangle (9,9) (1.2,1.2) rectangle (7.8,7.8);
  \fill[sWind,even odd rule] (1.2,1.2) rectangle (7.8,7.8) (2.2,2.2) rectangle (6.8,6.8);
  \fill[sIn,even odd rule] (2.2,2.2) rectangle (6.8,6.8) (3,3) rectangle (6,6);
  \threediag
  \draw[curve] (0,9)--(0,8.4)--(1.2,8.4)--(1.2,7.2)--(1.6,7.2)--(1.6,6.8)
    --(2.0,6.8)--(2.0,6.4)--(2.4,6.4)--(2.4,6.0)--(3,6.0);
  \draw[thick] (0,0) rectangle (9,9) (3,3) rectangle (6,6);
  \draw[path] (4.0,1.2)--(7.8,1.2)--(7.8,7.8)--(1.2,7.8)--(1.2,7.2);
  \draw[path] (4.0,1.2)--(1.2,1.2)--(1.2,7.2)--(7.2,7.2)--(7.2,1.8)--(1.8,1.8)
    --(1.8,6.8)--(6.8,6.8)--(6.8,2.2)--(2.2,2.2)--(2.2,6.8);
  \draw[endseg] (1.2,7.2)--(1.2,7.8);
  \draw[endseg] (1.8,6.8)--(2.2,6.8);
  \node[lab] (eo) at (-1.3,7.5) {$e_{\rm out}$};
  \draw[thin] (eo.east) -- (1.15,7.5);
  \node[lab] (ei) at (4.0,5.3) {$e_{\rm in}$};
  \draw[thin] (ei.north west) -- (2.0,6.75);
  \node[lab] (go) at (6.3,10.1) {$\Gamma_{\rm out}$};
  \draw[thin] (go.south) -- (6.3,7.82);
  \node[lab] (gi) at (4.6,3.6) {$\Gamma_{\rm in}$};
  \draw[thin] (gi.east) -- (6.78,3.6);
  \draw[obst] (4.0,-1.6) rectangle (5.4,1.2);
  \fill[danger] (4.0,1.2) circle (1.8pt);
  \node[lab,anchor=east] at (3.9,0.9) {$q$};
  \draw[muted,densely dotted] (-0.12,5.88) rectangle (3.12,9.12);
  \node[anchor=east] at (-0.2,6.3) {$Z$};
  \node[align=center] at (4.5,-2.9) {(b) the half-paths merge};
 \end{scope}
 \begin{scope}[shift={(24,0)}]
  \fill[sOut,even odd rule] (0,0) rectangle (9,9) (0.8,0.8) rectangle (8.2,8.2);
  \fill[sWind,even odd rule] (0.8,0.8) rectangle (8.2,8.2) (2.2,2.2) rectangle (6.8,6.8);
  \fill[sIn,even odd rule] (2.2,2.2) rectangle (6.8,6.8) (3,3) rectangle (6,6);
  \threediag
  \draw[curve] (0,9)--(0,8.4)--(0.4,8.4)--(0.4,8.0)--(0.8,8.0)--(0.8,7.6)
    --(1.2,7.6)--(1.2,7.2)--(1.6,7.2)--(1.6,6.8)--(2.0,6.8)--(2.0,6.4)
    --(2.4,6.4)--(2.4,6.0)--(3,6.0);
  \draw[thick] (0,0) rectangle (9,9) (3,3) rectangle (6,6);
  \draw[path] (4.0,1.3)--(7.7,1.3)--(7.7,7.7)--(0.8,7.7)--(0.8,0.8)--(8.2,0.8)
    --(8.2,8.2)--(0.8,8.2)--(0.8,7.7);
  \draw[path] (4.0,1.3)--(1.3,1.3)--(1.3,7.2)--(7.2,7.2)--(7.2,1.8)--(1.8,1.8)
    --(1.8,6.8)--(6.8,6.8)--(6.8,2.2)--(2.2,2.2)--(2.2,6.8);
  \draw[endseg] (0.8,7.7)--(0.8,8.2);
  \draw[endseg] (1.8,6.8)--(2.2,6.8);
  \node[lab] (eo) at (-1.3,7.95) {$e_{\rm out}$};
  \draw[thin] (eo.east) -- (0.75,7.95);
  \node[lab] (ei) at (4.0,5.3) {$e_{\rm in}$};
  \draw[thin] (ei.north west) -- (2.0,6.75);
  \node[lab] (go) at (6.3,10.1) {$\Gamma_{\rm out}$};
  \draw[thin] (go.south) -- (6.3,8.22);
  \node[lab] (gi) at (4.6,3.6) {$\Gamma_{\rm in}$};
  \draw[thin] (gi.east) -- (6.78,3.6);
  \draw[obst] (4.0,-1.6) rectangle (5.4,1.3);
  \fill[danger] (4.0,1.3) circle (1.8pt);
  \node[lab,anchor=east] at (3.9,1.0) {$q$};
  \draw[muted,densely dotted] (-0.12,5.88) rectangle (3.12,9.12);
  \node[anchor=east] at (-0.2,6.3) {$Z$};
  \node[align=center] at (4.5,-2.9) {(c) the half-paths spiral apart};
 \end{scope}
 \begin{scope}[shift={(0.5,-5.0)},font=\footnotesize]
  \fill[sOut,draw=black!40] (0,-0.35) rectangle (1,0.35);
  \node[anchor=west] at (1.2,0) {outer closed strip};
  \fill[sWind,draw=black!40] (8.5,-0.35) rectangle (9.5,0.35);
  \node[anchor=west] at (9.7,0) {open strip};
  \fill[sIn,draw=black!40] (15.5,-0.35) rectangle (16.5,0.35);
  \node[anchor=west] at (16.7,0) {inner closed strip};
  \draw[endseg] (24,-0.35)--(24,0.35);
  \node[anchor=west] at (24.4,0) {ends of the open strip};
 \end{scope}
\end{tikzpicture}
\caption{The strips that the path through a corner~$q$ of an obstacle cuts from
a closed strip (here $Q=C$). For readability, the spirals are closed after few
passes, as in \Cref{fig:spiral}(b) and~(c). (a)~The path through~$q$ is closed,
and it cuts $Q$ into two closed strips. (b)~The inner half-path, which starts to
the left of~$q$, winds inwards, and its spiral is closed; its curve~$\Gamma$ is
$\Gamma_{\rm in}$. The outer half-path makes one turn around $Q$ and then, in $Z$,
merges with the first leg of the inner one. This closes a loop through~$q$, which
is $\Gamma_{\rm out}$. (c)~The two half-paths wind in opposite directions and never
meet; both spirals are closed, and their curves are $\Gamma_{\rm out}$ and
$\Gamma_{\rm in}$. In (b) and~(c), the rest of the path is an arc from
$\Gamma_{\rm out}$ to $\Gamma_{\rm in}$, and cutting the ring between them along
this arc leaves a single open strip. It winds around $Q$ between consecutive turns
of the arc, from its end~$e_{\rm out}$ to its end~$e_{\rm in}$: in~(b),
$e_{\rm out}$ is the segment of the boundary curve where the half-paths merge, and
in~(c), it is the connecting segment of the outer spiral; in both, $e_{\rm in}$ is a
piece of the second leg of the $t$-th pass of the inner spiral. If a half-path
merges with the boundary of $Q$ instead, this boundary is $\Gamma_{\rm out}$ or
$\Gamma_{\rm in}$, and the closed strip on that side is empty.}
\label{fig:spiral-strips}
\end{figure}
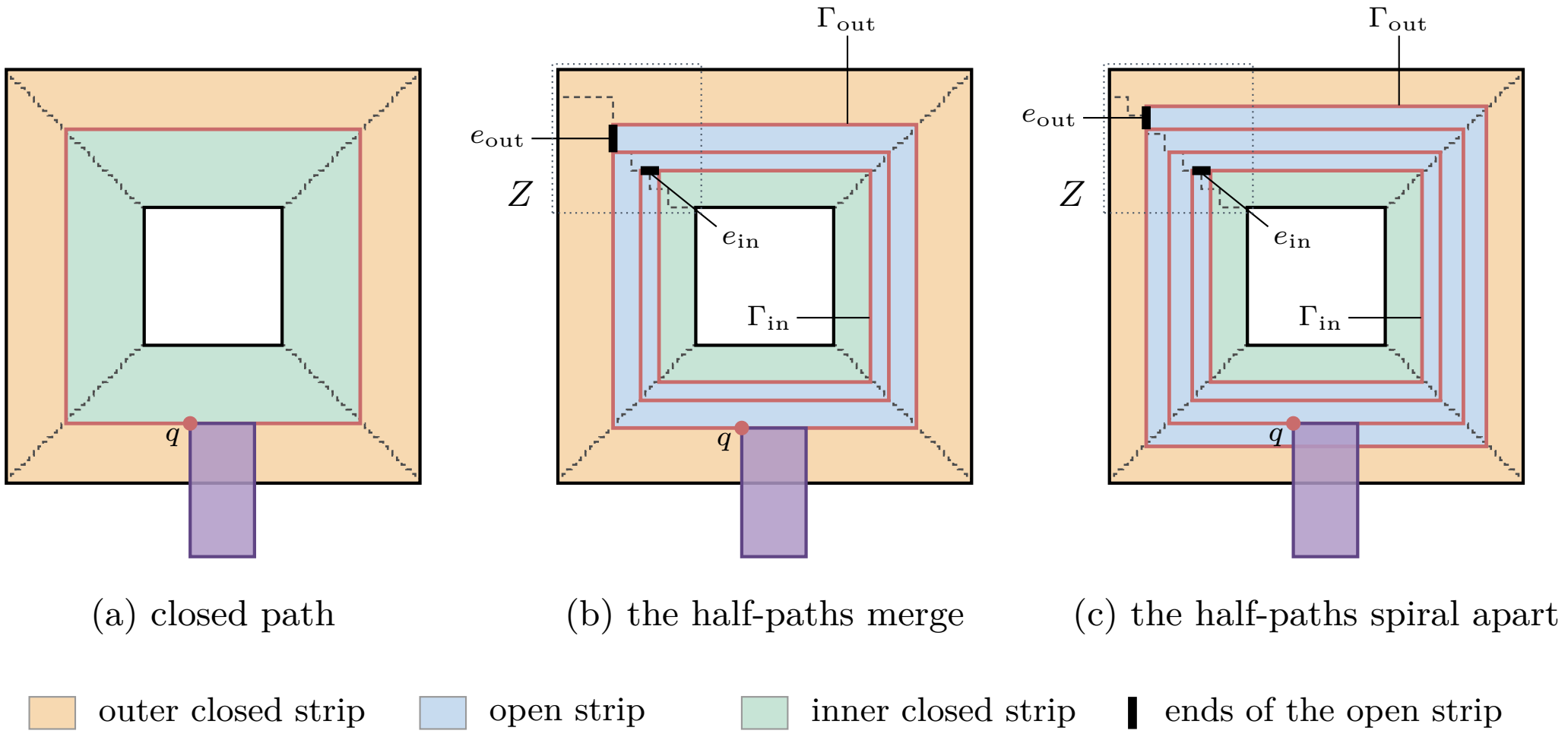

\emph{Strips.} After the last corner, the strips partition $C$, and each of them is a corridor whose subcorridors are strips of those of $C$. Its ends are pieces of the ends of $C$, segments of boundary curves where two paths merge, or the segments where a spiral is closed, so they are straight. No corner of an obstacle lies in the interior of a strip, since every such corner lies on a path.

\emph{Removing the obstacles.} Let $Q$ be a strip and $O$ an obstacle. An edge of $O$ ends only at corners of $O$, and no corner of $O$ lies in the interior of $Q$, so every edge of $O$ meets $Q$ in segments that run between two points of the boundary of $Q$. Both sides of $O$ are longer than $\delta_{\rm cor}$, hence longer than the width of $Q$. So such a segment either crosses a subcorridor of $Q$ transversally, from one longitudinal edge to the other, or runs along a subcorridor $S$, parallel to its longitudinal edges. In the second case, the segment cannot leave $Q$ through the longitudinal edges of $S$, since it is parallel to them. So it runs along the whole of $S$, and it stops only beyond the corners of $S$, at the outer edge of a neighbor of $S$ or at an end of $Q$. In \Cref{fig:obstacle-cases}(b), for instance, the bottom edge of $O$ runs from the outer edge of the left neighbor of $S$ to the outer edge of the right one. In the first case, the subcorridor ends at the segment. In the second case, $O$ covers the part of $S$ on one side of the segment, so $S$ and its corners are narrowed, and every neighbor of $S$ on that side is crossed by $O$ completely (\Cref{fig:obstacle-cases}). Either way, every component of $Q\setminus O$ is a corridor whose subcorridors are rectangles inside those of $Q$ and whose ends lie on edges of $Q$ or of $O$. Removing the obstacles one at a time, we partition $C$ minus the obstacles into corridors, each of width at most $\delta_{\rm cor}$ and with at most as many bends as its strip. This is where the paths through the obstacle corners are needed: at an obstacle corner inside a subcorridor, the free part of the subcorridor changes its width, which a single corridor cannot do.

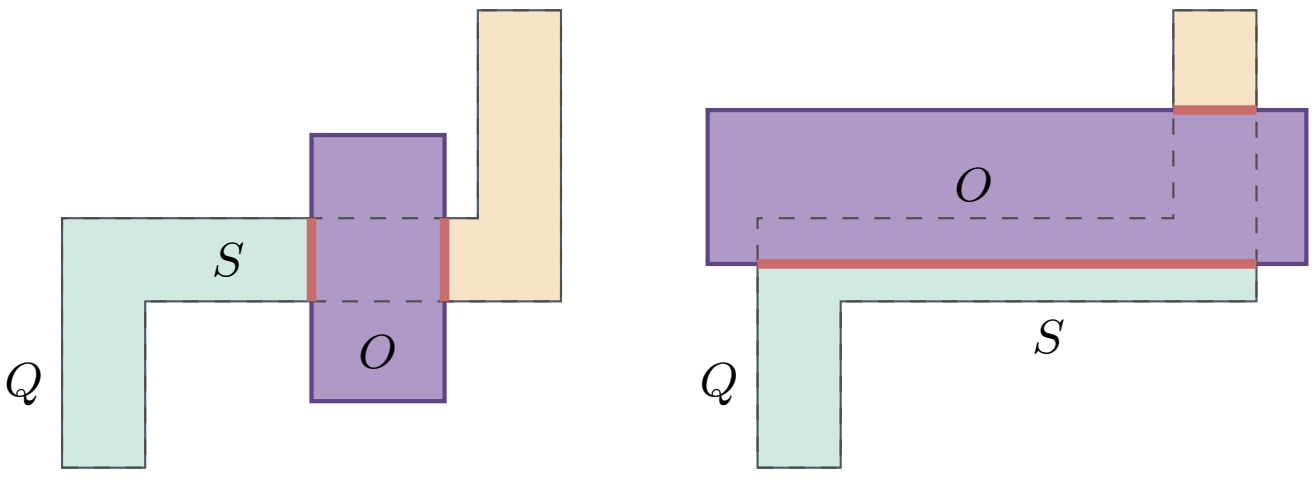
\begin{figure}[htb]
\centering
\begin{tikzpicture}[x=.55cm,y=.55cm,font=\small,
  obst/.style={fill=anchoritem!75,draw=anchoredge,thick},
  edge/.style={danger,line width=1.8pt},
  pieceA/.style={fill=thinitem!45,draw=muted},
  pieceB/.style={fill=orangeitem!40,draw=muted}]
 \def\Qpoly{(0,-2)--(1,-2)--(1,0)--(6,0)--(6,3.5)--(5,3.5)--(5,1)--(0,1)--cycle}
 \begin{scope}
  \fill[pieceA] (0,-2)--(1,-2)--(1,0)--(3,0)--(3,1)--(0,1)--cycle;
  \fill[pieceB] (4.6,0)--(6,0)--(6,3.5)--(5,3.5)--(5,1)--(4.6,1)--cycle;
  \draw[obst] (3,-1.2) rectangle (4.6,2.0);
  \draw[black!70,dashed] \Qpoly;
  \draw[edge] (3,0)--(3,1) (4.6,0)--(4.6,1);
  \node at (3.8,-0.6) {$O$};
  \node at (2,0.5) {$S$};
  \node[anchor=east] at (0,-1) {$Q$};
  \node[align=center] at (3,-3) {(a) an edge of $O$ crosses $S$:\\ $S$ ends there};
 \end{scope}
 \begin{scope}[xshift=4.6cm]
  \fill[pieceA] (0,-2)--(1,-2)--(1,0)--(6,0)--(6,0.45)--(0,0.45)--cycle;
  \fill[pieceB] (5,2.3) rectangle (6,3.5);
  \draw[obst] (-0.6,0.45) rectangle (6.6,2.3);
  \draw[black!70,dashed] \Qpoly;
  \draw[edge] (0,0.45)--(6,0.45) (5,2.3)--(6,2.3);
  \node at (2.6,1.4) {$O$};
  \node[anchor=north] at (3.5,0) {$S$};
  \node[anchor=east] at (0,-1) {$Q$};
  \node[align=center] at (3,-3) {(b) an edge of $O$ runs along $S$:\\ $S$ is narrowed};
 \end{scope}
\end{tikzpicture}
\caption{Removing an obstacle $O$ from a strip $Q$ (dashed outline), when no
corner of $O$ lies inside $Q$. The edges of $O$ that meet $Q$ are drawn bold.
(a)~An edge of $O$ crosses the subcorridor $S$ transversally. $S$ ends at it,
and $Q$ splits into two corridors with straight ends. (b)~The bottom edge of
$O$ runs along $S$ over its whole length, up to the outer edges of both
neighbors of $S$. $O$ covers the part of $S$ above this edge, so $S$ and its
corner with the left neighbor are narrowed. The right neighbor lies on the side
of $O$ and is crossed by $O$ completely; its part above $O$ is a separate
corridor. In both cases, the remaining pieces (shaded) are corridors.}
\label{fig:obstacle-cases}
\end{figure}

\emph{Counting.} Let $I_{\rm corr}$ be $I'_{\rm corr}$ without the discarded items, and let $I_{\rm cross}$ consist of the items of $I_{\rm corr}$ in $I'_{\rm cross}$ or cut by a path. Part~2 holds: the boundaries of the strips lie on the paths, including their connecting segments, and on the boundary of $C$. So an item of $I_C$ that crosses the boundary of a strip is cut by a path. If only a connecting segment cuts it, it was discarded; otherwise, it lies in $I_{\rm cross}$. Hence every item of $I_{\rm corr}\setminus I_{\rm cross}$ lies in one strip. Since it does not overlap any obstacle, and the corridors of the strip are separated only by the obstacles, it lies in one of these corridors. A corridor $C$ contains at most $4s$ obstacle corners, hence at most $8s$ half-paths, and each of them closes at most one spiral. So at most $8s\,p(I_C)/L_{\rm sp}\le\eps_{\rm cor}\,p(I_C)$ is discarded in $C$. The sets $I_C$ of different corridors are disjoint subsets of $I'_{\rm corr}$, so in total at most $\eps_{\rm cor}\,p(I)$ is discarded, and part~1 of \Cref{lem:aw} gives $p(I_{\rm corr})\ge p(I'_{\rm corr})-\eps_{\rm cor}\,p(I)\ge(1-O(\eps_{\rm cor}))\,p(I)$, with a constant in the $O$ that depends neither on~$s$ nor on~$\delta_{\rm cor}$.

Next, we bound the bends. By \Cref{lem:aw}, $C$ has at most $1/\eps_{\rm cor}$ bends. If $C$ is open, all its strips are open and have at most as many bends as $C$. Let $C$ be closed; then $C$ has at most $1/\eps_{\rm cor}$ subcorridors, and so does every closed strip. In a closed strip, a half-path passes $Z$ at most $L_{\rm sp}+1$ times, since otherwise its spiral is closed at some pass $t+1\le L_{\rm sp}+1$, where it ends. So a path through a corner in a closed strip, which consists of two half-paths, passes $Z$ at most $2(L_{\rm sp}+1)$ times. The open strip that it cuts off runs along it, between its consecutive turns, so this strip passes $Z$ at most as often, and so does every strip that later paths cut from it. Such a strip has one subcorridor in each subcorridor of $C$ between two consecutive passes through $Z$, and at most $1/\eps_{\rm cor}$ subcorridors before its first pass and after its last pass, since otherwise it would pass $Z$ once more. So it has at most $(2L_{\rm sp}+3)/\eps_{\rm cor}$ subcorridors. Hence every strip has at most $b_{\rm cor}\coloneqq2(L_{\rm sp}+2)/\eps_{\rm cor}$ bends.

We now show that every half-path has at most $b_{\rm cor}+1$ segments. Let $Q$ be the strip in which it is drawn. If $Q$ is open, the half-path has at most one segment per subcorridor of $Q$, and $Q$ has at most $b_{\rm cor}+1$ subcorridors. If $Q$ is closed, the half-path passes $Z$ at most $L_{\rm sp}+1$ times, and these passes split it into at most $L_{\rm sp}+2$ pieces: the part before the first pass, at most $L_{\rm sp}$ full turns around $Q$ between consecutive passes, and the part after the last pass, which is either the connecting segment or shorter than one turn, since otherwise the half-path would pass $Z$ once more. Each piece goes at most once around $Q$, so it has at most $1/\eps_{\rm cor}$ segments, one per subcorridor of $Q$, and the half-path has at most $(L_{\rm sp}+2)/\eps_{\rm cor}\le b_{\rm cor} + 1$ segments.

Each segment cuts fewer than $1/\delta_{\rm cor}$ items, every corridor $C$ has at most $8s$ half-paths, and there are constantly many corridors $C$ by \Cref{lem:aw}; this gives part~3 and bounds the numbers of strips and of corridors. Together with the bound on the bends, this gives part~4.
\end{proof}

\subsection{The Protected Corridor Decomposition}\label{app:protected-decomp}
We now combine the previous subsections for one round of the protection loop, with protected set $U$, its grid, and the thresholds $\eps_{\rm small}<\eps_{\rm large}$ of \Cref{app:corridor-classes}, after deleting $M_j$. We want to apply \Cref{lem:obstacles} to the non-small items, with the protected items as obstacles. The classification of \Cref{app:corridor-classes} is relative to the cells, whereas \Cref{lem:obstacles} needs items that are long in absolute terms: a non-small item in a very narrow column can be tiny in absolute terms. The uniform map of \Cref{def:protected-grid} resolves this. Write $F\coloneqq(f_x,f_y)$ for this map; in the stretched picture, ``large relative to the cell'' becomes ``large in absolute terms''.

\begin{remark}[Corridors under the map]
\label{rem:map-corridors}
The inverse map $F^{-1}=(f_x^{-1},f_y^{-1})$ is a bijection of $K$ whose
coordinates are strictly increasing. So it maps horizontal segments to
horizontal segments, vertical ones to vertical ones, and axis-parallel
rectangles to axis-parallel rectangles, and it preserves containment and the
left/right and above/below relations. Consequently, it maps a corridor to a
corridor, with the same facing edges; subcorridors to subcorridors of the same
orientation, U-bends to U-bends, Z-bends to Z-bends; monotone curves to monotone
curves, and private regions to private regions. What it does \emph{not}
preserve are lengths. In particular, ``long'' and ``short''
(\Cref{def:subcorridor}) always refer to the original picture.
\end{remark}

\begin{lemma}[Protected corridor decomposition]
\label{lem:protected-decomp}
Let $\eps_{\rm cor}>0$. There are a partition of $K$ into the protected items
and corridors, a boundary curve in every corner of every corridor, and disjoint
sets $Z,E_{\rm cross}\subseteq N$, such that:
\begin{enumerate}
 \item $p(Z)\le O(\eps_{\rm cor})\,p(N)$;
 \item $|E_{\rm cross}|$ and the number of corridors are at most a constant
 $c_0=c_0(\eps_{\rm cor},\eps_{\rm large},|U|)$ depending only on
 $\eps_{\rm cor}$, $\eps_{\rm large}$ and $|U|$, and every corridor has at most
 $b_{\rm cor}$ bends, the constant of \Cref{lem:obstacles} for $s=|U|$;
 \item \emph{local width:} for every horizontal subcorridor $H$, every
 vertical subcorridor $V$, and every cell $C$,
 \[
  h(H\cap C)\le\tfrac12\eps_{\rm large}\,h(C),\qquad
  w(V\cap C)\le\tfrac12\eps_{\rm large}\,w(C);
 \]
 in particular, every corridor has width at most $\frac12\eps_{\rm large}$;
 \item every item of $N\setminus(Z\cup E_{\rm cross})$ lies in the private
 region of a subcorridor, locally horizontal items in horizontal subcorridors
 and locally vertical items in vertical ones; no boundary curve cuts such an
 item.
\end{enumerate}
\end{lemma}

\Cref{fig:stretched-width} illustrates the stretched picture and the local width.

\begin{figure}[htb]
\centering
\begin{tikzpicture}[scale=1.45,font=\small]
 \begin{scope}
  \foreach \x in {1,2}{\draw[muted,dashed] (\x,0)--(\x,3);}
  \foreach \y in {1,2}{\draw[muted,dashed] (0,\y)--(3,\y);}
  \fill[anchoritem!75,draw=anchoredge,thick] (1,1) rectangle (2,2);
  \node at (1.5,1.5) {$F(u)$};
  \fill[pale,draw=black,thick] (0.4,0.2)--(0.6,0.2)--(0.6,2.4)--(2.8,2.4)
    --(2.8,2.6)--(0.4,2.6)--cycle;
  \fill[pale,draw=black,thick] (0.8,0.5) rectangle (2.8,0.7);
  \fill[orangeitem,draw=orangeedge] (0.45,0.35) rectangle (0.55,2.2);
  \fill[blueitem,draw=blueedge] (0.75,2.45) rectangle (2.6,2.55);
  \fill[blueitem,draw=blueedge] (1.0,0.55) rectangle (2.5,0.65);
  \draw[thick] (0,0) rectangle (3,3);
  \node[align=center] at (1.5,-.45) {(a) stretched picture:\\width $\le\delta_{\rm cor}$ everywhere};
 \end{scope}
 \draw[->,>=Stealth,thick] (3.35,1.5)--node[above] {$F^{-1}$} (4.25,1.5);
 \begin{scope}[xshift=4.6cm]
  \foreach \x in {1.5,1.95}{\draw[muted,dashed] (\x,0)--(\x,3);}
  \foreach \y in {0.6,2.1}{\draw[muted,dashed] (0,\y)--(3,\y);}
  \fill[anchoritem!75,draw=anchoredge,thick] (1.5,0.6) rectangle (1.95,2.1);
  \node at (1.725,1.35) {$u$};
  \fill[pale,draw=black,thick] (0.6,0.12)--(0.9,0.12)--(0.9,2.46)--(2.79,2.46)
    --(2.79,2.64)--(0.6,2.64)--cycle;
  \fill[pale,draw=black,thick] (1.2,0.3) rectangle (2.79,0.42);
  \fill[orangeitem,draw=orangeedge] (0.675,0.21) rectangle (0.825,2.1+0.18);
  \fill[blueitem,draw=blueedge] (1.125,2.505) rectangle (2.58,2.595);
  \fill[blueitem,draw=blueedge] (1.5,0.33) rectangle (2.475,0.39);
  \draw[thick] (0,0) rectangle (3,3);
  \node[align=center] at (1.5,-.45) {(b) original picture:\\thin relative to each cell};
 \end{scope}
\end{tikzpicture}
\caption{(a) In the stretched picture all cells have the same size, the
protected item $u$ is a union of cells and acts as an obstacle, and the
corridors have width at most $\delta_{\rm cor}$. (b) Mapping back stretches each row and
each column by its own factor. A horizontal piece in a row of height $h$ gets
thickness proportional to $h$, and a vertical piece in a column of width $w$
gets thickness proportional to $w$. So every piece remains a small
fraction of each cell it meets, whatever the absolute size of the cells.}
\label{fig:stretched-width}
\end{figure}

\begin{proof}
\emph{Stretch.} Apply $F$. The images $F(i)$, $i\in N$, are packed, since $F$
preserves disjointness of interiors (\Cref{def:protected-grid}). The images
$F(u)$, $u\in U$, are at most $|U|$ rectangles with pairwise disjoint
interiors, interior-disjoint from all $F(i)$, since everything comes from one
packing. Moreover, the edges of every protected item lie on grid lines, so
$F(u)$ is a union of cells of the uniform grid, and its width and height are at
least $1/m$.

\emph{Every item of $N$ is long in the stretched picture.} Let $i\in N_H$. By
definition, there is a cell $C$ with $w(i\cap C)>\eps_{\rm large}w(C)$. Inside
$C$, the map $F$ is affine with horizontal scale $1/(m_xw(C))$, so
\[
 \widetilde w_i\ \ge\ \widetilde w(i\cap C)=\frac{w(i\cap C)}{m_x\,w(C)}
 \ >\ \frac{\eps_{\rm large}}{m_x}\ \ge\ \frac{\eps_{\rm large}}{2|U|+1}=2\delta_{\rm cor},
 \qquad\text{where }\delta_{\rm cor}\coloneqq\frac{\eps_{\rm large}}{2(2|U|+1)},
\]
since $m_x,m_y\le m\le2|U|+1$. Symmetrically, $\widetilde h_i>2\delta_{\rm cor}$ for $i\in N_V$.

\emph{Apply \Cref{lem:obstacles}} to the items $F(N)$, with obstacles $F(U)$,
accuracy $\eps_{\rm cor}$, $\delta_{\rm cor}$ as above, and $s=|U|$. The
obstacles have width and height at least $1/m\ge1/(2|U|+1)>\delta_{\rm cor}$, as the lemma
requires. Let $Z$ be the items $i\in N$ with $F(i)\notin I_{\rm corr}$, and
$E_{\rm cross}$ those with $F(i)\in I_{\rm cross}$. Then property~1 is part~1 of
the lemma, and property~2 is parts~3 and~4, since $\delta_{\rm cor}$ and $s$
depend only on $\eps_{\rm large}$ and $|U|$.

\emph{Subcorridors and boundary curves.} Every corridor has width at most
$\delta_{\rm cor}$, and every remaining item of $F(N)$ inside it has a side
longer than $2\delta_{\rm cor}$. By \Cref{rem:one-subcorridor}, the image of a
locally horizontal item lies in a horizontal subcorridor, since its width
exceeds the corridor width, and the image of a locally vertical item lies in a
vertical one. By \Cref{lem:curves}, applied in each corridor to the remaining
items of $F(N)$ inside it, every corner has a boundary curve cutting none of
them, and each of them lies in the private region of its subcorridor. Mapping
everything back with $F^{-1}$ (\Cref{rem:map-corridors}) gives the partition
and property~4.

\emph{Local width (property~3).} Let $H$ be a horizontal subcorridor; its image
has height at most $\delta_{\rm cor}$. Inside one row, $F$ is affine with
vertical scale $1/(m_yh(C))$, so for every cell $C$,
\[
 h(H\cap C)=m_y\,h(C)\,\widetilde h\bigl(F(H\cap C)\bigr)
 \le m_y\,h(C)\,\delta_{\rm cor}=\frac{m_y}{2|U|+1}\cdot\frac{\eps_{\rm large}}2\,h(C)
 \le\tfrac12\eps_{\rm large}\,h(C).
\]
Since $\delta_{\rm cor}<1/m_y$, the image of $H$ meets at most two rows, so
$h(H)\le\frac12\eps_{\rm large}$, as the two rows have total height at most
$1$. Vertical subcorridors are symmetric.
\end{proof}

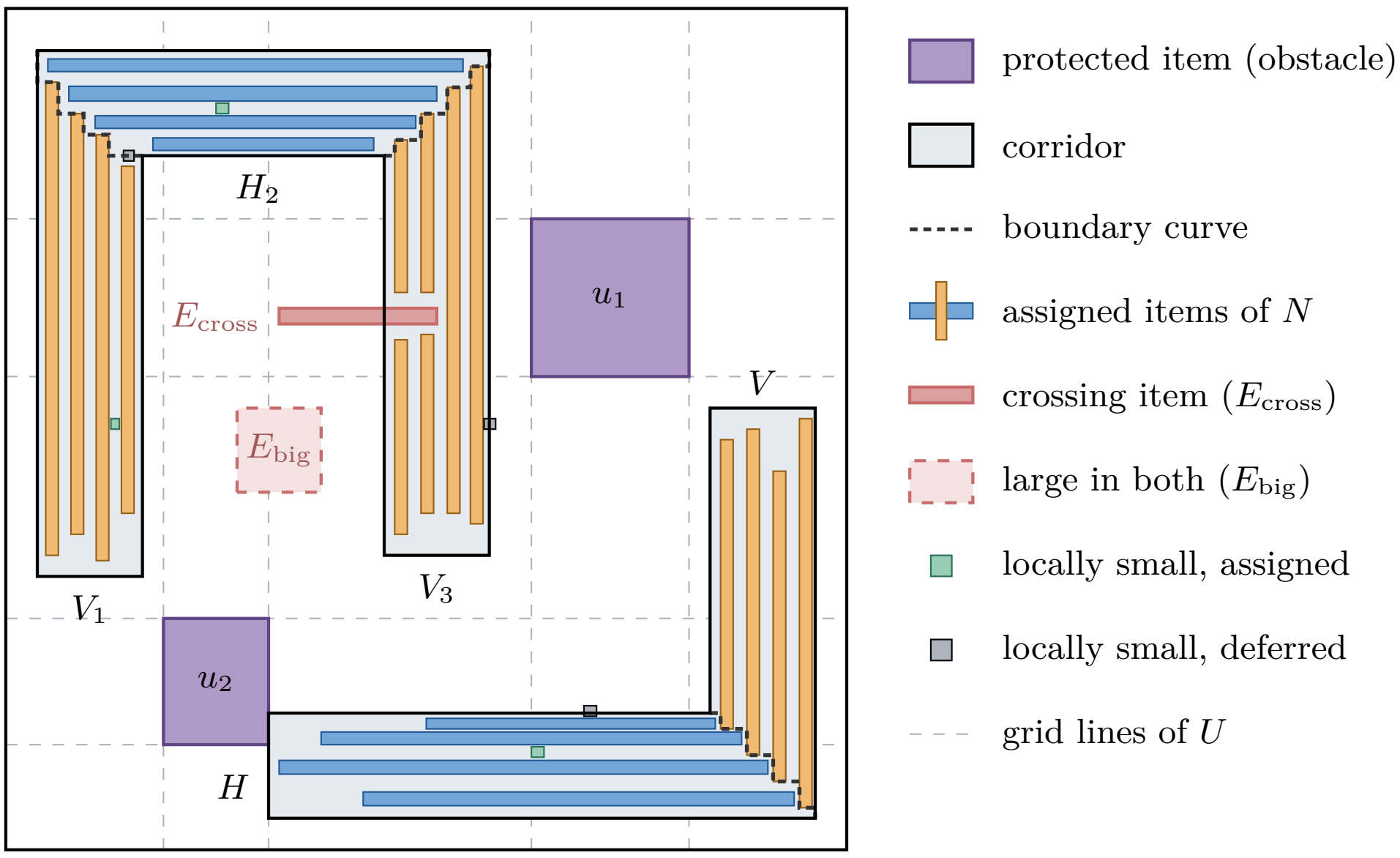
\begin{figure}[htb]
\centering
\begin{tikzpicture}[scale=.95,font=\small,
  curve/.style={black!80,dash pattern=on 2pt off 1.5pt,line width=1pt},
  hor/.style={fill=blueitem,draw=blueedge},
  ver/.style={fill=orangeitem,draw=orangeedge},
  smallin/.style={fill=thinitem,draw=thinedge},
  smallout/.style={fill=muted!45,draw=black}]
 \foreach \x in {1.5,2.5,5,6.5}{\draw[muted!45,dashed] (\x,0)--(\x,8);}
 \foreach \y in {1,2.2,4.5,6}{\draw[muted!45,dashed] (0,\y)--(8,\y);}

 \fill[anchoritem!75,draw=anchoredge,thick] (5,4.5) rectangle (6.5,6);
 \node at (5.75,5.25) {$u_1$};
 \fill[anchoritem!75,draw=anchoredge,thick] (1.5,1) rectangle (2.5,2.2);
 \node at (2,1.6) {$u_2$};

 \fill[pale] (0.3,2.6)--(1.3,2.6)--(1.3,6.6)--(3.6,6.6)--(3.6,2.8)--(4.6,2.8)
   --(4.6,7.6)--(0.3,7.6)--cycle;
 \fill[pale] (2.5,0.3)--(7.7,0.3)--(7.7,4.2)--(6.7,4.2)--(6.7,1.3)--(2.5,1.3)--cycle;

 \fill[danger!20,draw=danger,thick,dashed] (2.2,3.4) rectangle (3.0,4.2);
 \node[danger!80!black] at (2.6,3.8) {$E_{\rm big}$};

 \fill[ver] (0.38,2.8) rectangle (0.50,7.3);
 \fill[ver] (0.62,3.0) rectangle (0.74,7.0);
 \fill[ver] (0.86,2.75) rectangle (0.98,6.8);
 \fill[ver] (1.10,3.2) rectangle (1.22,6.5);
 \fill[hor] (0.40,7.40) rectangle (4.35,7.52);
 \fill[hor] (0.60,7.12) rectangle (4.10,7.26);
 \fill[hor] (0.85,6.86) rectangle (3.90,6.98);
 \fill[hor] (1.40,6.65) rectangle (3.50,6.77);
 \fill[ver] (3.70,3.0) rectangle (3.82,4.85);
 \fill[ver] (3.70,5.3) rectangle (3.82,6.75);
 \fill[ver] (3.95,3.2) rectangle (4.07,4.9);
 \fill[ver] (3.95,5.3) rectangle (4.07,7.0);
 \fill[ver] (4.20,3.2) rectangle (4.32,7.25);
 \fill[ver] (4.42,3.1) rectangle (4.54,7.45);

 \fill[hor] (4.00,1.15) rectangle (6.75,1.25);
 \fill[hor] (3.00,1.00) rectangle (7.00,1.12);
 \fill[hor] (2.60,0.72) rectangle (7.25,0.85);
 \fill[hor] (3.40,0.42) rectangle (7.50,0.55);
 \fill[ver] (6.80,1.15) rectangle (6.92,3.9);
 \fill[ver] (7.05,0.90) rectangle (7.17,4.0);
 \fill[ver] (7.30,0.65) rectangle (7.42,3.6);
 \fill[ver] (7.55,0.40) rectangle (7.67,4.1);

 \fill[danger!65,draw=danger,thick] (2.6,5.0) rectangle (4.1,5.15);
 \node[danger!80!black,anchor=east] at (2.55,5.07) {$E_{\rm cross}$};

 \fill[smallin] (2.00,7.00) rectangle (2.12,7.10);
 \fill[smallin] (1.00,4.00) rectangle (1.08,4.10);
 \fill[smallin] (5.00,0.88) rectangle (5.12,0.98);
 \fill[smallout] (1.12,6.55) rectangle (1.22,6.65);
 \fill[smallout] (4.55,4.00) rectangle (4.66,4.10);
 \fill[smallout] (5.50,1.27) rectangle (5.62,1.37);

 \draw[curve] (1.3,6.6)--(0.98,6.6)--(0.98,6.8)--(0.74,6.8)--(0.74,7.0)
   --(0.5,7.0)--(0.5,7.3)--(0.3,7.3)--(0.3,7.6);
 \draw[curve] (3.6,6.6)--(3.7,6.6)--(3.7,6.75)--(3.95,6.75)--(3.95,7.0)
   --(4.2,7.0)--(4.2,7.25)--(4.42,7.25)--(4.42,7.45)--(4.6,7.45)--(4.6,7.6);
 \draw[curve] (6.7,1.3)--(6.8,1.3)--(6.8,1.15)--(7.05,1.15)--(7.05,0.9)
   --(7.3,0.9)--(7.3,0.65)--(7.55,0.65)--(7.55,0.4)--(7.7,0.4)--(7.7,0.3);

 \draw[thick] (0.3,2.6)--(1.3,2.6)--(1.3,6.6)--(3.6,6.6)--(3.6,2.8)--(4.6,2.8)
   --(4.6,7.6)--(0.3,7.6)--cycle;
 \draw[thick] (2.5,0.3)--(7.7,0.3)--(7.7,4.2)--(6.7,4.2)--(6.7,1.3)--(2.5,1.3)
   --cycle;

 \draw[thick] (0,0) rectangle (8,8);

 \node[anchor=north] at (0.8,2.55) {$V_1$};
 \node[anchor=north] at (2.4,6.55) {$H_2$};
 \node[anchor=north] at (4.1,2.75) {$V_3$};
 \node[anchor=east] at (2.45,0.6) {$H$};
 \node[anchor=south] at (7.2,4.2) {$V$};

 \begin{scope}[shift={(8.6,0.3)}]
  \fill[anchoritem!75,draw=anchoredge,thick] (0,7.0) rectangle (0.6,7.4);
  \node[anchor=west] at (0.75,7.2) {protected item (obstacle)};
  \fill[pale,draw=black,thick] (0,6.2) rectangle (0.6,6.6);
  \node[anchor=west] at (0.75,6.4) {corridor};
  \draw[curve] (0,5.6)--(0.6,5.6);
  \node[anchor=west] at (0.75,5.6) {boundary curve};
  \fill[hor] (0,4.75) rectangle (0.6,4.9);
  \fill[ver] (0.25,4.55) rectangle (0.35,5.1);
  \node[anchor=west] at (0.75,4.8) {assigned items of $N$};
  \fill[danger!65,draw=danger,thick] (0,3.95) rectangle (0.6,4.1);
  \node[anchor=west] at (0.75,4.0) {crossing item ($E_{\rm cross}$)};
  \fill[danger!20,draw=danger,thick,dashed] (0,3.0) rectangle (0.6,3.4);
  \node[anchor=west] at (0.75,3.2) {large in both ($E_{\rm big}$)};
  \fill[smallin] (0.2,2.3) rectangle (0.4,2.5);
  \node[anchor=west] at (0.75,2.4) {locally small, assigned};
  \fill[smallout] (0.2,1.5) rectangle (0.4,1.7);
  \node[anchor=west] at (0.75,1.6) {locally small, deferred};
  \draw[muted!45,dashed] (0,0.8)--(0.6,0.8);
  \node[anchor=west] at (0.75,0.8) {grid lines of $U$};
 \end{scope}
\end{tikzpicture}
\caption{A schematic outcome of \Cref{lem:protected-decomp}, with protected
set $U=\{u_1,u_2\}$. Only two corridors are drawn: corridor $V_1,H_2,V_3$ and
corridor $H,V$. The rest of $K\setminus U$
is covered by further corridors, not shown. Every assigned item of $N$ lies in
the private region of a subcorridor of its own orientation, and the boundary
curves (dashed staircases) cut none of them. In the top-left corner, vertical
items of $V_1$ and horizontal items of $H_2$ interlock along the curve. The
crossing item sticks out of $V_3$ across the corridor boundary; the item in
$E_{\rm big}$ belongs to no corridor, and corridors may overlap it. Locally small items are deferred if a
corridor boundary or a boundary curve cuts them (gray), and assigned
otherwise (green). Not to scale: the corridors are much thinner than drawn.}
\label{fig:decomp-outcome}
\end{figure}

\paragraph*{Where every item goes.}
After \Cref{lem:protected-decomp}, every item of $O^*$ is in exactly one of the following groups.
\begin{itemize}
 \item \emph{Protected items} ($U$): they are the obstacles, form regions of the partition on their own, and are not touched.
 \item \emph{Deleted items}: $M_j$ (\Cref{app:corridor-classes}) and $Z$.
 \item \emph{Exceptions}: $E_{\rm big}$ and $E_{\rm cross}$. Their number is bounded in terms of $\eps_{\rm cor}$, $\eps_{\rm large}$ and $|U|$. Since $\eps_{\rm large}$ is one of the finitely many candidates $a_0,\dots,a_{k_{\rm gap}-1}$, taking the maximum over the candidates gives a bound that depends only on $|U|$ and the fixed parameters, as \Cref{lem:protection} requires.
 \item \emph{Assigned non-small items}: the rest of $N$, each in the private region of a subcorridor of its own orientation.
 \item \emph{Locally small items}. Such an item does not meet a protected item, so if its interior meets no corridor boundary and no boundary curve, it lies in the private region of a single subcorridor; we \emph{assign} it to that subcorridor. Otherwise, we call it \emph{deferred}: it is set aside, to be reinserted at the end in its cell $C(i)$ of \Cref{lem:grid-assignment}.
\end{itemize}
Nothing is said about the exceptions: the corridors may overlap them. This is fine, since in the final round of the protection loop they are deleted, and in any other round the construction is restarted. \Cref{fig:decomp-outcome} shows a schematic outcome with all these groups.

\subsection{Processing One Subcorridor}\label{app:processing}
\Cref{lem:protected-decomp} gives corridors, but we need boxes, i.e., rectangles, which are later turned into containers. A corridor is not a rectangle: its subcorridors overlap in the corners, and the private regions have staircase ends. We convert a corridor into boxes one subcorridor at a time, by deleting a thin \emph{slab} and shifting the remaining items by the height of the slab. This subsection describes the operation on a single subcorridor. It works only for \emph{acute} subcorridors (\Cref{def:bends}).

\paragraph*{Setting.}
Consider a corridor of \Cref{lem:protected-decomp} with its boundary curves and its assigned items, non-small and locally small. Let $S$ be an acute horizontal subcorridor that is not the whole corridor. Then its neighbors (one if $S$ is an end subcorridor, two if $S$ is the center of a U-bend) lie on the same side of $S$; after a reflection, we assume that they lie \emph{below} $S$. Let $[y_0,y_0+b_S]$ be the vertical extent of $S$, so $b_S$ is the distance between its longitudinal edges, and let $P(S)$ be its private region. For $y\in[y_0,y_0+b_S]$, let
\[
 \Gamma(y)\coloneqq\{x\in\mathbb R : (x,y)\in P(S)\}
\]
be the horizontal cross-section of $P(S)$ at height $y$, projected to the $x$-axis. An item at height $y$ inside $P(S)$ has its horizontal extent inside $\Gamma(y)$.

\begin{remark}[The private region of an acute subcorridor widens away from its neighbors]
\label{rem:widening}
Each $\Gamma(y)$ is an interval, and $\Gamma(y)\subseteq \Gamma(y')$ for $y\le y'$. Indeed,
the left end of $\Gamma(y)$ lies on the left boundary curve of $S$. If $S$ has a
left neighbor, this neighbor lies below $S$, so the outer vertex of their corner
is its top-left vertex, and the inner vertex lies on the bottom edge of $S$.
The boundary curve runs from the outer to the inner vertex moving only right
and down (\Cref{def:private}). So as $y$ grows, the left end of $\Gamma(y)$ moves
weakly to the left. If $S$ has no left neighbor, the left end is the vertical
end edge of the corridor and does not move. The right end is symmetric. For an
\emph{obtuse} $S$, this fails: the neighbors lie on opposite sides, so one end
of $\Gamma(y)$ moves outwards and the other inwards as $y$ grows.
\end{remark}

Let $0<\eps_{\rm box}\le\frac12$ with $1/\eps_{\rm box}\in\mathbb Z$, put $\Delta\coloneqq\eps_{\rm box}b_S$, and cut $P(S)$ by the horizontal lines $y=y_0+j\Delta$, $j=1,\dots,1/\eps_{\rm box}-1$, into \emph{slabs} $\Sigma_1,\dots,\Sigma_{1/\eps_{\rm box}}$, numbered from the bottom. By \Cref{rem:widening}, the top slab is the widest one.

\begin{lemma}[Processing an acute subcorridor]
\label{lem:process}
In the setting above, split the items assigned to $S$ into:
\begin{itemize}
 \item \emph{cut items}, whose interior meets one of the slab lines;
 \item \emph{top items}, lying in the top slab $\Sigma_{1/\eps_{\rm box}}$;
 \item \emph{moved items}: all others; each lies in a single slab $\Sigma_j$
 with $j<1/\eps_{\rm box}$.
\end{itemize}
For $j=1,\dots,1/\eps_{\rm box}-1$, let
\[
 B_{j+1}\coloneqq \Gamma(y_0+j\Delta)\times[y_0+j\Delta,\;y_0+(j+1)\Delta].
\]
This is a rectangle: its $x$-range is the interval $\Gamma(y_0+j\Delta)$, the
cross-section of $P(S)$ at the top of $\Sigma_j$, and its $y$-range is the
height range of $\Sigma_{j+1}$. Translate every moved item upwards by $\Delta$,
and remove the cut and top items. Then:
\begin{enumerate}
 \item the moved items of $\Sigma_j$ lie in the box $B_{j+1}$;
 \item the boxes are pairwise interior-disjoint rectangles inside $P(S)$, so
 the new placement is a packing together with the protected items and the
 items assigned to other subcorridors;
 \item the number of non-small cut items is at most
 $m/(\eps_{\rm box}\eps_{\rm large})$.
\end{enumerate}
The same holds for an acute vertical subcorridor, with the roles of the
coordinates exchanged.
\end{lemma}

\Cref{fig:processing} illustrates the lemma.

\begin{figure}[htb]
\centering
\def\privS{(1.2,0)--(1.2,0.3)--(0.9,0.3)--(0.9,0.8)--(0.6,0.8)--(0.6,1.3)
  --(0.3,1.3)--(0.3,1.7)--(0,1.7)--(0,2)--(8,2)--(8,1.8)--(7.7,1.8)--(7.7,1.4)
  --(7.4,1.4)--(7.4,0.9)--(7.1,0.9)--(7.1,0.4)--(6.8,0.4)--(6.8,0)--cycle}
\def\corr{(0,-1.2)--(0,2)--(8,2)--(8,-1.2)--(6.8,-1.2)--(6.8,0)--(1.2,0)
  --(1.2,-1.2)--cycle}
\begin{tikzpicture}[x=.6cm,y=1.3cm,font=\small,
  hor/.style={fill=blueitem,draw=blueedge},
  ver/.style={fill=orangeitem,draw=orangeedge},
  cut/.style={fill=danger!65,draw=danger,thick},
  thin/.style={fill=thinitem,draw=thinedge,thick},
  sm/.style={fill=white,draw=black},
  smcut/.style={fill=danger!65,draw=black}]
 \begin{scope}
  \fill[pale!45] \corr;
  \fill[pale] \privS;
  \begin{scope}
   \clip \privS;
   \fill[danger!15] (0,1.5) rectangle (8,2);
   \foreach \y in {0.5,1,1.5}{\draw[muted,dashed] (0,\y)--(8,\y);}
  \end{scope}
  \draw[black!80,dash pattern=on 2pt off 1.5pt,line width=.9pt]
    (1.2,0)--(1.2,0.3)--(0.9,0.3)--(0.9,0.8)--(0.6,0.8)--(0.6,1.3)--(0.3,1.3)
    --(0.3,1.7)--(0,1.7);
  \draw[black!80,dash pattern=on 2pt off 1.5pt,line width=.9pt]
    (6.8,0)--(6.8,0.4)--(7.1,0.4)--(7.1,0.9)--(7.4,0.9)--(7.4,1.4)--(7.7,1.4)
    --(7.7,1.8)--(8,1.8);
  \foreach \a/\b/\t in {0.95/1.1/0.25, 0.65/0.8/0.75, 0.35/0.5/1.25,
    0.08/0.22/1.65, 6.9/7.05/0.35, 7.2/7.35/0.85, 7.5/7.65/1.35,
    7.8/7.92/1.75}{\fill[ver] (\a,-1.1) rectangle (\b,\t);}
  \fill[hor] (1.3,0.08) rectangle (5.0,0.22);
  \fill[hor] (2.0,0.30) rectangle (6.7,0.43);
  \fill[cut] (3.0,0.45) rectangle (6.0,0.58);
  \fill[hor] (1.0,0.60) rectangle (2.8,0.73);
  \fill[hor] (0.7,0.82) rectangle (7.0,0.95);
  \fill[sm] (4.0,0.62) rectangle (4.12,0.72);
  \fill[cut] (5.8,0.96) rectangle (7.3,1.09);
  \fill[hor] (0.7,1.08) rectangle (5.5,1.21);
  \fill[hor] (0.4,1.30) rectangle (7.3,1.43);
  \fill[smcut] (2.0,1.46) rectangle (2.12,1.56);
  \fill[thin] (1.0,1.60) rectangle (7.6,1.70);
  \fill[thin] (0.2,1.75) rectangle (6.0,1.88);
  \fill[smcut] (6.5,1.78) rectangle (6.62,1.88);
  \draw[thick] \corr;
  \foreach \j/\y in {1/0.25,2/0.75,3/1.25,4/1.75}{
   \node[anchor=east,font=\scriptsize] at (-0.05,\y) {$\Sigma_{\j}$};}
  \draw[<->,>=Stealth] (8.25,1.5)--node[right,font=\scriptsize] {$\Delta$} (8.25,2);
  \node[font=\scriptsize] at (4,-0.6) {neighbors below $S$};
  \node[align=center] at (4,-1.75) {(a) slabs of the private region of $S$;\\
    $\Sigma_4$ (widest) is deleted};
 \end{scope}
 \draw[->,>=Stealth,thick] (8.8,0.5)--(9.6,0.5);
 \begin{scope}[xshift=10.2*.6cm]
  \fill[pale!45] \corr;
  \foreach \l/\r/\y in {0.9/7.1/0.5, 0.6/7.4/1, 0.3/7.7/1.5}{
   \fill[pale,draw=blueedge,thick] (\l,\y) rectangle (\r,\y+0.5);}
  \foreach \a/\b/\t in {0.95/1.1/0.25, 0.65/0.8/0.75, 0.35/0.5/1.25,
    0.08/0.22/1.65, 6.9/7.05/0.35, 7.2/7.35/0.85, 7.5/7.65/1.35,
    7.8/7.92/1.75}{\fill[ver] (\a,-1.1) rectangle (\b,\t);}
  \fill[hor] (1.3,0.58) rectangle (5.0,0.72);
  \fill[hor] (2.0,0.80) rectangle (6.7,0.93);
  \fill[hor] (1.0,1.10) rectangle (2.8,1.23);
  \fill[hor] (0.7,1.32) rectangle (7.0,1.45);
  \fill[sm] (4.0,1.12) rectangle (4.12,1.22);
  \fill[hor] (0.7,1.58) rectangle (5.5,1.71);
  \fill[hor] (0.4,1.80) rectangle (7.3,1.93);
  \draw[thick] \corr;
  \node[font=\scriptsize] at (6.0,0.66) {$B_2$};
  \node[font=\scriptsize] at (5.5,1.16) {$B_3$};
  \node[font=\scriptsize] at (6.4,1.65) {$B_4$};
  \node[font=\scriptsize] at (4,0.25) {empty};
  \node[align=center] at (4,-1.75) {(b) everything moves up by $\Delta$\\
    into the boxes $B_2,B_3,B_4$};
 \end{scope}
\end{tikzpicture}
\caption{Processing an acute horizontal subcorridor $S$ whose neighbors lie
below it, with $\eps_{\rm box}=1/4$. (a) The private region of $S$ lies between
two staircases (dashed) and widens upwards. It is cut into slabs
$\Sigma_1,\dots,\Sigma_4$ of height $\Delta=\eps_{\rm box}b_S$. Items cut by a slab
line are set aside (red; non-small ones become exceptions, small ones are
deferred). The non-small items of the widest slab $\Sigma_4$ are thin (green);
small items there are deferred. (b) All other items of $S$, small (white) and
non-small (blue), move up by $\Delta$; the items of $\Sigma_j$ fit into the
rectangle $B_{j+1}$. The slab $\Sigma_1$ becomes empty.}
\label{fig:processing}
\end{figure}

\begin{proof}
\emph{Property~1.} Let $i$ be a moved item of $\Sigma_j$. Its $y$-interval lies in $[y_0+(j-1)\Delta,\,y_0+j\Delta]$, and at each $y$ in such an interval, its horizontal
extent lies in $\Gamma(y)$, which is contained in $\Gamma(y_0+j\Delta)$ by
\Cref{rem:widening}, since $y\le y_0+j\Delta$. After the translation, the
heights of $i$ lie in $[y_0+j\Delta,\,y_0+(j+1)\Delta]$ and its horizontal
extent is unchanged, so $i\subseteq B_{j+1}$.

\emph{Property~2.} The boxes lie in disjoint horizontal bands, so they are
interior-disjoint. For $y\in[y_0+j\Delta,\,y_0+(j+1)\Delta]$, we have
$\Gamma(y_0+j\Delta)\subseteq \Gamma(y)$, again by \Cref{rem:widening}, so
$B_{j+1}\subseteq P(S)$. All moved items are translated by the same vector, so
they stay pairwise interior-disjoint. The protected items and the items assigned
to other subcorridors are interior-disjoint from $P(S)$, hence from the boxes.

\emph{Property~3.} Consider one slab line. The non-small items assigned to $S$
are locally horizontal (\Cref{lem:protected-decomp}), and those cut by the line
all meet it in their interior. Map them by $F$: they still meet one horizontal
line, and they are packed, so their stretched widths add up to at most $1$.
Each stretched width is larger than $\eps_{\rm large}/m$, by the computation in
the proof of \Cref{lem:protected-decomp}. So at most $m/\eps_{\rm large}$ of
them are cut by one line, and there are fewer than $1/\eps_{\rm box}$ lines.
\end{proof}

\paragraph*{What happens to the removed items.}
The items removed by \Cref{lem:process} are treated as follows:
\begin{itemize}
 \item the non-small top items are marked \emph{thin}: these are the thin items of the witness of \Cref{lem:corridor-witness};
 \item the non-small cut items are \emph{exceptions}; by property~3 of \Cref{lem:process}, there are constantly many of them;
 \item the locally small cut and top items are \emph{deferred}, like the locally small items cut by boundary curves (\Cref{app:protected-decomp}).
\end{itemize}
The order of the slabs matters: the deleted slab is the one \emph{away from} the neighbors. The items move in the direction in which $P(S)$ widens; moving towards the neighbors, they would not fit. This is why we delete the widest slab, and why we process only acute subcorridors.

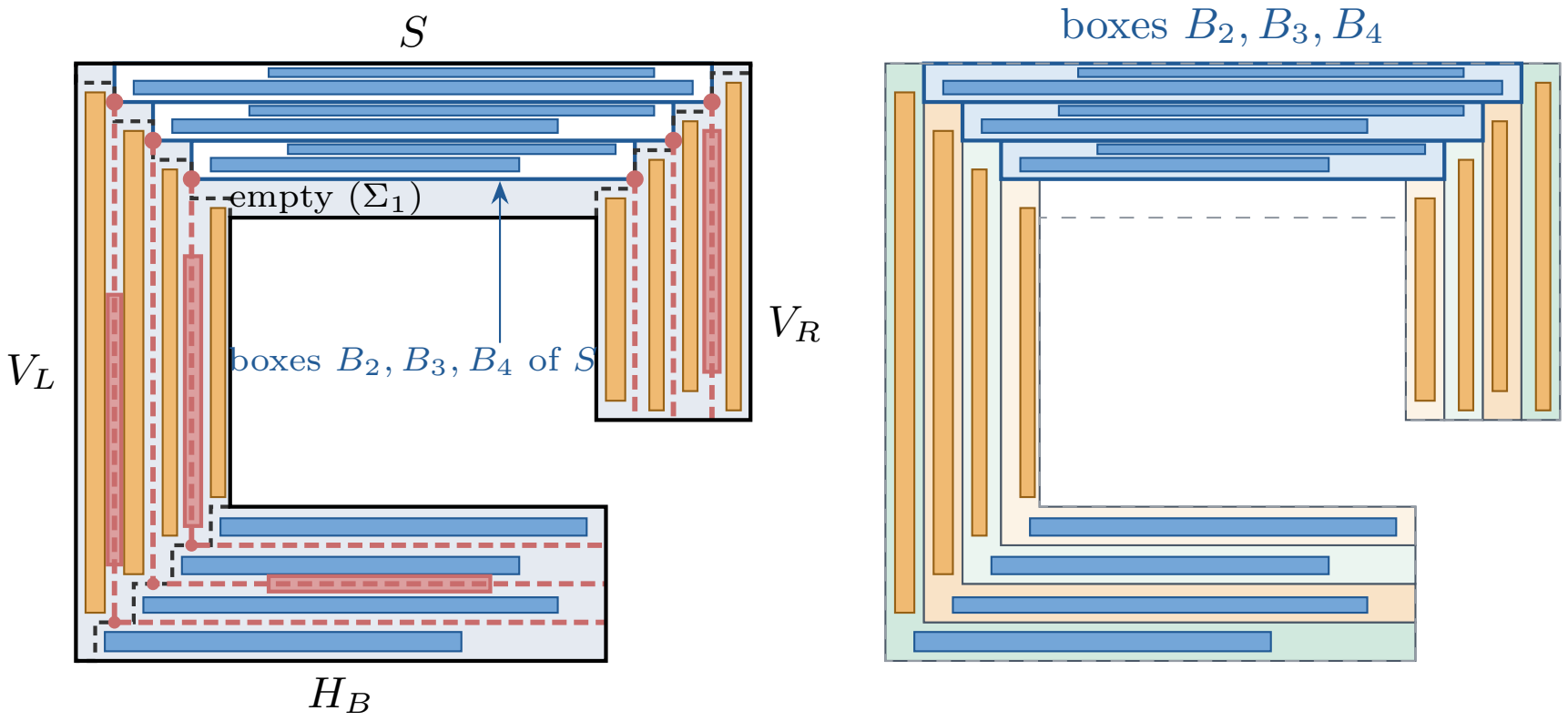
\begin{figure}[htb]
\centering
\def\corrR{(5.5,0)--(0,0)--(0,6.2)--(7,6.2)--(7,2.5)--(5.4,2.5)--(5.4,4.6)
  --(1.6,4.6)--(1.6,1.6)--(5.5,1.6)--cycle}
\def\survivors{%
  \foreach \a/\b/\c/\d in {1.40/1.7/1.55/4.7, 0.90/1.3/1.05/5.1,
    0.50/0.9/0.70/5.5, 0.10/0.5/0.30/5.9}{
   \fill[ver] (\a,\b) rectangle (\c,\d);}
  \foreach \a/\b/\c/\d in {1.5/1.3/5.3/1.48, 1.1/0.9/4.6/1.08,
    0.7/0.5/5.0/0.66, 0.3/0.1/4.0/0.3}{
   \fill[hor] (\a,\b) rectangle (\c,\d);}
  \foreach \a/\b/\c/\d in {5.5/2.7/5.7/4.8, 5.95/2.6/6.1/5.2,
    6.3/2.8/6.45/5.6, 6.75/2.6/6.9/6.0}{
   \fill[ver] (\a,\b) rectangle (\c,\d);}
  \foreach \a/\b/\c/\d in {1.4/5.08/4.6/5.22, 2.2/5.26/5.6/5.36,
    1.0/5.48/5.0/5.62, 1.8/5.66/6.0/5.76, 0.6/5.88/6.4/6.02,
    2.0/6.06/6.0/6.15}{
   \fill[hor] (\a,\b) rectangle (\c,\d);}}
\begin{tikzpicture}[x=.7cm,y=.7cm,font=\small,
  hor/.style={fill=blueitem,draw=blueedge},
  ver/.style={fill=orangeitem,draw=orangeedge},
  cut/.style={fill=danger!65,draw=danger,thick},
  curve/.style={black!80,dash pattern=on 2pt off 1.5pt,line width=.8pt},
  proj/.style={danger,line width=1.1pt,dash pattern=on 3pt off 1.5pt},
  box/.style={draw=blueedge,thick}]
 \begin{scope}
  \fill[pale] \corrR;
  \foreach \l/\r/\y in {1.2/5.8/5.0, 0.8/6.2/5.4, 0.4/6.6/5.8}{
   \draw[box,fill=white] (\l,\y) rectangle (\r,\y+0.4);}
  \draw[curve] (1.6,4.6)--(1.6,4.8)--(1.2,4.8)--(1.2,5.2)--(0.8,5.2)
    --(0.8,5.6)--(0.4,5.6)--(0.4,6.0)--(0,6.0)--(0,6.2);
  \draw[curve] (5.4,4.6)--(5.4,4.9)--(5.8,4.9)--(5.8,5.3)--(6.2,5.3)
    --(6.2,5.7)--(6.6,5.7)--(6.6,6.1)--(7,6.1)--(7,6.2);
  \draw[curve] (1.6,1.6)--(1.4,1.6)--(1.4,1.2)--(1.0,1.2)--(1.0,0.8)
    --(0.6,0.8)--(0.6,0.4)--(0.2,0.4)--(0.2,0)--(0,0);
  \survivors
  \fill[cut] (1.13,1.4) rectangle (1.30,4.2);
  \fill[cut] (0.33,1.0) rectangle (0.47,3.8);
  \fill[cut] (2.0,0.72) rectangle (4.3,0.88);
  \fill[cut] (6.52,3.0) rectangle (6.68,5.5);
  \foreach \c/\y in {1.2/5.0, 0.8/5.4, 0.4/5.8}{
   \draw[proj] (\c,\y)--(\c,\c)--(5.5,\c);}
  \foreach \c/\y in {5.8/5.0, 6.2/5.4, 6.6/5.8}{
   \draw[proj] (\c,\y)--(\c,2.5);}
  \foreach \p in {(1.2,5.0),(0.8,5.4),(0.4,5.8),(5.8,5.0),(6.2,5.4),
    (6.6,5.8)}{\fill[danger] \p circle (1.8pt);}
  \foreach \p in {(1.2,1.2),(0.8,0.8),(0.4,0.4)}{
   \fill[danger] \p circle (1.3pt);}
  \draw[thick] \corrR;
  \node[anchor=south] at (3.5,6.2) {$S$};
  \node[anchor=east] at (0,3) {$V_L$};
  \node[anchor=west] at (7,3.5) {$V_R$};
  \node[anchor=north] at (2.75,0) {$H_B$};
  \node[font=\scriptsize] at (2.6,4.8) {empty ($\Sigma_1$)};
  \node[font=\scriptsize,blueedge] at (3.5,3.1) {boxes $B_2,B_3,B_4$ of $S$};
  \draw[->,>=Stealth,blueedge,thin] (4.4,3.3)--(4.4,4.98);
  \node[align=center] at (3.5,-1.35) {(a) paths from the box corners,\\
    turning at the next boundary curve};
 \end{scope}
 \begin{scope}[xshift=8.4*.7cm]
  \foreach \c/\col in {0.4/thinitem!45, 0.8/orangeitem!40,
    1.2/thinitem!20, 1.6/orangeitem!18}{
   \pgfmathsetmacro{\lo}{\c-0.4}
   \pgfmathsetmacro{\tp}{5.0+(1.6-\c)}
   \fill[\col,draw=muted] (\lo,\tp)--(\c,\tp)--(\c,\c)--(5.5,\c)--(5.5,\lo)
     --(\lo,\lo)--cycle;}
  \foreach \c/\col in {5.8/orangeitem!18, 6.2/thinitem!20,
    6.6/orangeitem!40, 7/thinitem!45}{
   \pgfmathsetmacro{\lo}{\c-0.4}
   \pgfmathsetmacro{\tp}{5.0+(\c-5.8)}
   \fill[\col,draw=muted] (\lo,2.5) rectangle (\c,\tp);}
  \foreach \l/\r/\y in {1.2/5.8/5.0, 0.8/6.2/5.4, 0.4/6.6/5.8}{
   \draw[box,fill=blueitem!25] (\l,\y) rectangle (\r,\y+0.4);}
  \survivors
  \draw[muted!60,dashed] \corrR;
  \node[anchor=south,blueedge] at (3.5,6.2) {boxes $B_2,B_3,B_4$};
  \node[align=center] at (3.5,-1.35) {(b) boxes and $2/\eps_{\rm box}$ new
    corridors,\\ each with fewer subcorridors};
 \end{scope}
\end{tikzpicture}
\caption{Re-splitting the rest of the corridor $H_B,V_L,S,V_R$ after processing
$S$ (as in \Cref{fig:processing}, with $\eps_{\rm box}=1/4$; not to scale).
(a)~From each bottom corner of a box (big dots, on the boundary curves of $S$)
a path runs through the neighbor parallel to its long edges. When it meets the
next boundary curve (small dots), it turns and runs through the next
subcorridor, here $H_B$, up to the end of the corridor. The paths run
\emph{along} the subcorridors, so they cut only few non-small items (red), which
become exceptions. (b)~Between consecutive paths lie the new corridors. On
the left, each consists of a strip of $V_L$ and a strip of $H_B$, the
\emph{descendants} of $V_L$ and $H_B$. On the right, each consists of a strip of
$V_R$. Next to $S$, each new corridor ends at the bottom edge of a box or at
the top edge of $S$, in the part of $P(S)$ that became empty after the shift.
All remaining items lie in a box or in a new corridor.}
\label{fig:resplit}
\end{figure}

\paragraph*{The rest of the corridor.}
After the operation, all kept items of $S$ lie in the boxes, and the part of $P(S)$ outside the boxes is empty. The rest of the corridor has to be split again into corridors that avoid the boxes. The authors of~\cite[Section~6.1]{GGIHKW21} do this by projecting. The bottom corners of the boxes lie on the boundary curves of $S$. From each of them, a path runs through the neighbor, parallel to its longitudinal edges, up to its other boundary curve; from there, it continues through the next subcorridor in the same way, and so on, until it reaches an end of the corridor (\Cref{fig:resplit}) or, if the corridor is closed, the other boundary curve of $S$. Each segment of a path lies in the private region of one subcorridor and runs \emph{along} it. So, as in the proof of property~3 of \Cref{lem:process}, it cuts at most $m/\eps_{\rm large}$ non-small items, which become exceptions; the locally small items it cuts are deferred. No two paths cross: inside a subcorridor they are parallel, and at a corner all of them turn on the same monotone boundary curve.

The new corridors are the pieces between consecutive paths. If the corridor is open, each neighbor of $S$ carries $1/\eps_{\rm box}-1$ paths, which cut the part of the corridor beyond it into $1/\eps_{\rm box}$ strips. If it is closed, removing $S$ leaves a single chain of subcorridors from one neighbor of $S$ to the other; all $2/\eps_{\rm box}-2$ paths run through the whole chain and cut it into $2/\eps_{\rm box}-1$ strips. In both cases, the result is the boxes together with at most $2/\eps_{\rm box}$ new corridors, each with fewer subcorridors than the original one, since $S$ is no longer part of any of them.

Next to $S$, each new corridor ends at a straight edge: the bottom edge of a box, or the top edge of $S$ beyond the outermost box. The part of $P(S)$ between this edge and the boundary curve of $S$ is outside the boxes, hence empty after the shift, and it is added to the corridor. In a closed corridor, a path arriving from the far side of $S$ meets the boundary curve of $S$ in general between two box corners; we continue it straight up through this empty part, until it meets the bottom edge of a box or the top edge of $S$. This last segment cuts no item, and the pieces on both sides of it end at a straight edge, as required by \Cref{def:corridor}.

\paragraph*{Descendants.}
Every subcorridor of a new corridor is a strip of a subcorridor of the old one, cut parallel to its longitudinal edges; we call it a \emph{descendant} of the old subcorridor. It has the same orientation. The paths turn exactly where they meet a boundary curve, so the old boundary curves restricted to the new corners are boundary curves of the new corridor, and the items of the old subcorridor inside the strip are assigned to the descendant. The new corridors are strips of the old one, so they are not wider, and the local width bound (property~3 of \Cref{lem:protected-decomp}) still holds. Whether a descendant is long or short is decided by its own length (\Cref{def:subcorridor}). As~\cite{GGIHKW21}, we use this re-splitting without a formal proof.

\subsection{Two Processing Orders}\label{app:orders}
Processing acute subcorridors one at a time until every corridor is a single subcorridor turns everything into boxes. Items become thin only in the subcorridors that are processed, so we can \emph{choose} which subcorridors lose a slab. Kar, Khan, and Wiese~\cite{KKW26} propose the order \emph{horizontal last} (and symmetrically \emph{vertical last}) where we never process long horizontal subcorridors. A priori, a corridor might get stuck: all its acute subcorridors could be long and horizontal, and an obtuse subcorridor cannot be processed. We show that this never happens.

\paragraph*{Setting.}
We work with the corridors of \Cref{lem:protected-decomp} and all corridors created from them by processing (\Cref{app:processing}). All of them have width at most $\frac12\eps_{\rm large}$, by property~3 of \Cref{lem:protected-decomp} and since new corridors are not wider than the old ones. Long and short always refer to the \emph{current} length of a subcorridor (\Cref{def:subcorridor}), measured in the original picture (\Cref{rem:map-corridors}). For a vertical subcorridor $P$, let $x^-(P)$ and $x^+(P)$ be the $x$-coordinates of its left and right longitudinal edges.

Two kinds of size appear in this subsection. ``Non-small'', ``locally horizontal'', ``locally vertical'' and ``locally small'' are \emph{relative to the cells} (\Cref{app:corridor-classes}): a non-small item can be tiny in absolute terms, if its cell is tiny. ``Long'' and ``short'' for subcorridors, with threshold $\frac12$, and the corridor width $\frac12\eps_{\rm large}$ are \emph{absolute} lengths in the unit square.

\begin{definition}[Horizontal-last and vertical-last order]
\label{def:orders}
The \emph{horizontal-last order} starts from the corridors of
\Cref{lem:protected-decomp} and repeats the following: as long as some
corridor has at least two subcorridors, choose an acute subcorridor of it that
is vertical or short, which exists by statement~1 of \Cref{lem:something}
below, and process it
(\Cref{lem:process} and the re-splitting of \Cref{app:processing}). When every
corridor is a single subcorridor, each of them is a rectangle containing its
assigned items, and we take it as a box. The \emph{vertical-last order} is the
same with ``horizontal or short'' (statement~2 of \Cref{lem:something})
instead of ``vertical or short''.
\end{definition}

In words: the horizontal-last order never processes a long horizontal subcorridor, and the vertical-last order never processes a long vertical one. The choices in the definition are arbitrary: any acute subcorridor that is vertical or short will do. Different choices give different boxes and different thin items, but all the properties below hold for every choice.

It remains to show that the subcorridors required by \Cref{def:orders} always exist (\Cref{lem:something}). The tool is the following lemma on chains of obtuse subcorridors.

\begin{lemma}[Staircases]
\label{lem:staircase}
Let $P_0,P_1,\dots,P_k$, $k\ge2$, be consecutive subcorridors of a corridor in
$K$ such that $P_1,\dots,P_{k-1}$ are obtuse. Then $P_k\neq P_0$. If, moreover,
$P_0$ and $P_k$ are parallel, they are not both long.
\end{lemma}

\begin{figure}[htb]
\centering
\begin{tikzpicture}[scale=.95,font=\small]
 \fill[thinitem!18] (2.8,0) rectangle (6,6);
 \node[align=center,font=\scriptsize,thinitem!40!black] at (4.9,4.9)
   {$P_1,\dots,P_k$ lie in\\ $x\ge x^-(P_1)$};
 \fill[pale,draw=black,thick] (0.2,5.0)--(0.2,5.5)--(3.3,5.5)--(3.3,4.0)
   --(4.0,4.0)--(4.0,2.1)--(5.8,2.1)--(5.8,1.6)--(3.5,1.6)--(3.5,3.5)
   --(2.8,3.5)--(2.8,5.0)--cycle;
 \foreach \a/\b/\c/\d in {2.8/5.0/3.3/5.5, 2.8/3.5/3.3/4.0, 3.5/3.5/4.0/4.0,
   3.5/1.6/4.0/2.1}{\draw[muted,densely dotted] (\a,\b) rectangle (\c,\d);}
 \draw[danger,line width=1.6pt] (0.2,5.0)--(2.8,5.0);
 \draw[danger,line width=1.6pt] (4.0,2.1)--(5.8,2.1);
 \fill[danger] (2.8,5.0) circle (1.6pt) (4.0,2.1) circle (1.6pt);
 \node[danger!80!black,anchor=north] at (1.5,4.98) {$e$};
 \node[danger!80!black,anchor=south] at (4.9,2.12) {$e'$};
 \draw[danger,dashed] (0.2,5.0)--(0.2,0) (2.8,5.0)--(2.8,0)
   (4.0,2.1)--(4.0,0) (5.8,2.1)--(5.8,0);
 \draw[danger,line width=1.6pt] (0.2,0)--(2.8,0) (4.0,0)--(5.8,0);
 \node[anchor=south] at (1.5,5.5) {$P_0$};
 \node[anchor=east] at (2.8,4.25) {$P_1$};
 \node[anchor=south] at (3.65,4.0) {$P_2$};
 \node[anchor=west] at (4.0,3.05) {$P_3$};
 \node[anchor=north] at (4.65,1.6) {$P_4=P_k$};
 \draw[thick] (0,0) rectangle (6,6);
 \node[anchor=north east,font=\scriptsize] at (2.85,-0.05) {$x^-(P_1)$};
 \node[anchor=north west,font=\scriptsize] at (3.95,-0.05) {$x^+(P_{k-1})$};
 \draw[danger,line width=1.6pt] (0.2,0)--(2.8,0) (4.0,0)--(5.8,0);
 \node[anchor=north,font=\scriptsize] at (0,-0.05) {$0$};
 \node[anchor=north,font=\scriptsize] at (6,-0.05) {$1$};
\end{tikzpicture}
\caption{A chain $P_0,\dots,P_k$ ($k=4$) whose inner subcorridors
$P_1,P_2,P_3$ are obtuse. Each of them turns the opposite way from the previous
one, so the chain is a staircase moving to the right, and $P_1,\dots,P_k$ lie
in the shaded half-plane. The edge $e$ of $P_0$ ends at the inner vertex of
the corner $P_0\cap P_1$, and the edge $e'$ of $P_k$ starts at the inner vertex
of $P_{k-1}\cap P_k$. Their projections onto the $x$-axis have disjoint
interiors, so they cannot both be longer than $1/2$.}
\label{fig:staircase-chain}
\end{figure}
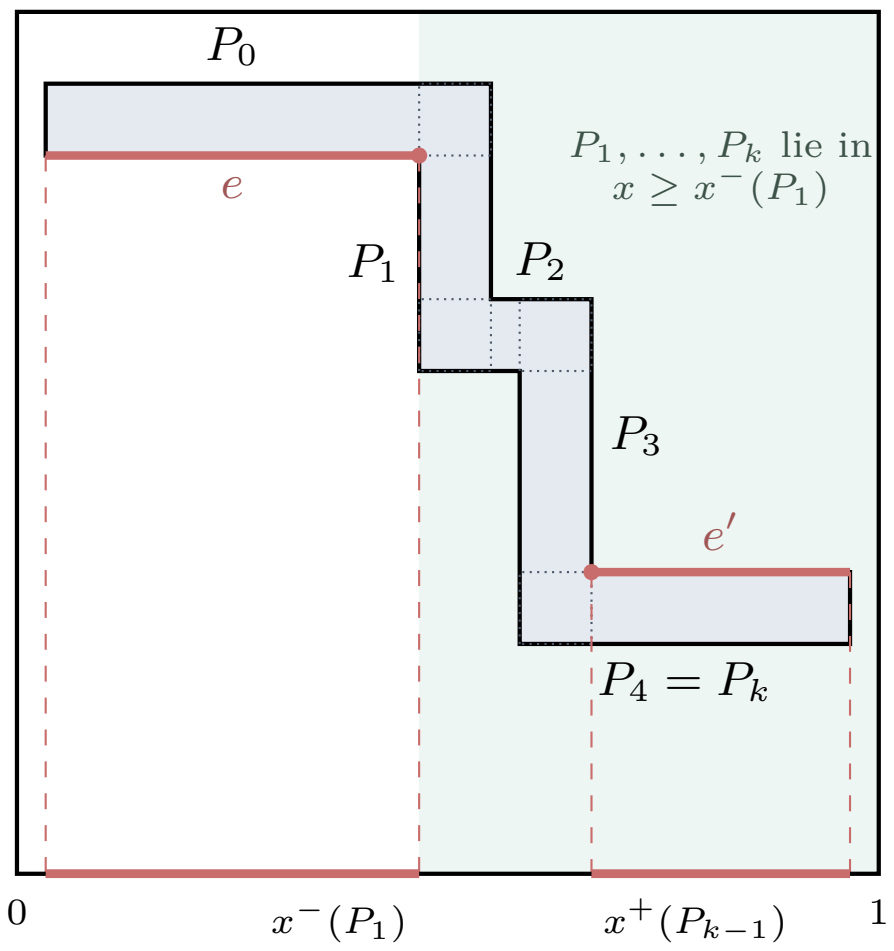

For $k=2$, the lemma says that the two sides of a Z-bend are not both long. \Cref{fig:staircase-chain} illustrates the general case.

\begin{proof}
Since $P_1,\dots,P_{k-1}$ are obtuse, consecutive bends turn in opposite
directions, so the chain is a monotone staircase: if $P_0$ is horizontal and
$P_1$ meets it at its right end, then every vertical $P_j$ has its predecessor
on its left and its successor on its right. Hence $P_1,\dots,P_k$ lie in the
half-plane $x\ge x^-(P_1)$ (\Cref{fig:staircase-chain}). The longitudinal edge
$e$ of $P_0$ facing $P_1$ ends at $x^-(P_1)$ and runs to the left, so
$P_k\ne P_0$. If $P_0$ and $P_k$ are parallel, the longitudinal edge $e'$ of
$P_k$ facing $P_{k-1}$ starts at $x^+(P_{k-1})\ge x^-(P_1)$ and runs to the
right. So the $x$-projections of $e$ and $e'$ have disjoint interiors in
$[0,1]$, and the two edges cannot both be longer than $1/2$.
\end{proof}

\begin{lemma}[There is always something to process]
\label{lem:something}
Let $C$ be a corridor with at least two subcorridors. Then:
\begin{enumerate}
 \item $C$ has an acute subcorridor that is \emph{vertical or short};
 \item $C$ has an acute subcorridor that is \emph{horizontal or short}.
\end{enumerate}
\end{lemma}

\begin{proof}
We prove statement~1; statement~2 is symmetric. Suppose that statement~1
fails, i.e., every acute subcorridor of $C$ is horizontal and long.

First, $C$ has an acute subcorridor: in an open corridor, the two end
subcorridors are acute; in a closed corridor, if all subcorridors were obtuse,
walking once around the ring from any $P_0$ back to $P_k=P_0$ would contradict
\Cref{lem:staircase}.

Let $P_0$ be acute, walk along the corridor ($P_0,P_1,\dots$, towards the other
end if the corridor is open), and let $P_k$ be the first acute subcorridor
after $P_0$. It exists and $P_k\ne P_0$: in an open corridor, the other end
subcorridor is acute, and in a closed one, \Cref{lem:staircase} excludes a
return to $P_0$ through obtuse subcorridors only. By assumption, $P_0$ and $P_k$
are both long and horizontal. They are parallel, so they are not consecutive,
and $k\ge2$. All of $P_1,\dots,P_{k-1}$ are obtuse, so this contradicts
\Cref{lem:staircase}.
\end{proof}

We now collect the properties of the two orders.

\begin{lemma}[Two processing orders]
\label{lem:orders}
Fix $\eps_{\rm box}$ as in \Cref{app:processing}. The horizontal-last order is
well defined and stops after a bounded number of processing steps. At the end:
\begin{enumerate}
 \item every assigned non-small item is in exactly one of three groups:
 \emph{thin} (a top item of a processed subcorridor), \emph{exception} (cut by
 a slab line or by a projection path), or \emph{boxed}; the boxed items,
 translated as in \Cref{lem:process}, lie in the boxes, the boxes are pairwise
 interior-disjoint, and they are interior-disjoint from the protected items;
 \item every assigned locally small item is boxed or deferred;
 \item the numbers of boxes and of exceptions are bounded by a constant
 depending only on $\eps_{\rm cor}$, $\eps_{\rm large}$, $|U|$ and
 $\eps_{\rm box}$, not on $\eps_{\rm small}$;
 \item no locally horizontal item of width larger than
 $\frac12+\eps_{\rm large}$ is thin.
\end{enumerate}
The vertical-last order satisfies properties~1--3, and property~4 with
``vertical'' and ``height'' instead of ``horizontal'' and ``width''.
\end{lemma}

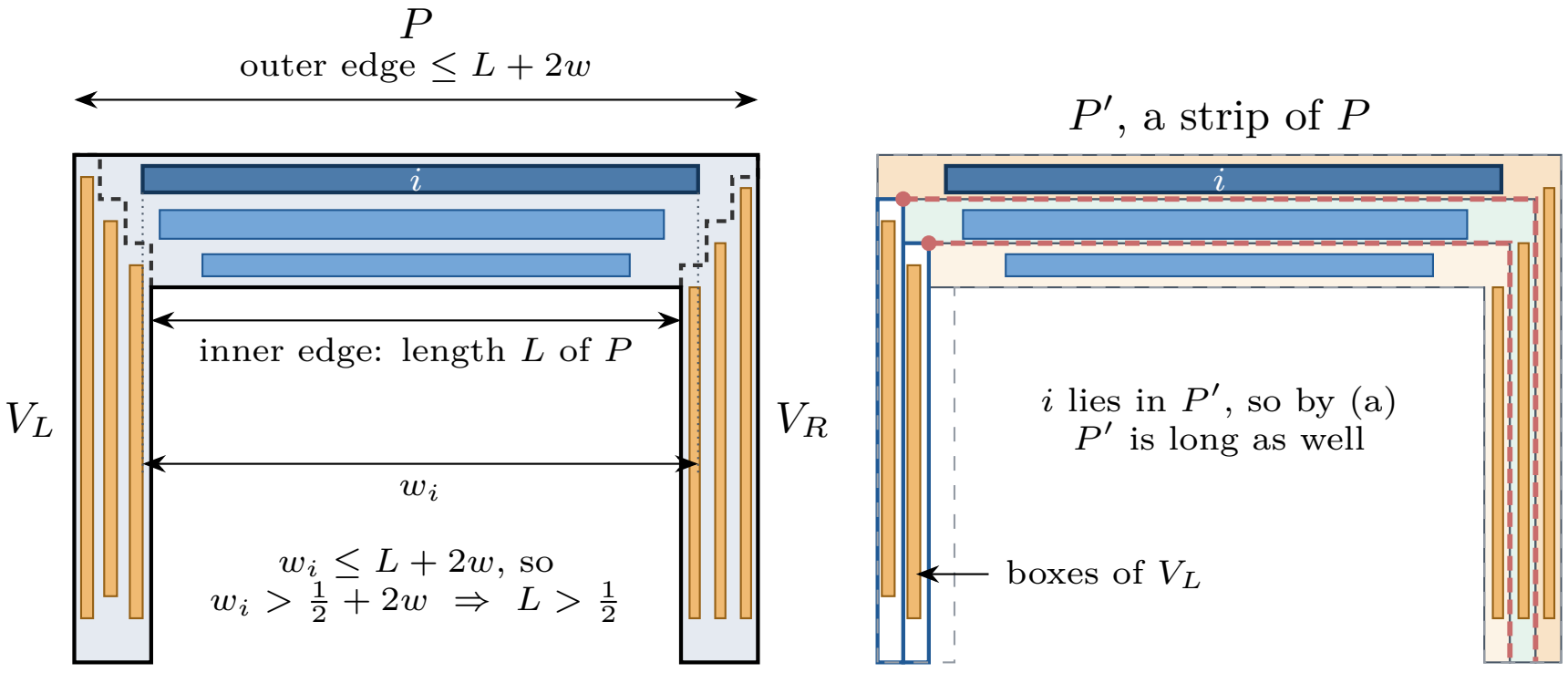
\begin{figure}[htb]
\centering
\def\corrU{(0,2.7)--(0,5)--(8,5)--(8,2.7)--(7.1,2.7)--(7.1,4.4)--(0.9,4.4)
  --(0.9,2.7)--cycle}
\begin{tikzpicture}[x=.62cm,y=1.6cm,font=\small,
  hor/.style={fill=blueitem,draw=blueedge},
  ver/.style={fill=orangeitem,draw=orangeedge},
  wide/.style={fill=blueedge!80,draw=blueedge!60!black,thick},
  curve/.style={black!80,dash pattern=on 2pt off 1.5pt,line width=.8pt},
  proj/.style={danger,line width=1.1pt,dash pattern=on 3pt off 1.5pt},
  dim/.style={<->,>=Stealth,thin}]
 \begin{scope}
  \fill[pale] \corrU;
  \draw[curve] (0.9,4.4)--(0.9,4.6)--(0.6,4.6)--(0.6,4.8)--(0.3,4.8)
    --(0.3,5.0)--(0,5.0);
  \draw[curve] (7.1,4.4)--(7.1,4.5)--(7.4,4.5)--(7.4,4.7)--(7.7,4.7)
    --(7.7,4.9)--(8,4.9)--(8,5.0);
  \fill[hor] (1.5,4.45) rectangle (6.5,4.55);
  \fill[hor] (1.0,4.62) rectangle (6.9,4.75);
  \fill[wide] (0.8,4.83) rectangle (7.3,4.95);
  \foreach \a/\b/\c/\d in {0.65/2.9/0.8/4.5, 0.35/3.0/0.5/4.7,
    0.08/2.9/0.22/4.9, 7.2/2.9/7.32/4.4, 7.5/2.9/7.62/4.6,
    7.8/2.9/7.92/4.85}{\fill[ver] (\a,\b) rectangle (\c,\d);}
  \draw[thick] \corrU;
  \draw[dim] (0,5.25)--node[above,font=\scriptsize] {outer edge
    $\le L+2w$} (8,5.25);
  \draw[dim] (0.9,4.25)--node[below,font=\scriptsize] {inner edge: length
    $L$ of $P$} (7.1,4.25);
  \draw[muted,densely dotted] (0.8,4.83)--(0.8,3.55) (7.3,4.83)--(7.3,3.55);
  \draw[dim] (0.8,3.6)--node[below,font=\scriptsize] {$w_i$} (7.3,3.6);
  \node[white,font=\scriptsize] at (4,4.89) {$i$};
  \node[align=center,font=\scriptsize] at (4,3.05)
    {$w_i\le L+2w$, so\\ $w_i>\frac12+2w\ \Rightarrow\ L>\frac12$};
  \node[anchor=east] at (0,3.8) {$V_L$};
  \node[anchor=west] at (8,3.8) {$V_R$};
  \node[anchor=south] at (4,5.45) {$P$};
  \node[align=center] at (4,2.3) {(a) a wide item forces $P$ to be long};
 \end{scope}
 \begin{scope}[xshift=9.4*.62cm]
  \fill[orangeitem!18,draw=muted] (0.6,4.4)--(0.6,4.6)--(7.4,4.6)--(7.4,2.7)
    --(7.1,2.7)--(7.1,4.4)--cycle;
  \fill[thinitem!25,draw=muted] (0.3,4.6)--(0.3,4.8)--(7.7,4.8)--(7.7,2.7)
    --(7.4,2.7)--(7.4,4.6)--cycle;
  \fill[orangeitem!40,draw=muted] (0,4.8)--(0,5.0)--(8,5.0)--(8,2.7)
    --(7.7,2.7)--(7.7,4.8)--cycle;
  \draw[draw=blueedge,thick,fill=white] (0.3,2.7) rectangle (0.6,4.6);
  \draw[draw=blueedge,thick,fill=white] (0,2.7) rectangle (0.3,4.8);
  \fill[ver] (0.35,2.9) rectangle (0.5,4.5);
  \fill[ver] (0.05,3.0) rectangle (0.2,4.7);
  \fill[hor] (1.5,4.45) rectangle (6.5,4.55);
  \fill[hor] (1.0,4.62) rectangle (6.9,4.75);
  \fill[wide] (0.8,4.83) rectangle (7.3,4.95);
  \foreach \a/\b/\c/\d in {7.2/2.9/7.32/4.4, 7.5/2.9/7.62/4.6,
    7.8/2.9/7.92/4.85}{\fill[ver] (\a,\b) rectangle (\c,\d);}
  \draw[proj] (0.6,4.6)--(7.4,4.6)--(7.4,2.7);
  \draw[proj] (0.3,4.8)--(7.7,4.8)--(7.7,2.7);
  \fill[danger] (0.6,4.6) circle (1.6pt) (0.3,4.8) circle (1.6pt);
  \draw[muted!60,dashed] \corrU;
  \node[white,font=\scriptsize] at (4,4.89) {$i$};
  \node[anchor=south] at (4,5.0) {$P'$, a strip of $P$};
  \draw[<-,>=Stealth,thin] (0.45,3.1)--(1.3,3.1)
    node[anchor=west,font=\scriptsize] {boxes of $V_L$};
  \node[align=center,font=\scriptsize] at (4,3.8)
    {$i$ lies in $P'$, so by (a)\\ $P'$ is long as well};
  \node[align=center] at (4,2.3) {(b) after processing $V_L$};
 \end{scope}
\end{tikzpicture}
\caption{Why a wide horizontal item $i$ is never thin in the horizontal-last
order. (a) The corridor $V_L,P,V_R$ has width $w$. At each corner, the outer
edge of $P$ reaches past the inner edge by at most $w$, so every item of $P$ has
width at most $L+2w$, where $L$ is the length of $P$ (see the paragraph after \Cref{rem:one-subcorridor}). If
$w_i>\frac12+2w$, then $L>\frac12$: $P$ is long, and the horizontal-last order
never processes it. (b) The order may process $V_L$, since it is vertical. Its
boxes are on the left, and the projection paths (red) cut $P$ lengthwise into
strips. The item $i$ is now in the strip $P'$, a horizontal subcorridor of a new
corridor, and the same argument shows that $P'$ is long. So this repeats: at
every moment, $i$ lies in a long horizontal subcorridor, which is never
processed. At the end that subcorridor is a box. So $i$ is boxed, or it becomes
an exception if a path happens to cut it, but it is never thin. An item of
width at most $\frac12+2w$ gets no such protection: it may lie in a short
horizontal subcorridor, and that one may be processed.}
\label{fig:wide-item}
\end{figure}

Since $\eps_{\rm large}\le d/2$ (\Cref{app:corridor-classes}), every long locally horizontal item, with $w_i>\ell=\frac12+d$, has width larger than $\frac12+\eps_{\rm large}$. So, by property~4, no long locally horizontal item is thin in the horizontal-last order, and no long locally vertical item is thin in the vertical-last order. \Cref{fig:wide-item} illustrates property~4.

\begin{proof}
\emph{Well defined.} As long as a corridor has at least two subcorridors,
statement~1 of \Cref{lem:something} provides an acute subcorridor $S$ that is
vertical or short, and $S$ is not the whole corridor, so \Cref{lem:process}
applies.

\emph{Termination and counting.} By property~2 of \Cref{lem:protected-decomp},
there are at most $c_0$ corridors at the start, each with at most
$b_{\rm cor}$ bends, hence with at most $n_0\coloneqq b_{\rm cor}+2$
subcorridors. Processing a corridor with $n$ subcorridors creates fewer than
$1/\eps_{\rm box}$ boxes and at most $2/\eps_{\rm box}$ corridors with fewer
than $n$ subcorridors (\Cref{app:processing}). Let $B(n)$ be the largest number
of processing steps spent on a corridor with at most $n$ subcorridors and on the
corridors created from it, and put $q\coloneqq2/\eps_{\rm box}$. Then $B(1)=0$,
since a corridor with a single subcorridor is never processed. For $n\ge2$, the
first step processes one subcorridor, and each of the at most $q$ new corridors
has at most $n-1$ subcorridors and causes at most $B(n-1)$ further steps; so
$B(n)\le1+q\,B(n-1)$. Unrolling this recursion gives
$B(n)\le1+q+\dots+q^{n-2}\le q^n$, and the total number of steps is at most
$c_0q^{n_0}$. Each step creates fewer than
$1/\eps_{\rm box}$ boxes and at most $q$ corridors, which bounds the number of
boxes. Each step creates at most $m/(\eps_{\rm box}\eps_{\rm large})$
exceptions on slab lines (property~3 of \Cref{lem:process}), and at most $q$
projection paths with at most $n_0$ segments each. A segment runs along one
subcorridor, inside its private region, so the non-small items it cuts are
assigned to that subcorridor and meet the line of the segment in their
interior. The counting in the proof of property~3 of \Cref{lem:process} bounds
them by $m/\eps_{\rm large}$ per segment. Recall that $m\le2|U|+1$. None of
these bounds involves $\eps_{\rm small}$, which gives property~3.

\emph{Properties~1 and~2.} Each step changes only the processed subcorridor
$S$: its items are removed or translated into boxes inside $P(S)$, and the new
placement is a packing (property~2 of \Cref{lem:process}). The other items stay
where they are and are assigned to descendants, or are cut by a path. The boxes
lie in $P(S)$, the new corridors avoid them, and no corridor meets a protected
item, so later steps never touch a box. At the end, each remaining corridor is
a rectangle with its items inside. Locally small items are deferred when they
are cut by a slab line or a path, or lie in a top slab, and otherwise end up in
a box.

\emph{Property~4.} Let $i$ be a locally horizontal item with
$w_i>\frac12+\eps_{\rm large}$. An item becomes thin only at the moment when the
subcorridor it lies in is processed. So it suffices to show that $i$ never lies
in a processed subcorridor. Consider any moment of the order at which $i$ is
still in a corridor, neither boxed nor cut. Then $i$ lies in the private region
of some horizontal subcorridor $P$: at the start by property~4 of
\Cref{lem:protected-decomp}, and later because a re-splitting passes the items
of a subcorridor to its descendants. The corridor of $P$ has width
$w\le\frac12\eps_{\rm large}$, by property~3 of \Cref{lem:protected-decomp} and
since new corridors are not wider than the old ones; so $w_i>\frac12+2w$. The horizontal extent of $P$
exceeds its length by at most the widths of its two neighbors, i.e., by at most
$2w$, as in the paragraph after \Cref{rem:one-subcorridor}; hence $P$ is long.
The horizontal-last order never processes a long horizontal subcorridor
(\Cref{def:orders}). So $i$ is never in a processed subcorridor, and it is never
thin: at the end, it is boxed, or it was cut by a path and is an exception.
\end{proof}

\subsection{The Thickness of the Thin Items}\label{app:thickness}
The thin items of the witness are the non-small items that are thin in at least one of the two orders, and \Cref{lem:corridor-witness} requires their total thickness to be at most $\tau$ in each orientation. Each processing step deletes one slab, of thickness an $\eps_{\rm box}$ fraction of the thickness of the processed subcorridor, which is at most $\frac12\eps_{\rm large}$. Since fewer than $m/\eps_{\rm large}$ non-small items can lie side by side at the same height (proof of property~3 of \Cref{lem:process}), the thin items of one slab have total thickness at most $m/\eps_{\rm large}$ times the thickness of the slab (\Cref{lem:band} below). A naive bound on the total thickness of the thin items is therefore the number of processing steps times $\frac{m}{\eps_{\rm large}}\cdot\frac12\eps_{\rm box}\eps_{\rm large}=\frac12m\,\eps_{\rm box}$. However, the number of steps is only bounded by $c_0(2/\eps_{\rm box})^{n_0}$ (proof of \Cref{lem:orders}), so this naive bound grows as $\eps_{\rm box}$ shrinks, and it cannot be made smaller than $\tau$ by choosing $\eps_{\rm box}$ small. Instead, we use that the processed subcorridors coming from the same original subcorridor share its thickness, so that the total depends only on the number of original subcorridors, not on the number of steps.

\paragraph*{Setting.}
Fix one of the two orders of \Cref{def:orders}. The \emph{original} subcorridors are those of the corridors of \Cref{lem:protected-decomp}. With $c_0$ and $n_0=b_{\rm cor}+2$ as in the proof of \Cref{lem:orders}, there are at most $c_1\coloneqq c_0n_0$ original subcorridors, a number that depends only on $\eps_{\rm cor}$, $\eps_{\rm large}$ and $|U|$, and \emph{not} on $\eps_{\rm box}$. We extend the word descendant transitively: $S$ is a descendant of itself, and a descendant of a descendant of $S$ is a descendant of $S$. The \emph{transverse interval} of a horizontal subcorridor $S$ is the $y$-interval between its longitudinal edges, and its length is the \emph{thickness} $b_S$, as in \Cref{app:processing}; for vertical subcorridors, we use the $x$-interval.

\begin{lemma}[Descendants share the thickness]
\label{lem:share}
Let $S$ be an original subcorridor, and let $\mathcal Q_S$ be the set of its
descendants that are processed in the fixed order. Their transverse intervals
lie in that of $S$ and have pairwise disjoint interiors. In particular,
$\sum_{Q\in\mathcal Q_S}b_Q\le b_S$.
\end{lemma}

\begin{figure}[htb]
\centering
\begin{tikzpicture}[x=.8cm,y=1.1cm,font=\footnotesize,
  alive/.style={fill=pale,draw=black},
  done/.style={fill=white,draw=black},
  slab/.style={fill=danger!45,draw=danger},
  boxed/.style={fill=white,draw=blueedge,very thick},
  path/.style={danger,line width=1pt,dash pattern=on 3pt off 1.5pt}]
 \draw[alive] (0,0) rectangle (3,3);
 \node at (1.5,1.5) {$S$};
 \node[align=center] at (1.5,-.55) {(1) the original\\ subcorridor $S$};
 \draw[->,>=Stealth,thick] (3.3,1.5)--(3.9,1.5);
 \begin{scope}[xshift=4.2*.8cm]
  \draw[alive] (0,0) rectangle (3,1);
  \draw[alive] (0,1) rectangle (3,2.2);
  \draw[done] (0,2.2) rectangle (3,3);
  \draw[slab] (0,2.8) rectangle (3,3);
  \draw[path] (-.2,1)--(3.2,1) (-.2,2.2)--(3.2,2.2);
  \node at (1.5,.5) {$A$};
  \node at (1.5,1.6) {$B$};
  \node at (1.5,2.5) {$C$ processed};
  \node[align=center] at (1.5,-.55) {(2) two paths split $S$;\\ later $C$ is processed};
 \end{scope}
 \draw[->,>=Stealth,thick] (7.5,1.5)--(8.1,1.5);
 \begin{scope}[xshift=8.4*.8cm]
  \draw[done] (0,0) rectangle (3,1);
  \draw[slab] (0,.75) rectangle (3,1);
  \draw[boxed] (0,1) rectangle (3,1.6);
  \draw[done] (0,1.6) rectangle (3,2.2);
  \draw[slab] (0,2.05) rectangle (3,2.2);
  \draw[done] (0,2.2) rectangle (3,3);
  \draw[slab] (0,2.8) rectangle (3,3);
  \draw[path] (-.2,1.6)--(3.2,1.6);
  \node at (1.5,.38) {$A$ processed};
  \node[blueedge] at (1.5,1.3) {$B_1$: box};
  \node at (1.5,1.83) {$B_2$ processed};
  \node at (1.5,2.5) {$C$};
  \node[align=center] at (1.5,-.55) {(3) a path splits $B$;\\ $A$ and $B_2$ are processed};
 \end{scope}
 \begin{scope}[xshift=13.6*.8cm]
  \draw[thick] (0,0)--(0,3);
  \foreach \y in {0,1,1.6,2.2,3}{\draw (-.1,\y)--(.1,\y);}
  \draw[<->,>=Stealth] (.35,0)--node[right,font=\scriptsize] {$b_A$} (.35,1);
  \draw[<->,>=Stealth] (.35,1.6)--node[right,font=\scriptsize] {$b_{B_2}$} (.35,2.2);
  \draw[<->,>=Stealth] (.35,2.2)--node[right,font=\scriptsize] {$b_C$} (.35,3);
  \draw[<->,>=Stealth] (-.4,0)--node[left,font=\scriptsize] {$b_S$} (-.4,3);
  \node[align=center] at (.3,-.55) {(4) disjoint\\ intervals};
 \end{scope}
\end{tikzpicture}
\caption{The descendants of one original horizontal subcorridor $S$ in one
processing order, drawn by their transverse intervals (the length direction
is compressed). (1)--(2) A processing step elsewhere sends projection paths
(red, dashed) along $S$, which split it into strips $A,B,C$ with disjoint
transverse intervals. When $C$ is processed, its thin slab (red, a fraction
$\eps_{\rm box}$ of its thickness $b_C$, on the side away from its neighbors) is
removed, and $C$ has no further descendants. (3) Later $B$ is split again, and
$A$ and $B_2$ are processed, while $B_1$ is never processed and ends as a box.
(4) The processed descendants $A,B_2,C$ have disjoint transverse intervals, so
their thicknesses add up to at most $b_S$, and their thin slabs to at most
$\eps_{\rm box}b_S$, however many steps there are.}
\label{fig:descendants}
\end{figure}
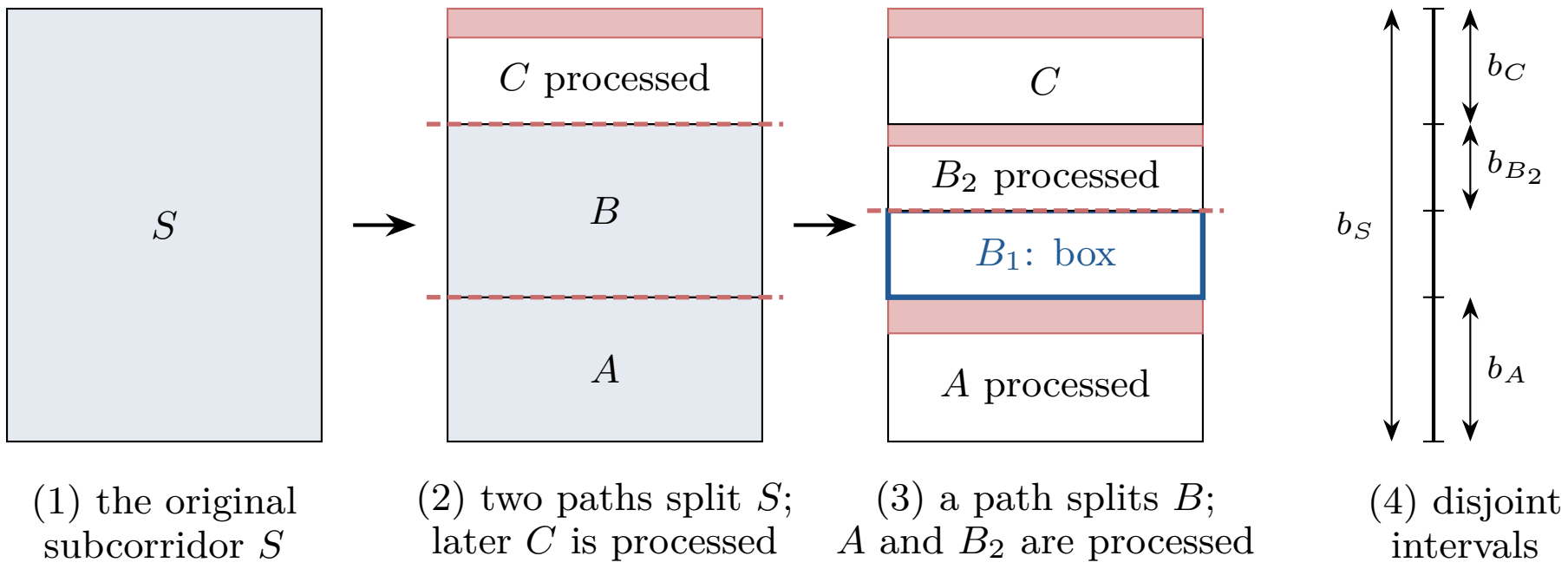

\Cref{fig:descendants} illustrates the lemma.

\begin{proof}
At any moment, call a descendant of $S$ \emph{alive} if it is a subcorridor of
a current corridor, and \emph{dead} if it has been processed. We show that the
alive and dead descendants together always have transverse intervals in that
of $S$, with pairwise disjoint interiors. At the start, $S$ is the only one.
A processing step changes this family in two ways only. The processed
subcorridor goes from alive to dead, which does not change any interval, and
afterwards it has no descendants, since it is not part of any new corridor. An
alive descendant met by the projection paths is replaced by its strips. They
are cut parallel to its longitudinal edges, so their transverse intervals are
subintervals of its own, with disjoint interiors. Both changes preserve the
property. At the end, the dead descendants are exactly $\mathcal Q_S$.
\end{proof}

The second ingredient turns ``a horizontal line meets fewer than $m/\eps_{\rm large}$ non-small items'' into a bound on their total height.

\begin{lemma}[Items in a thin band]
\label{lem:band}
Let $X$ be a set of packed locally horizontal items, all lying in a horizontal
band of height $\lambda$. Then $\sum_{i\in X}h_i\le\frac{m}{\eps_{\rm large}}\lambda$.
The same holds for locally vertical items in a vertical band, with widths
instead of heights.
\end{lemma}

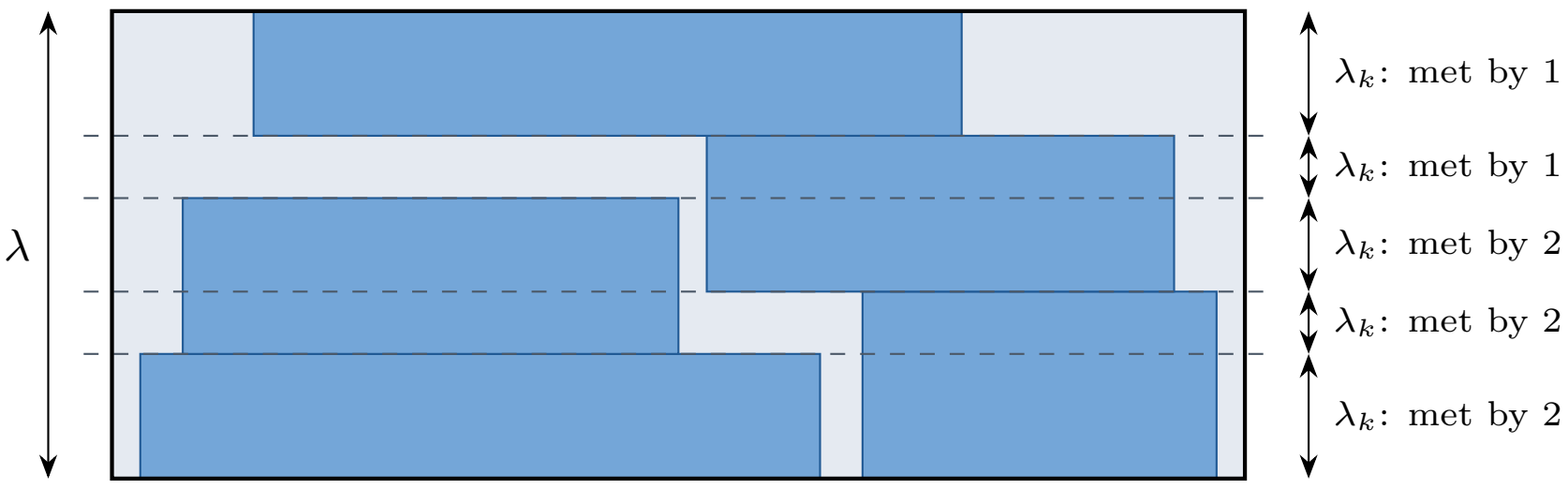
\begin{figure}[htb]
\centering
\begin{tikzpicture}[x=1cm,y=2.2cm,font=\small,
  hor/.style={fill=blueitem,draw=blueedge}]
 \fill[pale] (0,0) rectangle (8,1.5);
 \fill[hor] (0.2,0) rectangle (5.0,0.4);
 \fill[hor] (5.3,0) rectangle (7.8,0.6);
 \fill[hor] (0.5,0.4) rectangle (4.0,0.9);
 \fill[hor] (4.2,0.6) rectangle (7.5,1.1);
 \fill[hor] (1.0,1.1) rectangle (6.0,1.5);
 \foreach \y in {0.4,0.6,0.9,1.1}{\draw[muted,dashed] (-0.2,\y)--(8.2,\y);}
 \draw[thick] (0,0) rectangle (8,1.5);
 \foreach \a/\b/\n in {0/0.4/2, 0.4/0.6/2, 0.6/0.9/2, 0.9/1.1/1, 1.1/1.5/1}{
  \draw[<->,>=Stealth] (8.45,\a)--(8.45,\b);
  \node[anchor=west,font=\scriptsize] at (8.5,{(\a+\b)/2}) {$\lambda_k$:
    met by $\n$};}
 \draw[<->,>=Stealth] (-0.45,0)--node[left] {$\lambda$} (-0.45,1.5);
\end{tikzpicture}
\caption{The top and bottom edges of the items (dashed) cut the band into
elementary bands of heights $\lambda_1,\dots,\lambda_r$. Every item spans some
consecutive elementary bands, and its height is the sum of their heights.
Every elementary band is spanned by fewer than $m/\eps_{\rm large}$ items. Summing the heights of
all items in two ways gives $\sum_ih_i=\sum_k\lambda_k\cdot(\text{number of
items spanning band }k)\le(m/\eps_{\rm large})\,\lambda$.}
\label{fig:band-count}
\end{figure}

\begin{proof}
Sort the $y$-coordinates of the bottom and top edges of the items of $X$,
together with the bottom and top of the band: $y_0<y_1<\dots<y_r$. They cut the
band into $r$ \emph{elementary bands} $(y_{k-1},y_k)$ of heights
$\lambda_k\coloneqq y_k-y_{k-1}$, with $\sum_k\lambda_k=\lambda$
(\Cref{fig:band-count}). No item has an edge strictly inside an elementary
band. So each item either spans an elementary band completely or misses it, and
its height is the sum of the $\lambda_k$ of the bands it spans. All items
spanning band $k$ meet the horizontal line through the middle of that band, so
there are fewer than $m/\eps_{\rm large}$ of them (proof of property~3 of
\Cref{lem:process}). Counting each pair (item, band spanned by it) once per
item and once per band,
\[
 \sum_{i\in X}h_i
 =\sum_{k=1}^r\lambda_k\cdot\#\{i\in X:\ i\text{ spans band }k\}
 \le\frac{m}{\eps_{\rm large}}\sum_{k=1}^r\lambda_k=\frac{m}{\eps_{\rm large}}\lambda.
\]
The vertical case is symmetric.
\end{proof}

\begin{lemma}[Thickness of the thin items]
\label{lem:thickness}
In one order, the thin locally horizontal items satisfy
\[
 \sum_{i\text{ thin, locally horizontal}}h_i\ \le\ \tfrac12\,m\,c_1\,\eps_{\rm box},
\]
and symmetrically for the widths of the thin locally vertical items. Hence, if
$T_H$ and $T_V$ are the locally horizontal and locally vertical items that are
thin in at least one of the two orders, then
\[
 \sum_{i\in T_H}h_i\le m\,c_1\,\eps_{\rm box},\qquad
 \sum_{i\in T_V}w_i\le m\,c_1\,\eps_{\rm box}.
\]
In particular, both are at most $\tau$ if $\eps_{\rm box}\le\tau/(m\,c_1)$.
\end{lemma}

\begin{proof}
\emph{One processed subcorridor.} Let $Q$ be a processed horizontal subcorridor
of thickness $b_Q$. Its thin items are the non-small items in its top slab
(\Cref{lem:process}), a horizontal band of height $\eps_{\rm box}b_Q$. They are
still at their positions in $O^*$, since items move only when their own
subcorridor is processed, so they are packed. By \Cref{lem:band} with
$\lambda=\eps_{\rm box}b_Q$,
\[
 \sum_{i\text{ thin in }Q}h_i\ \le\ \frac{m}{\eps_{\rm large}}\,\eps_{\rm box}\,b_Q.
\]

\emph{All processed subcorridors.} Every processed $Q$ is a descendant of
exactly one original subcorridor $S$. By \Cref{lem:share},
\begin{align*}
 \sum_{i\text{ thin, locally horizontal}}h_i
 &\le\frac{m\,\eps_{\rm box}}{\eps_{\rm large}}\sum_{S\text{ original}}\ \sum_{Q\in\mathcal Q_S}b_Q
 \le\frac{m\,\eps_{\rm box}}{\eps_{\rm large}}\sum_{S\text{ original}}b_S\\
 &\le\frac{m\,\eps_{\rm box}}{\eps_{\rm large}}\cdot c_1\cdot\tfrac12\eps_{\rm large}
 =\tfrac12\,m\,c_1\,\eps_{\rm box},
\end{align*}
using $b_S\le\frac12\eps_{\rm large}$ (property~3 of \Cref{lem:protected-decomp}).
An item of $T_H$ is thin in one of the two orders, so its height is counted in
the bound of that order. Adding the two bounds gives the second claim.
\end{proof}

The bound is linear in $\eps_{\rm box}$, with a constant $m\,c_1$ that does not depend on $\eps_{\rm box}$: $m$ comes from the grid and $c_1$ from the decomposition. So we can first fix $\eps_{\rm cor}$ and $\eps_{\rm large}$, which determine $m$ and $c_1$, and then choose $\eps_{\rm box}\le\tau/(m\,c_1)$ with $1/\eps_{\rm box}\in\mathbb Z$; the numbers of boxes and exceptions are fixed only afterwards, and they may be huge in terms of $\eps_{\rm box}$.

\subsection{The Area of the Deferred Small Items}\label{app:deferred}
Locally small items are not packed into the boxes when they get in the way: they are \emph{deferred}, and at the end they are reinserted into the free cell $C(i)$ they are assigned to by \Cref{lem:grid-assignment}. This works with NFDH if, in every free cell, the deferred items have small total area. In this subsection, we bound that area. The deferred items of one order are of two kinds:
\begin{itemize}
 \item \emph{slab items}: locally small items lying in the top slab of a processed subcorridor (\Cref{lem:process});
 \item \emph{cut items}: locally small items whose interior meets a corridor boundary or a boundary curve (\Cref{lem:protected-decomp}), a slab line (\Cref{lem:process}), or a projection path (\Cref{app:processing}).
\end{itemize}
For slab items, we reuse the disjoint transverse intervals of \Cref{lem:share}. For cut items, we use that every cutting line is a monotone curve, and that locally small items stay close to the curve that cuts them. We cannot count \emph{segments} here: a boundary curve is a staircase with arbitrarily many steps, since its steps follow the items. What helps is that a monotone staircase inside a cell is no longer than a straight path across it.

\paragraph*{Setting.}
Fix one order. Deferred items are never moved: items move only when their subcorridor is processed, and then they are translated into boxes, not deferred. So the deferred items are at their positions in $O^*$, and they are packed. A \emph{cutting curve} is a corridor edge or a boundary curve of \Cref{lem:protected-decomp}, or a slab line or a segment of a projection path drawn in the order. Each cutting curve is a monotone rectilinear curve: a segment, or a staircase as in \Cref{def:private}.

\begin{remark}[Number of cutting curves]
\label{rem:ncut}
The number $N_{\rm cut}$ of cutting curves is bounded by a constant depending
only on $\eps_{\rm cor}$, $\eps_{\rm large}$, $|U|$ and $\eps_{\rm box}$, and not
on $\eps_{\rm small}$. Indeed, each of the at most $c_0$ corridors of
\Cref{lem:protected-decomp} has at most $2n_0+2$ edges and at most $n_0$
boundary curves. Each processing step draws fewer than $1/\eps_{\rm box}$ slab
lines and at most $2/\eps_{\rm box}$ paths of at most $n_0$ segments, and there
are at most $c_0(2/\eps_{\rm box})^{n_0}$ steps (proof of \Cref{lem:orders}).
The new corridors are bounded by path segments and by pieces of the old
boundaries and curves, so they add no further cutting curves.
\end{remark}

The following lemma bounds the area of the region close to a cutting curve inside a cell; its proof does not depend on the number of steps of the curve.

\begin{lemma}[Neighborhood of a monotone curve]
\label{lem:sausage}
Let $\gamma$ be a monotone rectilinear curve, $C$ a cell, $a,b>0$, and
$R\coloneqq[-a,a]\times[-b,b]$. Then the set $(\gamma\oplus R)\cap C$ of points
of $C$ covered by a translate of $R$ centered on $\gamma$ has area at most
\[
 2b\,\bigl(w(C)+2a\bigr)+2a\,\bigl(h(C)+2b\bigr)+4ab .
\]
\end{lemma}

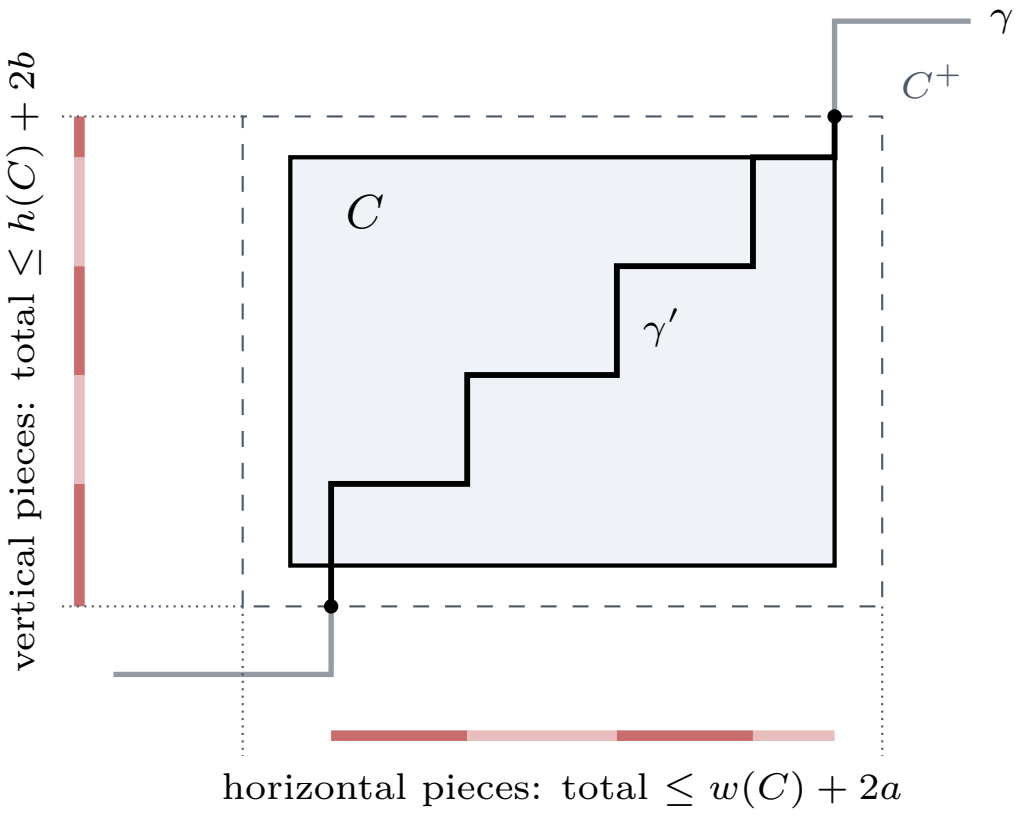
\begin{figure}[!htbp]
\centering
\def\gammaprime{(0.3,-0.3)--(0.3,0.6)--(1.3,0.6)--(1.3,1.4)--(2.4,1.4)
  --(2.4,2.2)--(3.4,2.2)--(3.4,3.0)--(4.0,3.0)--(4.0,3.3)}
\def\sausage{(-0.05,-0.6)--(-0.05,0)--(-0.05,0.9)--(0.95,0.9)--(0.95,1.7)
  --(2.05,1.7)--(2.05,2.5)--(3.05,2.5)--(3.05,3.3)--(3.65,3.3)--(3.65,3.6)
  --(4.35,3.6)--(4.35,3.0)--(4.35,2.7)--(3.75,2.7)--(3.75,1.9)--(2.75,1.9)
  --(2.75,1.1)--(1.65,1.1)--(1.65,0.3)--(0.65,0.3)--(0.65,-0.6)--cycle}
\begin{tikzpicture}[scale=0.9,font=\small,
  plus/.style={muted,dashed},
  gam/.style={black,line width=1.1pt},
  proj/.style={danger,line width=2pt}]
 \begin{scope}
  \fill[pale!60] (0,0) rectangle (4,3);
  \draw[thick] (0,0) rectangle (4,3);
  \draw[plus] (-0.35,-0.3) rectangle (4.35,3.3);
  \draw[muted!60,line width=1pt] (-1.3,-0.8)--(0.3,-0.8)--(0.3,-0.3);
  \draw[muted!60,line width=1pt] (4.0,3.3)--(4.0,4.0)--(5.0,4.0);
  \draw[gam] \gammaprime;
  \fill (0.3,-0.3) circle (1.5pt) (4.0,3.3) circle (1.5pt);
  \foreach \l/\r/\c in {0.3/1.3/danger, 1.3/2.4/danger!45, 2.4/3.4/danger,
    3.4/4.0/danger!45}{\draw[proj,\c] (\l,-1.25)--(\r,-1.25);}
  \draw[muted,densely dotted] (-0.35,-0.3)--(-0.35,-1.4) (4.35,-0.3)--(4.35,-1.4);
  \node[font=\scriptsize,align=center] at (2,-1.65) {horizontal pieces: total
    $\le w(C)+2a$};
  \foreach \l/\r/\c in {-0.3/0.6/danger, 0.6/1.4/danger!45, 1.4/2.2/danger,
    2.2/3.0/danger!45, 3.0/3.3/danger}{\draw[proj,\c] (-1.55,\l)--(-1.55,\r);}
  \draw[muted,densely dotted] (-0.35,-0.3)--(-1.7,-0.3) (-0.35,3.3)--(-1.7,3.3);
  \node[font=\scriptsize,align=center,rotate=90] at (-1.95,1.5) {vertical
    pieces: total $\le h(C)+2b$};
  \node at (0.55,2.6) {$C$};
  \node[muted,font=\scriptsize,anchor=south west] at (4.35,3.3) {$C^+$};
  \node[font=\scriptsize,anchor=west] at (5.0,4.0) {$\gamma$};
  \node[font=\scriptsize,anchor=west] at (2.45,1.75) {$\gamma'$};
  \node[align=center] at (2,-2.35) {(a) only $\gamma'=\gamma\cap C^+$ matters;
    it is\\ one monotone piece, so it never moves back};
 \end{scope}
 \begin{scope}[yshift=-7.0cm]
  \fill[pale!60] (0,0) rectangle (4,3);
  \fill[muted!20] \sausage;
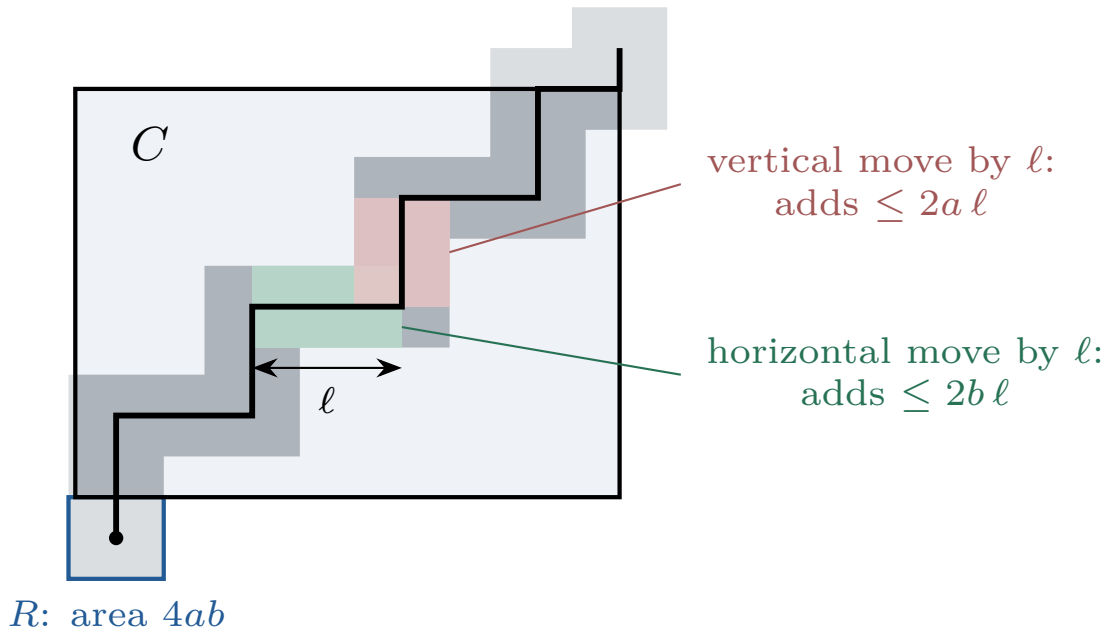
  \begin{scope}
   \clip (0,0) rectangle (4,3);
   \fill[muted!45] \sausage;
  \end{scope}
  \fill[thinitem!70,opacity=.8] (1.3,1.1) rectangle (2.4,1.7);
  \fill[danger!40,opacity=.8] (2.05,1.4) rectangle (2.75,2.2);
  \draw[blueedge,thick] (-0.05,-0.6) rectangle (0.65,0);
  \draw[thick] (0,0) rectangle (4,3);
  \draw[gam] \gammaprime;
  \fill (0.3,-0.3) circle (1.5pt);
  \node[blueedge,font=\scriptsize,anchor=north] at (0.3,-0.62) {$R$: area $4ab$};
  \draw[<->,>=Stealth,thin] (1.3,0.95)--node[below,font=\scriptsize] {$\ell$}
    (2.4,0.95);
  \node[thinedge,font=\scriptsize,align=center,anchor=west] at (4.5,0.9)
    {horizontal move by $\ell$:\\ adds $\le2b\,\ell$};
  \draw[thinedge,thin] (4.45,0.9)--(2.4,1.25);
  \node[danger!80!black,font=\scriptsize,align=center,anchor=west] at (4.5,2.3)
    {vertical move by $\ell$:\\ adds $\le2a\,\ell$};
  \draw[danger!80!black,thin] (4.45,2.3)--(2.75,1.8);
  \node at (0.55,2.6) {$C$};
  \node[align=center] at (2,-2.35) {(b) slide $R$ along $\gamma'$; the dark
    part\\ $(\gamma\oplus R)\cap C$ is what is counted};
 \end{scope}
\end{tikzpicture}
\caption{The proof of \Cref{lem:sausage}. (a) A point of $C$ can only be
reached from points of $\gamma$ inside the enlarged cell $C^+=C\oplus R$
(dashed). The part $\gamma'$ of $\gamma$ inside $C^+$ is a single monotone
staircase. Its horizontal pieces project onto disjoint intervals of the
$x$-range of $C^+$ (red, below), so their total length is at most $w(C)+2a$.
The same holds for the vertical pieces and $h(C)+2b$. (b) Slide the box $R$
along $\gamma'$. It starts with area $4ab$. A horizontal move by $\ell$ sweeps
a new band of height $2b$ (green), and a vertical move by $\ell$ a band of
width $2a$ (red). The number of steps of the staircase never enters, only the
total horizontal and vertical lengths.}
\label{fig:sausage}
\end{figure}

\begin{proof}
Let $C^+\coloneqq C\oplus R$ be the cell enlarged by $a$ on the left and right
and by $b$ at the top and bottom. A point $p\in C$ with $p=q+r$, $q\in\gamma$,
$r\in R$, has $q=p-r\in C^+$, since $R$ is symmetric. So
$(\gamma\oplus R)\cap C\subseteq\gamma'\oplus R$ with
$\gamma'\coloneqq\gamma\cap C^+$.

\emph{$\gamma'$ is one monotone piece.} If $p,q\in\gamma\cap C^+$, the part of
$\gamma$ between them is monotone, hence it stays in the axis-parallel bounding
box of $p$ and $q$, which lies in the rectangle $C^+$. So $\gamma'$ is
connected and monotone. A monotone curve never moves back, so its horizontal
pieces have total length at most the width $w(C)+2a$ of $C^+$, and its vertical
pieces have total length at most $h(C)+2b$.

\emph{Sweeping.} Slide $R$ along $\gamma'$, starting with area $4ab$. Moving it
horizontally by $\ell$ adds at most $2b\,\ell$ new area, and moving it
vertically by $\ell$ adds at most $2a\,\ell$. Summing over the pieces of
$\gamma'$ gives the bound (\Cref{fig:sausage}).
\end{proof}

\begin{lemma}[Area of the deferred small items]
\label{lem:deferred-area}
Assume $c_1\eps_{\rm box}\le1$ and $\eps_{\rm small}\le\frac1{48}$. Fix one
order. For every free cell $C$, the deferred locally small items $i$ with
$C(i)=C$ have total area at most
\[
 \bigl(12\,\eps_{\rm large}+36\,N_{\rm cut}\,\eps_{\rm small}\bigr)\area(C).
\]
\end{lemma}

\Cref{fig:deferred-area} shows the two kinds of regions used in the proof.

\begin{figure}[htb]
\centering
\begin{tikzpicture}[scale=.8,font=\footnotesize,
  band/.style={fill=orangeitem!35},
  strip/.style={fill=pale,draw=muted},
  slab/.style={fill=danger!55},
  sm/.style={fill=white,draw=black},
  smcut/.style={fill=danger!65,draw=black}]
 \begin{scope}
  \fill[band] (0,0) rectangle (4.5,0.3) (0,3.2) rectangle (4.5,3.5)
    (0,0.3) rectangle (0.35,3.2) (4.15,0.3) rectangle (4.5,3.2);
  \draw[strip] (-0.4,1.2) rectangle (4.9,1.65);
  \draw[muted,densely dashed] (-0.4,1.42)--(4.9,1.42);
  \fill[slab] (-0.4,1.36) rectangle (4.9,1.42);
  \fill[slab] (-0.4,1.59) rectangle (4.9,1.65);
  \draw[strip] (-0.4,3.32) rectangle (4.9,3.72);
  \fill[slab] (-0.4,3.32) rectangle (4.9,3.38);
  \draw[strip] (2.9,-0.4) rectangle (3.3,3.9);
  \fill[slab] (2.9,-0.4) rectangle (2.96,3.9);
  \draw[thick] (0,0) rectangle (4.5,3.5);
  \node at (1.4,2.5) {$C$};
  \node[anchor=west,font=\scriptsize] at (4.95,1.42) {$S$};
  \node[anchor=west,font=\scriptsize] at (4.95,3.52) {$S'$};
  \draw[<->,>=Stealth] (-0.65,3.2)--node[left,font=\scriptsize]
    {$\frac12\eps_{\rm large}h(C)$} (-0.65,3.5);
  \node[align=center] at (2.25,-0.95) {(a) thin slabs: inside the row,\\
    or in one of the four edge bands};
 \end{scope}
 \begin{scope}[xshift=6.4cm]
  \fill[pale!45] (0,0) rectangle (4.5,3.5);
  \fill[muted!25] (0.12,0.05)--(0.12,0.35)--(1.02,0.35)--(1.02,1.15)
    --(2.02,1.15)--(2.02,2.05)--(3.22,2.05)--(3.22,2.95)--(4.02,2.95)
    --(4.02,3.45)--(4.38,3.45)--(4.38,2.65)--(3.58,2.65)--(3.58,1.75)
    --(2.38,1.75)--(2.38,0.85)--(1.38,0.85)--(1.38,0.05)--cycle;
  \fill[smcut] (1.1,0.5) rectangle (1.32,0.68);
  \fill[smcut] (2.6,1.82) rectangle (2.82,2.0);
  \fill[smcut] (3.3,2.3) rectangle (3.5,2.45);
  \fill[sm] (0.5,1.6) rectangle (0.72,1.78);
  \fill[sm] (3.6,0.7) rectangle (3.82,0.88);
  \fill[sm] (1.6,2.6) rectangle (1.82,2.78);
  \draw[black,line width=1pt] (0.3,0.2)--(1.2,0.2)--(1.2,1.0)--(2.2,1.0)
    --(2.2,1.9)--(3.4,1.9)--(3.4,2.8)--(4.2,2.8)--(4.2,3.3);
  \fill (1.7,1.0) circle (1.2pt);
  \draw[blueedge,thick,densely dashed] (1.52,0.85) rectangle (1.88,1.15);
  \node[blueedge,font=\scriptsize,anchor=north] at (1.7,0.83) {$R$};
  \node[anchor=east,font=\scriptsize] at (3.98,3.2) {$\gamma$};
  \draw[thick] (0,0) rectangle (4.5,3.5);
  \node at (0.45,3.1) {$C$};
  \node[align=center] at (2.25,-0.95) {(b) items cut by $\gamma$ lie in
    $\gamma\oplus R$,\\ a thin sausage along $\gamma$};
 \end{scope}
\end{tikzpicture}
\caption{The deferred locally small items assigned to a free cell $C$ lie in
two kinds of thin regions (thicknesses exaggerated). (a) Thin slabs (red). The
processed descendants of a horizontal subcorridor $S$ whose transverse
interval lies inside the row of $C$ have disjoint transverse intervals, so
their thin slabs have total height at most $\eps_{\rm box}b_S$. A subcorridor
$S'$ crossing the top of the row meets $C$ only in the top edge band (orange),
of height $\frac12\eps_{\rm large}h(C)$; the same holds for every such
subcorridor, so all of them together use only the four edge bands. (b) An item
cut by a monotone curve $\gamma$ lies within one item size of a point of
$\gamma$, so inside $\gamma\oplus R$, where $R$ is a box of width
$4\eps_{\rm small}w(C)$ and height $4\eps_{\rm small}h(C)$. Since $\gamma$ is
monotone, its horizontal pieces have total length about $w(C)$ and its
vertical pieces about $h(C)$, so this region has area about
$8\eps_{\rm small}\area(C)$, however many steps $\gamma$ has.}
\label{fig:deferred-area}
\end{figure}

\begin{proof}
The deferred items are locally $\eps_{\rm small}$-small and packed, so by
\Cref{lem:grid-assignment}, each of them satisfies $\area(i)\le4\area(i\cap C)$,
$w_i\le2\eps_{\rm small}w(C)$ and $h_i\le2\eps_{\rm small}h(C)$, and the sets
$i\cap C$ have pairwise disjoint interiors. Hence it suffices to find a region
$Y_C\subseteq C$ that contains $i\cap C$ for every such item, with
$\area(Y_C)\le(3\eps_{\rm large}+9N_{\rm cut}\eps_{\rm small})\area(C)$. Only
the part $i\cap C$ has to lie in $Y_C$: an item assigned to $C$ may stick out
of $C$, and the part outside $C$ is paid for by the factor~$4$. Let $Y_C$ be
the union of the thin slabs inside $C$ and of the sets $(\gamma\oplus R_C)\cap
C$ over all cutting curves $\gamma$, where $R_C\coloneqq[-a,a]\times[-b,b]$
with $a\coloneqq2\eps_{\rm small}w(C)$ and $b\coloneqq2\eps_{\rm small}h(C)$.

\emph{The items lie in $Y_C$.} A slab item lies in a thin slab. A cut item $i$
contains a point $q$ of some cutting curve $\gamma$, and every point of $i$
differs from $q$ by at most $w_i\le a$ horizontally and by at most $h_i\le b$
vertically. So $i\subseteq\gamma\oplus R_C$.

\emph{Thin slabs.} We first note a consequence of property~3 of
\Cref{lem:protected-decomp}. Let $S$ be an original horizontal subcorridor
with transverse interval $I_S$, and let $r$ be a row whose interior meets
$I_S$. Then $S$ meets some cell $C'$ of $r$ with positive area, and
$|I_S\cap r|=h(S\cap C')\le\frac12\eps_{\rm large}h(r)$. In particular, $I_S$
does not contain the whole row. Now let $r$ be the row of $C$. The thin slab of
a processed descendant $Q$ of $S$ is a horizontal band whose $y$-interval, of
length $\eps_{\rm box}b_Q$, lies in $I_Q\subseteq I_S$ (\Cref{lem:share}).
There are two cases.
\begin{itemize}
 \item $I_S\subseteq r$. Then the slabs of all processed descendants of $S$
 meet $C$ in area at most
 $w(C)\,\eps_{\rm box}\sum_Qb_Q\le w(C)\,\eps_{\rm box}\,b_S
 \le\frac12\eps_{\rm box}\eps_{\rm large}\area(C)$, by \Cref{lem:share} and
 $b_S=|I_S\cap r|$.
 \item $I_S$ contains the top line $y=y_k$ of $r$ in its interior; the bottom
 line is symmetric. Then $I_S=[y',y'']$ with $y'<y_k<y''$, and $y'$ lies
 inside $r$, since $I_S$ does not contain the whole row. So the part of $S$ in
 the row $r$ has height $y_k-y'=|I_S\cap r|\le\frac12\eps_{\rm large}h(C)$.
 Every slab of a descendant of $S$ has its $y$-interval inside $I_S$, so,
 inside $C$, it lies in the \emph{top band}
 $[y_k-\frac12\eps_{\rm large}h(C),\,y_k]$ of $C$. Here, $b_S$ may be large
 compared with $h(C)$, since most of $S$ may lie in the row above. So we do not
 bound the slabs by their thickness, but only use where they lie: the slabs of
 all such $S$ together lie in the same top band, of area
 $\frac12\eps_{\rm large}\area(C)$.
\end{itemize}
If the interior of $r$ does not meet $I_S$, the slabs of $S$ do not meet $C$
with positive area. Summing the first case over the at most $c_1$ original
subcorridors and adding the top and bottom bands, the horizontal slabs use area
at most $(\frac12c_1\eps_{\rm box}\eps_{\rm large}+\eps_{\rm large})\area(C)$
in $C$. With the vertical slabs, and since $c_1\eps_{\rm box}\le1$, the thin
slabs use area at most $3\eps_{\rm large}\area(C)$.

\emph{Cutting curves.} By \Cref{lem:sausage}, each cutting curve $\gamma$
contributes at most
\[
 2b\,w(C)+2a\,h(C)+12ab
 =\bigl(8\eps_{\rm small}+48\eps_{\rm small}^2\bigr)\area(C)
 \le9\eps_{\rm small}\area(C),
\]
using $\eps_{\rm small}\le\frac1{48}$. Summing over the $N_{\rm cut}$ cutting
curves gives at most $9N_{\rm cut}\eps_{\rm small}\area(C)$.
\end{proof}

The two terms of the bound are made small in different ways. The slab term $12\eps_{\rm large}$ is small because $\eps_{\rm large}\le\kappa^3/64$ (\Cref{app:corridor-classes}); its assumption $c_1\eps_{\rm box}\le1$ follows from the choice $\eps_{\rm box}\le\tau/(m\,c_1)$ of \Cref{lem:thickness}, since $\tau\le1$. The cut term $36N_{\rm cut}\eps_{\rm small}$ is small because $\eps_{\rm small}$ is chosen after $N_{\rm cut}$ is known: $N_{\rm cut}$ depends only on $\eps_{\rm cor}$, $\eps_{\rm large}$, $|U|$ and $\eps_{\rm box}$, so the requirement that $\eps_{\rm small}$ is small compared with $1/N_{\rm cut}$ is of the form ``$\eps_{\rm small}$ is small enough in terms of $\eps_{\rm large}$'', and it is built into the function $g$ of \Cref{app:corridor-classes}. The bound is relative to the area of each free cell, so narrow or flat cells are not disadvantaged.

\subsection{From Boxes to Containers}\label{app:boxes-containers}
The processing orders pack almost all non-small items into constantly many boxes, but inside a box the items may be arranged arbitrarily, whereas we need containers. Moreover, the deferred locally small items have to be put back into the free cells they are assigned to, and the boxes may cover these cells completely. Both problems are solved by one operation: deleting a cheap strip (\Cref{lem:cheap-strip}) and applying resource augmentation (\Cref{lem:augmentation-rounding}) restructures each box into containers, and in addition leaves an empty strip in it. The empty strips are the room for the deferred items.

For $s\in(0,r_{\rm RA}]$, let $N(s)$ denote the number of containers given by \Cref{lem:augmentation-rounding}; it is a constant depending only on $s$.

\begin{lemma}[Structuring a rectangle]
\label{lem:structure}
Let $X$ be a set of items packed in a $u\times v$ rectangle with $h_i\le\beta v$
for all $i\in X$, and let $0<2\alpha\le\varphi<1$ with $\alpha\le r_{\rm RA}$.
Then there is a subset $X'\subseteq X$ with
\[
 p(X')\ge\Bigl(1-\frac{\varphi+\beta}{1-\varphi}-C_{\rm RA}\,\alpha\Bigr)p(X)
\]
and a container packing of $X'$ with at most $N(\alpha)$ containers inside a
$u\times(1-\varphi/2)v$ rectangle, whose area containers have smallness at most
$\alpha$. The same holds with the roles of widths and heights exchanged.
\end{lemma}

\begin{proof}
By \Cref{lem:cheap-strip}, after deleting items of profit at most
$\frac{\varphi+\beta}{1-\varphi}p(X)$, the remaining items fit in a
$u\times(1-\varphi)v$ rectangle. Apply \Cref{lem:augmentation-rounding} with
$s=\alpha$ to this packing. It loses at most a $C_{\rm RA}\alpha$ fraction of
the remaining profit, so the kept set $X'$ satisfies
\[
 p(X')\ge(1-C_{\rm RA}\alpha)\Bigl(1-\frac{\varphi+\beta}{1-\varphi}\Bigr)p(X)
 \ge\Bigl(1-\frac{\varphi+\beta}{1-\varphi}-C_{\rm RA}\,\alpha\Bigr)p(X),
\]
since $(1-a)(1-b)\ge1-a-b$ for $a,b\ge0$. It produces at most $N(\alpha)$
containers, with area containers of smallness at most $\alpha$, inside a
rectangle of height
\[
 (1-\varphi)(1+\alpha)v\le(1-\varphi)(1+\tfrac\varphi2)v
 =\bigl(1-\tfrac\varphi2-\tfrac{\varphi^2}2\bigr)v
 \le(1-\tfrac\varphi2)v.
\]
\end{proof}

\paragraph*{Setting.}
Fix one order, its boxes, and its boxed items, translated as in \Cref{lem:process}. A box $B$ is \emph{horizontal} if it comes from a horizontal subcorridor, either as a box $B_{j+1}$ of \Cref{lem:process} or as a final single subcorridor. Then its items are locally horizontal or locally small. Its \emph{thickness} $b_B$ is its height, and its transverse interval $I_B$ is its $y$-interval. Vertical boxes are symmetric. We fix
\[
 \varphi\coloneqq\beta\coloneqq\frac{\kappa}{10},\qquad
 \alpha\coloneqq\min\Bigl\{\frac{\kappa}{40\,C_{\rm RA}},\,r_{\rm RA}\Bigr\}.
\]
These are the parameters of \Cref{lem:structure}, which we apply to each box. The parameter $\beta$ is the tallness threshold of \Cref{lem:cheap-strip}: items of a box of thickness $b_B$ that are taller than $\beta b_B$ are removed first, as \emph{tall} items. The parameter $\varphi$ is the fraction of the thickness freed by deleting the strip, and $\alpha$ is the augmentation, with $2\alpha\le\kappa/20<\varphi$, as $C_{\rm RA}\ge 1$ by \Cref{lem:augmentation-rounding}. All three depend only on $\kappa$ and the absolute constants of \Cref{lem:augmentation-rounding}.

\begin{remark}[Boxes are thin in every cell]
\label{rem:box-thin}
Let $B$ be a horizontal box. Then there are an original subcorridor $S$ and a
descendant $Q$ of $S$ such that either $Q$ is processed and $B$ is one of its
boxes $B_{j+1}\subseteq P(Q)$, or $Q$ is never processed and ends as the box
$B=Q$. In both cases, $I_B\subseteq I_Q\subseteq I_S$; the second inclusion
holds for every descendant of $S$, processed or not, as shown in the proof of
\Cref{lem:share}. Let $r$ be a row whose interior meets $I_B$. Then it also meets
$I_S$, so $|I_B\cap r|\le|I_S\cap r|\le\frac12\eps_{\rm large}h(r)$, as in the
proof of \Cref{lem:deferred-area}. Hence $B$ either has $I_B$ inside such a row,
or it crosses one of the row's lines and meets the row only in the band of
height $\frac12\eps_{\rm large}h(r)$ along that line. Vertical boxes are
symmetric, with columns instead of rows.
\end{remark}

\begin{lemma}[Converting one box]
\label{lem:convert}
Let $B$ be a horizontal box of thickness $b_B$, and let $X_B$ be its items.
\begin{enumerate}
 \item Fewer than $m/(\beta\eps_{\rm large})$ non-small items of $X_B$ have
 height larger than $\beta b_B$.
 \item Let $X'_B$ be the items of $X_B$ of height at most $\beta b_B$. There are
 a set $Y_B\subseteq X'_B$ with $p(Y_B)\ge(1-\frac\kappa4)\,p(X'_B)$ and a
 container packing of $Y_B$ with at most $N(\alpha)$ containers inside $B$,
 leaving the strip of height $\frac\varphi2b_B$ at the top of $B$ empty. Its
 area containers have smallness at most $\alpha\le\frac\kappa4$.
\end{enumerate}
The same holds for vertical boxes, with widths in place of heights.
\end{lemma}

\begin{proof}
\emph{Property~1.} An item of $X_B$ was translated at most once, by
\Cref{lem:process}, when its subcorridor was processed, and this translation is
vertical; if $B$ is a subcorridor that was never processed, its items were not
translated at all. So the $x$-intervals of the items of $X_B$, and hence their
stretched widths, are those in $O^*$. Every non-small
item of $X_B$ has stretched width larger than $\eps_{\rm large}/m$ (proof of
\Cref{lem:protected-decomp}). Since $X_B$ is packed, a horizontal line meets the
interiors of fewer than $m/\eps_{\rm large}$ of them, as in the proof of
property~3 of \Cref{lem:process}. This is all that the proof of \Cref{lem:band}
uses, so, with the band $B$ of height $b_B$, it gives $\sum h_i\le\frac{m}{\eps_{\rm
large}}b_B$ over the non-small items of $X_B$. Let $n_B$ be the number of non-small
items of $X_B$ of height larger than $\beta b_B$. If $n_B\ge1$, then
\[
 n_B\,\beta b_B<\sum_{\substack{i\in X_B\text{ non-small},\\ h_i>\beta b_B}}h_i
 \le\sum_{i\in X_B\text{ non-small}}h_i\le\frac{m}{\eps_{\rm large}}\,b_B,
\]
so $n_B<m/(\beta\eps_{\rm large})$; if $n_B=0$, there is nothing to show.

\emph{Property~2.} Apply \Cref{lem:structure} to $X'_B$ in the $w(B)\times b_B$
rectangle $B$. The profit loss is at most
\[
 \frac{\varphi+\beta}{1-\varphi}+C_{\rm RA}\alpha
 \le\kappa\Bigl(\frac1{5(1-\kappa/10)}+\frac1{40}\Bigr)
 \le\kappa\Bigl(\frac{800}{3999}+\frac1{40}\Bigr)<\frac\kappa4,
\]
since $\kappa<1/400$ gives $1-\kappa/10>3999/4000$, and
$\frac{800}{3999}<\frac9{40}$. The containers lie in a $w(B)\times(1-\frac\varphi2)b_B$
rectangle, which we place at the bottom of $B$.
\end{proof}

The tall non-small items of property~1 become \emph{exceptions}. The tall locally small items are deferred; we call them \emph{conversion-deferred}.

\begin{lemma}[Area of the conversion-deferred items]
\label{lem:conv-deferred}
Let $N_{\rm sub}$ be the number of subcorridors that are processed in the order
or end as a box. For every free cell $C$, the conversion-deferred items $i$ with
$C(i)=C$ have total area at most
\[
 \frac{8N_{\rm sub}\,\eps_{\rm small}}{\beta\,\eps_{\rm box}}\,\area(C)
 =\frac{80N_{\rm sub}\,\eps_{\rm small}}{\kappa\,\eps_{\rm box}}\,\area(C).
\]
\end{lemma}

\begin{proof}
We count at the positions in $O^*$, where the items are packed. Let $i$ be a
conversion-deferred item with $C(i)=C$, say in a horizontal box $B$ of
thickness $b_B$. In $O^*$,
the item $i$ lies in the private region of a horizontal subcorridor $Q$ of
thickness $b_Q$ that was either processed, and then $b_B=\eps_{\rm box}b_Q$, or
became the box itself, and then $b_B=b_Q$. In both cases, $b_Q\le b_B/\eps_{\rm
box}$. Since $i$ is tall and locally small, \Cref{lem:grid-assignment} gives
\[
 b_Q\le\frac{b_B}{\eps_{\rm box}}<\frac{h_i}{\beta\,\eps_{\rm box}}
 \le\frac{2\eps_{\rm small}\,h(C)}{\beta\,\eps_{\rm box}} .
\]
So $i\cap C\subseteq Q\cap C$, a set of area at most $w(C)\,b_Q<\frac{2\eps_{\rm
small}}{\beta\eps_{\rm box}}\area(C)$. For vertical boxes, the same argument
with widths gives the same bound. Let $\mathcal P_C$ be the set of subcorridors
$Q$, of both orientations, that are processed or end as a box and whose private
region contains, in $O^*$, a conversion-deferred item $i$ with $C(i)=C$. There
are at most $N_{\rm sub}$ of them, and the union $Y'_C$ of the sets $Q\cap C$,
$Q\in\mathcal P_C$, contains $i\cap C$ for every conversion-deferred item $i$
with $C(i)=C$. By the bound above, $\area(Y'_C)\le N_{\rm
sub}\frac{2\eps_{\rm small}}{\beta\eps_{\rm box}}\area(C)$.
As in the proof of \Cref{lem:deferred-area}, \Cref{lem:grid-assignment} gives
the factor~$4$.
\end{proof}

So the conversion-deferred items may be many, but their subcorridors are extremely thin relative to the cell, and the bound tends to $0$ with $\eps_{\rm small}$.

\begin{lemma}[Room in a free cell]
\label{lem:room}
Let $\mathcal R$ be the union of all containers of \Cref{lem:convert}, over all
boxes. Then every free cell $C$ satisfies
$\area(\mathcal R\cap C)\le(1-\frac\varphi4)\area(C)$.
\end{lemma}

\begin{proof}
The boxes are pairwise interior-disjoint. Let $B$ be a horizontal box. If $I_B$
lies in the row of $C$, then $B\cap C$ is a rectangle of full height $b_B$, and
the containers of $B$ avoid its top strip of height $\frac\varphi2b_B$, so they
cover at most $(1-\frac\varphi2)\area(B\cap C)$. Otherwise, by
\Cref{rem:box-thin}, $B\cap C$ lies in the top or the bottom band of $C$, of
height $\frac12\eps_{\rm large}h(C)$. Vertical boxes are symmetric, with the
left and right bands. The four bands have total area at most $2\eps_{\rm
large}\area(C)$. Hence
\[
 \area(\mathcal R\cap C)\le(1-\tfrac\varphi2)\area(C)+2\eps_{\rm large}\area(C)
 \le(1-\tfrac\varphi4)\area(C),
\]
since $2\eps_{\rm large}\le\kappa^3/32\le\kappa/40=\varphi/4$.
\end{proof}

\begin{lemma}[Reinsertion into free tiles]
\label{lem:tiles}
Let $N_{\rm cont}$ be an upper bound on the number of containers of
\Cref{lem:convert}, over all boxes, and let
$k_{\rm tile}\coloneqq\lceil320N_{\rm cont}/\kappa\rceil$. Assume
that $\eps_{\rm small}\le\kappa/(8k_{\rm tile})$, and that for every free cell
$C$, the deferred items $i$ with $C(i)=C$ have total area at most
$\frac\kappa{200}\area(C)$. Then all deferred items can be packed, each into its
own cell $C(i)$, into area containers of smallness $\frac\kappa4$. These
containers are pairwise interior-disjoint and interior-disjoint from $\mathcal
R$, and there are at most $k_{\rm tile}^2$ of them per cell.
\end{lemma}

\begin{proof}
Divide $C$ into $k_{\rm tile}\times k_{\rm tile}$ equal \emph{tiles} of size
$\frac{w(C)}{k_{\rm tile}}\times\frac{h(C)}{k_{\rm tile}}$, and call a tile
\emph{free} if it is interior-disjoint from $\mathcal R$. A tile that is not
free either lies in a container, or its interior meets the boundary of a
container. A horizontal or vertical segment meets the interiors of at most
$k_{\rm tile}$ tiles, so the boundary of one container meets at most $4k_{\rm
tile}$ tiles, and there are at most $N_{\rm cont}$ containers. With
\Cref{lem:room}, the free tiles have total area at least
\[
 \Bigl(\frac\varphi4-N_{\rm cont}\cdot\frac{4k_{\rm tile}}{k_{\rm tile}^2}\Bigr)\area(C)
 \ge\frac\varphi8\area(C)=\frac{\kappa}{80}\area(C),
\]
by the choice of $k_{\rm tile}$.

Every deferred item $i$ with $C(i)=C$ satisfies $w_i\le2\eps_{\rm
small}w(C)\le\frac\kappa4\cdot\frac{w(C)}{k_{\rm tile}}$, and similarly for the
height (\Cref{lem:grid-assignment}). So it is $\frac\kappa4$-small for a tile,
and its area is at most a $\frac{\kappa^2}{16}$ fraction of the area of a tile.
We assign the deferred items with $C(i)=C$ to the free tiles greedily. Go through
the free tiles one after the other, and assign items to the current tile $t$ as
long as the total area of the items assigned to $t$ stays at most
$(1-\frac\kappa2)\area(t)$; when the next item would exceed this bound, move on
to the next free tile. When we move on from a tile $t$, the items assigned to
$t$ have total area larger than $(1-\frac\kappa2-\frac{\kappa^2}{16})\area(t)
\ge\frac12\area(t)$, since the item that did not fit has area at most
$\frac{\kappa^2}{16}\area(t)$. If some item remained unassigned after the last
free tile, the assigned items would have total area larger than half the total
area of the free tiles, i.e., larger than
$\frac12\cdot\frac\kappa{80}\area(C)>\frac\kappa{200}\area(C)$, contradicting
the assumption. So all deferred items with $C(i)=C$ are assigned. The items
assigned to a tile $t$ are $\frac\kappa4$-small for $t$ and have total area at
most $(1-2\cdot\frac\kappa4)\area(t)$, so \Cref{lem:container-fit} packs them
into $t$ as an area container of smallness $\frac\kappa4$.
\end{proof}

\begin{lemma}[Container packing of one order]
\label{lem:one-order}
Fix one order, and assume that $c_1\eps_{\rm box}\le1$,
$\eps_{\rm small}\le\min\{\frac1{48},\frac\kappa{8k_{\rm tile}}\}$ with
$k_{\rm tile}$ as in \Cref{lem:tiles}, and
\[
 36N_{\rm cut}\,\eps_{\rm small}+\frac{80N_{\rm sub}\,\eps_{\rm small}}{\kappa\,\eps_{\rm box}}\le\frac\kappa{400}.
\]
Then the following form a container packing: the protected items, each in a
singleton container at its position; the sets $Y_B$ of \Cref{lem:convert}, in
their containers; and all deferred locally small items, in the tiles of
\Cref{lem:tiles}. Compared with all items of the round, it misses only:
\begin{itemize}
 \item the deleted items $M_j$ (\Cref{app:corridor-classes}) and $Z$
 (\Cref{lem:protected-decomp});
 \item the items marked thin in this order;
 \item the exceptions: $E_{\rm big}$, $E_{\rm cross}$, the non-small items cut by
 a slab line or a projection path, and the tall non-small items of
 \Cref{lem:convert}; there are at most a constant number of them, depending only
 on $\eps_{\rm cor}$, $\eps_{\rm large}$, $|U|$, $\eps_{\rm box}$ and $\kappa$;
 \item the \emph{conversion losses}: in every box $B$, the items of $X'_B\setminus
 Y_B$ of \Cref{lem:convert}, i.e., the items deleted with the cheap strip and the
 items dropped by resource augmentation. Their total profit, over all boxes, is
 at most $\frac\kappa4$ times the profit of the boxed items.
\end{itemize}
The number of containers is at most $N_{\rm box}N(\alpha)+m^2k_{\rm tile}^2+|U|$,
where $N_{\rm box}$ is the number of boxes; this is a constant depending only on
$\eps_{\rm cor}$, $\eps_{\rm large}$, $|U|$, $\eps_{\rm box}$ and $\kappa$, and
not on $\eps_{\rm small}$.
\end{lemma}

\begin{proof}
\emph{Deferred area.} Consider a free cell $C$ and the deferred items of
\Cref{app:protected-decomp,app:processing,app:orders}. By \Cref{lem:deferred-area},
which uses $c_1\eps_{\rm box}\le1$ and $\eps_{\rm small}\le\frac1{48}$, they have
area at most $(12\eps_{\rm large}+36N_{\rm cut}\eps_{\rm small})\area(C)$. The
conversion-deferred ones have area at most $\frac{80N_{\rm sub}\eps_{\rm
small}}{\kappa\eps_{\rm box}}\area(C)$ (\Cref{lem:conv-deferred}). Since
$\eps_{\rm large}\le\kappa^3/64$ and $\kappa<1/400$, we have $12\eps_{\rm
large}\le\kappa/400$. With the last assumption, the total is at most
$\frac\kappa{200}\area(C)$. So \Cref{lem:tiles} applies.

\emph{Disjointness.} The containers of \Cref{lem:convert} lie in their boxes,
which are pairwise interior-disjoint and avoid the protected items (property~1
of \Cref{lem:orders}). The tiles lie in free cells, which avoid the protected
items. They avoid $\mathcal R$, and tiles of different cells are
interior-disjoint.

\emph{What is missing.} By properties~1 and~2 of \Cref{lem:orders}, every item of
the round is protected, deleted, thin, an exception, boxed, or deferred. All
deferred items are reinserted. Of the boxed items, only the tall non-small ones
and the loss of property~2 of \Cref{lem:convert} are missing. Summed over the
disjoint boxes, this loss is at most $\frac\kappa4$ times the profit of the boxed
items. The number of exceptions is bounded by property~3 of \Cref{lem:orders}
and property~1 of \Cref{lem:convert}. There are at most $N_{\rm box}N(\alpha)$
containers from the boxes, where $N_{\rm box}$ is the number of boxes, at most
$m^2k_{\rm tile}^2$ tiles, and $|U|$ singletons. Here, $N_{\rm box}$ depends
only on $\eps_{\rm cor}$, $\eps_{\rm large}$, $|U|$ and $\eps_{\rm box}$
(property~3 of \Cref{lem:orders}), $N(\alpha)$ only on $\kappa$, since
$\alpha=\min\{\kappa/(40C_{\rm RA}),r_{\rm RA}\}$ and $N(\alpha)$ is the number of
containers of \Cref{lem:augmentation-rounding} for $s=\alpha$, $k_{\rm tile}$
only on $N_{\rm cont}\le N(\alpha)N_{\rm box}$ and $\kappa$, and $m\le2|U|+1$.
\end{proof}

The order of the parameter choices matters again: $\varphi$, $\beta$, $\alpha$ and $N(\alpha)$ depend only on $\kappa$; then $\eps_{\rm large}$ and $\eps_{\rm box}$ determine $N_{\rm box}$, $N_{\rm sub}$, $N_{\rm cut}$, $N_{\rm cont}$ and $k_{\rm tile}$; and only then is $\eps_{\rm small}$ chosen, small enough for the assumptions of \Cref{lem:one-order}. These assumptions are requirements of the form ``$\eps_{\rm small}$ is small enough in terms of $\eps_{\rm large}$'', so they are built into the function $g$. The empty strips are what makes the reinsertion work: without them, a free cell could be completely covered by containers, with no room for the deferred items.

\subsection{Choosing the Parameters}\label{app:corridor-parameters}
The previous subsections imposed conditions on the parameters, and several of them were postponed with the words ``built into $g$''. Each parameter may depend only on parameters chosen before it. The delicate one is $\eps_{\rm small}$: it has to be small compared with quantities that depend on $\eps_{\rm large}$, on $\eps_{\rm box}$, and on the protected set, and yet it is produced together with $\eps_{\rm large}$ by \Cref{lem:weighted-gap}. We collect all conditions and show that one order of choices satisfies all of them.

\begin{center}
\renewcommand{\arraystretch}{1.25}
\begin{tabular}{lll}
 & condition & used in \\\hline
 (C1) & $\eps_{\rm large}\le d/2$ & \Cref{lem:orders} (long items are never thin) \\
 (C2) & $\eps_{\rm large}\le\kappa^3/64$ & \Cref{lem:deferred-area,lem:room,lem:one-order} \\
 (C3) & $1/\eps_{\rm box}\in\mathbb Z$, $\eps_{\rm box}\le\frac12$ & \Cref{lem:process} \\
 (C4) & $\eps_{\rm box}\le\tau/(m\,c_1)$ & \Cref{lem:thickness} \\
 (C5) & $c_1\eps_{\rm box}\le1$ & \Cref{lem:deferred-area,lem:one-order} \\
 (C6) & $\eps_{\rm small}\le\frac1{48}$ & \Cref{lem:deferred-area} \\
 (C7) & $\eps_{\rm small}\le\frac\kappa{8k_{\rm tile}}$ & \Cref{lem:tiles} \\
 (C8) & $36N_{\rm cut}\eps_{\rm small}+\frac{80N_{\rm sub}\eps_{\rm
 small}}{\kappa\eps_{\rm box}}\le\frac\kappa{400}$ & \Cref{lem:one-order} \\
 (C9) & $\eps_{\rm small}<\eps_{\rm large}$ & \Cref{app:corridor-classes} \\
\end{tabular}
\end{center}
In addition, three parameters only control profit losses: the accuracy $\eps_{\rm cor}$ of \Cref{lem:protected-decomp}, the number $k_{\rm gap}$ of candidate gaps, and the threshold $\theta$ of the protection loop. Write $c_Z\ge1$ for an absolute constant with $p(Z)\le c_Z\,\eps_{\rm cor}\,p(N)$ in property~1 of \Cref{lem:protected-decomp}; it exists since that property is an $O(\cdot)$ bound, and enlarging it keeps the bound valid. Like $C_{\rm RA}$ and $r_{\rm RA}$ (\Cref{rem:augmentation}), $c_Z$ is an absolute constant, and we do not list it among the quantities that a bound depends on. Recall that $\kappa<1/400$ and $\tau\le1$ (\Cref{sec:witness}).

\begin{definition}[Parameter choice]
\label{def:params}
The parameters of the corridor construction are chosen as follows.
\begin{enumerate}
 \item \emph{Fixed:} $\kappa$, $\tau$ and $d$, as in \Cref{sec:witness}.
 \item \emph{Depending only on $\kappa$ and $d$:} $\varphi$, $\beta$, $\alpha$
 and $N(\alpha)$ as in \Cref{app:boxes-containers},
 $\eps_{\rm cor}\coloneqq1/\lceil2c_Z/\kappa\rceil$, so that
 $1/\eps_{\rm cor}\in\mathbb Z$ and $c_Z\eps_{\rm cor}\le\frac\kappa2$, and
 $k_{\rm gap}=\lceil8/\kappa\rceil$, $\theta=\kappa$ and
 $a_0=\min\{d/2,\kappa^3/64\}$ as in \Cref{app:corridor-classes}.
 \item \emph{For every $s\in\mathbb N$ and every candidate $x\in(0,a_0]$:} let
 $m\coloneqq2s+1$. Let $c_0$ be the bound on the number of corridors of
 property~2 of \Cref{lem:protected-decomp} with $\eps_{\rm large}=x$ and
 $|U|=s$. Let $n_0\coloneqq b_{\rm cor}+2$, with $b_{\rm cor}$ the bound on
 the number of bends of \Cref{lem:obstacles} for this $s$, $c_1\coloneqq c_0n_0$, and
 \[
  \eps_{\rm box}(s,x)\coloneqq\frac1{\lceil m\,c_1/\tau\rceil}.
 \]
 Let $L\coloneqq c_0(2/\eps_{\rm box})^{n_0}$, with $\eps_{\rm box}=\eps_{\rm
 box}(s,x)$, and
 \[
  \begin{aligned}
   N_{\rm box}&\coloneqq c_0+3L/\eps_{\rm box}, &
   N_{\rm sub}&\coloneqq N_{\rm box},\\
   N_{\rm cut}&\coloneqq c_0(3n_0+2)+(2n_0+1)L/\eps_{\rm box}, &
   N_{\rm cont}&\coloneqq N(\alpha)\,N_{\rm box},
  \end{aligned}
 \]
 and $k_{\rm tile}\coloneqq\lceil320N_{\rm cont}/\kappa\rceil$. Put
 \[
  g_s(x)\coloneqq\min\Bigl\{\frac x2,\ \frac1{48},\ \frac\kappa{8k_{\rm tile}},\
  \frac{\kappa}{400\,\bigl(36N_{\rm cut}+80N_{\rm sub}/(\kappa\,\eps_{\rm
  box})\bigr)}\Bigr\}.
 \]
 \item \emph{In a round with protected set $U$}, let $s\coloneqq|U|$. Apply
 \Cref{lem:weighted-gap} as in \Cref{app:corridor-classes}, with $g=g_s$. It
 gives $\eps_{\rm large}=a_j$ and $\eps_{\rm small}=a_{j+1}=g_s(a_j)$. Put
 $\eps_{\rm box}\coloneqq\eps_{\rm box}(s,\eps_{\rm large})$.
\end{enumerate}
\end{definition}

\emph{The grid size.} Write $m^*\coloneqq\max\{m_x,m_y\}$ for the grid size of the round (\Cref{def:protected-grid}), called $m$ in the previous subsections. It depends on the positions of the protected items, not only on their number $s$, whereas every quantity of \Cref{def:params} must depend on $s$ only, as \Cref{lem:protection} requires of the bound $b(s)$. Item~3 therefore uses $m=2s+1$, which is an upper bound: $m^*\le2s+1$, with equality unless protected items share edge coordinates. This is safe. The bound $c_0$ of \Cref{lem:protected-decomp} already depends on $|U|=s$ only, and $\eps_{\rm box}$ is defined from $m$ and used in the round as it is. The grid size enters the previous subsections only through the following bounds, written here with $m^*$:
\begin{itemize}
 \item fewer than $m_xm_y/\eps_{\rm large}^2\le(m^*)^2/\eps_{\rm large}^2$ items in $E_{\rm big}$ (\Cref{app:corridor-classes});
 \item fewer than $m^*/\eps_{\rm large}$ non-small items meeting a line along a subcorridor, and at most $m^*/(\eps_{\rm box}\eps_{\rm large})$ exceptions on the slab lines of one step (property~3 of \Cref{lem:process} and its proof);
 \item at most $2n_0m^*/(\eps_{\rm box}\eps_{\rm large})$ exceptions on the projection paths of one step (proof of \Cref{lem:orders});
 \item total height at most $(m^*/\eps_{\rm large})\lambda$ in a band of height $\lambda$ (\Cref{lem:band});
 \item total thickness at most $m^*c_1\eps_{\rm box}$ of the thin items in each orientation (\Cref{lem:thickness});
 \item fewer than $m^*/(\beta\eps_{\rm large})$ tall items per box (property~1 of \Cref{lem:convert});
 \item at most $(m^*)^2k_{\rm tile}^2$ tiles (\Cref{lem:one-order}).
\end{itemize}
Each of them is nondecreasing in $m^*$, so it remains valid with $m^*$ replaced by $m$. In particular, (C4) for $m$ gives $m^*c_1\eps_{\rm box}\le m\,c_1\eps_{\rm box}\le\tau$.

\emph{The four upper bounds.} $N_{\rm box}$, $N_{\rm sub}$, $N_{\rm cut}$ and $N_{\rm cont}$ are upper bounds, in one order, on the number of boxes, on the number of subcorridors of \Cref{lem:conv-deferred}, on the number of cutting curves of \Cref{rem:ncut}, and on the number of containers of \Cref{lem:convert}, respectively. The area bounds of \Cref{lem:deferred-area,lem:conv-deferred} are nondecreasing in the number of cutting curves and of subcorridors, and \Cref{lem:tiles} is stated for an upper bound $N_{\rm cont}$ on the number of containers. Hence these lemmas hold with the upper bounds of \Cref{def:params} in place of the actual numbers of the round, and from now on the names refer to the quantities of \Cref{def:params}. To see that they are indeed upper bounds, recall from the proof of \Cref{lem:orders} that $L$ bounds the number of processing steps, and that each step creates fewer than $1/\eps_{\rm box}$ boxes $B_{j+1}$ and at most $2/\eps_{\rm box}$ new corridors.
\begin{itemize}
 \item \emph{$N_{\rm box}$.} There are fewer than $L/\eps_{\rm box}$ boxes from slabs. Every corridor that is never processed again becomes a box, and at most $c_0+2L/\eps_{\rm box}$ corridors ever exist.
 \item \emph{$N_{\rm sub}$.} At most $L$ subcorridors are processed, one per step, and at most $c_0+2L/\eps_{\rm box}$ end as a box.
 \item \emph{$N_{\rm cut}$} (\Cref{rem:ncut}). The original corridors have at most $c_0(2n_0+2)$ edges and $c_0n_0$ boundary curves. Every step (at most $L$) draws fewer than $1/\eps_{\rm box}$ slab lines and at most $2/\eps_{\rm box}$ paths of at most $n_0$ segments each, so at most $(2n_0+1)/\eps_{\rm box}$ cutting curves.
 \item \emph{$N_{\rm cont}$.} Each of the at most $N_{\rm box}$ boxes gets at most $N(\alpha)$ containers (\Cref{lem:convert}).
\end{itemize}
These bounds are crude; they only need to be computable from $s$, $x$, $\kappa$ and $\tau$ before $\eps_{\rm small}$ is chosen.

\begin{lemma}[Compatible parameters]
\label{lem:params}
In every round, whatever index $j$ \Cref{lem:weighted-gap} gives, the parameters
of \Cref{def:params} satisfy (C1)--(C9). Moreover:
\begin{enumerate}
 \item $p(M_j)\le\frac\kappa2\OPT$, and $p(Z)\le\frac\kappa2\,p(N)$;
 \item the numbers of corridors, boxes, containers and exceptions, for both
 orders together, are bounded by a constant $b(s)$ that depends only on $s$
 and on the fixed parameters $\kappa$, $\tau$ and $d$.
\end{enumerate}
\end{lemma}

\begin{proof}
Let $x\coloneqq\eps_{\rm large}$, and let $m$, $c_0$, $n_0$, $c_1$, $\eps_{\rm
box}$, $L$, $N_{\rm box}$, $N_{\rm sub}$, $N_{\rm cut}$, $N_{\rm cont}$ and
$k_{\rm tile}$ be as in \Cref{def:params}, computed from $s$, $x$, $\kappa$ and
$\tau$. We check the
conditions in the order in which the parameters are chosen.

\emph{$\eps_{\rm large}$: (C1) and~(C2).} Both hold since $x\le a_0=\min\{d/2,\kappa^3/64\}$.

\emph{$\eps_{\rm box}$: (C3)--(C5).} By definition, $\eps_{\rm box}=1/\lceil
mc_1/\tau\rceil$ is the reciprocal of an integer, and $\eps_{\rm box}\le\tau/(mc_1)$,
which is (C4). Since $m\ge1\ge\tau$, it follows that $c_1\eps_{\rm box}\le\tau/m\le1$,
which is (C5). For the rest of (C3), $\lceil mc_1/\tau\rceil\ge c_1=c_0n_0\ge
n_0\ge3$, since $c_0\ge1$ (it is an upper bound) and $b_{\rm cor}\ge1/\eps_{\rm cor}\ge1$;
so $\eps_{\rm box}\le\frac13$.

\emph{$\eps_{\rm small}$: (C6)--(C9).} We have $\eps_{\rm small}=g_s(x)$, which is
at most each of the four terms in the definition of $g_s$, with the quantities
above, i.e., those of the round. The term $x/2$ gives (C9),
the term $\frac1{48}$ gives (C6), and the term $\kappa/(8k_{\rm tile})$ gives
(C7). The last term gives (C8), since the left-hand side of (C8) is $\eps_{\rm
small}$ times $36N_{\rm cut}+80N_{\rm sub}/(\kappa\eps_{\rm box})$.

\emph{Property~1.} The bound on $p(M_j)$ is shown in \Cref{app:corridor-classes}.
By the definition of $c_Z$, $p(Z)\le c_Z\eps_{\rm cor}\,p(N)$. Since
$\eps_{\rm cor}=1/\lceil2c_Z/\kappa\rceil\le\kappa/(2c_Z)$, we get
$c_Z\eps_{\rm cor}\le\frac\kappa2$.

\emph{Property~2.} We count each order separately and add the two; the items of
$E_{\rm big}$ and $E_{\rm cross}$ are the same in both orders.
\begin{itemize}
 \item \emph{Corridors.} \Cref{lem:protected-decomp} gives at most $c_0$
 corridors, and each of the at most $L$ processing steps of an order creates at
 most $2/\eps_{\rm box}$ more.
 \item \emph{Boxes.} At most $N_{\rm box}$ per order.
 \item \emph{Containers.} Per order, \Cref{lem:one-order} gives at most
 $N_{\rm cont}$ containers from the boxes and at most $m^2k_{\rm tile}^2$ tiles;
 in addition, there are $s$ singletons.
 \item \emph{Exceptions.} There are fewer than $m^2/x^2$ items in $E_{\rm big}$
 (\Cref{app:corridor-classes}) and at most $c_0$ in $E_{\rm cross}$
 (\Cref{lem:protected-decomp}). Per step, at most $m/(\eps_{\rm box}x)$ items are
 cut by slab lines (\Cref{lem:process}) and at most $2n_0m/(\eps_{\rm box}x)$ by
 projection paths (proof of \Cref{lem:orders}). Per box, fewer than
 $m/(\beta x)=10m/(\kappa x)$ non-small items are tall (\Cref{lem:convert}).
\end{itemize}
In total, for both orders together, the four numbers are at most
\[
 \begin{aligned}
  \text{corridors:}\quad&c_0+2\cdot L\cdot\frac2{\eps_{\rm box}},\\
  \text{boxes:}\quad&2N_{\rm box},\\
  \text{containers:}\quad&s+2\bigl(N_{\rm cont}+m^2k_{\rm tile}^2\bigr),\\
  \text{exceptions:}\quad&\underbrace{\frac{m^2}{x^2}+c_0}_{E_{\rm big},\,E_{\rm cross}}
  +2\Bigl(\underbrace{L\cdot\frac{(2n_0+1)m}{\eps_{\rm box}x}}_{\text{slab lines, paths}}
  +\underbrace{N_{\rm box}\cdot\frac{10m}{\kappa x}}_{\text{tall items}}\Bigr).
 \end{aligned}
\]
Each of these expressions is a function of $s$, $x$, $\kappa$, $\tau$ and $d$
only, since all quantities in \Cref{def:params} are. The value
$x=\eps_{\rm large}$ is one of the finitely many candidates $a_0,\dots,a_{k_{\rm
gap}-1}$, which are determined by $s$, $\kappa$, $\tau$ and $d$. Let $b(s)$ be
the maximum of the four expressions over these candidates.
\end{proof}

In particular, $\eps_{\rm box}$ sits between $\eps_{\rm large}$ and $\eps_{\rm small}$: it cannot be chosen before $\eps_{\rm large}$, since $c_1$ depends on $\eps_{\rm large}$, and it cannot be chosen after $\eps_{\rm small}$, since $N_{\rm cut}$, $N_{\rm sub}$ and $k_{\rm tile}$, which $\eps_{\rm small}$ must beat, depend on $\eps_{\rm box}$. There is no circularity with the protection loop either: the bound $b(s)$ uses only $g_s$ for the current size $s$, and \Cref{lem:protection} iterates $b$ fewer than $1/\theta$ times.

\subsection{The Witness}\label{app:witness}
One round of the construction, for a protected set $U$, consists of the protected grid of $U$, the choice of the thresholds with $g_{|U|}$, the protected corridor decomposition, the two processing orders, and the two conversions into containers. It deletes three kinds of items: the set $M_j$, the corridor losses $Z$, and constantly many exceptions. The first two are cheap (property~1 of \Cref{lem:params}). The exceptions are few, but they may be valuable, so we run the protection loop on them. The witness is \emph{one} partition $F\dotcup T_H\dotcup T_V$ that has to serve \emph{both} orders, so the exceptions of both orders are protected and deleted together.

\begin{definition}[Exceptions of a round]
\label{def:round-exceptions}
For a protected set $A\subseteq O^*$, run the round with $U=A$, and let $E(A)$
be the set of all non-small items that are exceptions in it:
\begin{itemize}
 \item the items of $E_{\rm big}$ (\Cref{app:corridor-classes}) and $E_{\rm cross}$
 (\Cref{lem:protected-decomp});
 \item the non-small items cut by a slab line or a projection path, in either
 order (\Cref{app:processing});
 \item the tall non-small items, in either conversion (\Cref{lem:convert}).
\end{itemize}
\end{definition}

Exceptions are unprotected by definition, so $E(A)\subseteq O^*\setminus A$, and $|E(A)|\le b(|A|)$ by property~2 of \Cref{lem:params}. We now prove \Cref{lem:corridor-witness}, which we restate.

\corridorwitnesslemma*

\begin{proof}
If $\OPT=0$, take $O=\emptyset$. Otherwise, apply \Cref{lem:protection} with
$X=O^*$, $A_0=\emptyset$, $\theta=\kappa$, and the exceptions $E(A)$ of
\Cref{def:round-exceptions}. It stops with a protected set $U$ of constant size,
bounded in terms of $\kappa$, $\tau$ and $d$ only, and with $p(E(U))\le\kappa\OPT$.
Consider the round for $U$, and put
\[
 O\coloneqq O^*\setminus\bigl(M_j\cup Z\cup E(U)\bigr).
\]
By property~1 of \Cref{lem:params}, $p(M_j)\le\frac\kappa2\OPT$ and
$p(Z)\le\frac\kappa2p(N)\le\frac\kappa2\OPT$, since $N\subseteq O^*$. Together
with $p(E(U))\le\kappa\OPT$, this gives
\begin{align*}
 P=p(O)&\ge\OPT-p(M_j)-p(Z)-p(E(U))\\
 &\ge\Bigl(1-\frac\kappa2-\frac\kappa2-\kappa\Bigr)\OPT
 =(1-2\kappa)\OPT\ge(1-\xi)\OPT,
\end{align*}
since $\kappa=\xi/4$.

Let $T_H$ and $T_V$ be the locally horizontal and locally vertical items of $O$,
respectively, that are thin in at least one of the two orders, and let
$F\coloneqq O\setminus(T_H\cup T_V)$. Thin items are non-small, and every
non-small item of $O$ is locally horizontal or locally vertical
(\Cref{rem:orientation}), so $O=F\dotcup T_H\dotcup T_V$ is a partition. By
\Cref{lem:thickness}, $\sum_{i\in T_H}h_i\le mc_1\eps_{\rm box}$, which is at most
$\tau$ by (C4), and the same holds for $T_V$.
\end{proof}

\subsection{The Corridor Bound}\label{app:corridor-bound}
Fix the witness $O=F\dotcup T_H\dotcup T_V$ of \Cref{lem:corridor-witness} and the final round of the protection loop, and recall that $L_T$ is the set of long thin items. For $o\in\{\mathrm{h},\mathrm{v}\}$ (horizontal-last and vertical-last), let $\Pi_o$ be the container packing of \Cref{lem:one-order} for that order, \emph{restricted to $O$}: same containers and positions, with the items outside $O$ deleted. This is a container packing, since deleting items from a container keeps it a container of the same type. The restriction is needed: an item boxed and packed in one order may be cut or tall in the other order, and then it lies in $E(U)$, not in $O$.

Let $\mathcal B_o$ be the set of boxes of order $o$, and for $B\in\mathcal B_o$ let $X'_B$ and $Y_B$ be as in \Cref{lem:convert}. The \emph{conversion loss} of order $o$ is
\[
 \Psi_o\coloneqq O\cap\bigcup_{B\in\mathcal B_o}(X'_B\setminus Y_B).
\]
The sets $X'_B$, $B\in\mathcal B_o$, are disjoint subsets of $O^*$, and $p(Y_B)\ge(1-\frac\kappa4)\,p(X'_B)$ by property~2 of \Cref{lem:convert}, so
\[
 p(\Psi_o)\le\sum_{B\in\mathcal B_o}p(X'_B\setminus Y_B)
 \le\frac\kappa4\sum_{B\in\mathcal B_o}p(X'_B)\le\frac\kappa4\OPT.
\]

\begin{lemma}[Long thin items are long in the right direction]
\label{lem:long-thin}
Every $i\in L_T\cap T_H$ has $w_i>\frac12+\eps_{\rm large}$. Symmetrically, every
$i\in L_T\cap T_V$ has $h_i>\frac12+\eps_{\rm large}$.
\end{lemma}

\begin{proof}
Let $i\in L_T\cap T_H$. By \Cref{lem:corridor-witness}, $h_i\le\tau<\ell$. Since
$\max\{w_i,h_i\}>\ell$, we get $w_i>\ell=\frac12+d\ge\frac12+2\eps_{\rm
large}>\frac12+\eps_{\rm large}$, by (C1).
\end{proof}

\begin{lemma}[The two packings]
\label{lem:two-packings}
The packing $\Pi_{\rm h}$ contains every item of $F\cup(L_T\cap T_H)$ outside
$\Psi_{\rm h}$, and the packing $\Pi_{\rm v}$ contains every item of
$F\cup(L_T\cap T_V)$ outside $\Psi_{\rm v}$. Both have constantly many
containers, and all their area containers have smallness at most $\frac\kappa4$.
\end{lemma}

\begin{proof}
We consider $\Pi_{\rm h}$; the other packing is symmetric. All items considered
below are in $O$, so the restriction to $O$ deletes none of them.

\emph{Items of $F$.} There are three cases.
\begin{itemize}
 \item A protected item is in its singleton container.
 \item A locally small item is boxed or deferred (property~2 of
 \Cref{lem:orders}). If it is deferred, or boxed and tall in its box, hence
 conversion-deferred, it is reinserted (\Cref{lem:one-order}). Otherwise, it is
 in $X'_B$ for its box $B$, and it is packed unless it is in $\Psi_{\rm h}$.
 \item A non-small item of $F$ is not thin in either order and not an exception,
 so it is boxed (property~1 of \Cref{lem:orders}). It is not tall in its box,
 since tall non-small items are in $E(U)$. So it is in $X'_B$ for its box $B$,
 and it is packed unless it is in $\Psi_{\rm h}$.
\end{itemize}

\emph{Items of $L_T\cap T_H$.} By \Cref{lem:long-thin} and property~4 of
\Cref{lem:orders}, such an item is not thin in the horizontal-last order. It is
not an exception, since it is in $O$. So it is boxed and not tall in its box,
hence in $X'_B$, and it is packed unless it is in $\Psi_{\rm h}$.

The number of containers is bounded by \Cref{lem:one-order}. The area containers
are those of \Cref{lem:convert}, which have smallness at most $\alpha\le\frac\kappa4$,
and the tiles of \Cref{lem:tiles}, which have smallness $\frac\kappa4$.
\end{proof}

We now prove \Cref{lem:corridor}, which we restate.

\corridorlemma*

\begin{proof}
Let $\Pi_B$ be the one of $\Pi_{\rm h}$ and $\Pi_{\rm v}$ with larger profit. By
\Cref{lem:two-packings}, it has constantly many containers, and its area
containers have smallness at most $\kappa/4$. Since $F$ is disjoint from
$L_T\subseteq T$, \Cref{lem:two-packings} gives
\[
 p(\Pi_{\rm h})\ge f+p(L_T\cap T_H)-p(\Psi_{\rm h}),\qquad
 p(\Pi_{\rm v})\ge f+p(L_T\cap T_V)-p(\Psi_{\rm v}).
\]
The larger of two numbers is at least their average, and $p(L_T\cap
T_H)+p(L_T\cap T_V)=l$ since $T=T_H\dotcup T_V$. So
\[
 p(\Pi_B)\ge f+\tfrac12\,l-\tfrac12\bigl(p(\Psi_{\rm h})+p(\Psi_{\rm v})\bigr)
 \ge f+\tfrac12\,l-\tfrac\kappa4\OPT.
\]
Finally, $\frac\kappa4\OPT=\frac\xi{16}\OPT\le\frac\xi{16}\cdot\frac{P}{1-\xi}\le\xi P$,
by \Cref{lem:corridor-witness} and since $\xi<1/100$ (\Cref{sec:witness}).
\end{proof}

The factor $\frac12$ comes from the two orders. An item of $L_T\cap T_H$ is never thin in the horizontal-last order, but in the vertical-last order the long horizontal subcorridor that holds it may be processed, and the item may lie in the deleted slab; the items of $L_T\cap T_V$ behave symmetrically. Averaging the two orders keeps each long thin item with weight $\frac12$. The short thin items $S_T$ are given up entirely; their total thickness is at most $\tau$, and the other two constructions take care of them.

\section{Proof of the Ring Bound (\texorpdfstring{\Cref{lem:ring}}{Lemma \ref{lem:ring}})}\label{app:ring}

In this section, we prove the ring bound. We first move all long items of $J$ to the boundary of the knapsack, where they form four stacks: a \emph{ring}. Deleting one of the four stacks and rearranging the other three gives a boundary L, which we complement by containers for the short items in the remaining space. This yields four candidate L-and-container packings, one for each deleted stack, and the best of them satisfies the bound of \Cref{lem:ring}.

\ringlemma*

\subsection{Three Stacks to an L}
A \emph{compact bottom stack} consists of items arranged in consecutive horizontal layers, starting at the bottom boundary. Each layer contains one item and has height equal to that item's height. There are no vertical gaps between layers, so the stack has total height $b=\sum_i h_i$. The horizontal positions of the items may differ.
Compact top stacks are defined analogously, starting at the top boundary. Compact left and right stacks use consecutive vertical layers, starting at the corresponding boundary. Several stacks together must still form a feasible packing. The four stacks together on the four sides of the knapsack define a \emph{ring}, which gives the name to the construction.

The following lemma turns three of the four stacks of the ring into an L. In our application, the bottom stack forms the set $\mathcal H$, and the left and right stacks together form the set $\mathcal V$.

\begin{lemma}[Three stacks to an L {\cite[adaptation of the proof of Lemma~22]{GGIHKW21}}]
\label{lem:three-stacks}
Consider a feasible packing in $K$ of a set $\mathcal H$ of items with $w_i>1/2$ and a set $\mathcal V$ of items with $h_i>1/2$. Suppose that every item of $\mathcal H$, except possibly one item $q$, lies in $[0,1]\times[0,1/2]$, and that the $x$-interval of $q$ is interior-disjoint from the $x$-intervals of all items of $\mathcal V$. Let $b\coloneqq\sum_{i\in\mathcal H}h_i$ and $a\coloneqq\sum_{i\in\mathcal V}w_i$. Then the items of $\mathcal H\cup\mathcal V$ admit an L-packing in $L(a,b)$ without rotations, in which the items of $\mathcal H$ lie in $[0,1]\times[0,b]$ and the items of $\mathcal V$ in $[0,a]\times[0,1]$. Reflections and the coordinate-symmetric statement apply to the other choices of three sides.
\end{lemma}
\begin{proof}
For an item $i$, let $I_x(i)$ and $I_y(i)$ be its $x$-interval and $y$-interval in the given packing.
Every $i\in\mathcal H$ has $w_i>1/2$, so $1/2$ lies in the interior of $I_x(i)$. Hence any two items of $\mathcal H$ overlap in their $x$-intervals, and by feasibility their $y$-intervals are interior-disjoint. Symmetrically, every $v\in\mathcal V$ has $1/2$ in the interior of $I_y(v)$, and the items of $\mathcal V$ have pairwise interior-disjoint $x$-intervals. In particular, $a,b\le1$.

\emph{Construction.} Sort the items of $\mathcal H$ by non-increasing width $w_1\ge w_2\ge\dots$, and let $H_k$ be the total height of the first $k$ of them, with $H_0=0$. Sort the items of $\mathcal V$ by non-increasing height $h_1\ge h_2\ge\dots$, and let $W_j$ be the total width of the first $j$ of them, with $W_0=0$.
Place the $k$-th item of $\mathcal H$ right-aligned in $[1-w_k,1]\times[H_{k-1},H_k]$, and the $j$-th item of $\mathcal V$ top-aligned in $[W_{j-1},W_j]\times[1-h_j,1]$.
The items of $\mathcal H$ then lie in $[0,1]\times[0,b]$ with pairwise interior-disjoint $y$-intervals, and the items of $\mathcal V$ lie in $[0,a]\times[0,1]$ with pairwise interior-disjoint $x$-intervals. If the $k$-th item of $\mathcal H$ and the $j$-th item of $\mathcal V$ overlap, then their $x$-intervals overlap, so $W_j>1-w_k$, and their $y$-intervals overlap, so $H_k>1-h_j$. It therefore suffices to show that, for all $k$ and $j$,
\[
 h_j+H_k>1\quad\text{implies}\quad w_k+W_j\le1.
\]

\emph{Analysis.} Fix $k$ and $j$ with $h_j+H_k>1$. Let $\mathcal H_k$ be the first $k$ items of $\mathcal H$ and $\mathcal V_j$ the first $j$ items of $\mathcal V$, in the sorted orders.
Every $v\in\mathcal V_j$ has $h_v\ge h_j$, and $I_y(v)=[y,y+h_v]\subseteq[0,1]$ for some $y$. Hence $y\le1-h_v\le1-h_j$ and $y+h_v\ge h_v\ge h_j$, so
\begin{equation}\label{eq:vertical-span}
 [1-h_j,h_j]\subseteq I_y(v)\qquad\text{for all }v\in\mathcal V_j.
\end{equation}
Note that $1-h_j<1/2<h_j$.

\emph{Case 1: $q\notin\mathcal H_k$.} Then all items of $\mathcal H_k$ lie in $[0,1]\times[0,1/2]$, and their $y$-intervals are interior-disjoint with total length $H_k>1-h_j$ by assumption. So they do not all lie in $[0,1-h_j]$, and some $u\in\mathcal H_k$ has $I_y(u)=[y_u,t_u]$ with $1-h_j<t_u\le1/2$. Choose $c$ with $\max\{y_u,1-h_j\}<c<t_u$. Then $c$ lies in the interior of $I_y(u)$, and by~\eqref{eq:vertical-span} also in the interior of $I_y(v)$ for every $v\in\mathcal V_j$. By feasibility, $I_x(u)$ is interior-disjoint from every $I_x(v)$ with $v\in\mathcal V_j$, and these are pairwise interior-disjoint. All of them lie in $[0,1]$, so $w_u+W_j\le1$. Since $u\in\mathcal H_k$, we have $w_u\ge w_k$, and hence $w_k+W_j\le1$.

\emph{Case 2: $q\in\mathcal H_k$.} By assumption, $I_x(q)$ is interior-disjoint from all $I_x(v)$ with $v\in\mathcal V$, and these are pairwise interior-disjoint. Hence $w_q+a\le1$, and since $w_k\le w_q$ and $W_j\le a$, we get $w_k+W_j\le1$.

In both cases, the implication holds, so no two items overlap, and the construction is an L-packing in $L(a,b)$ without rotations.
\end{proof}

The cited lemma states a $3/4$-profit guarantee for an arbitrary feasible collection of such items. We use only its three-stack transformation, which preserves every item after one stack has been removed.

\subsection{The Ring Packing}
\paragraph*{Parameters.}
Besides the parameters of \Cref{sec:witness}, the construction uses the augmentation parameter $r$ of \Cref{lem:augmentation-rounding}, chosen as
\begin{equation}
 \label{eq:ring-parameters}
 0<r\le\min\{r_{\rm RA},\kappa/1000,\xi/(4C_{\rm RA})\},
\end{equation}
and we write $\rho(r)\coloneqq C_{\rm RA}r$ for the relative profit loss of \Cref{lem:augmentation-rounding}. In particular, $\rho(r)\le\xi/4$. Recall also that $\tau,\eta,d,\gamma\le\kappa/1000$.

The proof of \Cref{lem:ring} proceeds in four main steps. First, we establish a geometric structural property (\Cref{lem:ring-construction}) showing that all long items can be safely compacted against the knapsack boundaries without overlapping. Second, relying on this compacted boundary ring, we define four candidate packings---each deleting one boundary stack and turning the remaining three into an L-shape by \Cref{lem:three-stacks}---and bound their retained profit for the long items (\Cref{lem:ring-long}). Third, we show that the short thin items can always be packed into two dedicated containers outside the L-region (\Cref{lem:ring-short-thin}). Fourth, we pack a highly profitable subset of short fat items into the remaining central core using Steinberg's criterion and resource augmentation (\Cref{lem:ring-short-fat}). Finally, we assemble these components and use an averaging argument over the four candidates to prove that the most profitable one satisfies the required profit bound and structural properties (proof of \Cref{lem:ring} at the end of this section).

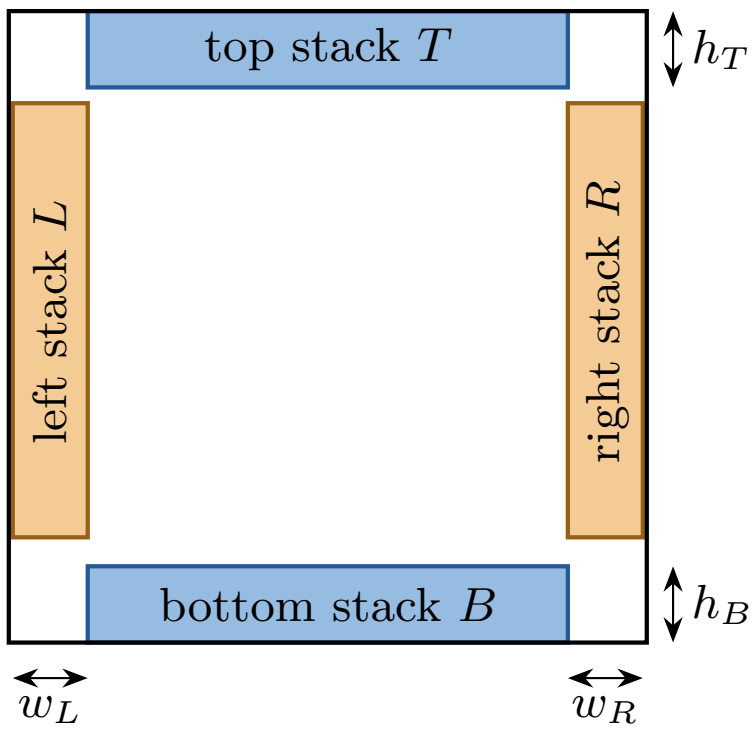
\begin{figure}[ht]
\centering
\begin{tikzpicture}[scale=.87, font=\small]
 \fill[blueitem!75,draw=blueedge,thick] (1.1,4.72) rectangle (4.75,5.3);
 \fill[blueitem!75,draw=blueedge,thick] (1.1,.5) rectangle (4.75,1.08);
 \fill[orangeitem!75,draw=orangeedge,thick] (.53,1.3) rectangle (1.1,4.6);
 \fill[orangeitem!75,draw=orangeedge,thick] (4.75,1.3) rectangle (5.32,4.6);
 \draw[thick] (.5,.5) rectangle (5.35,5.3);
 \node at (2.93,5.01) {top stack \(T\)};
 \node at (2.93,.79) {bottom stack \(B\)};
 \node[rotate=90] at (.81,2.94) {left stack \(L\)};
 \node[rotate=90] at (5.05,2.94) {right stack \(R\)};
 \draw[<->,>=Stealth] (5.55,4.72) -- node[right] {\(h_T\)} (5.55,5.3);
 \draw[<->,>=Stealth] (5.55,.5) -- node[right] {\(h_B\)} (5.55,1.08);
 \draw[<->,>=Stealth] (.53,.23) -- node[below] {\(w_L\)} (1.1,.23);
 \draw[<->,>=Stealth] (4.75,.23) -- node[below] {\(w_R\)} (5.32,.23);
\end{tikzpicture}
\caption{Schematic four-sided ring used to account for long rectangles. The thicknesses denote sums of heights or widths of packed \emph{items}.}\label{fig:ring}
\end{figure}

The following lemma shows that all long items $L_T \dotcup L_F$ can be packed in four boundary stacks. Let the thicknesses of the resulting top, bottom, left and right stacks be $h_T,h_B,w_L,$ and $w_R$, respectively.
The resulting boundary-ring picture is indicated in Figure~\ref{fig:ring}.
\begin{lemma}[Ring construction]\label{lem:ring-construction}
Let $\mathcal H,\mathcal V$ be a feasible collection of rectangles, where every $i\in\mathcal H$ has $w_i>1/2$, $h_i\le\eta$, and every $i\in\mathcal V$ has $h_i>1/2$, $w_i\le\eta$.
All these rectangles can be moved, without rotations or deletions, into bottom and top horizontal stacks and left and right vertical stacks. With stack thicknesses $h_B,h_T,w_L,w_R$,
\begin{align}
     h_B+h_T=\sum_{i\in\mathcal H}h_i\le1,\qquad
     w_L+w_R=\sum_{i\in\mathcal V}w_i\le1,\qquad
     \max\{h_B,h_T,w_L,w_R\}\le\tfrac12+\eta.
     \label{eq:stack-bounds}
\end{align}
At most one stack exceeds thickness $1/2$.
\end{lemma}
\begin{proof}
Every horizontal rectangle crosses $x=1/2$, so the interiors of their vertical projections are disjoint. Every vertical rectangle crosses $y=1/2$, giving the analogous disjointness of horizontal projections and the two sum bounds.

First consider a horizontal rectangle entirely below $y=1/2$. If a vertical rectangle overlaps its horizontal projection, that vertical rectangle cannot lie below it: the vertical rectangle's upper edge is above $1/2$. Feasibility therefore puts the horizontal rectangle below the vertical one. Moving the horizontal rectangle downward preserves this separation. The symmetric argument permits upward moves of horizontal rectangles above $y=1/2$. Packing each such group against its boundary in its original vertical order preserves separation within the group. Analogously, a vertical rectangle to the left of $x=1/2$ can move left, and one to the right can move right, provided the opposite-orientation rectangles still cross the middle line.

There is at most one rectangle whose interior contains the center $(1/2,1/2)$. Suppose it is a horizontal rectangle $q$. Every other horizontal rectangle is below or above $q$ and is therefore on the corresponding side of $y=1/2$. Compact those below $q$ downward and those above $q$ upward. Keep $q$'s horizontal interval fixed and place it immediately above the compacted bottom stack. If its original lower coordinate was $y_q$, the total height below it is at most $y_q$. Hence its new upper edge is at most $y_q+h_q\le1/2+\eta$ and does not reach the top stack.

This move of $q$ is also safe relative to every vertical rectangle. Both $q$ and each vertical rectangle originally crossed $y=1/2$, so their horizontal projections were disjoint. Those projections have not changed. There can be no vertical rectangle crossing $x=1/2$ in its interior, since it would also contain the center. We may therefore compact all vertical rectangles leftward or rightward by the preceding safe-move argument. Their vertical intervals stay fixed. The horizontal rectangles continue to cross $x=1/2$, as required by that argument. The two vertical stack widths are at most $1/2$, the top horizontal stack height is at most $1/2$, and the bottom stack, including $q$, has height at most $1/2+\eta$.

If the center rectangle is vertical, apply the same argument with the coordinate roles exchanged; this changes the proof order, not the orientation of any item. If there is no center rectangle, all rectangles lie on the appropriate sides of the middle lines, so the direct boundary compactions apply.
\end{proof}

Next, we build four candidates, indexed by the deleted stack $D\in\{\mathrm T,\mathrm B,\mathrm L,\mathrm R\}$. For $D=\mathrm T$, keep every item of $L_T$ outside the top stack. To the bottom stack's $L_F$ items, apply \Cref{lem:density-selection} with $s_i=h_i$, $v_i=p_i$, and $\lambda=1-\kappa$. Also apply \Cref{lem:density-selection} to all vertical $L_F$ items, with $s_i=w_i$, $v_i=p_i$, and $\lambda=(1-\kappa)/2$. Delete the unselected items and close the gaps in the retained stacks using the same boundary-directed moves as in \Cref{lem:ring-construction}. Then apply \Cref{lem:three-stacks}, with the bottom stack as $\mathcal H$ and the left and right stacks as $\mathcal V$. Its assumptions hold: by the proof of \Cref{lem:ring-construction}, every item of the bottom stack other than the center item $q$ lies in $[0,1]\times[0,1/2]$, and the $x$-interval of $q$ is interior-disjoint from those of all vertical items; deleting items and moving the others towards the boundary preserves both properties. The other three candidates are defined symmetrically.

Let $a_D^*$ and $b_D^*$ be the thicknesses of the vertical and the horizontal arm of the resulting L, that is, the total width of the retained vertical items and the total height of the retained horizontal items. To bound them, we use the following reference values, which depend only on the stack thicknesses:
\begin{align}\label{eq:ideal-arms}
    \begin{array}{c|cc}
     D & a_D^0 & b_D^0\\ \hline
     \mathrm T & (w_L+w_R)/2 & h_B\\
     \mathrm B & (w_L+w_R)/2 & h_T\\
     \mathrm L & w_R & (h_T+h_B)/2\\
     \mathrm R & w_L & (h_T+h_B)/2 .
    \end{array}
\end{align}
Then
\begin{equation}\label{eq:arm-bounds}
 a_D^*\le(1-\kappa)a_D^0+\eta+\tau,\qquad
 b_D^*\le(1-\kappa)b_D^0+\eta+\tau.
\end{equation}
Indeed, consider $D=\mathrm T$. The vertical arm consists of the retained vertical items of $L_T$, whose total width is at most $\tau$ by \Cref{lem:corridor-witness}, and of the vertical items of $L_F$ selected by \Cref{lem:density-selection} with $\lambda=(1-\kappa)/2$. Every item of $L_F$ has its shorter side at most $\eta$, so the latter have total width at most $\frac{1-\kappa}2(w_L+w_R)+\eta$. Similarly, the horizontal arm consists of the items of $L_T$ in the bottom stack, of total height at most $\tau$, and of the selected items of $L_F$ in the bottom stack, of total height at most $(1-\kappa)h_B+\eta$. The other three candidates are symmetric.

The following lemma gives a lower bound on the total profit of all four candidates.
\begin{lemma}[Long items]\label{lem:ring-long}
For $D\in\{\mathrm T,\mathrm B,\mathrm L,\mathrm R\}$, let $L_D$ be the set of long items retained in the candidate that deletes stack $D$. Then
\[
 \sum_{D\in\{\mathrm T,\mathrm B,\mathrm L,\mathrm R\}}p(L_D)
 \ge 3p(L_T)+2(1-\kappa)p(L_F).
\]
\end{lemma}
\begin{proof}
Every long thin item belongs to exactly one boundary stack. It is discarded when that stack is deleted and retained in the other three candidates. Hence these items contribute exactly $3p(L_T)$ to the sum.

Let $H_F$ and $V_F$ denote the horizontal and vertical long fat items, respectively. Every item of $L_F$ is long and has its shorter side at most $\eta$, so it is either horizontal or vertical, and hence $L_F=H_F\dotcup V_F$. When deleting the top stack, \Cref{lem:density-selection} retains at least a $(1-\kappa)$ fraction of the bottom stack's fat profit. Deleting the bottom stack gives the corresponding guarantee for the top stack. Since these two stacks partition $H_F$, their combined contribution is at least $(1-\kappa)p(H_F)$.

Each of the left- and right-deletion candidates selects from all of $H_F$ with fraction $(1-\kappa)/2$. Together they contribute at least another $(1-\kappa)p(H_F)$. Therefore
\[
 \sum_{D\in\{\mathrm T,\mathrm B,\mathrm L,\mathrm R\}} p(L_D\cap H_F)\ge 2(1-\kappa)p(H_F).
\]
The symmetric argument gives
$\sum_D p(L_D\cap V_F)\ge 2(1-\kappa)p(V_F)$.
Adding these bounds and using
$L_F=H_F\mathbin{\dot\cup}V_F$ proves the claim.
\end{proof}

\begin{figure}[ht]
\centering
\begin{tikzpicture}[scale=.87, font=\small]
 \fill[pale!75] (.5,.5) -- (6.5,.5) -- (6.5,1.8)
   -- (1.8,1.8) -- (1.8,6.5) -- (.5,6.5) -- cycle;
 \fill[pale!35] (2.35,2.35) rectangle (6.5,6.5);
 \draw[thick] (1.8,6.5) -- (1.8,1.8) -- (6.5,1.8);

 \fill[blueitem!18,draw=blueedge,thick]
   (2.35,1.8) rectangle (6.5,2.35);

 \fill[blueitem!75,draw=blueedge,thick]
   (2.35,1.82) rectangle (5.10,1.97);
 \fill[blueitem!75,draw=blueedge,thick]
   (2.35,1.99) rectangle (4.75,2.14);
 \fill[blueitem!75,draw=blueedge,thick]
   (2.35,2.16) rectangle (5.25,2.31);

 \draw[blueedge] (6.5,2.075) -- (6.85,2.075);
 \node[anchor=west] at (6.85,2.075) {\(S_T\cap T_H\)};

 \fill[orangeitem!18,draw=orangeedge,thick]
   (1.8,2.35) rectangle (2.35,6.5);

 \fill[orangeitem!75,draw=orangeedge,thick]
   (1.82,2.35) rectangle (1.97,5.10);
 \fill[orangeitem!75,draw=orangeedge,thick]
   (1.99,2.35) rectangle (2.14,4.75);
 \fill[orangeitem!75,draw=orangeedge,thick]
   (2.16,2.35) rectangle (2.31,5.25);

 \draw[orangeedge] (2.075,6.5) -- (2.075,6.85);
 \node[above] at (2.075,6.85) {\(S_T\cap T_V\)};

 \fill[danger!30,draw=danger,dashed,thick] (1.8,1.8) rectangle (2.35,2.35);
 \draw[thick] (.5,.5) rectangle (6.5,6.5);

 \node at (1.15,1.15) {\(L(a,b)\)};
 \node at (4.15,1.15) {horizontal long items};
 \node[rotate=90] at (1.15,4.15) {vertical long items};
 \node[align=center] at (4.425,4.425)
   {core for \(S_F\)\\[3pt]\(D_x\times D_y\)};

 \draw[<->,>=Stealth] (.5,.15) --
   node[below] {\(a\)} (1.8,.15);
 \draw[<->,>=Stealth] (1.8,.15) --
   node[below] {\(\tau\)} (2.35,.15);
 \draw[<->,>=Stealth] (2.35,.15) --
   node[below] {\(D_x=1-a-\tau\)} (6.5,.15);

 \draw[<->,>=Stealth] (.15,.5) --
   node[left] {\(b\)} (.15,1.8);
 \draw[<->,>=Stealth] (.15,1.8) --
   node[left] {\(\tau\)} (.15,2.35);
 \draw[<->,>=Stealth] (.15,2.35) --
   node[above,sloped] {\(D_y=1-b-\tau\)} (.15,6.5);
\end{tikzpicture}
\caption{The L-packing and the two containers for short thin items,
with $a=a_D$ and $b=b_D$ for the chosen candidate.
Items in $S_T\cap T_H$ are stacked vertically in
$[a+\tau,1]\times[b,b+\tau]$; items in $S_T\cap T_V$
are placed side by side in $[a,a+\tau]\times[b+\tau,1]$.
The remaining core is $[a+\tau,1]\times[b+\tau,1]$.
The red dashed $\tau\times\tau$ corner is unused.}
\label{fig:l-short-thin}
\end{figure}
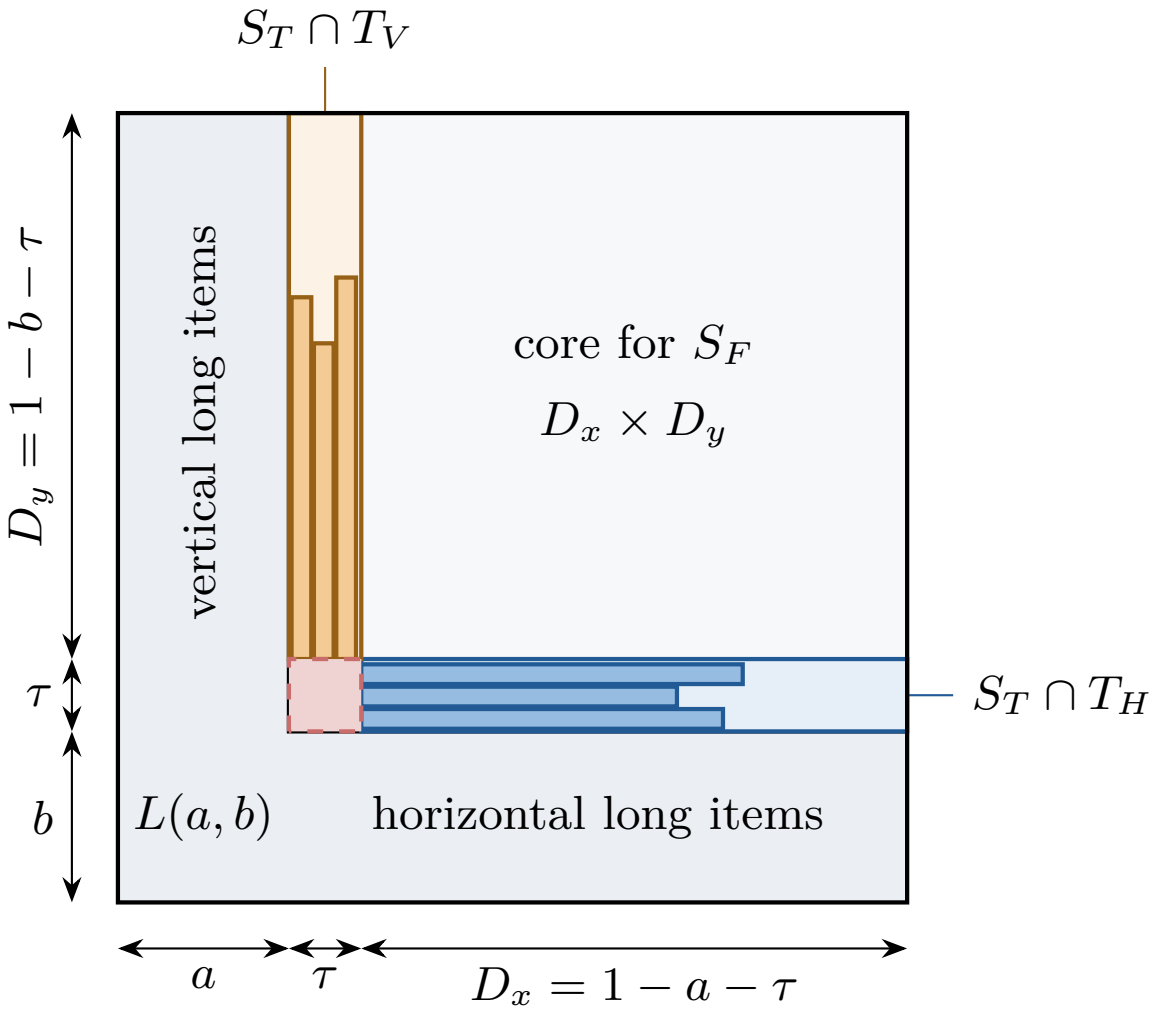

Next, we place all items in $S_T$. For this, round $a_D^*,b_D^*$ upward to multiples of $\gamma$, i.e., define $a_D \coloneqq \lceil a_D^*/\gamma \rceil \gamma$ and $b_D \coloneqq \lceil b_D^*/\gamma \rceil \gamma$. The existing L-packing remains feasible, since $L(a_D^*,b_D^*)\subseteq L(a_D,b_D)$. This rounding is what makes the arms of the L lie in $\Lambda\cup\{0\}$, as required in \Cref{lem:ring}: they are multiples of $\gamma$, and since $a_D^*,b_D^*\le1$ and $1=m_\gamma\gamma$ is itself a multiple of $\gamma$, they are at most $1$.
Place $S_T\cap T_H$ in the horizontal container
\begin{align}
     [a_D+\tau,1]\times[b_D,b_D+\tau] \label{eq:ST-horizontal-container}
\end{align}

and $S_T\cap T_V$ in the vertical container
\begin{align}
     [a_D,a_D+\tau]\times[b_D+\tau,1]. \label{eq:ST-vertical-container}
\end{align}
They are disjoint and lie outside the L (see \Cref{fig:l-short-thin}).

The following lemma shows that we can pack all items in $S_T$ into these two containers.
\begin{lemma}[Short thin items]
\label{lem:ring-short-thin}
For every candidate $D\in\{\mathrm T,\mathrm B,\mathrm L,\mathrm R\}$, all items in $S_T$ can be packed into the two designated containers \eqref{eq:ST-horizontal-container} and \eqref{eq:ST-vertical-container}.
Thus every candidate retains profit $p(S_T)$ from short thin items and the total profit over all candidates is $4p(S_T).$
\end{lemma}
\begin{proof}
Fix a candidate $D$. By~\eqref{eq:stack-bounds}
and~\eqref{eq:ideal-arms}, both $a_D^0$ and $b_D^0$
are at most $1/2+\eta$. Hence, by~\eqref{eq:arm-bounds} and since the rounding increases each arm by at most $\gamma$,
\[
 \max\{a_D,b_D\}+\tau
 \le (1-\kappa)(\tfrac12+\eta)+\eta+2\tau+\gamma
 \le \tfrac12-\tfrac{\kappa}{2}+\tfrac{5\kappa}{1000}
 \le \tfrac12-d,
\]
where we used $\eta,\tau,\gamma,d\le\kappa/1000$.
Consequently,
\[
 1-a_D-\tau\ge\ell,
 \qquad
 1-b_D-\tau\ge\ell.
\]

The horizontal container~\eqref{eq:ST-horizontal-container} therefore has width at least $\ell$ and height $\tau$. Every item in $S_T\cap T_H$ has width at most $\ell$, and by \Cref{lem:corridor-witness}, their total height is at most $\tau$, so these items fit by stacking them vertically.

Similarly, the vertical container~\eqref{eq:ST-vertical-container} has height at least $\ell$ and width $\tau$. Every item in $S_T\cap T_V$ has height at most $\ell$, and by \Cref{lem:corridor-witness}, their total width is at most $\tau$, so these items fit side by side.
The two containers are disjoint and lie outside the L, so together they retain all of $S_T$.
\end{proof}

The remaining core is
\[
 [a_D+\tau,1]\times[b_D+\tau,1],
\]
of width $D_x=1-a_D-\tau$ and height $D_y=1-b_D-\tau$. Here we pack a selected subset of short fat items $S_F$. We select a subset of $S_F$ separately for each candidate.
The subsets may differ. However, the following lemma bounds the sum of their profits over the four candidates.
\begin{lemma}[Short fat items]
\label{lem:ring-short-fat}
For every $D\in\{\mathrm T,\mathrm B,\mathrm L,\mathrm R\}$, there is a subset $F_D\subseteq S_F$ that has a container packing in the core $[a_D+\tau,1]\times[b_D+\tau,1]$ with constantly many containers, in which every area container has smallness at most $r$. Moreover,
\begin{equation*}
 \sum_{D\in\{\mathrm T,\mathrm B,\mathrm L,\mathrm R\}}p(F_D)
 \ge 2(1-\kappa)(1-\rho(r))p(S_F).
\end{equation*}
\end{lemma}

\begin{proof}
    If $S_F=\emptyset$, take $F_D=\emptyset$ for every $D$.
    Otherwise set $A\coloneqq\area(S_F)>0$.
    Our goal is to pack a highly profitable subset of $S_F$ into the core of size $D_x \times D_y$. To obtain a structured container packing, we first construct an unstructured packing in a vertically shrunken core of size $D_x \times D_y/(1+r)$, reserving the remaining space for resource augmentation.

    For each candidate $D$, define the target area bound
    \[
     c_D \coloneqq \ell\left(D_x+\frac{D_y}{1+r}-2\ell-\eta\right).
    \]
    We first bound the sides of the shrunken core. The rounding gives $a_D\le a_D^*+\gamma$ and $b_D\le b_D^*+\gamma$, so by~\eqref{eq:arm-bounds},
    \[
     a_D\le(1-\kappa)a_D^0+\eta+\tau+\gamma,\qquad
     b_D\le(1-\kappa)b_D^0+\eta+\tau+\gamma.
    \]
    By~\eqref{eq:stack-bounds} and~\eqref{eq:ideal-arms}, we have $a_D^0,b_D^0\le\frac12+\eta$: an entry of the table is either the average of two stacks of total thickness at most $1$, or a single stack of thickness at most $\frac12+\eta$. Moreover, $D_y\le1$ implies $\frac{D_y}{1+r}\ge D_y(1-r)\ge D_y-r$. With $D_x=1-a_D-\tau$ and $D_y=1-b_D-\tau$, we obtain
    \begin{align*}
     \min\left\{D_x,\frac{D_y}{1+r}\right\}
     &\ge1-(1-\kappa)(\tfrac12+\eta)-\eta-2\tau-\gamma-r,\\
     D_x+\frac{D_y}{1+r}
     &\ge2-(1-\kappa)(a_D^0+b_D^0)-2\eta-4\tau-2\gamma-r.
    \end{align*}
    Now we use the parameter choices of \Cref{sec:witness} and~\eqref{eq:ring-parameters}, by which $\eta,\tau,\gamma,d,r\le\kappa/1000$. For the first bound, this gives
    \begin{align*}
     \min\left\{D_x,\frac{D_y}{1+r}\right\}
     &\ge\tfrac12+\tfrac\kappa2-(2-\kappa)\eta-2\tau-\gamma-r
     \ge\tfrac12+\tfrac\kappa2-\tfrac{6\kappa}{1000}\\
     &\ge\tfrac12+\tfrac{\kappa}{1000}+\tfrac\kappa3
     \ge\tfrac12+d+\tfrac\kappa3
     =\ell+\tfrac{\kappa}{3},
    \end{align*}
    where the first step expands $1-(1-\kappa)(\frac12+\eta)-\eta=\frac12+\frac\kappa2-(2-\kappa)\eta$, and the third step uses $\frac\kappa2-\frac{6\kappa}{1000}\ge\frac\kappa3+\frac{\kappa}{1000}$.
    For the second bound, $2\eta+4\tau+2\gamma+r\le\frac{9\kappa}{1000}$, so
    \[
     D_x+\frac{D_y}{1+r}\ge2-(1-\kappa)(a_D^0+b_D^0)-\frac{9\kappa}{1000}.
    \]
    In particular, both side lengths of the shrunken core exceed $\ell$, and $c_D\ge\ell\bigl(\frac{2\kappa}3-\eta\bigr)>0$.

    Every item $i \in S_F$ satisfies $\max\{w_i,h_i\} \le \ell$. Since $\max\{D_x, D_y/(1+r)\} \le 1 < 2\ell$, Steinberg's packing criterion (\Cref{thm:steinberg}) guarantees that \emph{any} subset of $S_F$ will geometrically fit into the shrunken core $D_x \times D_y/(1+r)$, provided its total area does not exceed
    \[
     \frac12\left[ D_x\frac{D_y}{1+r} -(2\ell-D_x)\left(2\ell-\frac{D_y}{1+r}\right) \right] = c_D+\eta\ell.
    \]

    To find a profitable subset that satisfies this area bound, we apply \Cref{lem:density-selection} to $S_F$ with $s_i=\area(i)$, $v_i=p_i$, and fraction $\lambda = \min\{1, c_D/A\}$. This yields a subset $F_D' \subseteq S_F$ with profit $p(F_D') \ge \min\{1, c_D/A\} p(S_F)$. Because the maximum area of any item in $S_F$ is bounded by $\eta\ell$, the total area of $F_D'$ is at most
    \[
     \lambda A + \max_{i \in S_F} \area(i) \le \min\{A, c_D\} + \eta\ell \le c_D + \eta\ell.
    \]
    Thus, $F_D'$ fits completely into the unstructured shrunken core.

    Finally, we restore the core to its true height $D_y$, effectively expanding the available space by a factor of $1+r$. By the resource augmentation property (\Cref{lem:augmentation-rounding}), we can restructure $F_D'$ into a subset $F_D \subseteq F_D'$ that packs into constantly many containers inside the actual core $D_x \times D_y$, whose area containers are $r$-small. This structuring costs at most a relative profit loss of $\rho(r)$, yielding
    \begin{equation}
     p(F_D) \ge (1-\rho(r)) p(F_D') \ge (1-\rho(r)) \min\{1, c_D/A\} p(S_F).
     \label{eq:sf-candidate-profit}
    \end{equation}

    To complete the proof, we must sum these profits over all four candidates $D \in \{\mathrm T, \mathrm B, \mathrm L, \mathrm R\}$ and show that $\sum_{D \in \{\mathrm T, \mathrm B, \mathrm L, \mathrm R\}} \min\{1, c_D/A\} \ge 2(1-\kappa)$.

    Define the ideal capacity $C_D \coloneqq (1 - a_D^0 - b_D^0)/2$ and let $C_D^+ \coloneqq \max\{0, C_D\}$.
    Using the lower bound for $D_x + \frac{D_y}{1+r}$ and $\ell = 1/2 + d$, we can relate $c_D$ to $C_D$:
    \begin{align*}
      c_D &\ge \ell \left( 2 - (1-\kappa)(a_D^0+b_D^0) - \frac{9\kappa}{1000} - 2\ell - \eta \right) \\
          &= \left(\frac{1}{2}+d\right) \left( 1 - (1-\kappa)(a_D^0+b_D^0) - 2d - \eta - \frac{9\kappa}{1000} \right) \\
          &= \frac{1 - (1-\kappa)(a_D^0+b_D^0)}{2} + d\left(1 - (1-\kappa)(a_D^0+b_D^0)\right) - \ell\left(2d + \eta + \frac{9\kappa}{1000}\right) \\
          &= (1-\kappa)C_D + \frac{\kappa}{2} + d\left(1 - (1-\kappa)(a_D^0+b_D^0)\right) - \ell\left(2d + \eta + \frac{9\kappa}{1000}\right).
    \end{align*}
    We bound the last three terms. By \eqref{eq:stack-bounds} and \eqref{eq:ideal-arms}, we have $a_D^0+b_D^0\le 1+\eta\le 1/(1-\kappa)$, so the term with factor $d$ is nonnegative.
    Moreover, $\ell<1$ and $2d+\eta+9\kappa/1000\le 12\kappa/1000$ by the choice of parameters in \Cref{sec:witness}.
    Hence
    \[
     c_D\ \ge\ (1-\kappa)C_D+\frac{\kappa}{2}-\frac{12\kappa}{1000}\ \ge\ (1-\kappa)C_D .
    \]
    Together with $c_D>0$, shown above, this gives $c_D\ge\max\{(1-\kappa)C_D,\,0\}=(1-\kappa)C_D^+$.

    Next, we bound the total area $A = \area(S_F)$. The long horizontal items each have width at least $1/2$ and total height $h_B+h_T$. The long vertical items each have height at least $1/2$ and total width $w_L+w_R$. Since they are disjoint from $S_F$ and all fit in the unit knapsack, the available area for $S_F$ is bounded by:
    \[
      A \le 1 - \frac{h_B + h_T}{2} - \frac{w_L + w_R}{2}.
    \]

    Now, consider the top and bottom deletion candidates ($D = \mathrm T$ and $D = \mathrm B$). Using \eqref{eq:ideal-arms}, their ideal capacities sum to
    \begin{align*}
      C_T + C_B &= \frac{1 - (w_L+w_R)/2 - h_B}{2} + \frac{1 - (w_L+w_R)/2 - h_T}{2} \\
      &= 1 - \frac{h_B + h_T}{2} - \frac{w_L + w_R}{2}.
    \end{align*}
    Therefore, $C_T + C_B \ge A$, which implies $C_T^+ + C_B^+ \ge A$.
    For any non-negative real numbers $x,y$ satisfying $x+y \ge A > 0$, we have $\min\{1, x/A\} + \min\{1, y/A\} \ge 1$. Consequently,
    \[
      \min\{1, C_T^+/A\} + \min\{1, C_B^+/A\} \ge 1.
    \]
    Because $c_D \ge (1-\kappa)C_D^+$, this gives
    \[
      \min\{1, c_T/A\} + \min\{1, c_B/A\} \ge 1 - \kappa.
    \]
    By a symmetric argument for the left and right deletion candidates ($D = \mathrm L$ and $D = \mathrm R$), we obtain $C_L + C_R \ge A$, which yields
    \[
      \min\{1, c_L/A\} + \min\{1, c_R/A\} \ge 1 - \kappa.
    \]
    Summing \eqref{eq:sf-candidate-profit} over all four candidates, we finally obtain
    \begin{align*}
      \sum_{D \in \{\mathrm T,\mathrm B,\mathrm L,\mathrm R\}} p(F_D) &\ge (1-\rho(r)) p(S_F) \sum_{D \in \{\mathrm T,\mathrm B,\mathrm L,\mathrm R\}} \min\{1, c_D/A\} \\
      &\ge 2 (1-\kappa)(1-\rho(r)) p(S_F).
    \end{align*}
\end{proof}

\begin{proof}[Proof of \Cref{lem:ring}]
With the individual components established, we can now assemble the final packing and bound its profit.
For each candidate $D \in \{\mathrm T, \mathrm B, \mathrm L, \mathrm R\}$, we construct a combined candidate packing $\Pi_D$ consisting of:
\begin{itemize}
    \item The long items $L_D$ packed within the boundary L-region,
    \item The short thin items $S_T$ packed in the two designated containers outside the L (\Cref{lem:ring-short-thin}),
    \item The subset of short fat items $F_D$ packed in the structured core containers (\Cref{lem:ring-short-fat}).
\end{itemize}
By construction, the L-region, the two short-thin containers, and the core are pairwise interior-disjoint. Thus, $\Pi_D$ is a geometrically feasible packing.

Summing the profits of these four candidates using our previous bounds, we obtain:
\begin{align*}
    \sum_{D \in \{\mathrm T, \mathrm B, \mathrm L, \mathrm R\}} p(\Pi_D)
    &\ge 3p(L_T) + 2(1-\kappa)p(L_F) + 4p(S_T) + 2(1-\kappa)(1-\rho(r))p(S_F).
\end{align*}

Let $\Pi_R$ be the most profitable of these four existential candidates.
Its profit is at least their average. This gives the structural lower bound:
\begin{align*}
    p(\Pi_R)
    &\ge \frac{3}{4}p(L_T) + p(S_T) + \frac{1-\kappa}{2}p(L_F) + \frac{(1-\kappa)(1-\rho(r))}{2}p(S_F).
\end{align*}

To simplify this expression, we apply the inequality $(1-\kappa)(1-\rho(r)) \ge 1 - \kappa - \rho(r)$. Because $p(L_F) + p(S_F) \le p(O) = P$, the combined error terms subtract at most $\frac{\kappa+\rho(r)}{2}P$ from the total. This yields:
\begin{align*}
    p(\Pi_R)
    &\ge \frac{3}{4}p(L_T) + p(S_T) + \frac{1}{2}\bigl(p(L_F) + p(S_F)\bigr) - \frac{\kappa+\rho(r)}{2}P.
\end{align*}

Recall our global profit definitions: $p(L_T) = l$, $p(S_T) = t - l$, and $p(L_F) + p(S_F) = f - g$. Substituting these into the inequality gives:
\begin{align*}
    p(\Pi_R)
    &\ge \frac{3}{4}l + (t - l) + \frac{1}{2}(f - g) - \frac{\kappa+\rho(r)}{2}P \\
    &= t - \frac{1}{4}l + \frac{1}{2}(f - g) - \frac{\kappa+\rho(r)}{2}P.
\end{align*}

Finally, our parameter choices \eqref{eq:ring-parameters} ensure that $\kappa = \xi/4$ and $\rho(r) \le \xi/4$. Therefore, the combined error fraction is $\frac{\kappa+\rho(r)}{2} \le \frac{\xi}{4} < \xi$, which establishes the profit bound of \Cref{lem:ring}:
\[
    p(\Pi_R) \ge t - \frac{1}{4}l + \frac{1}{2}(f - g) - \xi P.
\]

It remains to verify the structural properties of $\Pi_R$. All its items belong to $J$: the long items to $L_T\cup L_F$, and the short items to $S_T\cup S_F$. The deleted stack may be any of the four, so the L lies at one of the four corners of $K$; after a reflection, as discussed in \Cref{sec:containers}, it lies at the bottom-left corner. The long items of $J$ are horizontal or vertical and lie in the L, and the short items lie in containers in $[a_D,1]\times[b_D,1]$, so $\Pi_R$ is an L-and-container packing. The arm thicknesses $a_D$ and $b_D$ lie in $\Lambda\cup\{0\}$ by the rounding above. The packing uses the two containers for $S_T$, which are horizontal and vertical, and the containers of \Cref{lem:ring-short-fat} for $F_D$, which come from one application of \Cref{lem:augmentation-rounding} with parameter $r$. Hence the number of containers is a constant, and every area container has smallness at most $r\le\kappa/1000\le\kappa/4$. This completes the proof of \Cref{lem:ring}.
\end{proof}

\section{Proof of the Anchor Bound (\texorpdfstring{\Cref{lem:anchor}}{Lemma \ref{lem:anchor}})}\label{app:anchor}
In this section, we prove the anchor bound. We keep the items of $G$, which are large in both dimensions and hence constantly many, at their positions as \emph{anchors}, and use them to define a protected grid. Relative to this grid, every other item is horizontal, vertical, or small. We construct two candidate container packings around the anchors: one keeps the horizontal and the small items, the other the vertical and the small items. The better of the two satisfies the bound of \Cref{lem:anchor}. The construction uses the augmentation parameter $r$ from~\eqref{eq:ring-parameters}, so that $\rho(r)=C_{\rm RA}r\le\xi/4=\kappa$ and $r\le\kappa/1000$.
Recall that $P$ is the total profit of the witness.

\anchorlemma*

\subsection{The Anchor Packing}
We keep every item of $G$ in a singleton container and construct two packings around the protected items. One favors horizontal items and the other favors vertical items. Both retain almost all profit from a temporary small-item class. Their average gives the third inequality.

    Every rectangle $i\in G$ satisfies $w_i,h_i>\eta$, so $w_i h_i>\eta^2$. Since the rectangles of $O$ are nonoverlapping in the unit square, $|G|<1/\eta^2$. For fixed $\eta$, this is a constant. If $P=0$, keeping $G$ in singleton containers proves \Cref{lem:anchor}. Assume $P>0$.

    We use the protected grid of \Cref{def:protected-grid}, starting with $A=G$. The protected set may be enlarged, but its items always keep their positions in $O$. All transformed dimensions below refer to the uniform coordinate map of the current grid.

    The following lemma states that we can partition the optimal witness $O$ into five distinct groups:
    \begin{itemize}
        \item Protected Anchors $A$: A constant-sized set of items that define a grid. It includes the items in $G$ plus a few extra troublesome items.
        \item Horizontal items $\mathcal{H}$: Items that are long in width ($\widetilde w_i > \delta_{\rm a}$) but short in height ($\widetilde h_i\le \mu$). The lemma guarantees these items will not cross any horizontal grid lines defined by the anchors.
        \item Vertical items $\mathcal{V}$: Items that are short in width ($\widetilde w_i\le \mu$) but long in height ($\widetilde h_i> \delta_{\rm a}$). They will not cross any vertical grid lines.
        \item Small items $\mathcal{S}$: Items that are short in both dimensions ($\max\{\widetilde w_i, \widetilde h_i\}\le \mu$).
        \item Discarded items $D$: A set of problematic items that we do not pack. We obtain a guarantee that the profit loss here is small: $p(D) \le 2\kappa P$.
    \end{itemize}
    Note that no surviving item has a dimension within $(\mu, \delta_{\rm a}]$.

    \begin{lemma}[Anchor grid and temporary classes]
    \label{lem:anchor-grid}
    There are a constant-size protected set $A\supseteq G$, thresholds $0<\mu<\delta_{\rm a}$, and a partition
    \begin{equation}
    \label{eq:anchor-partition}
     O=A\dotcup\mathcal H\dotcup\mathcal V\dotcup\mathcal S\dotcup D
    \end{equation}
    such that $p(D)\le2\kappa P$, $m\mu\le\kappa^2/1000$, and
    \[
    \begin{array}{c|cc}
     &\widetilde w_i&\widetilde h_i\\ \hline
    \mathcal H&>\delta_{\rm a}&\le\mu\\
    \mathcal V&\le\mu&>\delta_{\rm a}\\
    \mathcal S&\le\mu&\le\mu
    \end{array}
    \]
    Every item of $\mathcal H$ lies in one grid row, and every item of $\mathcal V$ lies in one grid column.
\end{lemma}
    \begin{proof}
    For the current protected set $A$, let $m = \max\{m_x, m_y\}$ be the maximum number of rows or columns in either dimension. We define
    \[
     \beta_{\rm a}=\min\left\{\frac12,\frac{\kappa^2}{1000m}\right\},
     \qquad q=\left\lceil\frac2\kappa\right\rceil.
    \]
    Apply \Cref{lem:weighted-gap} to the two transformed side lengths and the $q$ intervals $(\beta_{\rm a}^{j+2},\beta_{\rm a}^{j+1}]$, $j=0,\ldots,q-1$, that is, with $2$ measurements and $q$ intervals. Choose an interval $(\mu,\delta_{\rm a}]$ whose intermediate-item set $M \subseteq O \setminus A$ has profit at most $\kappa P$. This gives $m\mu\le\kappa^2/1000$ and $\mu<1/m$. Remove $M$.

    For all items outside $A \cup M$, we classify them into sets $\mathcal{H}, \mathcal{V},$ and $\mathcal{S}$ according to the table in the lemma statement. Since the gap $(\mu, \delta_{\rm a}]$ was removed, no item has a dimension in that range. However, some items may violate the desired grid structure. We define the exception set $E \subseteq O\setminus(A\cup M)$ to contain:
    \begin{enumerate}
        \item Items that are large in both dimensions (both transformed sides greater than $\delta_{\rm a}$).
        \item Horizontal items whose interiors cross an internal horizontal grid line.
        \item Vertical items whose interiors cross an internal vertical grid line.
    \end{enumerate}
    Because these exceptions are geometrically large in at least one dimension, there is limited physical space for them. The transformed unit square can only pack fewer than $1/\delta_{\rm a}^2$ items of the first type. Any items from $\mathcal{H}$ that cross a specific horizontal grid line must lie side-by-side without overlapping. Since the total transformed width of the knapsack is $1$, and each item in $\mathcal{H}$ has a transformed width strictly greater than $\delta_{\rm a}$, fewer than $1/\delta_{\rm a}$ items can meet that line. The vertical argument is identical. Summing these bounds across the $m_x - 1$ internal vertical lines and $m_y - 1$ internal horizontal lines, the total number of exceptions is strictly bounded by a constant:
    \[
     |E|<1/\delta_{\rm a}^2+\frac{m_x+m_y-2}{\delta_{\rm a}}.
    \]

    Apply \Cref{lem:protection} with $X=O$, initial protected set $G$, and $\theta=\kappa$; this is allowed since $\delta_{\rm a}\ge\beta_{\rm a}^q$ and $m\le2|A|+1$, so the above bound on $|E|$ depends only on $|A|$ and $\kappa$. Restart the grid and classification whenever $p(E)>\kappa P$. In the final round put $D=M\cup E$ and classify the remaining items into $\mathcal H,\mathcal V,\mathcal S$. Only that round's sets are discarded, so $p(D)\le2\kappa P$. No protected item from $A$ is ever discarded. Because $M$ was removed, all remaining items cleanly fit the dimensional bounds for $\mathcal{H}, \mathcal{V},$ and $\mathcal{S}$. Because $E$ was removed, every item in $\mathcal{H}$ lies entirely within a single grid row, and every item in $\mathcal{V}$ lies entirely within a single grid column.
\end{proof}

The classes $\mathcal H,\mathcal V,\mathcal S$ are used only in this proof. They do not replace the fixed classes $F,T,L_T,L_F,S_T,S_F$. In particular, $\mathcal S$ refers to small transformed dimensions.

Next, we construct the candidate that favors horizontal items, i.e., that packs items from $A\cup\mathcal H\cup\mathcal S$. Note that $\mathcal H$ is not the set of all horizontal items but the set of those kept in the previous step. The candidate that favors vertical items can be derived analogously as the setting is symmetric. Thus, the analysis focuses on the horizontal case.

We keep the grid defined by the anchors $A$. Within a grid row, every protected item either covers the whole row height or is absent. The free space is therefore a union of rectangular \emph{free components}, each consisting of consecutive cells in that row. There are $O(|A|^2+1)$ such components in total. Let $R_H\subseteq\mathcal S$ be the items whose interiors cross a horizontal grid line. Defer them. Every other item of $\mathcal H\cup\mathcal S$ lies in one free component. For a component $B$ of width $u$ and height $v$, define
\[
 J_B:=\{i\in\mathcal H\cup(\mathcal S\setminus R_H):
                          i\text{ is contained in }B\}.
\]

\begin{lemma}[Packing the resident items]
\label{lem:anchor-residents}
There is a subset of $J_B$ that has a container packing inside $B$ with constantly many containers, whose area containers have smallness at most $r$, of profit at least $(1-3\kappa)p(J_B)$, that leaves the top strip $T_B$ of size $u\times\kappa v/2$ empty.
\end{lemma}

\begin{figure}[htbp]
    \centering
    \begin{tikzpicture}[scale=.87,font=\small]
     \begin{scope}
      \fill[pale!35] (0,0) rectangle (3.6,3.2);
      \fill[danger!22] (0,1.2) rectangle (3.6,2);
      \fill[blueitem!75,draw=blueedge,thick] (.15,.25) rectangle (3.35,.5);
      \fill[blueitem!75,draw=blueedge,thick] (.5,.85) rectangle (3.1,1.05);
      \fill[thinitem!75,draw=thinedge,thick] (.2,.65) rectangle (.48,.83);
      \fill[blueitem!75,draw=blueedge,thick] (.25,1.45) rectangle (3.3,1.75);
      \draw[danger,very thick] (1.5,1.4)--(2,1.8) (1.5,1.8)--(2,1.4);
      \fill[blueitem!75,draw=blueedge,thick] (.25,2.45) rectangle (3.2,2.7);
      \fill[thinitem!75,draw=thinedge,thick] (2.65,2.95) rectangle (2.9,3.1);
      \draw[thick] (0,0) rectangle (3.6,3.2);
      \draw[danger,dashed] (0,1.2)--(3.6,1.2) (0,2)--(3.6,2);
      \draw[<->,>=Stealth] (-.25,1.2)--node[left] {$\kappa v$}(-.25,2);
      \node at (1.8,-.45) {(a) Delete a strip};
      \node[anchor=south west] at (0,3.28) {$B$};
     \end{scope}
     \draw[->,>=Stealth,thick] (3.8,1.6)--(4.45,1.6);
     \begin{scope}[xshift=4.7cm]
      \fill[pale!35] (0,0) rectangle (3.6,2.4);
      \draw[muted,dashed] (0,2.4)--(0,3.2)--(3.6,3.2)--(3.6,2.4);
      \fill[blueitem!75,draw=blueedge,thick] (.15,.25) rectangle (3.35,.5);
      \fill[blueitem!75,draw=blueedge,thick] (.5,.85) rectangle (3.1,1.05);
      \fill[thinitem!75,draw=thinedge,thick] (.2,.65) rectangle (.48,.83);
      \fill[blueitem!75,draw=blueedge,thick] (.25,1.65) rectangle (3.2,1.9);
      \fill[thinitem!75,draw=thinedge,thick] (2.65,2.15) rectangle (2.9,2.3);
      \draw[thick] (0,0) rectangle (3.6,2.4);
      \node[align=center] at (1.8,-.6) {(b) Close the gap\\$u\times(1-\kappa)v$};
     \end{scope}
     \draw[->,>=Stealth,thick] (8.5,1.6)--(9.15,1.6);
     \begin{scope}[xshift=9.4cm]
      \fill[pale!35] (0,0) rectangle (3.6,2.8);
      \fill[thinitem!40,draw=thinedge,thick] (0,2.8) rectangle (3.6,3.2);
      \fill[pale!85,draw=blueedge,thick] (.1,.1) rectangle (3.5,1.0);
      \fill[pale!85,draw=blueedge,thick] (.1,1.1) rectangle (1.5,2.5);
      \fill[pale!85,draw=blueedge,thick] (1.6,1.1) rectangle (3.5,2.5);
      \node at (1.8,.55) {$C_1$};
      \node at (.8,1.8) {$C_2$};
      \node at (2.55,1.8) {$C_3$};
      \node at (1.8,3) {$T_B$};
      \draw[thick] (0,0) rectangle (3.6,3.2);
      \draw[<->,>=Stealth] (3.85,2.8)--node[right] {$\kappa v/2$}(3.85,3.2);
      \node[align=center] at (1.8,-.6) {(c) Containers and\\reserved space};
     \end{scope}
    \end{tikzpicture}
    \caption{Inside a free component $B$, delete the items intersecting
    a strip and shift the items above it downward. Resource augmentation
    then gives containers below the reserved strip $T_B$.
    The pale boxes in (c) represent containers. All moves stay inside
    $B$, so protected items are unaffected. Schematic, not to scale.}
    \label{fig:anchor-compression}
    \end{figure}
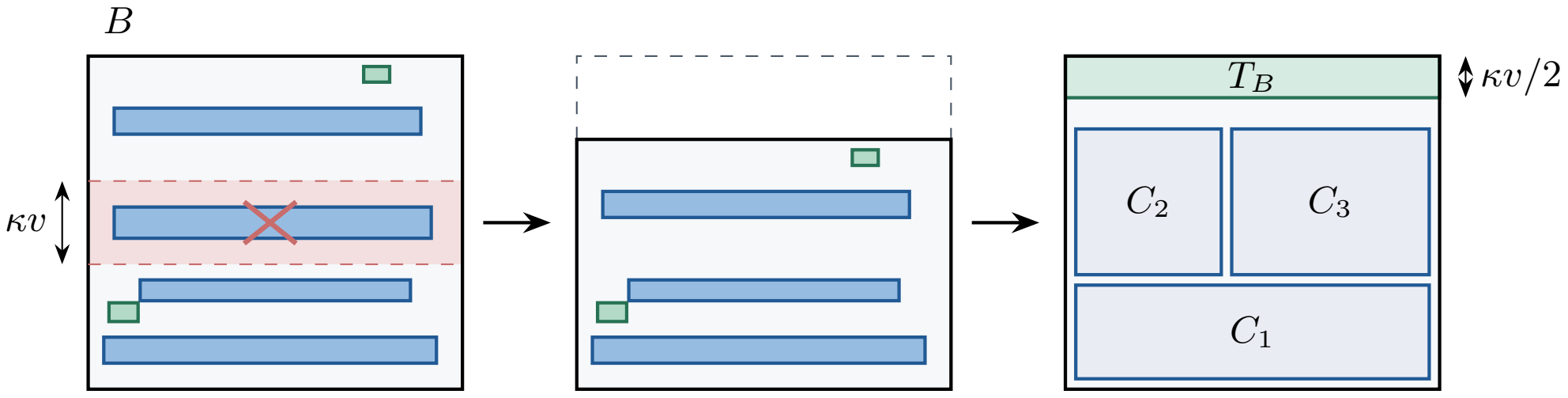

\begin{proof}
We first free a horizontal strip of $B$ using \Cref{lem:cheap-strip} and then
convert the remaining packing into containers by resource augmentation
(see \Cref{fig:anchor-compression}).

The map $f_y$ is affine on the row of $B$, so every resident item has
\[
 h_i=m_y\widetilde h_i v\le m\mu v.
\]
Apply \Cref{lem:cheap-strip} with $\varphi=\kappa$ and $\beta=m\mu$. Since $(\kappa+m\mu)/(1-\kappa)\le2\kappa$, deleting a suitable strip loses at most $2\kappa p(J_B)$. Closing the gap packs the survivors in $u\times(1-\kappa)v$.

We now have an unstructured but feasible packing. Apply \Cref{lem:augmentation-rounding} with $r$. Since $\rho(r)\le\kappa$ and $r\le\kappa/1000$, the resulting containers retain profit at least
\[
 (1-\rho(r))(1-2\kappa)p(J_B)\ge(1-3\kappa)p(J_B)
\]
and fit in
\[
 u\times(1-\kappa)(1+r)v
 \subseteq u\times(1-\kappa/2)v.
\]
Place them at the bottom of $B$. This leaves $T_B$ free and changes no protected item.
\end{proof}

\begin{figure}[ht]
    \centering
    \begin{tikzpicture}[scale=.87,font=\small]
     \fill[pale!30] (0,0) rectangle (4,2.8);
     \fill[thinitem!25] (0,0) rectangle (4,.35);
     \fill[thinitem!25] (0,2.45) rectangle (4,2.8);
     \draw[muted,dashed] (-.2,0)--(4.35,0) (-.2,2.8)--(4.35,2.8);
     \draw[muted,dashed] (0,-.3)--(0,3.1) (4,-.3)--(4,3.1);
     \draw[thick] (0,0) rectangle (4,2.8);
     \fill[thinitem!75,draw=thinedge,thick] (.65,2.52) rectangle (1.25,2.92);
     \fill[thinitem!75,draw=thinedge,thick] (2,-.12) rectangle (2.45,.24);
     \fill[thinitem!75,draw=thinedge,thick] (3.65,2.58) rectangle (4.15,2.90);
     \node[font=\scriptsize] at (.95,2.72) {1};
     \node[font=\scriptsize] at (2.225,.06) {2};
     \node[font=\scriptsize] at (3.9,2.74) {3};
     \node at (2,1.4) {$C$};
     \draw[<->,>=Stealth] (-.35,2.45)--node[left] {$m\mu h(C)$}(-.35,2.8);
     \node at (2,-.6) {(a) Maximum-overlap cell};
     \draw[->,>=Stealth,thick] (4.6,1.4)--node[above] {NFDH}(5.9,1.4);
     \begin{scope}[xshift=6.3cm]
      \fill[pale!30] (0,0) rectangle (4.5,2.2);
      \fill[thinitem!25,draw=thinedge,thick] (0,2.2) rectangle (4.5,2.8);
      \fill[pale!85,draw=blueedge,thick] (.1,.1) rectangle (4.4,.8);
      \fill[pale!85,draw=blueedge,thick] (.1,.9) rectangle (2.1,2.05);
      \fill[pale!85,draw=blueedge,thick] (2.2,.9) rectangle (4.4,2.05);
      \node at (2.25,.45) {containers from $J_B$};
      \fill[thinitem!75,draw=thinedge,thick] (.2,2.2) rectangle (.8,2.6);
      \fill[thinitem!75,draw=thinedge,thick] (.9,2.2) rectangle (1.35,2.56);
      \fill[thinitem!75,draw=thinedge,thick] (1.45,2.2) rectangle (1.95,2.52);
      \node[font=\scriptsize] at (.5,2.4) {1};
      \node[font=\scriptsize] at (1.125,2.38) {2};
      \node[font=\scriptsize] at (1.7,2.36) {3};
      \node at (3.8,2.5) {$T_B$};
      \draw[thick] (0,0) rectangle (4.5,2.8);
      \node at (2.25,-.6) {(b) Reinsert in the strip of $B$};
     \end{scope}
    \end{tikzpicture}
    \caption{Deferred items overlap the top or bottom bands of their
    assigned cell $C$. Charge each whole item to a maximum-overlap
    cell, then pack the items assigned to its component $B$ into
    $T_B$. The numbered rectangles keep their dimensions.
    The drawing shows the placement before inward rounding.}
    \label{fig:anchor-reinsertion}
    \end{figure}
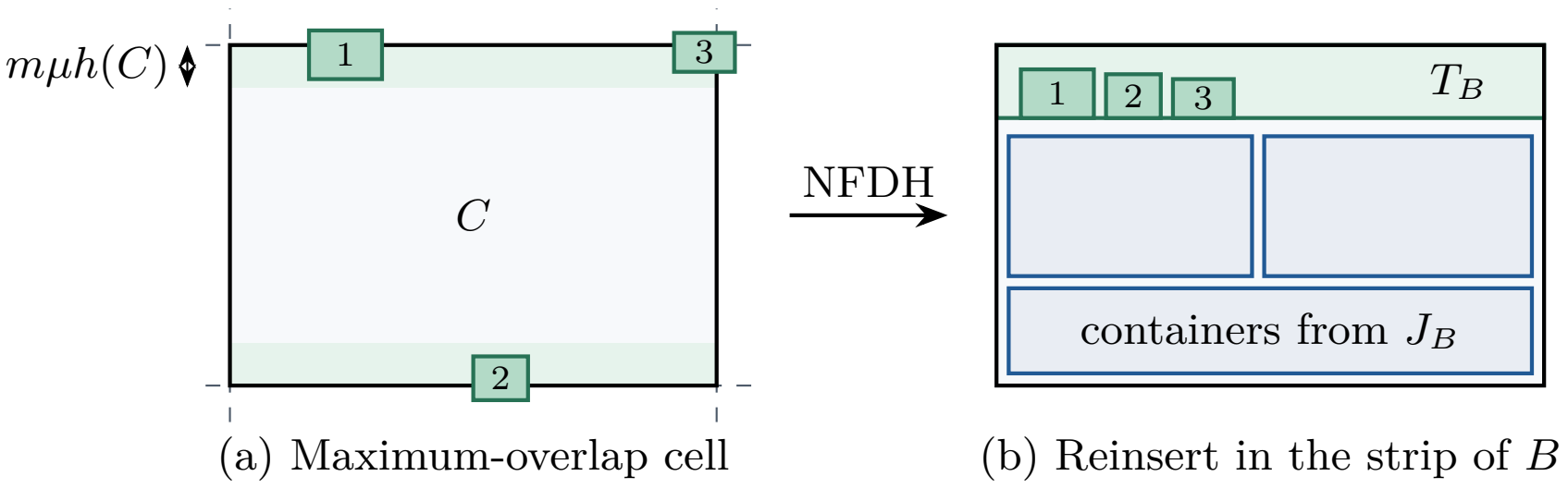

    Now we consider the prior deferred small items $R_H$. Assign each item $i\in R_H$ to a grid cell $C$ maximizing its original overlap $\area(i\cap C)$. Assign it also to the free component $B$ containing $C$. For a component $B$, write $R_B$ for its assigned items. We pack a subset of these items into the assigned components without losing too much profit. See \Cref{fig:anchor-reinsertion} for a visualization.
    \begin{lemma}[Deferred-item bounds] \label{lem:anchor-deferred}
    If $B$ has width $u$ and height $v$, then $\area(R_B)\le8m\mu uv$ and for all $i \in R_B$, it holds $w_i\le2m\mu u$ and $h_i\le2m\mu v$.
    \end{lemma}
    \begin{proof}
    Items of $\mathcal S$ are locally $m\mu$-small in the protected grid. Apply \Cref{lem:grid-assignment} with $\nu=m\mu$. It gives the full side bounds relative to the assigned cell, and hence relative to $B$. Since the items of $R_H$ cross horizontal grid lines, the full area assigned to a cell $C$ is at most $8m\mu\area(C)$. Summing over the cells of $B$ proves the area bound.
    \end{proof}

    \begin{lemma}[Reinserting the deferred items]
    \label{lem:anchor-small-packing}
    For each component $B$, a subset of $R_B$ of profit at least $(1-\kappa)p(R_B)$ can be packed into a single container inside the reserved strip $T_B$, which is a horizontal or vertical container, or an area container with smallness at most $\kappa/11$.
    \end{lemma}
    \begin{proof}
        If $R_B = \emptyset$, the lemma holds immediately without packing any items. Thus, assume $|R_B| \ge 1$.
        Recall that the reserved strip $T_B$ has width $u$ and height $\kappa v / 2$. By \Cref{lem:anchor-deferred} and $m\mu\le\kappa^2/1000$, we evaluate the size of any item $i \in R_B$ relative to $T_B$:
        \[
         \frac{w_i}{u}\le2m\mu\le\frac{\kappa}{12},\qquad
         \frac{h_i}{\kappa v/2}\le\frac{4m\mu}{\kappa}
         \le\frac{\kappa}{250}<\frac{\kappa}{12}.
        \]
        Moreover,
        \[
         \frac{\area(R_B)}{\area(T_B)}
         \le\frac{16m\mu}{\kappa}\le\frac{16\kappa}{1000}<1.
        \]
        Thus $R_B$ is a $(\kappa/12)$-small area assignment to $T_B$.
        By the third case of \Cref{lem:container-rounding}, with $\sigma=\kappa/12$, it has a feasible packing there of profit at least $(1-\kappa/2)p(R_B)\ge(1-\kappa)p(R_B)$.
        The packing uses one container, which is a horizontal or vertical container, or an area container with smallness $\frac{\kappa/12}{1-\kappa/12}\le\frac\kappa{11}$.
        \Cref{fig:anchor-reinsertion} illustrates the reserved-space construction.
    \end{proof}

\begin{proof}[Proof of \Cref{lem:anchor}]
    We now assemble the final packing by comparing two coordinate-symmetric candidates: a horizontal candidate $\Pi_{\rm hor}$ and a vertical candidate $\Pi_{\rm ver}$.

    In the horizontal construction, the sets of resident items $J_B$ across all free components $B$ form a partition of $\mathcal H \dotcup (\mathcal S \setminus R_H)$, while the deferred sets $R_B$ partition the remaining small items $R_H$. Keeping the anchors of $A$ fixed in singleton containers and applying \Cref{lem:anchor-residents,lem:anchor-small-packing} to every free component gives a total profit of:
    \begin{align*}
     p(\Pi_{\rm hor}) &\ge p(A) + (1-3\kappa)p\bigl(\mathcal H \dotcup (\mathcal S \setminus R_H)\bigr) + (1-\kappa)p(R_H) \\
     &\ge p(A) + (1-3\kappa)\Bigl(p(\mathcal H) + p(\mathcal S) - p(R_H)\Bigr) + (1-\kappa)p(R_H) \\
     &\ge p(A) + p(\mathcal H) + p(\mathcal S) - 3\kappa\Bigl(p(\mathcal H) + p(\mathcal S)\Bigr) \\
     &\ge p(A) + p(\mathcal H) + p(\mathcal S) - 3\kappa P.
    \end{align*}

    For the vertical candidate, use grid columns, defer items of $\mathcal S$ crossing vertical grid lines, and reserve a side strip in every free component. The coordinate-symmetric construction gives
    \[
     p(\Pi_{\rm ver})
     \ge p(A)+p(\mathcal V)+p(\mathcal S)-3\kappa P.
    \]

    Let $\Pi_Q$ be the candidate achieving the higher profit. Taking the average of their profit bounds, we obtain:
    \[
     p(\Pi_Q) \ge p(A) + \frac{1}{2}\bigl(p(\mathcal H) + p(\mathcal V)\bigr) + p(\mathcal S) - 3\kappa P.
    \]
    By \Cref{lem:anchor-grid}, we have $p(\mathcal H) + p(\mathcal V) = P - p(A) - p(\mathcal S) - p(D)$, $p(D)\le2\kappa P$, and $G\subseteq A$.
    Thus,
    \begin{align*}
     p(\Pi_Q) &\ge p(A) + \frac{1}{2}\bigl(P - p(A) - p(\mathcal S) - p(D)\bigr) + p(\mathcal S) - 3\kappa P \\
     &= \frac{1}{2}\bigl(P + p(A) + p(\mathcal S) - p(D)\bigr) - 3\kappa P \\
     &\ge \frac{1}{2}\bigl(P + g - 2\kappa P\bigr) - 3\kappa P \\
     &= \frac{1}{2}(P + g) - 4\kappa P.
    \end{align*}
    Finally, using $\xi = 4\kappa$, we establish the bound of \Cref{lem:anchor}:
    \[
     p(\Pi_Q) \ge \frac{1}{2}(P + g) - \xi P.
    \]
    Both candidates keep every item of $A$, hence every item of $G$.

It remains to verify the structural properties of $\Pi_Q$. The protected set $A$ has constant size by \Cref{lem:anchor-grid}, so there are constantly many free components. Each free component contributes the containers of \Cref{lem:anchor-residents}, which come from one application of \Cref{lem:augmentation-rounding} and are therefore constantly many, and the single container of \Cref{lem:anchor-small-packing}. Together with the singleton containers of $A$, the number of containers is a constant. Every area container has smallness at most $\max\{r,\kappa/11\}\le\kappa/4$, since $r\le\kappa/1000$. This completes the proof of \Cref{lem:anchor}.
\end{proof}

\section{The Parameters}\label{app:parameters}
We collect the parameters of the paper in the order in which they are chosen, and check that the number $c$ of containers used by the algorithm depends only on $\eps$. Write $N(s)$ for the number of containers of \Cref{lem:augmentation-rounding} with parameter $s$, as in \Cref{app:boxes-containers}. Besides $\eps$, the parameters depend on the absolute constants $C_{\rm RA}$ and $r_{\rm RA}$ of \Cref{lem:augmentation-rounding} and $c_Z$ of \Cref{app:corridor-parameters}.

\paragraph*{Order of the choices.}
\begin{enumerate}
 \item \emph{Accuracy} (\Cref{sec:alg}). $\bar\eps=\min\{\eps,1\}$, $\xi=\bar\eps/200$ and $\kappa=\xi/4$.
 \item \emph{Common parameters} (\Cref{sec:witness,sec:alg}). $\tau=\eta=d=\kappa/1000$, $m_\gamma=\lceil1000/\kappa\rceil$ and $\gamma=1/m_\gamma$; hence also $\ell=\frac12+d$.
 \item \emph{Internal parameters of the three constructions.} They depend only on the parameters of the first two steps.
 \begin{itemize}
  \item \emph{Ring and anchor} (\Cref{app:ring,app:anchor}). We take $r\coloneqq\min\{r_{\rm RA},\kappa/1000,\xi/(4C_{\rm RA})\}$, the largest value allowed by~\eqref{eq:ring-parameters}. The anchor construction also uses $q=\lceil2/\kappa\rceil$ and, in each round of its protection loop, chooses $\beta_{\rm a}$, $\mu$ and $\delta_{\rm a}$ from $\kappa$ and the current grid (\Cref{lem:anchor-grid}).
  \item \emph{Corridor} (\Cref{app:corridor-parameters}). First $\varphi$, $\beta$, $\alpha$, $N(\alpha)$, $\eps_{\rm cor}$, $k_{\rm gap}$, $\theta$ and $a_0$, which depend only on $\kappa$ and $d$. Then, for every size $s$ of the protected set and every candidate threshold, the quantities of item~3 of \Cref{def:params}, which depend on $s$, the candidate, $\kappa$ and $\tau$. In each round of the protection loop, $\eps_{\rm large}$, $\eps_{\rm box}$ and $\eps_{\rm small}$ are then chosen as in item~4 of \Cref{def:params}.
 \end{itemize}
 \item \emph{Number of containers.} $c$ is an upper bound on the number of containers in \Cref{lem:ring,lem:corridor,lem:anchor}; see below.
 \item \emph{Search parameters} (\Cref{sec:alg}). $\eps_{\rm S}=2\kappa$, $\delta=\kappa/2$, $k=\lceil1/\eps_{\rm S}\rceil$ and $\Lambda=\{j\gamma:j\in[m_\gamma]\}$; the searches also use the thresholds $\ell$ and $\eta$ of step~2.
\end{enumerate}
The only parameters chosen per instance are those chosen per round of a protection loop, and they are used only in the proofs of the structural lemmas. No structural lemma uses $c$ or the parameters of step~5, so choosing them last is not circular.

\paragraph*{The number of containers.}
We bound the number of containers of each structured packing by a quantity that depends only on the parameters of steps~1--3 and not on the instance; $c$ is the maximum of the three bounds. For a protection loop with exception bound $b$, let $\bar b(s)\coloneqq\max_{s'\le s}b(s')$, which is nondecreasing. By the proof of \Cref{lem:protection}, a loop started with $|A_0|=s_0$ and threshold $\theta$ ends with a protected set of size at most $K_{\lceil1/\theta\rceil}$, where $K_0=s_0$ and $K_{j+1}=K_j+\bar b(K_j)$.
\begin{itemize}
 \item \emph{Ring.} $\Pi_R$ has the two containers of $S_T$ and the containers of one application of \Cref{lem:augmentation-rounding} with parameter $r$, so at most $2+N(r)$ containers (\Cref{app:ring}).
 \item \emph{Corridor.} Let $b$ be the function of property~2 of \Cref{lem:params}, and let $s^*\coloneqq K_{\lceil1/\kappa\rceil}$ for $s_0=0$. The final protected set $U$ has $|U|\le s^*$, and $\Pi_B$ is the packing of one order in the final round, so it has at most $\bar b(s^*)$ containers.
 \item \emph{Anchor.} The protection loop of \Cref{lem:anchor-grid} starts with $A_0=G$, where $|G|<1/\eta^2$, and has exception bound $b_{\rm a}(s)\coloneqq\beta_s^{-2q}+4s\,\beta_s^{-q}$, where $\beta_s\coloneqq\min\{\frac12,\kappa^2/(1000(2s+1))\}$, since $m\le2s+1$ gives $\beta_{\rm a}\ge\beta_s$, $\delta_{\rm a}\ge\beta_{\rm a}^q\ge\beta_s^q$ and $m_x+m_y-2\le4s$. Let $s^*_{\rm a}\coloneqq K_{\lceil1/\kappa\rceil}$ for $s_0=\lceil1/\eta^2\rceil$ and $b=b_{\rm a}$. The free components of the final grid are unions of cells, so there are at most $(2s^*_{\rm a}+1)^2$ of them, and each receives the containers of one application of \Cref{lem:augmentation-rounding} with parameter $r$ and one further container (\Cref{lem:anchor-residents,lem:anchor-small-packing}). So $\Pi_Q$ has at most $s^*_{\rm a}+(2s^*_{\rm a}+1)^2(N(r)+1)$ containers.
\end{itemize}
Each of these bounds is obtained from the parameters of steps~1--3 by finitely many explicit operations, and from the function $N$ and the corridor bound $c_0$ of \Cref{lem:protected-decomp}, which come from \cite{GGIHKW21} and are not specified there. So $c$ is a constant for every fixed $\eps$, which is all that the running-time bound of \Cref{sec:alg} uses.

\end{document}